\documentclass[12pt]{article}

\usepackage{amsfonts}
\usepackage{amssymb}
\usepackage{graphicx}
\usepackage{amsmath}
\usepackage[bottom]{footmisc}
\usepackage{xcolor}
\usepackage{natbib}
\usepackage{rotating}
\usepackage{bm}
\usepackage{booktabs}
\usepackage{float}

\usepackage{setspace}
\renewcommand{\baselinestretch}{1.3}
\newcommand{\bc}{\begin{center}}
	\newcommand{\ec}{\end{center}}
\newcommand{\be}{\begin{equation}}
	\newcommand{\ee}{\end{equation}}
\newcommand{\bea}{\begin{eqnarray}}
	\newcommand{\eea}{\end{eqnarray}}
\newcommand{\bean}{\begin{eqnarray*}}
	\newcommand{\eean}{\end{eqnarray*}}

\newtheorem{proposition}{Proposition}

\newcounter{pkt}

\def\EE{\mathord{I\kern-.35em E}}
\def\PP{\mathord{I\kern-.3em P}}
\def\QQ{\mathord{Q\kern-5pt\hbox{\raise1.1pt\hbox{\vrule height5pt}}\kern5pt}}
\def\RR{\mathord{I\kern-.3em R}}

\newcounter{saveeqn}

\begin{document}

\title{\vspace*{-0.7 in} \textbf{Mixed-Frequency Considerations for Functional VARs}}
	
\author{Stephanie Ettmeier\thanks{
		\setlength{\baselineskip}{4mm}  
		Correspondence: S. Ettmeier: CERGE-EI,  a joint workplace of Charles University and the Economics Institute of the Czech Academy of Sciences, Politick\'ych v\v{e}z\v{n}u 7, 111 21 Prague, Czech Republic.
		Email: stephanie.ettmeier@cerge-ei.cz. 
		C.H. Kim: Humboldt-Universit\"at zu Berlin and Berlin School of Economics, Spandauer Stra{\ss}e 1, 10178 Berlin, Germany.
		Email: chi.hyun.kim@hu-berlin.de.
		F. Schorfheide: Department of Economics, University of Pennsylvania, Philadelphia, PA 19104-6297, USA. Email: schorf@ssc.upenn.edu. 
		The work on this paper was supported by the Czech Science Foundation grant No. 26-22994I and completed with institutional support RVO 67985998 from the Czech Academy of Sciences. Financial support from the UNCE project (UNCE24/SSH/020) is gratefully acknowledged. We thank Minsu Chang and Michael Tran as well as participants at various seminars and conferences for helpful comments and suggestions.} \\
	{\em \small CERGE-EI}
	\and Chi Hyun Kim \\ {\em \small Humboldt-Universit\"at zu Berlin}
	\and Frank Schorfheide \\
	{\em \small University of Pennsylvania}, \\ {\em \small CEPR, PIER, NBER} }

\date{This Version: \today \\}

\maketitle

\begin{abstract}
We extend the functional vector autoregression (fVAR), which models cross-sectional densities jointly with macroeconomic aggregates, to a mixed-frequency setting via state-space methods and distinguish two sources of information loss: low-frequency sampling of the cross-section, and observation of yearly averages in place of period-level outcomes. Using an analytical decomposition, simulation experiments, and German administrative earnings data (SIAB), we show that low-frequency sampling introduces only minor distortions under sufficient shrinkage, whereas temporal aggregation can distort estimated distributions and impulse responses when idiosyncratic volatility is high relative to the heterogeneity of unit-specific means. Under weak shrinkage, low-frequency sampling can induce aliasing: spurious cycles at the sampling frequency. We show how to detect and damp such cycles, document that numerical marginal data density approximations become unreliable under weak shrinkage, and propose two \textit{ex-ante} diagnostics for temporal aggregation. (JEL C11, C32, C52, E32)
\end{abstract}


\thispagestyle{empty}

%	\clearpage

\clearpage
\setcounter{page}{1}

\section{Introduction}
\label{sec:introduction}

Fluctuations in macroeconomic aggregates have heterogeneous effects across households, workers, and firms, and a substantial literature has been concerned with the joint dynamics of macroeconomic aggregates and the cross-sectional distributions of micro-level outcomes. A prominent approach is the functional vector autoregression (fVAR) of \citet{ChangEtAl2024}, henceforth CCS. It augments a vector autoregression (VAR) for macroeconomic aggregates with the log density of a unit-level outcome and delivers impulse response functions (IRFs) of distributional statistics, such as percentiles or inequality measures, to aggregate shocks. However, a practical obstacle limits the empirical application of the fVAR. While the fVAR as developed in CCS assumes that micro and macro data are observed at the same frequency, macroeconomic aggregates are typically observed at quarterly or monthly frequency, whereas micro-level cross-sections are often available only annually or biennially\footnote{The German Socio-Economic Panel (SOEP) and the U.S. Panel Study of Income Dynamics (PSID) are annual and biennial, respectively, and the Survey of Consumer Finances is triennial; administrative data are often released as annual records.} and sometimes record temporal averages rather than period-level outcomes. 

For aggregate mixed-frequency VARs, the distinction between observing period-level and time-aggregated values of a macro variable is a  familiar measurement issue, handled cleanly by state-space methods, e.g., \cite{SchorfheideSong2015}. In the functional setting, the same distinction is qualitatively different. Letting $\bar{p}_t(\cdot)$ denote the cross-sectional density of $\bar{x}_{it}= \frac{1}{4} \sum_{q=0}^3 x_{i,t-q}$, in general $\bar{p}_t(x) \not= \frac{1}{4} \sum_{q=0}^3 p_{t-q}(x)$. 
Treating temporal averages as period-level outcomes is therefore not a measurement issue but a misspecification of the object the fVAR is designed to track. The size of this misspecification depends on the time-series properties of the unit-level processes $\{x_{it}\}_{t=1}^T$ and may differ substantially across applications: while household-level earnings might be fairly smooth over the course of a year, firm-level variables such as investment could be volatile due to lumpiness of large investments. 

Several papers combine aggregates with lower-frequency cross-sectional data, but treat temporal averages in different ways: as end-of-period levels \citep{MarcellinoRenzettiTornese2024a}, by treating the distribution of yearly averages, rather than that of period-level outcomes, as the object of interest \citep{ChangSchorfheideForthcoming, MarcellinoRenzettiTornese2024b}, or by approximating it with the average period-level densities \citep{BayerCalderonKuhn2025}.\footnote{In unpublished work, \cite{DePolisEtAl2026} use a mixed-frequency fVAR to nowcast the income distribution in the UK.}  None of these studies examines how far the density of yearly averages can deviate from that of period-level outcomes, which matters whenever the latter is the object of interest. A second problem arises even without temporal averaging: when aggregate and cross-sectional dynamics are only weakly linked, the aggregates carry little information about the unobserved quarters. In this case, the estimated model may fill these quarters with spurious cycles that are invisible in annual data, a phenomenon known as aliasing. Because the fourth-quarter observations cannot rule out such cycles, the prior has to: aliasing is a data limitation that becomes visible in the estimates when the prior imposes little shrinkage.  

Our paper makes three contributions. First, building on the mixed-frequency implementation of \citet{ChangSchorfheideForthcoming}, we distinguish between two sources of information loss: (i) low-frequency sampling (once every four quarters, throughout the paper) and (ii) temporal aggregation. Using a stylized panel first-order autoregressive, AR(1), model, we derive an analytical decomposition of the gap between the cross-sectional variance of period-level outcomes and that of their temporal averages. The size of the gap relative to the total cross-sectional variance depends on the share of cross-sectional dispersion driven by within-unit volatility (e.g., quarter-to-quarter fluctuations in an individual's earnings) relative to between-unit heterogeneity in long-run levels (e.g., persistent differences across workers due to occupation or education), scaled by a function of unit-level persistence. Second, we provide diagnostics for aliased cycles together with a way to suppress them, and show that numerical marginal data density (MDD) approximations can be unreliable for hyperparameter selection under mixed-frequency sampling. Third, we develop two practical diagnostics, a quantile-quantile (Q-Q) comparison of period-level and temporally averaged distributions and a back-of-the-envelope calculation based on a panel AR model, that allow applied researchers to assess, \textit{ex ante}, whether their data are likely to be substantially affected by temporal aggregation.

We assess the analytical results through simulation experiments and an application to German administrative earnings data from the Sample of Integrated Labour Market Biographies (SIAB). Three findings emerge. First, mixed-frequency sampling by itself, that is, observing period-level outcomes in fourth quarters (Q4) only, introduces only minor distortions, provided that the prior uses about the same amount of shrinkage as in the setting where micro observations for all quarters are available (full information, FI): the Kalman smoother bridges unobserved quarters effectively, and FI and Q4 estimates of densities and IRFs are nearly indistinguishable. Second, temporal aggregation, treating yearly averages as if they were period-level outcomes, is the dominant source of distortion. As predicted by the analytical decomposition, it is small when between-unit heterogeneity dominates and substantial when within-unit volatility dominates; in the latter case, percentiles are compressed toward the median and IRFs are attenuated and delayed at short horizons. In the German earnings data the distortion is small, and our diagnostics correctly anticipate this from features of the data alone. Third, too little shrinkage can introduce aliasing, which manifests itself in implausible high-frequency fluctuations of the densities and oscillating IRFs.

Our paper builds on two strands of literature. The first is the literature on functional VARs. The fVAR framework used in this paper was developed by CCS to estimate the effect of productivity shocks on the U.S. earnings distribution. Subsequent applications include \citet{ChangSchorfheideForthcoming} to the effects of monetary policy shocks on earnings, consumption, and financial income; \citet{Ettmeier2023} to the effects of fiscal policy shocks on household-level outcomes; and \citet{LenzaSavoia2024} to the effects of business cycle shocks on firm-level outcomes. A parallel approach represents the functional object through functional principal components rather than the sieve expansion of CCS. This approach originates with \citet{ChangParkPyun2021} and has been extended to aggregate and functional time series by \citet{ChangKimPark2025}, who examine the interaction between macroeconomic aggregates and the income distribution, and by \citet{BjornlandChangCross2026}, who study the response of the U.S. stock-return distribution to oil market shocks. Except for the financial-income analysis in \citet{ChangSchorfheideForthcoming}, these studies use aggregate and functional variables observed at the same frequency.

The second strand is the mixed-frequency macroeconometrics literature, which has developed two broad approaches to combining data observed at different frequencies; see \citet{ForoniMarcellino2017} for a survey. State-space methods treat low-frequency series as containing missing observations and use the Kalman filter to bridge unobserved periods \citep{MarianoMurasawa2003, GiannoneReichlinSmall2008, AruobaDieboldScotti2009, BanburaModugno2014, SchorfheideSong2015, SchorfheideSong2024}. Mixed-data sampling (MIDAS) regressions, introduced by \citet{GhyselsSantaClaraValkanov2004} and \citet{GhyselsSinkoValkanov2007}, relate a low-frequency variable to high-frequency regressors through a parsimoniously parameterized lag polynomial. \citet{BaiGhyselsWright2013} study the relationship between the two approaches.

The remainder of the paper is organized as follows. Section~\ref{sec:model} introduces a stylized generative model and derives the analytical decomposition of cross-sectional variances under temporal aggregation. Section~\ref{sec:fVAR} presents the mixed-frequency fVAR and its estimation. Section~\ref{sec:simulation} reports simulation experiments designed around the analytical decomposition. Aliasing and potential inaccuracies of numerical MDD approximations are discussed in Section~\ref{sec:oddsandends}.    Section~\ref{sec:empirics} applies the framework to the SIAB. Section~\ref{sec:recommendations} develops the diagnostic toolkit and provides recommendations for practitioners. Section~\ref{sec:conclusion} concludes. Formal derivations, proofs, estimation details, and information about the data are relegated to an Online Appendix.

\section{A Stylized Generative Model}
\label{sec:model}

We introduce a stylized data-generating process (DGP) in Section~\ref{subsec:model.setup} that combines a univariate aggregate variable with a cross-section of unit-level outcomes. In Section~\ref{subsec:model.aggregation} we describe a temporal aggregation scheme for the micro-level data that captures the fact that in many applications a researcher might only have access to micro-level observations that are averages over the span of a year. Finally, in Section~\ref{subsec:model.variance} we derive explicit formulas for the cross-sectional variances of period-level and temporally aggregated outcomes, which allows us to characterize analytically how the two distributions differ. 

\subsection{Aggregate and Unit-Level Dynamics}
\label{subsec:model.setup}

The stylized model has two blocks: a law of motion for a scalar aggregate variable $Y_t$, and a law of motion for a cross-section of unit-level outcomes $\{x_{it}\}_{i=1}^N$:
\be
x_{it} = \rho x_{i,t-1} + \gamma_{i,0} + \gamma_{i,Y} Y_t + u_{it}, \quad u_{it} \sim {\cal N}(0, \sigma_i^2), \quad |\rho|<1,
\label{eq:model.xit}
\ee
with coefficient vector $\gamma_i' = [\gamma_{i,0}, \gamma_{i,Y}]$. In the empirical application of Section \ref{sec:empirics}, $x_{it}$ will be a standardized measure of individual labor earnings. Cross-sectional 
heterogeneity is captured by a correlated random effects (CRE) distribution: we assume that $(\gamma_i, \sigma_i^2)$ is drawn from\footnote{Throughout, $IG(a,b)$ denotes the inverse-gamma distribution with shape $a$ and scale $b$, with density $p_{IG}(x|a,b) = \frac{b^a}{\Gamma(a)} x^{-(a+1)} e^{-b/x}$ for $x > 0$ and mean $b/(a-1)$ for $a > 1$. Under the parameterization $IG(\underline{\nu}/2, \underline{s}^2/2)$, $\mathbb{E}[\sigma_i^2] = \underline{s}^2/(\underline{\nu}-2)$.}
\be
p(\gamma_i | \sigma_i^2, \xi) = p_{\cal N}\big( \gamma_i \,\big|\, \underline{\gamma}, \, \sigma_i^2 \underline{V}_\gamma \big),
\quad p(\sigma_i^2 | \xi) = p_{IG}\big( \sigma_i^2 \,\big|\, \underline{\nu}/2, \underline{s}^2/2 \big),
\label{eq:model.cre}
\ee
with
\be
\underline{\gamma} = \begin{bmatrix} 0 \\ \underline{\gamma}_Y \end{bmatrix}, \qquad
\underline{V}_\gamma = \begin{bmatrix} \underline{v}_{\gamma,0}^2 & \cdot \\
	\varphi \, \underline{v}_{\gamma,0} \underline{v}_{\gamma,Y} & \underline{v}_{\gamma,Y}^2
\end{bmatrix},
\label{eq:model.Vgamma}
\ee
where the hyperparameter vector is $\xi = [\underline{\gamma}_Y, \underline{v}_{\gamma,0}, \underline{v}_{\gamma,Y},\varphi, \underline{\nu}, \underline{s}^2]'$.
 The intercept $\gamma_{i,0}$ has mean zero; $\underline{v}_{\gamma,0}^2$ and $\underline{v}_{\gamma,Y}^2$ parameterize the cross-sectional dispersion in the unit-specific long-run level and in the loading on $Y_t$, 
respectively. The correlation parameter $\varphi$ permits an association between the two: a positive $\varphi$ corresponds to units with a higher long-run level responding more strongly to aggregate conditions.

Averaging \eqref{eq:model.xit} across $i$, letting $N \longrightarrow \infty$, and using the CRE moments yields the cross-sectional mean
\be
\mu_{x,t} = \rho \, \mu_{x,t-1} + \underline{\gamma}_Y Y_t.
\label{eq:model.mut}
\ee
The aggregate block closes the system by letting $Y_t$ depend on its own lag and on the lagged cross-sectional mean of the unit-level outcomes:
\be
Y_t = B_{yy} Y_{t-1} + B_{y\mu} \, \mu_{x,t-1} + D^{1/2} \epsilon_t, \quad \epsilon_t \sim {\cal N}(0, 1).
\label{eq:model.Yt}
\ee
The system has a triangular structure: $Y_t$ affects the unit-level outcomes contemporaneously through \eqref{eq:model.xit}, while the cross-sectional distribution affects $Y_t$ only with a one-period lag through \eqref{eq:model.Yt}. Combining \eqref{eq:model.Yt} and \eqref{eq:model.mut} delivers a reduced-form representation for the pair $(Y_t, \mu_{x,t})$:
\be
\begin{bmatrix} Y_t \\ \mu_{x,t} \end{bmatrix}
=
\begin{bmatrix}
	B_{yy} & B_{y\mu} \\
	\underline{\gamma}_Y B_{yy} & \underline{\gamma}_Y B_{y\mu} + \rho
\end{bmatrix}
\begin{bmatrix} Y_{t-1} \\ \mu_{x,t-1} \end{bmatrix}
+
\begin{bmatrix} D^{1/2} \\ \underline{\gamma}_Y D^{1/2} \end{bmatrix} \epsilon_t.
\label{eq:model.rf}
\ee
The DGP is parameterized by $(B_{yy}, B_{y\mu}, D, \rho, \xi)$; its stability is governed by the autoregressive matrix in \eqref{eq:model.rf}. The univariate specification for $Y_t$ is chosen to keep the subsequent analytical derivations tractable; in the empirical application, $Y_t$ is multivariate. 

\subsection{Temporal Aggregation}
\label{subsec:model.aggregation}

We treat a period $t$ as a quarter and define the four-quarter averages of the unit-level outcomes as 
\be
\bar{x}_{it} = \frac{1}{4} \sum_{q=0}^3 x_{i,t-q}.
\label{eq:xbar}
\ee
Because yearly averages typically become available at the end of a year, i.e., in the fourth quarter, we index years by $a = \lceil t/4 \rceil$, so that $t = 4a$ is the fourth quarter of year $a$. We denote the average over year $a$ as $\bar{x}_{i,4a}$, which keeps the time index on the quarterly scale and indicates  that the average is available in the fourth quarter of year $a$. We let the corresponding average of the cross-sectional mean be $\bar{\mu}_{x,4a} = \tfrac{1}{4} \sum_{q=0}^3 \mu_{x,4a-q}$. The econometrician's information about the cross-section can differ in two ways: in the frequency at which cross-sectional observations are available (FI versus Q4), and in whether the recorded observations are period-level quantities $x_{it}$ or yearly averages $\bar{x}_{i,4a}$, i.e., four-quarter moving averages (MA) (baseline versus MA). This leads to four information sets summarized in Table~\ref{tab:infosets}.

\begin{table}[t!]
	\caption{Information Sets}
	\label{tab:infosets}
	\begin{center}
		\begin{tabular}{ll} \hline \hline 
			Label & Description \\ \hline 
			FI & period-level observations $\{x_{it}\}_{i=1}^N$ are available in every period $t$ \\
			Q4 & period-level observations $\{x_{i,4a}\}_{i=1}^N$ are available only in fourth quarters \\
			MA-FI & four-quarter moving averages $\{\bar{x}_{it}\}_{i=1}^N$ are available in every period $t$ \\
			MA-Q4 & yearly averages $\{\bar{x}_{i,4a}\}_{i=1}^N$ are available only in fourth quarters \\ \hline 
		\end{tabular}        		
	\end{center}
\end{table} 

FI serves as the benchmark. Q4 reduces the frequency at which period-level observations are available. MA-Q4 further replaces period-level observations with yearly averages. MA-FI does not correspond to a sampling situation that an applied researcher would typically face; we include it as an analytical device. Because MA-FI features temporal aggregation but no mixed-frequency sampling, comparing FI with MA-FI isolates the effect of temporal aggregation, while comparing FI with Q4 isolates the effect of mixed-frequency sampling. The simulation experiments in Section~\ref{sec:simulation} exploit this decomposition. The distinction between Q4 and MA-Q4 matters because the cross-sectional distribution of the yearly average $\bar{x}_{i,4a}$ is not the same object as the cross-sectional distribution of $x_{i,4a}$. 

\subsection{Cross-Sectional Variances and the Temporal-Aggregation Gap}
\label{subsec:model.variance}

We now compare the cross-sectional variances of the period-level outcome $x_{it}$ and of the yearly average $\bar{x}_{i,4a}$ for the stylized model of Section~\ref{subsec:model.setup}. The comparison isolates how temporal averaging changes the cross-sectional dispersion and identifies the DGP parameters that govern the size of the change. Derivations are given in Online Appendix \ref{app:analytics}. It can be shown that $\mu_{x,t}$ is a sufficient statistic for the information in the aggregate history $Y_{-\infty:t}$ that characterizes the cross-sectional variance of the period-level outcome:
\be
\mathbb{V}\big[ x_{it} \,\big|\, Y_{-\infty:t} \big] = \frac{\underline{s}^2/(\underline{\nu}-2)}{1-\rho^2} + \mathbb{E}[\sigma_i^2] \bigg[ \frac{\underline{v}_{\gamma,0}^2}{(1-\rho)^2} + \left( \frac{\underline{v}_{\gamma,Y}}{\underline{\gamma}_Y} \right)^{\!\!2} \mu_{x,t}^2 + \frac{2\varphi}{1-\rho} \, \underline{v}_{\gamma,0} \!\left( \frac{\underline{v}_{\gamma,Y}}{\underline{\gamma}_Y} \right)\! \mu_{x,t} \bigg].
\label{eq:V.xit}
\ee
The variance is taken over the idiosyncratic shocks $u_{it}$ and the random coefficients $(\gamma_i, \sigma_i^2)$ drawn from the CRE distribution \eqref{eq:model.cre}. We condition on the aggregate history $Y_{-\infty:t}$. The first term captures the contribution of the idiosyncratic shocks $u_{it}$. The second term captures the dispersion of the unit-specific long-run levels. Because the CRE distribution scales the prior covariance of $\gamma_i$ by $\sigma_i^2$, this term and the remaining ones are proportional to $\mathbb{E}[\sigma_i^2] = \underline{s}^2/(\underline{\nu}-2)$, the same factor that appears in the first term. The remaining terms capture the dispersion of the loadings on $Y_t$, together with the correlation between long-run levels and loadings; both vanish in steady state when $\mu_{x,t} = 0$.

The corresponding variance for the yearly average is
\begin{eqnarray}
\lefteqn{\mathbb{V}\big[ \bar{x}_{i,4a} \,\big|\, Y_{-\infty:4a} \big]} \label{eq:V.xbar} \\
& = & \frac{\underline{s}^2/(\underline{\nu}-2)}{1-\rho^2} \cdot \omega(\rho) + \mathbb{E}[\sigma_i^2] \bigg[ \frac{\underline{v}_{\gamma,0}^2}{(1-\rho)^2} + \left( \frac{\underline{v}_{\gamma,Y}}{\underline{\gamma}_Y} \right)^{\!\!2} \bar{\mu}_{x,4a}^2 + \frac{2\varphi}{1-\rho} \, \underline{v}_{\gamma,0} \!\left( \frac{\underline{v}_{\gamma,Y}}{\underline{\gamma}_Y} \right)\! \bar{\mu}_{x,4a} \bigg], \nonumber 
\end{eqnarray}
where
\be
\omega(\rho) = \frac{1}{4} + \frac{1}{8} \big( 3\rho + 2\rho^2 + \rho^3 \big).
\label{eq:omega.rho}
\ee
Comparing \eqref{eq:V.xit} and \eqref{eq:V.xbar}, the dispersion of the unit-specific long-run levels and the loadings on $Y_t$ enters both expressions identically (up to the substitution of $\bar{\mu}_{x,4a}$ for $\mu_{x,t}$ in the mean-dependent terms). The idiosyncratic contribution, by contrast, is scaled by the factor $\omega(\rho) \leq 1$. Temporal averaging thus dampens the within-unit component of cross-sectional variance while leaving the between-unit component unchanged.

The function $\omega(\rho)$ satisfies $\omega(0) = 1/4$ and $\omega(\rho) \to 1$ as $\rho \to 1$. It is the fraction of the idiosyncratic cross-sectional variance that survives temporal averaging. The intuition is that persistence determines how redundant the four within-year observations of a given unit are. At $\rho = 0$, the four realizations are independent draws. Averaging them blurs each unit's position in the cross-section, and the idiosyncratic component of the cross-sectional variance shrinks by a factor of four. As $\rho$ rises, the four within-year realizations become increasingly similar: each of them carries roughly the same information about where the unit sits in the cross-section, so averaging loses less. At the $\rho \to 1$ limit, the four observations are essentially the same number and averaging leaves the cross-sectional spread unchanged.

The first two variance components in (\ref{eq:V.xit}) and (\ref{eq:V.xbar}) correspond to economically distinct sources of cross-sectional dispersion. The between-unit term, $\mathbb{E}[\sigma_i^2] \,\underline{v}_{\gamma,0}^2/(1-\rho)^2$, captures permanent differences in unit-specific long-run levels: in earnings data, this is the dispersion that would remain if every individual's income trajectory were replaced by its long-run average, reflecting differences in occupation, education, employer, and other persistent characteristics. The within-unit term, $\underline{s}^2/(\underline{\nu}-2)/(1-\rho^2)$, captures variability of an individual around their own long-run level: in earnings data, these are quarter-to-quarter fluctuations in pay, bonus periods, and shifts between part-time and full-time hours. The gap between the two variances, evaluated at a common $\mu_{x,t} = \bar{\mu}_{x,4a}$, is therefore
\be
\mathbb{V}\big[ x_{it} \,\big|\, Y_{-\infty:t} \big] - \mathbb{V}\big[ \bar{x}_{i,4a} \,\big|\, Y_{-\infty:4a} \big] = \big( 1 - \omega(\rho) \big) \cdot \frac{\underline{s}^2/(\underline{\nu}-2)}{1-\rho^2}.
\label{eq:gap}
\ee
The gap equals the product of the idiosyncratic contribution $\underline{s}^2/(\underline{\nu}-2)/(1-\rho^2)$ and the dampening wedge $1 - \omega(\rho)$. 

\begin{figure}[t!]
	\caption{The Temporal-Aggregation Gap}
	\label{fig:model.gap}
	\begin{center}
		\begin{tabular}{ccc}
			& {\footnotesize Fixed Idiosyncratic Shock Variance} & {\footnotesize Fixed Within-Unit Variance}\\
			\rotatebox{90}{\phantom{aaaaaaaaaa} Gap} &
			\includegraphics[width=2.8in]{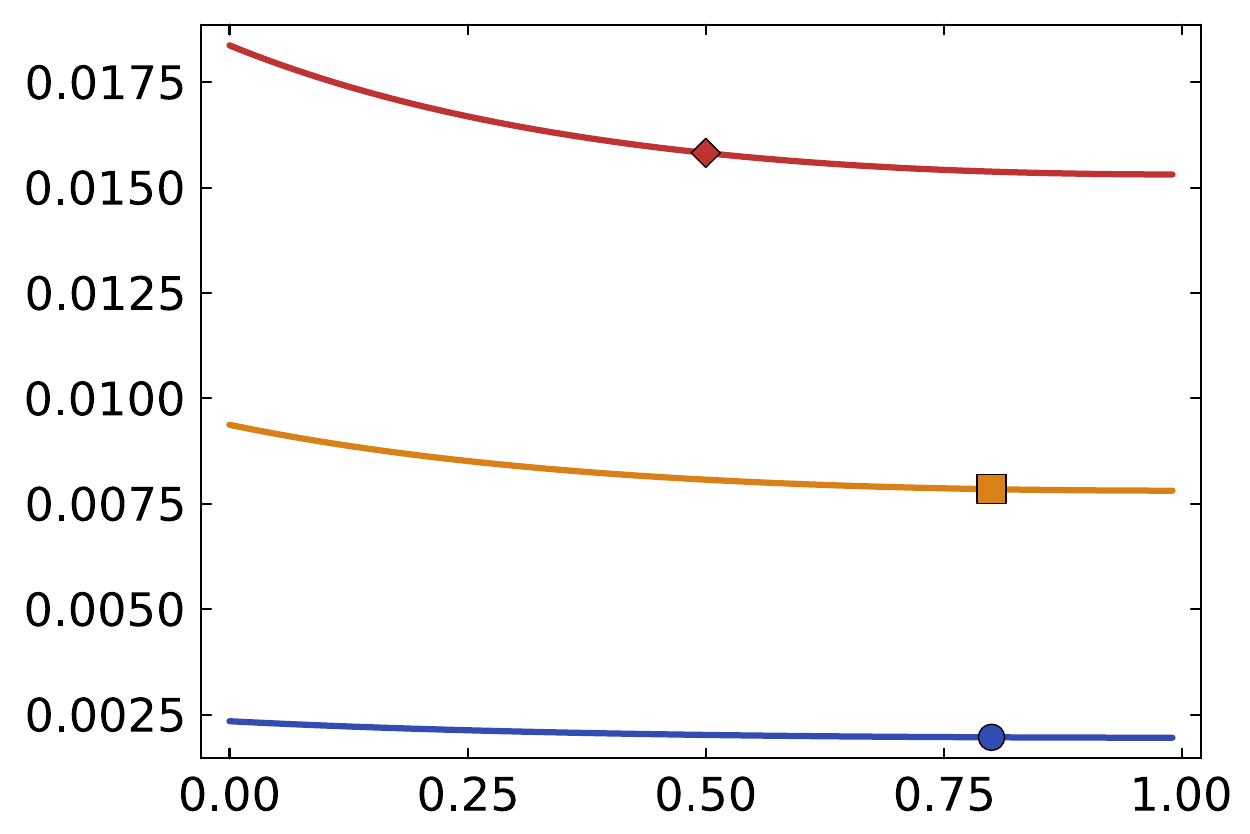}  & 		
			\includegraphics[width=2.8in]{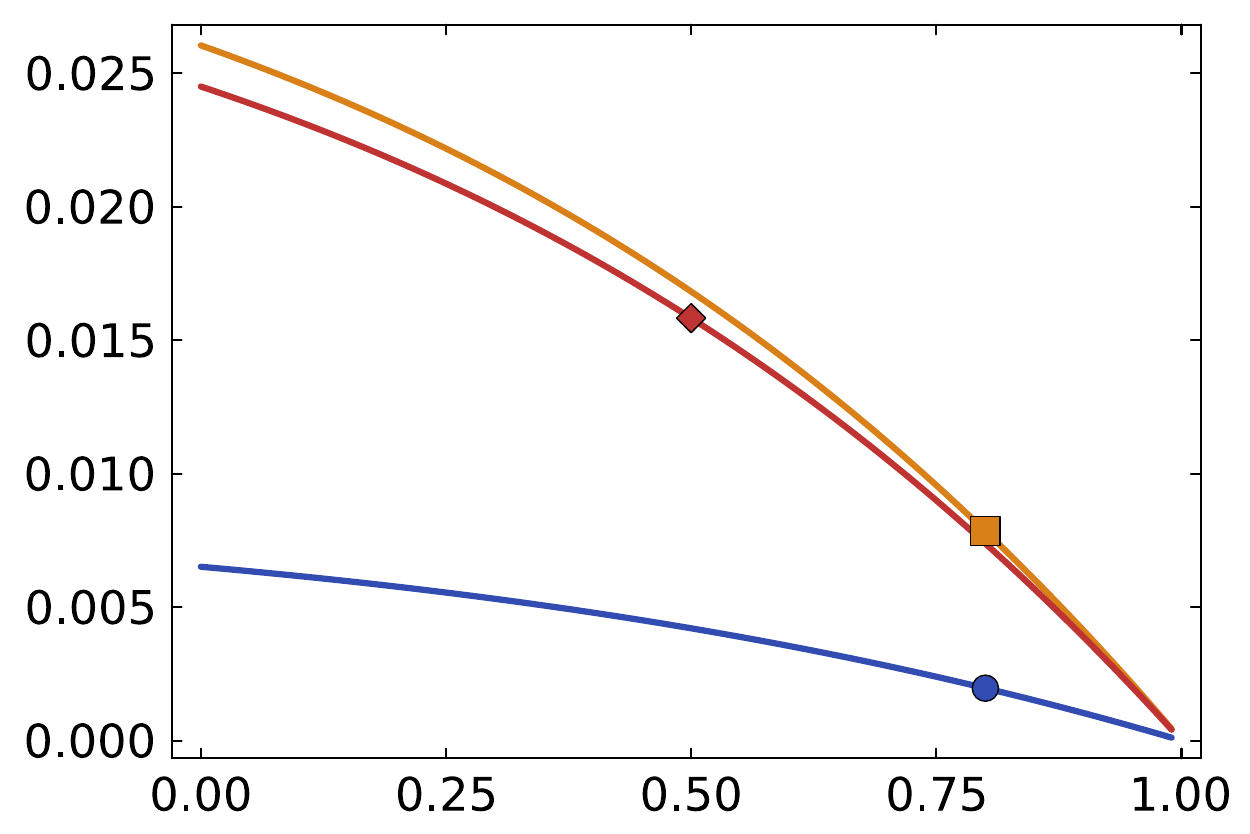} \\[-2ex]
			& $\rho$ & $\rho$ 
		\end{tabular}		
	\end{center}
	{\footnotesize {\em Notes}: The gap \eqref{eq:gap} as a function of the persistence $\rho$. Blue: low risk. Orange: medium risk. Red: high risk. The left panel holds the idiosyncratic shock variance fixed; the right panel holds the stationary within-unit variance fixed. Circles and squares mark $\rho = 0.8$ for low and medium risk, respectively. Diamonds mark $\rho = 0.5$ for high risk. }\setlength{\baselineskip}{4mm}
\end{figure}

The gap varies with the composition of cross-sectional heterogeneity. Figure~\ref{fig:model.gap} plots the gap \eqref{eq:gap} directly, isolating its two determinants. We consider three values for the scale of the idiosyncratic shock variance: $\underline{s}^2 = \underline{\nu}\cdot 0.05^2$ (low risk), $\underline{\nu}\cdot 0.1^2$ (medium risk), and $\underline{\nu}\cdot 0.14^2$ (high risk), with $\underline{\nu}=10$. In both panels the gap rises with idiosyncratic risk: raising $\underline{s}^2$ from $\underline{\nu} \cdot 0.05^2$ to $\underline{\nu} \cdot 0.1^2$ quadruples the gap at every $\rho$. Holding the idiosyncratic shock variance $\underline{s}^2/(\underline{\nu}-2)$ fixed (left panel), the gap is nearly flat in $\rho$: the within-unit contribution $\underline{s}^2/(\underline{\nu}-2)/(1-\rho^2)$ rises with persistence while the dampening wedge $1 - \omega(\rho)$ falls, and the two effects roughly offset. Holding the stationary within-unit variance $\underline{s}^2/(\underline{\nu}-2)/(1-\rho^2)$ fixed (right panel) isolates the dampening wedge alone, and the gap declines monotonically in $\rho$, vanishing as $\rho \to 1$. The simulation experiments in Section~\ref{sec:simulation} trace out the implications beyond the variance -- for estimated densities, percentile differences, and IRFs.

\section{A Mixed-Frequency Functional VAR}
\label{sec:fVAR}
	
We present a mixed-frequency version of the functional VAR (MF-fVAR). Section~\ref{subsec:FI-fVAR.spec} reviews the fVAR of CCS under FI, and Section~\ref{subsec:fVAR.MF} extends the framework to a mixed-frequency setting via state-space methods, following \citet{ChangSchorfheideForthcoming}.

\subsection{Full Information fVAR Specification}
\label{subsec:FI-fVAR.spec}

\noindent {\bf An Infinite-Dimensional Nonlinear State-Space Model.} In each period $t = 1, \ldots, T$ the econometrician observes the macroeconomic aggregates $Y_t$ together with a sample of $N$ draws $x_{it}$, $i = 1, \ldots, N$, from the cross-sectional density $p_t^x(x)$. We adopt the constant-$N$ convention to simplify the notation; in practice $N$ varies from period to period. The measurement equation for the cross-sectional observations takes the form
\be
x_{it} \stackrel{iid}{\sim} p_t^x(x) = \frac{\exp\{ \ell_t(x) \}}{\int \exp\{ \ell_t(x) \} dx}, \quad i = 1, \ldots, N, \quad t = 1, \ldots, T,
\label{eq:fVAR.ME}
\ee
where $\ell_t(x) = \ln p_t^x(x)$ denotes the log density. We collect the time-$t$ cross-sectional observations as $x_{1:N,t}$. The log density $\ell_t$ in \eqref{eq:fVAR.ME} can be viewed as an infinite-dimensional state variable. 

We assume that the deviations $\tilde{Y}_t = Y_t - Y_*$ and $\tilde{\ell}_t = \ell_t - \ell_*$ from a steady state $(Y_*, \ell_*(x))$ evolve jointly according to:
\bea
\tilde{Y}_t & = & B_{yy} \tilde{Y}_{t-1} + \int B_{yl}(\tilde{x}) \, \tilde{\ell}_{t-1}(\tilde{x}) \, d\tilde{x} + u_{y,t}, 
\label{eq:fVAR.ST} \\
\tilde{\ell}_t(x) & = & B_{ly}(x) \tilde{Y}_{t-1} + \int B_{ll}(x, \tilde{x}) \, \tilde{\ell}_{t-1}(\tilde{x}) \, d\tilde{x} + u_{l,t}(x). \nonumber
\eea
The aggregate innovation $u_{y,t}$ has covariance $\Omega_{yy}$. The functional innovation $u_{l,t}(x)$ is a random element of a Hilbert space with covariance function $\Omega_{ll}(x, \tilde{x})$, and its 
covariance with $u_{y,t}$ is denoted $\Omega_{yl}(x)$. Equation \eqref{eq:fVAR.ST} is written in reduced form and generalizes \eqref{eq:model.rf}. Equations \eqref{eq:fVAR.ME} and \eqref{eq:fVAR.ST} define an infinite-dimensional nonlinear state-space	model for the observables $\{Y_t, x_{1:N,t}\}_{t=1}^T$. Direct estimation is impractical, and we proceed in two steps: replace the infinite-dimensional objects by finite-dimensional ones and linearize the measurement equation.

\noindent {\bf A Finite-Dimensional Nonlinear State-Space Model.} We replace $\ell_t(x)$ by a sieve approximation indexed by the dimension $K$:
\be
\ell_t^{(K)}(x) = \sum_{k=1}^K \alpha_{k,t} \, \zeta_k(x) = \zeta'(x) \alpha_t,
\label{eq:fVAR.sieve}
\ee
with $\zeta(x) = [\zeta_1(x), \ldots, \zeta_K(x)]'$ a vector of basis functions, and analogously $\ell_*^{(K)}(x) = \zeta'(x) \alpha_*$. We write $\tilde{\alpha}_t = \alpha_t - \alpha_*$ so that $\tilde{\ell}_t^{(K)}(x) = \ell_t^{(K)}(x) - \ell_*^{(K)}(x)  = \zeta'(x)\tilde{\alpha}_t$. The	$(K)$-superscript is dropped from $\zeta(x)$, $\alpha_t$, and $\alpha_*$ to simplify the notation.

The measurement equation \eqref{eq:fVAR.ME} can then be written using the $K$-dimensional sufficient statistic $\bar{\zeta}(x_{1:N,t}) = N^{-1} \sum_{i=1}^N \zeta(x_{it})$:
\bea
p^{(K)}(x_{1:N,t} | \alpha_t) & = & \exp\big\{ N \, {\cal L}^{(K)}(\alpha_t | x_{1:N,t}) \big\}, 
\label{eq:fVAR.ME.approx} \\
{\cal L}^{(K)}(\alpha_t | x_{1:N,t}) & = & \bar{\zeta}'(x_{1:N,t}) \alpha_t - \ln \int \exp\{ \zeta'(x) \alpha_t \} \, dx. \nonumber
\eea

Approximating the kernels $B_{ll}$ and $B_{yl}$, the function $B_{ly}$, and the functional innovation $u_{l,t}$ in \eqref{eq:fVAR.ST} with the same type of sieve (see CCS) turns the state-transition equation into a VAR for $W_t = [Y_t', \alpha_t']'$:
\be
W_t = \Phi W_{t-1} + u_t, \quad u_t \sim {\cal N}(0, \Sigma).
\label{eq:fVAR.ST.compact}
\ee
For the quantitative implementation we add more lags to (\ref{eq:fVAR.ST.compact}) and include an intercept in the state-transition equation that absorbs the steady states in $Y_*$ and $\ell_*$.
 Moreover, we pre-multiply the system by a lower-triangular matrix $A$ that diagonalizes the covariance matrix $\Sigma$ to obtain a quasi-structural form:
\be
A W_t = \sum_{j=1}^p B_j W_{t-j} + B_0 + \epsilon_t, \quad \epsilon_t \sim {\cal N}(0, D).
\label{eq:largeVAR.A}
\ee
$D$ is a diagonal matrix with diagonal elements $D_i$ and the matrix $A$ is normalized to have ones on the diagonal.
A consequence of the lower-triangular structure of $A$ is that the likelihood function for $W_t$ implied by (\ref{eq:largeVAR.A}) can be expressed as the product of equation-by-equation likelihood functions, which accelerates the estimation.

\noindent {\bf A Finite-Dimensional Linear State-Space Model.} The likelihood implied by \eqref{eq:fVAR.ME.approx} is nonlinear in $\alpha_t$ because of the integral in ${\cal L}^{(K)}(\alpha_t | x_{1:N,t})$. A second-order Taylor expansion of $\ln p^{(K)}(x_{1:N,t} | \alpha_t)$ around the maximum likelihood estimator $\hat{\alpha}_t$ gives the linear Gaussian measurement equation
\be
\hat{\alpha}_t = \alpha_t + N^{-1/2} \eta_t, \quad \eta_t \sim {\cal N}\big(0, \, \kappa_t \hat{V}_t\big),
\label{eq:fVAR.ME.lin}
\ee
where $\hat{V}_t$ is the negative inverse Hessian of the average log likelihood ${\cal L}^{(K)}(\cdot)$ evaluated at $\hat{\alpha}_t$. We will discuss the choice of the scalar $\kappa_t$ below.

A large cross-sectional dimension $N$ justifies a two-step procedure. In the first step, one estimates, separately for each $t$, the log-sieve density model for $x_{1:N,t}$ by maximizing the log likelihood ${\cal L}^{(K)}(\alpha_t | x_{1:N,t})$. This produces the sequence $\hat{\alpha}_t$. In the second step, one estimates the approximate state-space model with measurement equation (\ref{eq:fVAR.ME.lin}) and state-transition equation (\ref{eq:largeVAR.A}). A formal justification is given in CCS.

\noindent {\bf Bayesian Estimation.} We use a prior distribution for the VAR coefficients in (\ref{eq:largeVAR.A}) that builds on \citet{Chan2022} and facilitates equation-by-equation estimation. It has some of the key features of the Minnesota prior: it is centered at univariate unit-root representations, the prior variance decays with the lag order, and it is controlled by two important hyperparameters: $\lambda_1$ scales the overall precision of the prior distribution (a larger value implies more shrinkage toward the prior mean), and $\lambda_2$ the relative precision of coefficients that determine the effect of lagged $\alpha_t$s on current $Y_t$. The posterior sampler is based on \citet{Carter1994} and iterates over a simulation smoother that samples $\alpha_{1:T}$ conditional on the VAR parameters, and the VAR parameters $(A,B_0,B_1,\ldots,B_p,D)$ conditional on $W_t' = [Y_t',\alpha_t']$, $t=1,\ldots,T$. We compute an analytical MDD by equating $\alpha_t$ with $\hat{\alpha}_t$. Details are provided in Online Appendix~\ref{app:fVAR}.

\subsection{Mixed-Frequency Extension}
\label{subsec:fVAR.MF}

We extend the fVAR framework to settings in which cross-sectional observations are not available in every period. The extension uses the state-space structure already implicit in the linearized measurement equation \eqref{eq:fVAR.ME.lin}: in periods without cross-sectional observations, we set the measurement-error scale $\kappa_t$ to a large value, which removes the period's likelihood contribution while letting the Kalman filter and smoother infer the latent sieve coefficients $\alpha_t$ from the state-transition dynamics. 

\noindent {\bf State-Space Representation.} Formally, let ${\cal T}_{\text{obs}} \subseteq \{1, \ldots, T\}$ denote the set of periods in which the econometrician observes a cross-section. Define the covariance matrix scale factor in (\ref{eq:fVAR.ME.lin}) as
\be
\kappa_t = 
\begin{cases} 
	\kappa_{\text{obs}}  & \text{if } t \in {\cal T}_{\text{obs}}, \\
	\kappa_{\text{nobs}} & \text{otherwise},
\end{cases}
\label{eq:kappa.def}
\ee
with $\kappa_{\text{obs}} \le 1 \ll \kappa_{\text{nobs}}$. For $\kappa_{\text{nobs}}$ sufficiently large, the measurement-error variance in periods $t \notin {\cal T}_{\text{obs}}$ dominates the prior variance of $\alpha_t$ implied by the state-transition equation, so that the corresponding likelihood increment becomes uninformative. Inference about $\alpha_t$ in those periods comes essentially from the state-transition equation \eqref{eq:fVAR.ST.compact} and adjacent observed periods. This is one of the standard state-space approaches to missing observations \citep{GiannoneReichlinSmall2008}.

The four information sets defined in Table~\ref{tab:infosets} then correspond to the following settings: FI and MA-FI set ${\cal T}_{\text{obs}} = \{1, \ldots, T\}$, while Q4 and MA-Q4 set ${\cal T}_{\text{obs}} = \{4, 8, \ldots, T\}$; under FI and Q4 the estimates $\hat{\alpha}_t$ are based on $\{x_{it}\}_{i=1}^N$, whereas under MA-FI and MA-Q4 they are based on $\{\bar{x}_{it}\}_{i=1}^N$. Under Q4 sampling we typically do not have observations $\{x_{it}\}_{i=1}^N$, and hence no estimates $\hat{\alpha}_t$ for $t \not \in {\cal T}_{\text{obs}}$. To be able to use inflated measurement-error variances in periods $t \not \in {\cal T}_{\text{obs}}$, we pad the $\hat{\alpha}_t$ sequence by setting 
\be
   \hat{\alpha}_{4(a-1)+q} = \hat{\alpha}_{4(a-1)} + \frac{q}{4} \big( \hat{\alpha}_{4a} - \hat{\alpha}_{4(a-1)} \big), \quad q =1,\ldots,3, \quad \mbox{for} \; a>1,
   \label{eq:padding}
\ee
and $\hat{\alpha}_{4(a-1)+q}=\hat{\alpha}_{4a}$ for $a=1$. Moreover, we set $\hat V_{4(a-1)+q} = \hat V_{4a}$. The padded values reflect the belief that $\alpha_{4(a-1)+q}$ is close to $\alpha_{4(a-1)}$ and $\alpha_{4a}$.

The Q4 scheme is a correctly specified mixed-frequency model: $\hat{\alpha}_t$ is a noisy estimate of $\alpha_t$ in observed periods, and the Kalman smoother fills in the latent sieve coefficients in unobserved periods using the joint dynamics in \eqref{eq:fVAR.ST.compact}. The MA-Q4 scheme combines mixed-frequency sampling with a misspecification: the econometrician treats $\bar{x}_{i,4a}$ as if it were $x_{i,4a}$, so the estimated $\hat{\alpha}_t$ targets the cross-sectional density of yearly averages, not of period-level outcomes. As discussed in Section~\ref{subsec:model.aggregation}, these are not the same object. The state-transition equation \eqref{eq:fVAR.ST.compact} is therefore estimated against a target that is itself a transformation of the object the model is designed to track. The MA-FI scheme isolates this effect from the mixed-frequency component by holding ${\cal T}_{\text{obs}}$ at the FI benchmark; comparing FI with MA-FI quantifies the temporal-aggregation distortion alone.

\noindent {\bf Dummy Observations.} As is common for Minnesota-style priors \citep[e.g.,][]{DelNegroFS2011, GiannoneLenzaPrimiceri2015}, the prior can be augmented with dummy observations. In the empirical application we use co-persistence dummy observations, which express the belief that when all elements of $W_t$ are stable at some level, they tend to stay there; their weight is controlled by the hyperparameter $\lambda_*$. The dummy observations need not respect the mixed-frequency structure of the actual data. Details are provided in Online Appendix~\ref{app:fVAR}.

\noindent {\bf Posterior Sampling.} The Gibbs sampler is the same as under FI: it alternates between draws of the VAR parameters given the latent states and draws of the states from the simulation smoother. In periods without cross-sectional observations, the smoother interpolates $\alpha_t$ based on the state-transition equation; see Online Appendix~\ref{app:MF}.

\noindent {\bf MDD Approximation.} Under Q4 sampling, $\hat\alpha_t$ is only available in quarter four of each year, while quarters one to three are unobserved. Unlike under FI, an  analytical formula for the MDD is no longer available because it requires the full sequence $W_{1:T}$. Following the strategy of \cite{SchorfheideSong2015}, we approximate the MDD by a modified harmonic mean estimator (or trimmed reciprocal importance-sampling estimator; see \citet{Geweke1999}) that uses the draws from the simulation smoother in the Gibbs sampler. The estimator averages, over the Gibbs draws, the ratio of an importance density for the latent quarterly states to the complete-data MDD, which is available in closed form. The exact expression, the trimming of the importance density, and the adjustment for finite $\kappa_{\text{nobs}}$ are given in Online Appendix~\ref{app:MF}.

\section{Simulation Experiments}
\label{sec:simulation}

We use the DGP of Section~\ref{sec:model} to assess how the four information sets in Table~\ref{tab:infosets} affect inference about the cross-sectional distribution and its dynamics. We also refer to the four information sets as schemes. For each parameterization, we simulate unit-level histories, estimate the fVAR under each scheme from the implied sequence of cross-sections, and compare the resulting density estimates, percentile paths, and IRFs.

\subsection{Setup and Parameterizations}
\label{subsec:simulation.setup}

\begin{table}[t!]
	\caption{DGP Parameters}
	\label{tab:simulation.designs}
	\begin{center}
		\begin{tabular}{lccc} \hline \hline 
			Param. &  Design 1 & Design 2 & Design 3 \\ \hline
			$B_{yy}$   & 0.95 & 0.95 & 0.95 \\
			$B_{y\mu}$ & 0.001 & 0.001 & 0.001 \\
			$D^{1/2}$  & 0.01 & 0.01 & 0.01 \\
			$\rho$     & 0.8  & 0.8  & {\bf 0.5}  \\
			$\underline{\gamma}_Y$     & 0.5 & 0.5 & 0.5  \\
			$\underline{v}_{\gamma,0}$ & 0.5 & {\bf 0.05} & {\bf 0.05} \\
			$\underline{v}_{\gamma,Y}$ & 0.5 & 0.5 & 0.5 \\
			$\varphi$                  & 0.0 & 0.0 & 0.0  \\
			$\underline{\nu}$ & 10 & 10 & 10 \\
			$\underline{s}^2$ & $\underline{\nu} \cdot 0.05^2$ & $\mathbf{\underline{\nu} \cdot 0.1^2}$ & $\mathbf{\underline{\nu} \cdot 0.14^2}$ \\ \hline
		\end{tabular}
	\end{center}
	{\footnotesize {\em Notes}: Bold entries mark the parameter values that differ from Design 1.}\setlength{\baselineskip}{4mm}
\end{table}

The three DGP parameterizations are summarized in Table~\ref{tab:simulation.designs}. They differ in the persistence $\rho$, the dispersion $\underline{v}_{\gamma,0}$ of the unit-specific intercepts, and the scale $\underline{s}^2$ of the idiosyncratic shock variances. In Design~1 most of the cross-sectional dispersion stems from the heterogeneous intercepts, and the unit-level series are smooth. Design~2 shifts dispersion toward within-unit volatility by lowering $\underline{v}_{\gamma,0}$ from 0.5 to 0.05 and raising $\underline{s}^2$. Design~3 additionally lowers persistence from $\rho = 0.8$ to $\rho = 0.5$ and raises $\underline{s}^2$ further. By the variance decomposition in Section~\ref{subsec:model.variance}, the gap between the distributions of $x_{it}$ and $\bar{x}_{i,4a}$ should therefore increase from Design~1 to Design~3.

\begin{figure}[th!]
	\caption{Sample Percentiles: $x_{it}$ versus $\bar{x}_{it}$}
	\label{fig:dgp.pctl.raw.ma}
	\begin{center}
		\begin{tabular}{ccc}
			Design 1 & Design 2 & Design 3\\
			\includegraphics[width=2in]{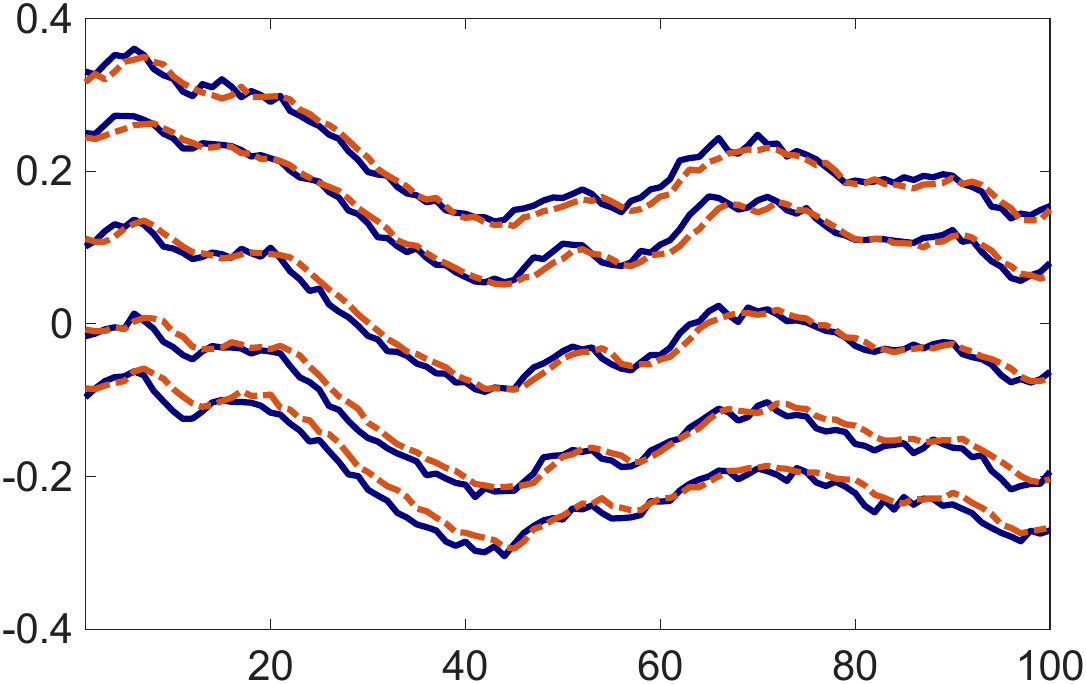} & 			\includegraphics[width=2in]{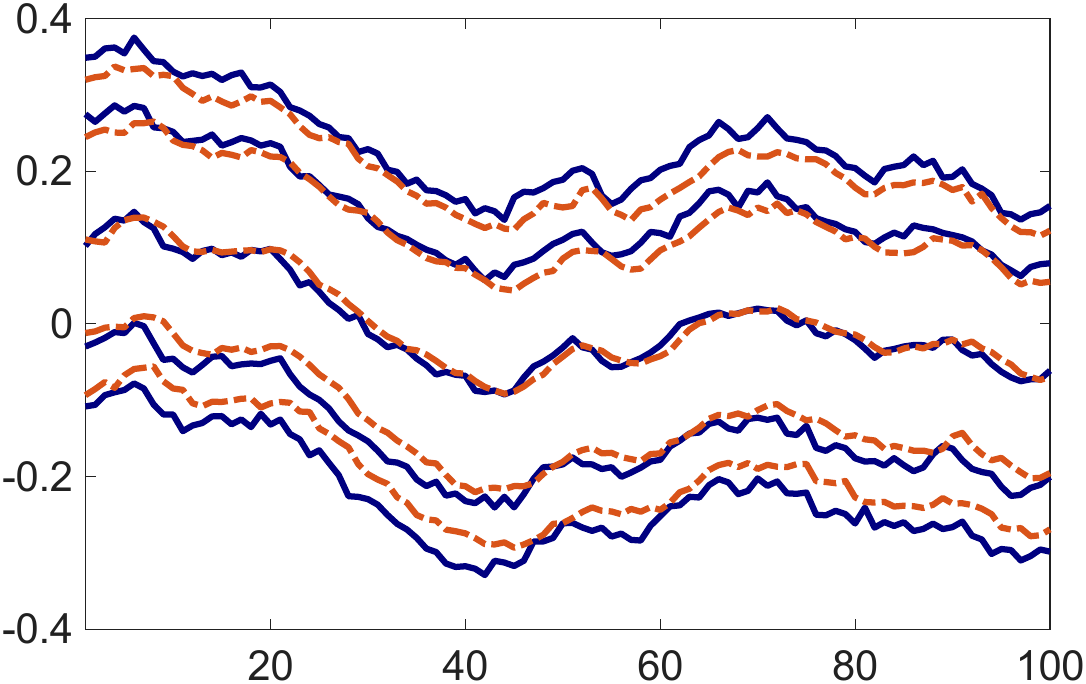} & 		
			\includegraphics[width=2in]{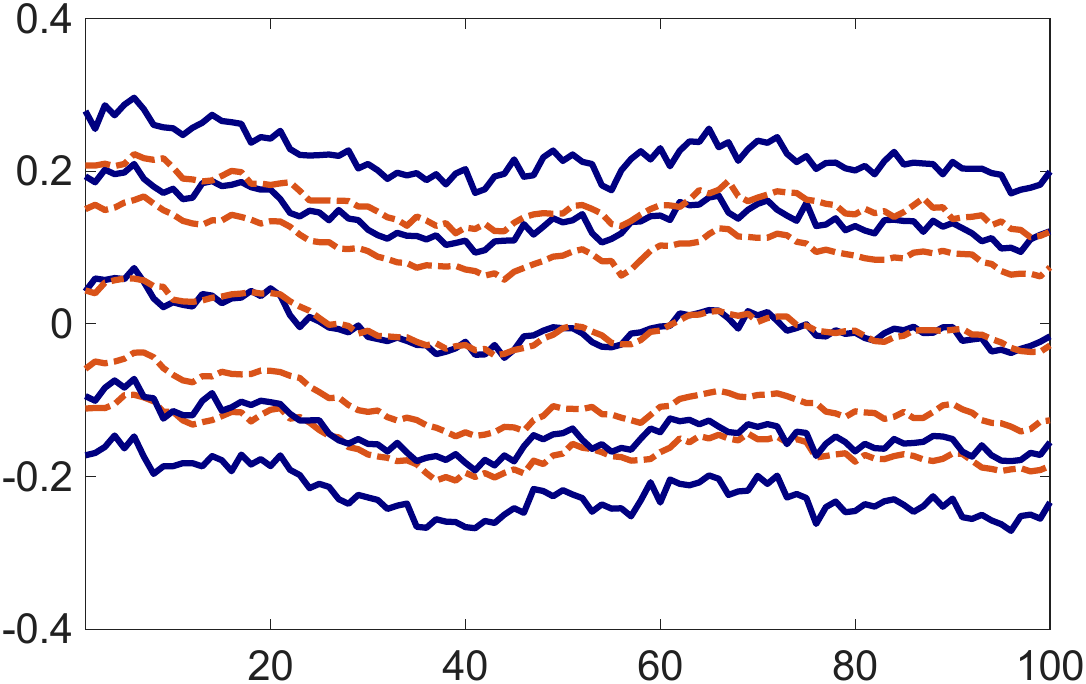}
		\end{tabular}		
	\end{center}
	{\footnotesize {\em Notes}: Blue lines are percentiles (10, 20, 50, 80, 90) of the cross-sectional distribution of the raw data $x_{it}$. Red lines are percentiles (10, 20, 50, 80, 90) of the cross-sectional distribution of the four-quarter MAs $\bar{x}_{it}$.}\setlength{\baselineskip}{4mm}
\end{figure}

For each design we set $N = 1{,}000$. We begin by independently drawing the unit-specific $(\gamma_i,\sigma_i^2)$ for each $i$ from the CRE distribution. We then simulate the aggregate variable $Y_t$ and the unit-level paths by drawing macro innovations $\epsilon_t$ and unit-level innovations $u_{it}$ from their respective Gaussian distributions, and retain $T = 100$ quarters after discarding $T_0 = 100$ burn-in periods. Figure~\ref{fig:dgp.pctl.raw.ma} plots time series of cross-sectional sample percentiles of $x_{it}$ and $\bar{x}_{i,4a}$ for each design. Design 1 shows nearly identical paths for the two; Designs 2 and 3 show the temporal-average percentiles compressed toward the median, with the compression most pronounced in Design 3. This pattern previews the discrepancies in the fitted densities reported below.

The fVAR is estimated under each of the four schemes: FI, Q4, MA-FI, MA-Q4.\footnote{Recall from Section~\ref{subsec:fVAR.MF} that our implementation of Q4 estimation requires padding. In the simulation, we simply use the actual Q1 to Q3 $\hat{\alpha}_t$ values to do the padding, instead of the interpolation in (\ref{eq:padding}). We set $\kappa_{\text{obs}}= 10^{-4}$, so that $\alpha_{4a} \approx \hat{\alpha}_{4a}$, and $\kappa_{\text{nobs}}= 5{,}000$.}  For every design-scheme combination we use cubic splines as our basis functions. After some preliminary exploration we set the sieve dimension to $K=6$. Conditional on this choice we select the lag length $p$ and the prior hyperparameters $\lambda_1$ and $\lambda_2$ by maximizing the MDD over a grid, computed as described in Online Appendix~\ref{app:fVAR}. The selected values are reported in Table~\ref{tab:simulation.mdd}.
 Only under Q4 sampling in Design 2 do we not use the global maximum of the MDD, which lies at $(\ln \lambda_1, \ln \lambda_2) = (4, -9)$, but the highest local maximum in the region selected under Q4 in Designs 1 and 3, for comparability across designs. Unlike in the empirical application, we do not use co-persistence dummy observations in the simulations. The subsequent analysis conditions on the model specifications in Table~\ref{tab:simulation.mdd}. 

\begin{table}[t!]
	\caption{MDD-Optimal Specifications}
	\label{tab:simulation.mdd}
	\begin{center}
		\begin{tabular}{llccc} \hline \hline
			Design & Scheme & $\ln \lambda_1$ & $\ln \lambda_2$ & $p$ \\ \hline
			Design 1 & FI    &  3 &  5 & 1 \\
			& Q4    & -3 & 17 & 4 \\
			& MA-FI &  5 &  4 & 4 \\
			& MA-Q4 & -3 & 12 & 4 \\[1mm]
			Design 2 & FI    &  3 &  5 & 1 \\
			& Q4$^{\dagger}$    & -3 & 16 & 4 \\
			& MA-FI &  5 &  2 & 4 \\
			& MA-Q4 & -3 & 14 & 4 \\[1mm]
			Design 3 & FI    &  3 &  2 & 1 \\
			& Q4    & -2 & 16 & 4 \\
			& MA-FI &  4 &  4 & 2 \\
			& MA-Q4 & -3 & 18 & 4 \\ \hline
		\end{tabular}
	\end{center}
	{\footnotesize {\em Notes}: Specifications maximizing the MDD for each design-scheme combination, with $K=6$ throughout. The grid runs over integer values of $\ln \lambda_1$ and $\ln \lambda_2$ from $-10$ to $20$ and over $p \in \{1,2,4\}$. The remaining hyperparameters are fixed at $\lambda_3 = 1$, $\lambda_4 = 2$, and $\lambda_5 = 0.001$. We exclude the co-persistence dummy observations. Under Q4 and MA-Q4 sampling the MDD is evaluated with the modified harmonic mean estimator, described in Eq. \eqref{eq:app.mdd.q4} of Online Appendix~\ref{app:MF}, using $\tau = 0.99$ and $N_{\text{sim}} = 50{,}000$. $\dagger$ The reported hyperparameters for Design~2 under Q4 are not the global optima.}\setlength{\baselineskip}{4mm}
\end{table}

\subsection{Density Discrepancies}
\label{subsec:simulation.discrepancies}

For each scheme $s \in \{\textrm{FI}, \textrm{Q4}, \textrm{MA-FI}, \textrm{MA-Q4}\}$, the smoothed sieve coefficients $\bar{\alpha}_t^{(s)}$ deliver the estimated cross-sectional density at time $t$,
\be
\hat{p}_t^{(s)}(x) = \frac{\exp\{ \zeta'(x) \bar{\alpha}_t^{(s)} \}}{\int \exp\{ \zeta'(x) \bar{\alpha}_t^{(s)} \} \, dx},
\label{eq:fVAR.density.estimate}
\ee
with $\bar{\alpha}_t^{(s)} = \mathbb{E}[\alpha_t \mid Y_{1:T}, \cdot ]$ denoting the posterior mean of the smoothed state under scheme $s$. Differences across schemes reflect the combined effect of the mixed-frequency sampling pattern (FI versus Q4) and of treating yearly averages as period-level outcomes (FI versus MA-FI). To quantify differences between estimated densities, we compute Kullback--Leibler (KL) divergences between two densities $\hat{p}$ and $\hat{q}$ as 
\be
D_{\textrm{KL}}(\hat{p} \, \| \, \hat{q}) = \int \big[ \ln \hat{p}(x) - \ln \hat{q}(x) \big] \hat{p}(x) \, dx.
\label{eq:fVAR.KL}
\ee
Results for the Hellinger and total variation distances are qualitatively similar and are reported in Online Appendix~\ref{app:simulation}.

\begin{figure}[t!]
	\caption{KL Discrepancies for Smoothed Distributions}
	\label{fig:simulation.KL.timeseries}
	\begin{center}
		\begin{tabular}{ccc}
			Design 1 & Design 2 & Design 3 \\
			\includegraphics[width=2in]{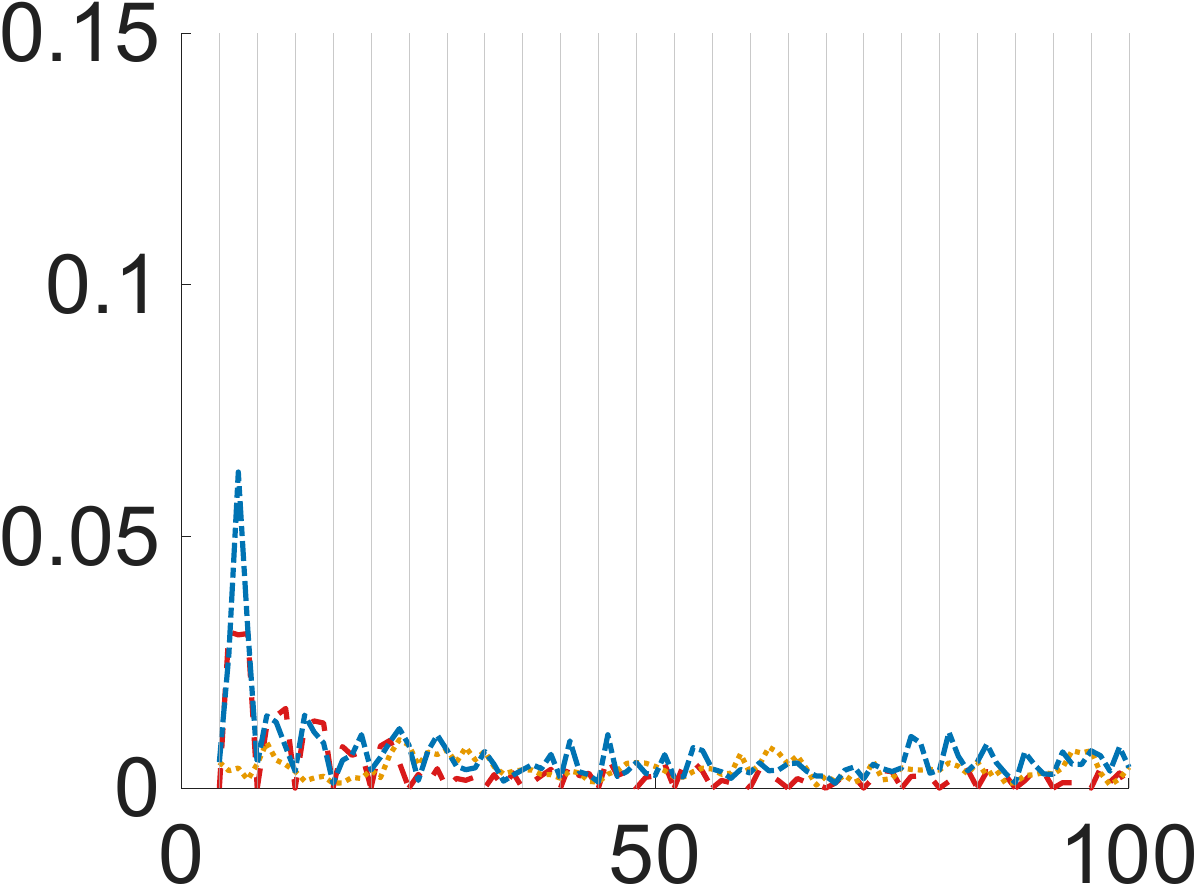} & 	
			\includegraphics[width=2in]{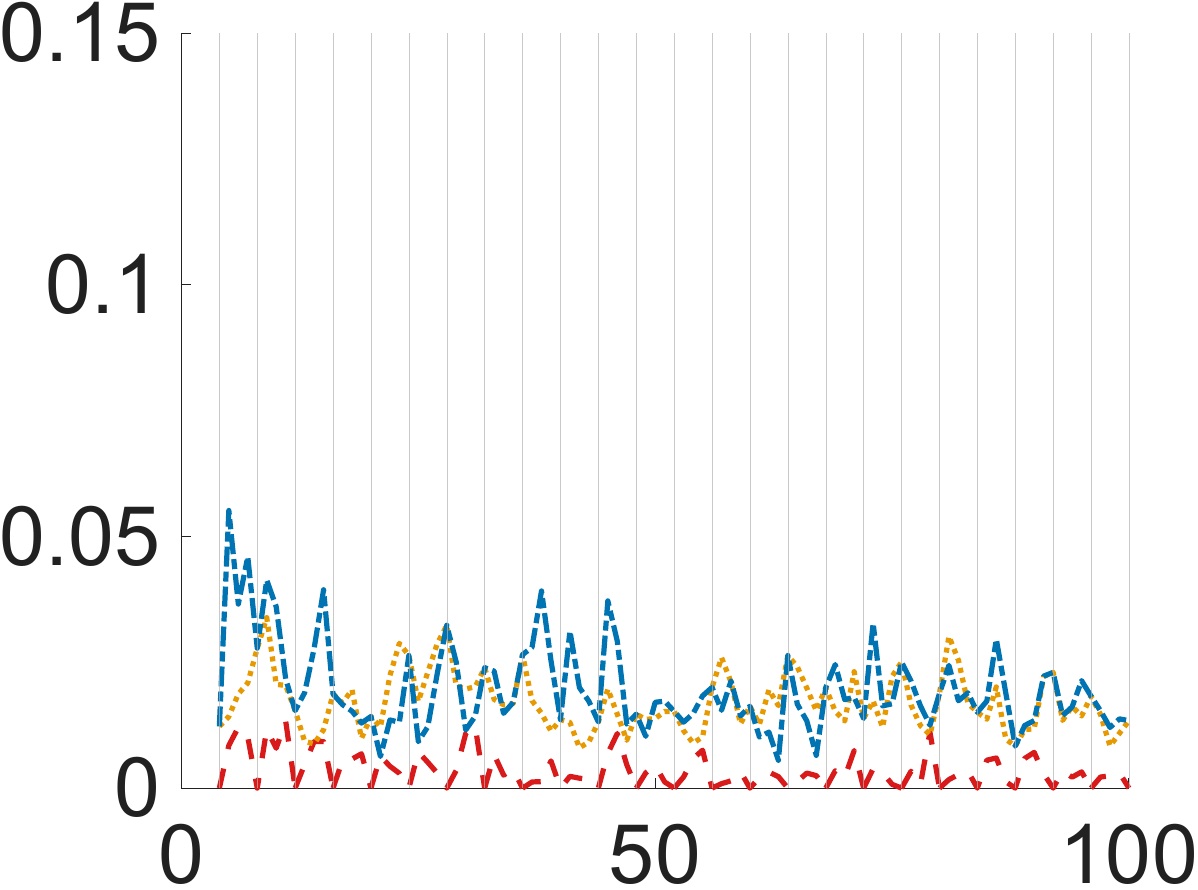} & 		
			\includegraphics[width=2in]{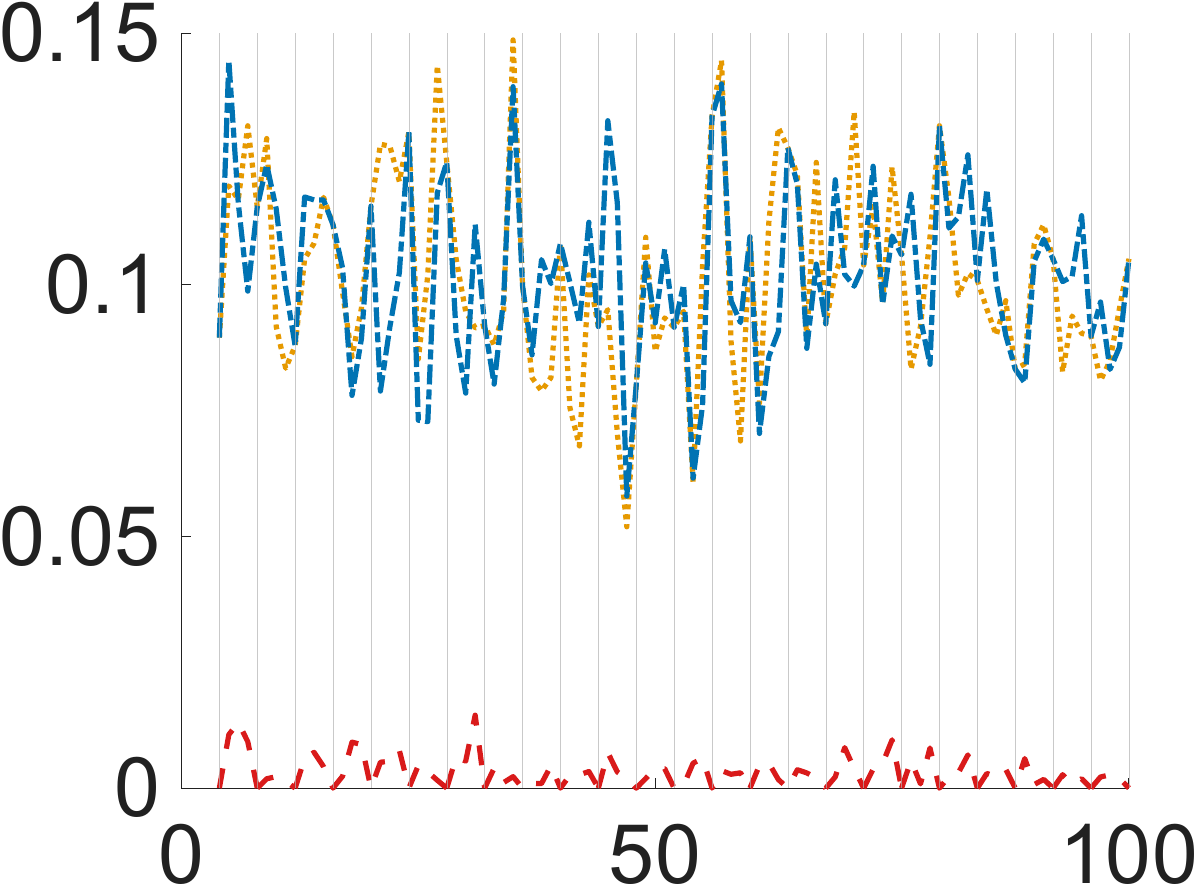}
		\end{tabular}		
	\end{center}
	{\footnotesize {\em Notes}: FI vs. Q4 is dashed red, FI vs. MA-FI is dotted orange, FI vs. MA-Q4 is dash-dotted blue. Gray vertical lines indicate Q4 periods. }\setlength{\baselineskip}{4mm}
\end{figure}

Figure~\ref{fig:simulation.KL.timeseries} reports the time series of KL discrepancies for three pairwise comparisons in each design: FI versus Q4 (dashed red), FI versus MA-FI (dotted orange), and FI versus MA-Q4 (dash-dotted blue). The pattern is consistent across designs: the FI versus Q4 discrepancy is small, while the discrepancies involving MA-FI and MA-Q4 are substantially larger. Mixed-frequency sampling on its own, captured by the FI versus Q4 comparison, introduces only minor distortions relative to FI. The dominant source of discrepancy is temporal aggregation, isolated by the FI versus MA-FI comparison. Adding mixed-frequency sampling to temporal aggregation, in the FI versus MA-Q4 
comparison, does not materially worsen the picture.

The magnitude of the MA discrepancies grows from Design 1 to Design 3, consistent with the variance decomposition in Section~\ref{subsec:model.variance}: as cross-sectional dispersion shifts from between-unit to within-unit sources and persistence falls, the gap between the distributions of $x_{it}$ and $\bar{x}_{i,4a}$ widens, and so does the distortion induced by treating the latter as if it were the former. The FI versus Q4 discrepancy, in contrast, remains small in all three designs. Box plots by within-year quarter (Figure~\ref{fig:simulation.KL.byquarter} in Online Appendix~\ref{app:simulation}) show that the FI versus Q4 discrepancy is essentially zero in fourth quarters and rises only modestly in Q1 to Q3: the Kalman smoother bridges the unobserved quarters effectively. The MA discrepancies, in contrast, are of similar size in all four quarters, including Q4. The temporal-aggregation distortion thus does not stem from missing observations; the density of yearly averages is simply a different object from the density of period-level outcomes.

The differences carry over to the percentiles of the smoothed densities (Figure~\ref{fig:simulation.percentile.differences} in Online Appendix~\ref{app:simulation}). The Q4 percentiles stay close to the FI percentiles in all designs. In Designs~2 and~3 the MA-FI and MA-Q4 10th percentiles lie above and the 90th percentiles below their FI counterparts, reproducing the compression toward the median visible in Figure~\ref{fig:dgp.pctl.raw.ma}.

\subsection{Impulse Response Functions}
\label{subsec:simulation.percentiles}

\begin{figure}[t!]
	\caption{Percentile Impulse Responses}
	\label{fig:simulation.percentile.IRFs}
	\begin{center}
		\begin{tabular}{cccc}
			& 10th Pctl & 50th Pctl & 90th Pctl \\
			\rotatebox{90}{\phantom{a} Design 1} &
			\includegraphics[width=1.85in]{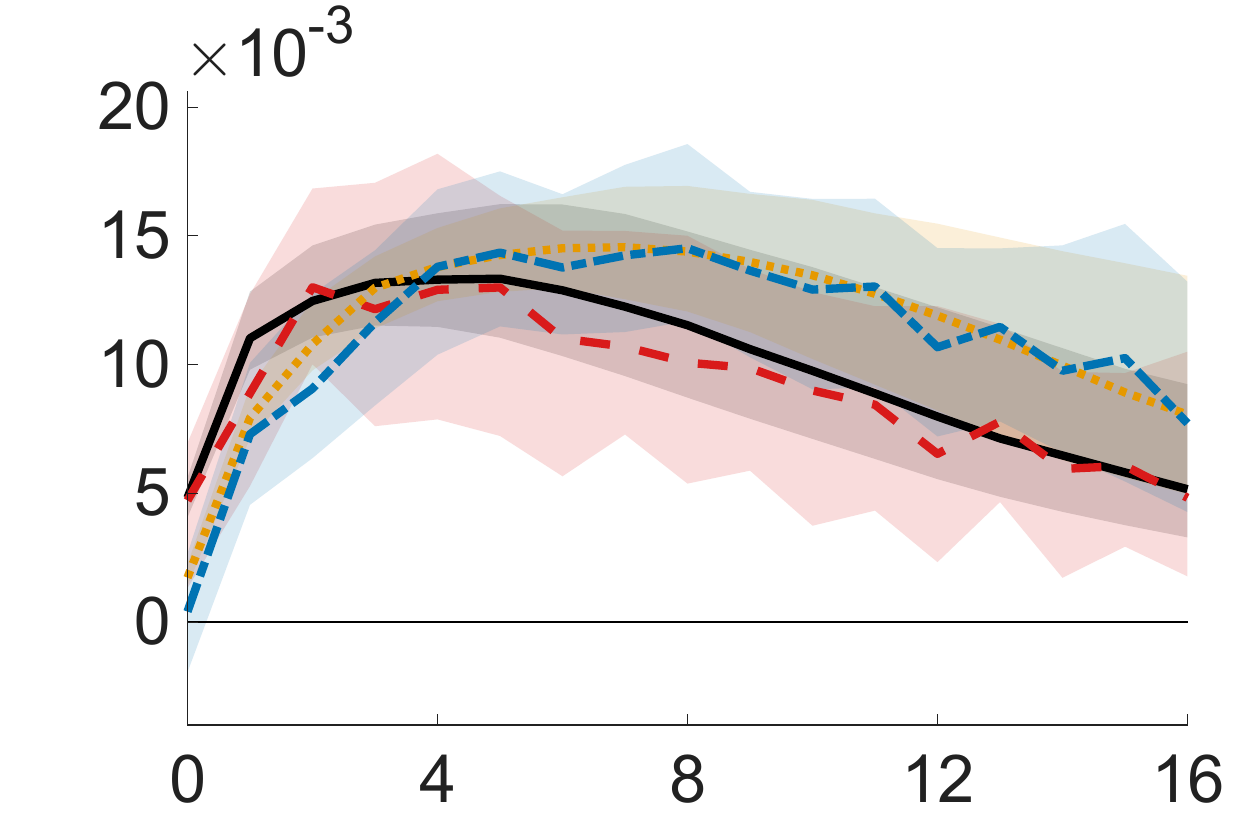} &
			\includegraphics[width=1.85in]{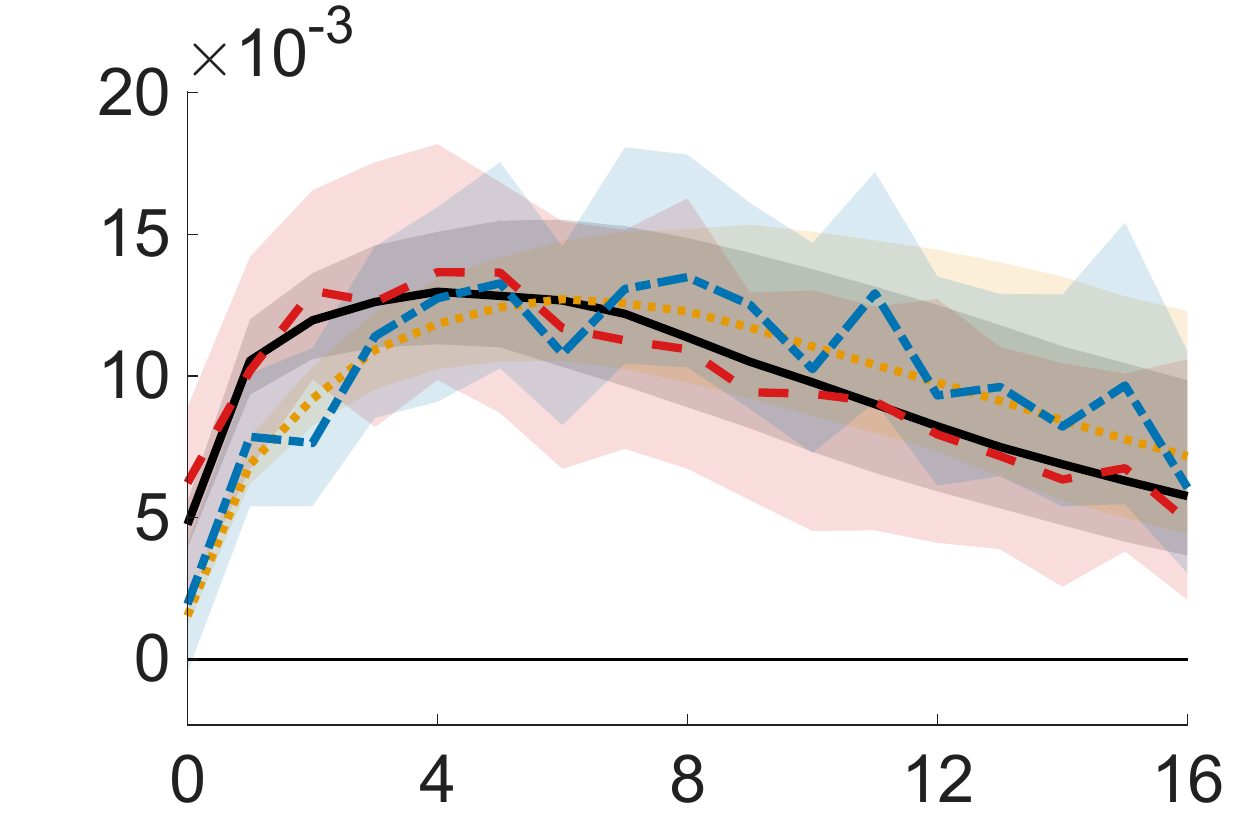} &
			\includegraphics[width=1.85in]{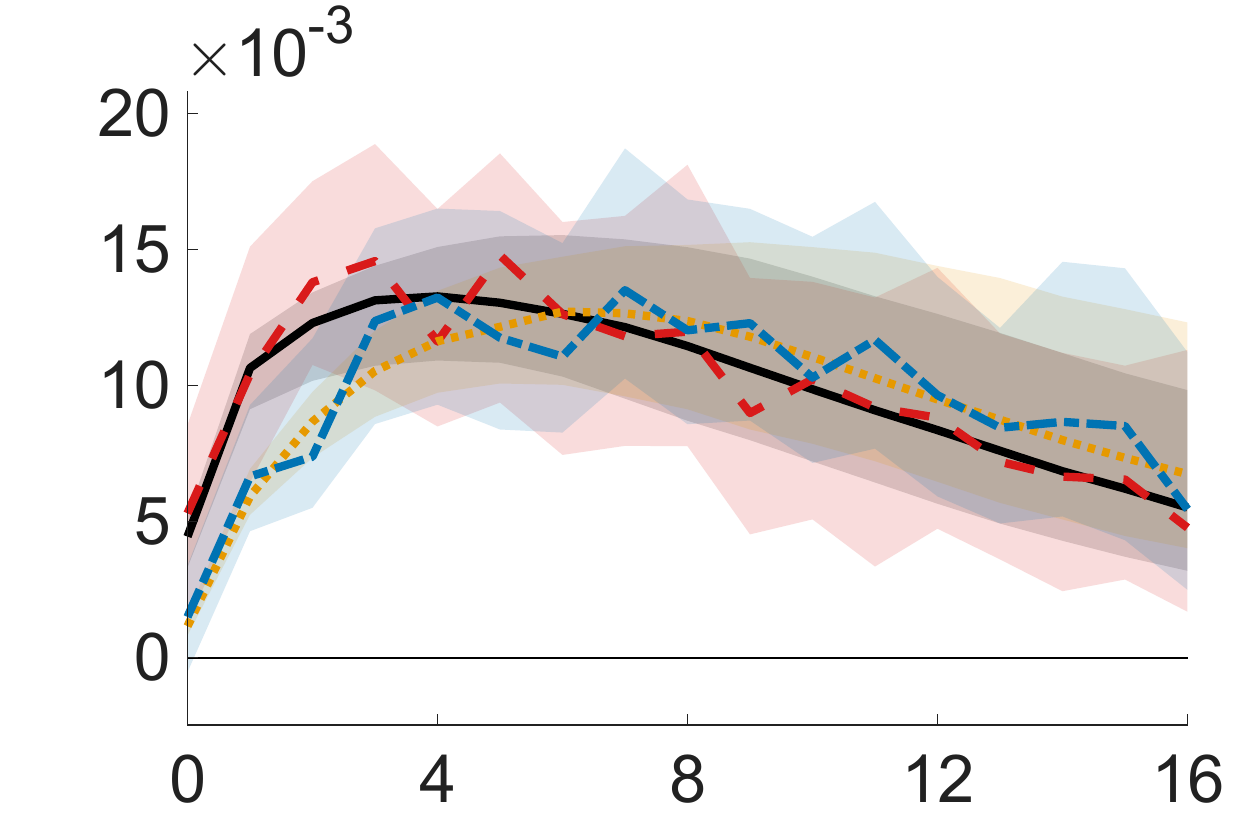} \\
							\rotatebox{90}{\phantom{a} Design 2} &
							\includegraphics[width=1.85in]{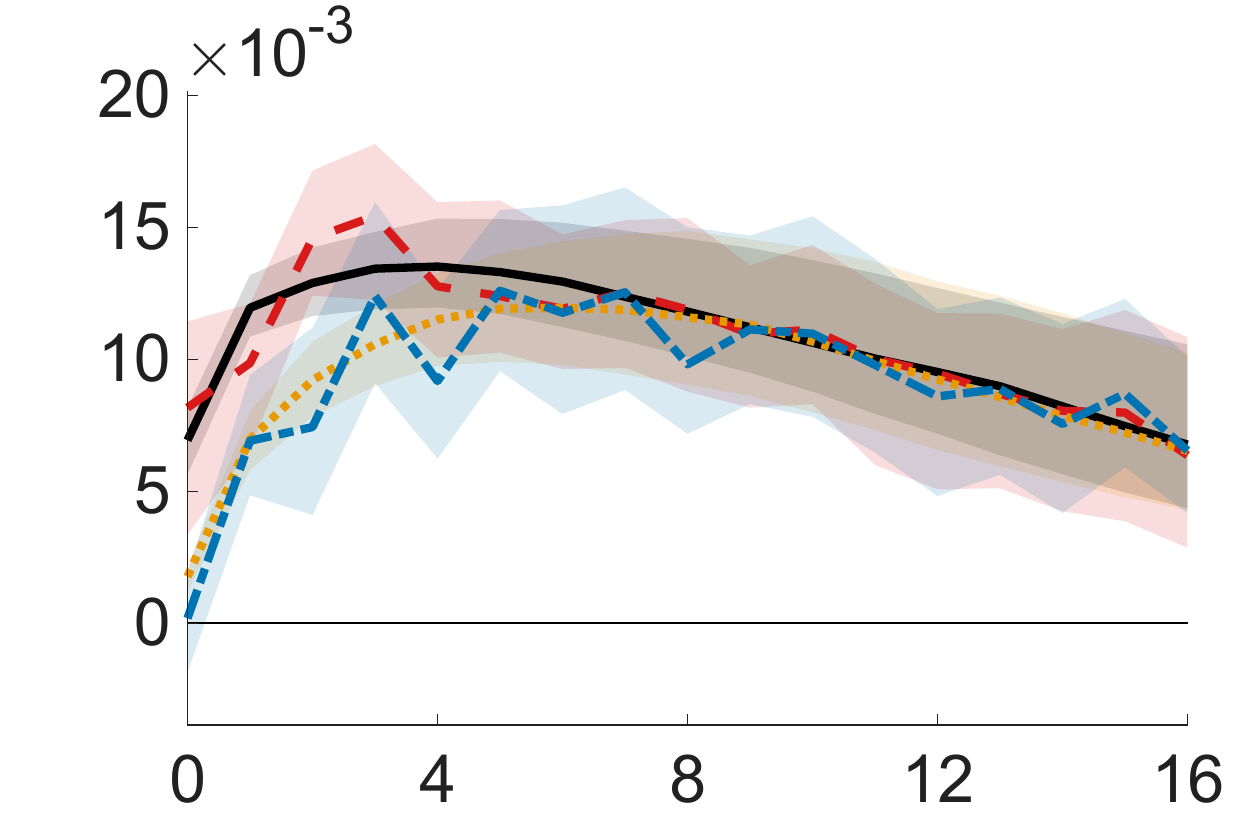} &
							\includegraphics[width=1.85in]{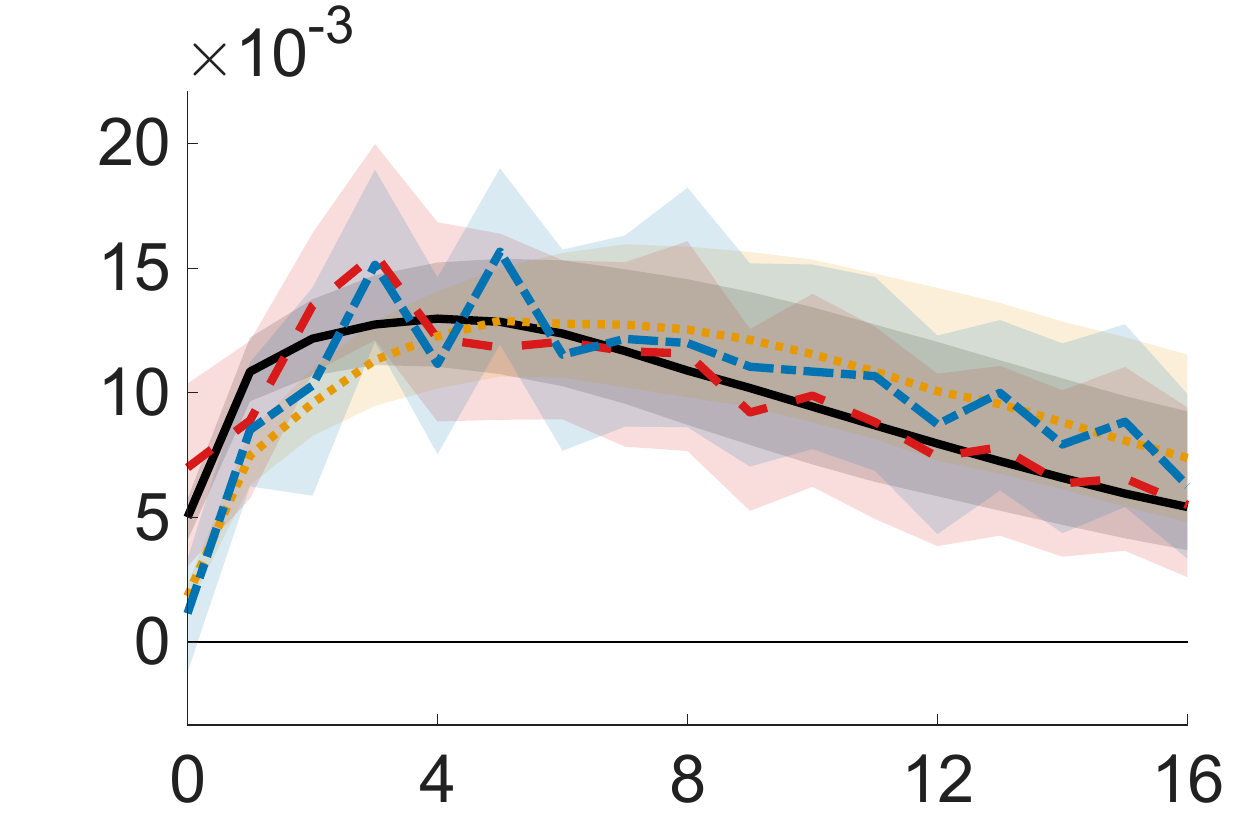} &
							\includegraphics[width=1.85in]{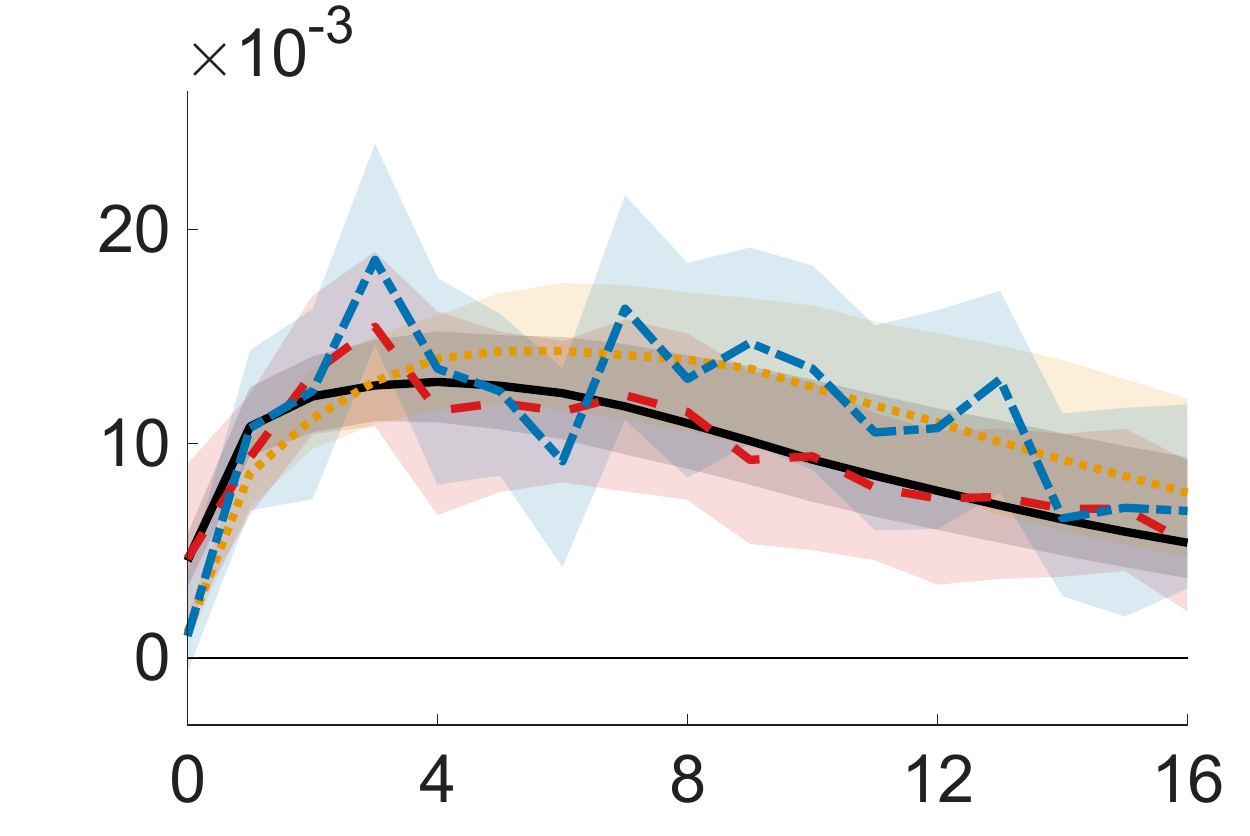} \\
			\rotatebox{90}{\phantom{a} Design 3} &
			\includegraphics[width=1.85in]{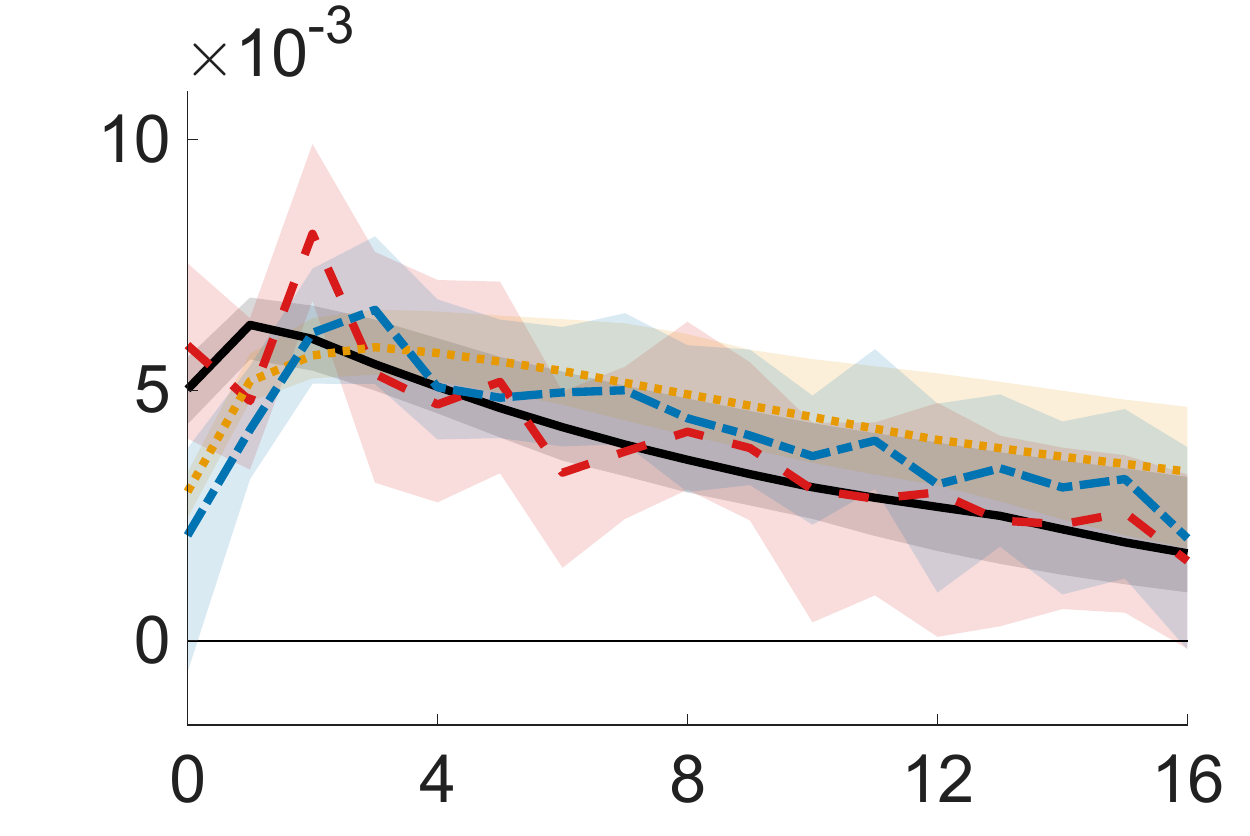} &
			\includegraphics[width=1.85in]{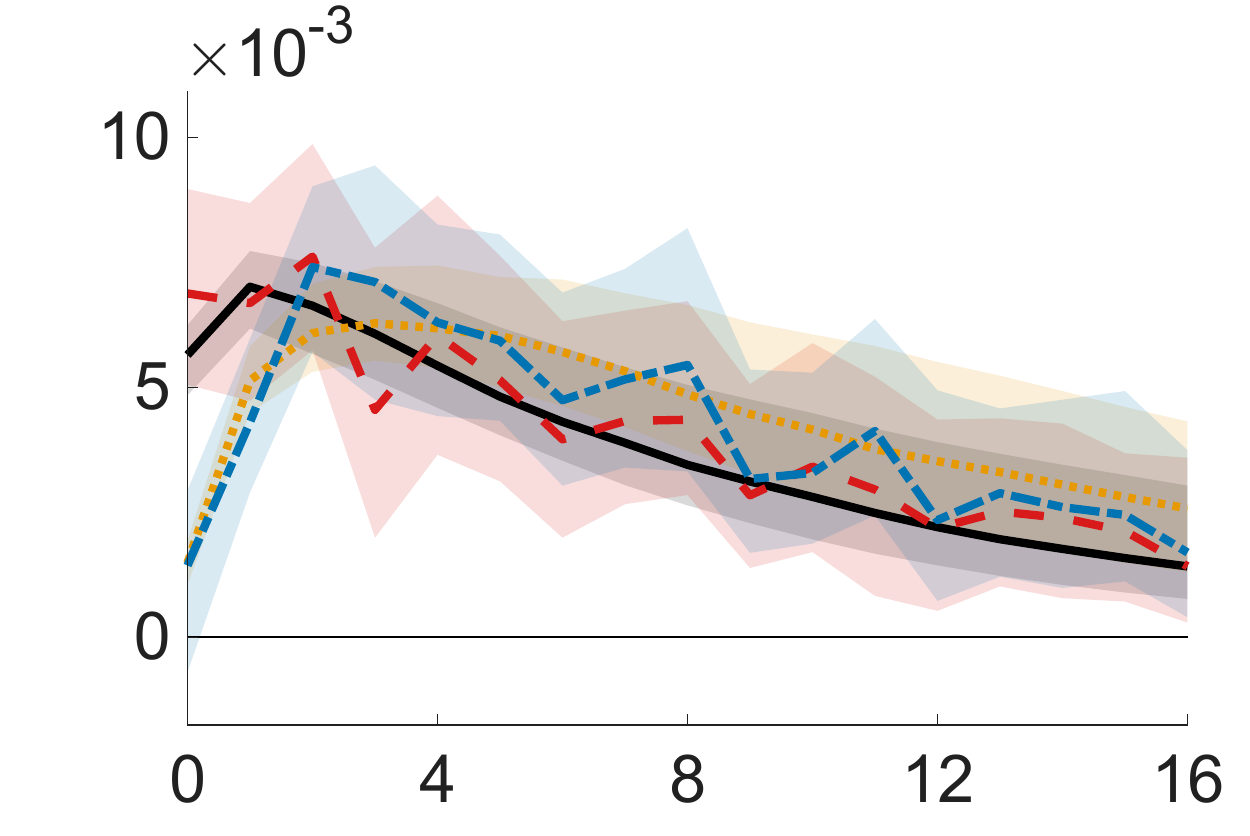} &
			\includegraphics[width=1.85in]{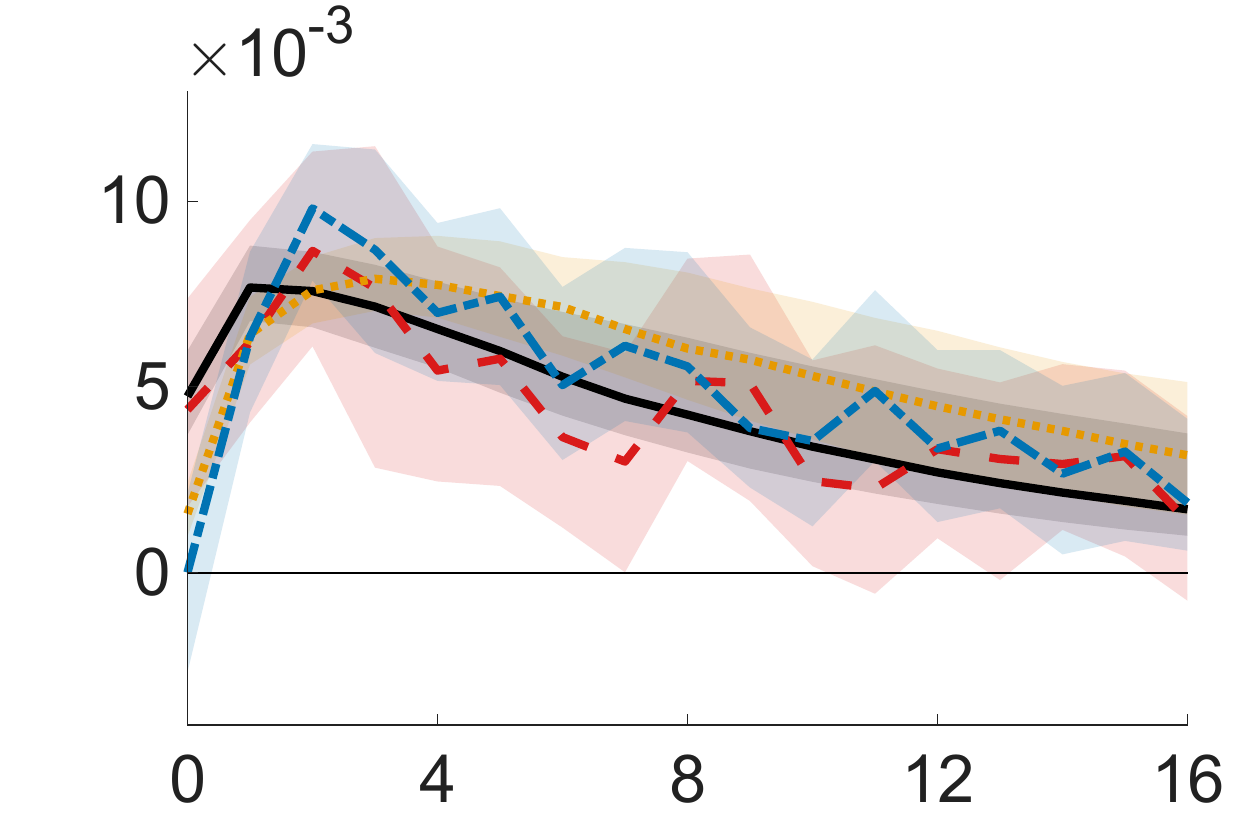}
		\end{tabular}
	\end{center}
	{\footnotesize {\em Notes}: Responses to a one-standard-deviation positive shock to $Y_t$, expressed as deviations from the steady-state percentile in units of $x_{it}$. FI in solid black, Q4 in dashed red, MA-FI in dotted orange, MA-Q4 in dash-dotted blue. Lines: posterior median. Shaded bands: 68\% credible sets.}\setlength{\baselineskip}{4mm}
\end{figure}

We turn from levels to dynamics. Following CCS, we compute IRFs around the deterministic steady state implied by the estimated fVAR: for each posterior draw we apply a one-standard-deviation structural shock, identified via a Cholesky factorization of $\Sigma$ with $Y_t$ ordered first, iterate the companion form of (\ref{eq:largeVAR.A}) forward, convert the sieve coefficients into densities via \eqref{eq:fVAR.density.estimate}, and compute percentiles of the shocked densities relative to the steady-state density. Pointwise credible bands are obtained from the posterior distribution of the IRF paths.

Figure~\ref{fig:simulation.percentile.IRFs} reports IRFs of the 10th, 50th, and 90th percentiles to a one-standard-deviation shock to the aggregate variable  $Y_t$. The schemes that target the period-level density (FI in solid black, Q4 in dashed red) deliver responses that are nearly indistinguishable apart from short-horizon oscillations under Q4, which we discuss in Section~\ref{sec:oddsandends}. The schemes that target the yearly-average density (MA-FI in dotted orange, MA-Q4 in dash-dotted blue) are also very similar to each other but differ systematically in terms of magnitude from the period-level schemes. In Design 1 the differences across schemes are modest. In Designs 2 and 3 the MA  schemes produce attenuated responses at short horizons and reach their peaks later than the period-level schemes; at longer horizons the MA responses are at or above the period-level responses. The pattern is consistent with the density-level findings: temporal aggregation, not mixed-frequency sampling, is what matters for inference about distributional dynamics.

\section{Oscillating IRFs and MDD Accuracy}
\label{sec:oddsandends}

The simulations in Section~\ref{sec:simulation} reveal two features of Q4 estimation that matter for practitioners. First, the Q4 IRFs in Figure~\ref{fig:simulation.percentile.IRFs} oscillate. Second, under Q4 and MA-Q4 sampling the MDD selects much less shrinkage than under FI sampling ($\ln \lambda_1 = -3$ versus $3$) and more lags ($p=4$ versus $p=1$; see Table~\ref{tab:simulation.mdd}), although less data should make shrinkage more attractive. We trace both features to two sources: aliasing, i.e., cycles that are invisible when the cross-section is observed only once a year (Section~\ref{subsec:oddsandends.aliasing}), and an inaccurate numerical MDD approximation when the prior is loose (Section~\ref{subsec:oddsandends.mdd}). The practical implication is to use more shrinkage than the MDD approximation suggests and to monitor its accuracy.

\subsection{Aliasing and Oscillating IRFs}
\label{subsec:oddsandends.aliasing}  

\noindent {\bf Example: An AR(4) Observed in Fourth Quarters Only.} Consider the quarterly AR(4) process
\be
y_t = \phi_1 y_{t-1} +  \phi_2 y_{t-2} + \phi_3 y_{t-3} + \phi_4 y_{t-4} + u_t, \quad u_t \stackrel{iid}{\sim} {\cal N}(0,\sigma^2),
\label{eq:AR4}
\ee
with $\theta = [\phi_1,\ldots,\phi_4,\sigma^2]'$, which is observed only in periods ${\cal T}_{\text{obs}} = \{4, 8, \ldots\}$. If the interaction between the cross-sectional distribution and the aggregates is weak, this example captures the essence of the Q4 inference problem for the sieve coefficients. The IRFs of $y_t$ are given by $\psi_h = M'F^hM$, where
\be
F = \begin{bmatrix} \phi_1 & \phi_2 & \phi_3 & \phi_4 \\
	1 & 0 & 0 & 0 \\
	0 & 1 & 0 & 0 \\
	0 & 0 & 1 & 0
\end{bmatrix}, \quad  M' = \begin{bmatrix} 1 & 0 & 0 & 0 \end{bmatrix},
\label{eq:AR4.companion.form}
\ee
so the dynamics are governed by the eigenvalues of the companion matrix $F$. A complex pair of eigenvalues $\mu_{3,4} = \varrho e^{\pm i\vartheta}$ generates a cycle with a period of $2\pi/\vartheta$ quarters. If this period is four quarters ($\vartheta = \pi/2$) or two quarters ($\vartheta = \pi$), then
\[
\mu_{3,4}^h = \varrho^h e^{\pm i h \vartheta} = \varrho^h, \quad h = 4,8,12,\ldots,
\]
that is, observed once a year, the cycle is indistinguishable from a positive real eigenvalue $\varrho$. This phenomenon is called aliasing.\footnote{An example is $\theta = [ 0, -\varrho^2, 0, 0, \sigma^2]'$ and $\tilde{\theta} = [\varrho, 0, 0, 0, \sigma^2/(1+\varrho^2)]'$. Observed once a year, both parameterizations deliver an AR(1) process with coefficient $\varrho^4$; see Online Appendix~\ref{app:analytics}. Aliasing is the time-series counterpart of the sampling problem familiar from signal processing \citep{Shannon1949, OppenheimSchafer2010}. For some discussion in the time series literature see, for instance, \citet{Priestley1981} and  \citet{HansenSargent1983}.\label{FN.aliasing}} The Q4 observations thus carry no information on whether such cycles are present; this has to come from the prior. A thorough discussion of identification in mixed-frequency autoregressive models can be found in \cite{AndersonDeistlerFelsensteinFunovits2016}. 

\noindent {\bf Aliasing Diagnostics.} In the MF-fVAR, aliasing can arise if the companion matrix $F$ of (\ref{eq:largeVAR.A}), the multivariate generalization of (\ref{eq:AR4.companion.form}), has eigenvalues $\mu$ whose implied cycle length $P(\mu) = 2\pi/|\arg \mu|$ is close to four or two quarters. We collect these eigenvalues in the sets ${\cal A}_4$ (complex eigenvalues with $P(\mu) \in [3,5]$) and ${\cal A}_2$ (complex eigenvalues with $P(\mu) \in [2, 2.5]$ and all negative real eigenvalues), let ${\cal A} = {\cal A}_4 \cup {\cal A}_2$ with complement ${\cal A}^c$, and denote by $\varrho_4$ and $\varrho_2$ the largest modulus of the eigenvalues in ${\cal A}_4$ and ${\cal A}_2$ (zero if the set is empty). Computed draw by draw, the posterior distributions of $\varrho_4$ and $\varrho_2$, compared with the largest modulus $\varrho_c$ of the eigenvalues in ${\cal A}^c$, show how important the aliasing frequencies are for the estimated dynamics.

\noindent {\bf Removing Aliased Cycles \textit{Ex Post}.} For a given draw of the fVAR parameters, the IRFs can be decomposed into a component generated by the eigenvalues in ${\cal A}$ and a component $\Psi_h^c$ generated by all other eigenvalues, which we call the ablated IRF. Alternatively, one can construct a damped companion matrix $F_c$ in which the aliased eigenvalues are shrunk toward zero while all other eigenvalues remain unchanged. Unlike the ablated IRF, $F_c$ is again the companion form of a VAR and can therefore also be used in the simulation smoother. Formulas and properties are given in Online Appendix~\ref{app:analytics}.

\begin{figure}[t!]
	\caption{Eigenvalues and Ablated IRFs: MA-FI versus MA-Q4 for Design 3}
	\label{fig:simulation.ev}
	\begin{center}
		\begin{tabular}{cc}
			(1,1) Eigenvalues at Posterior Mean 
			& (1,2) Posterior Distribution of $\varrho_4$ \\ 
			\includegraphics[width=2.2in]{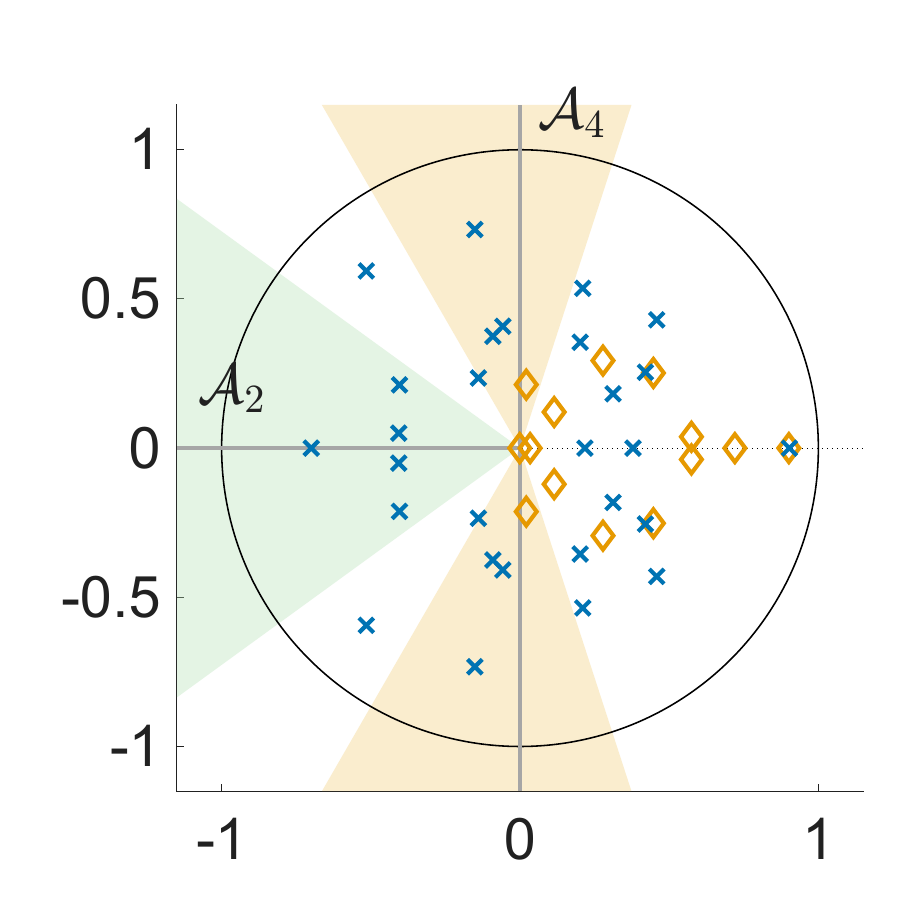} &
			\includegraphics[width=2.2in]{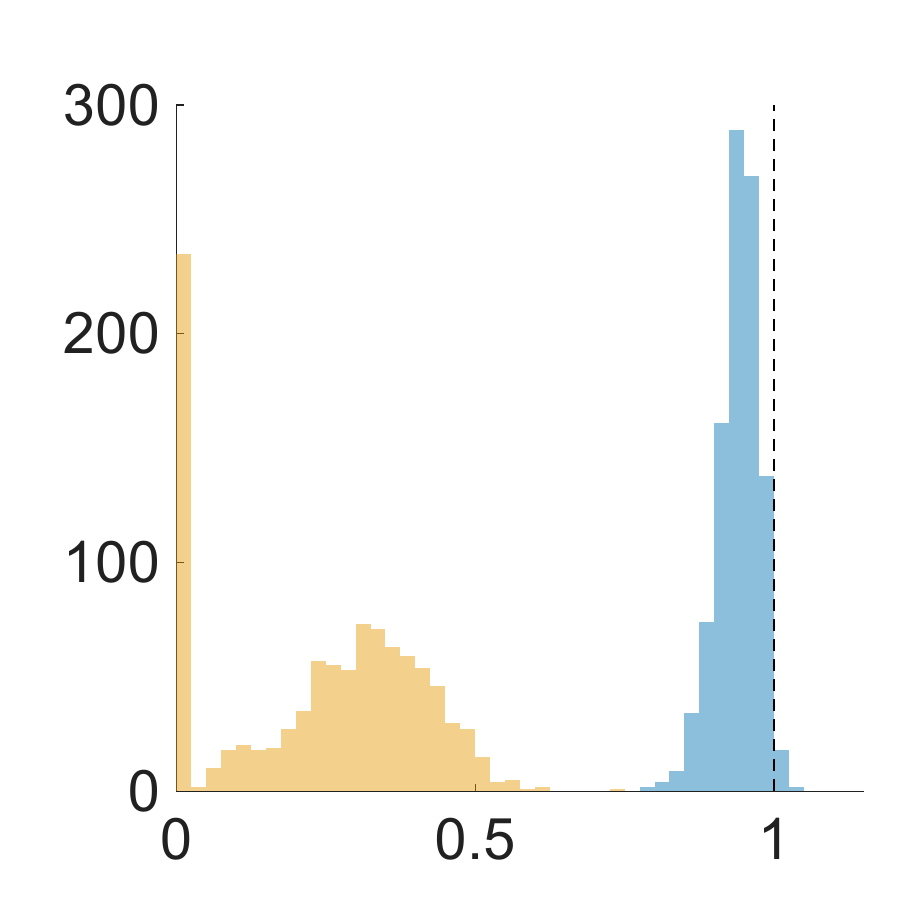} \\[2ex]
			(2,1) 10th Pctl IRF, MA-FI & (2,2) 10th Pctl IRF, MA-Q4 \\
			\includegraphics[width=2.75in]{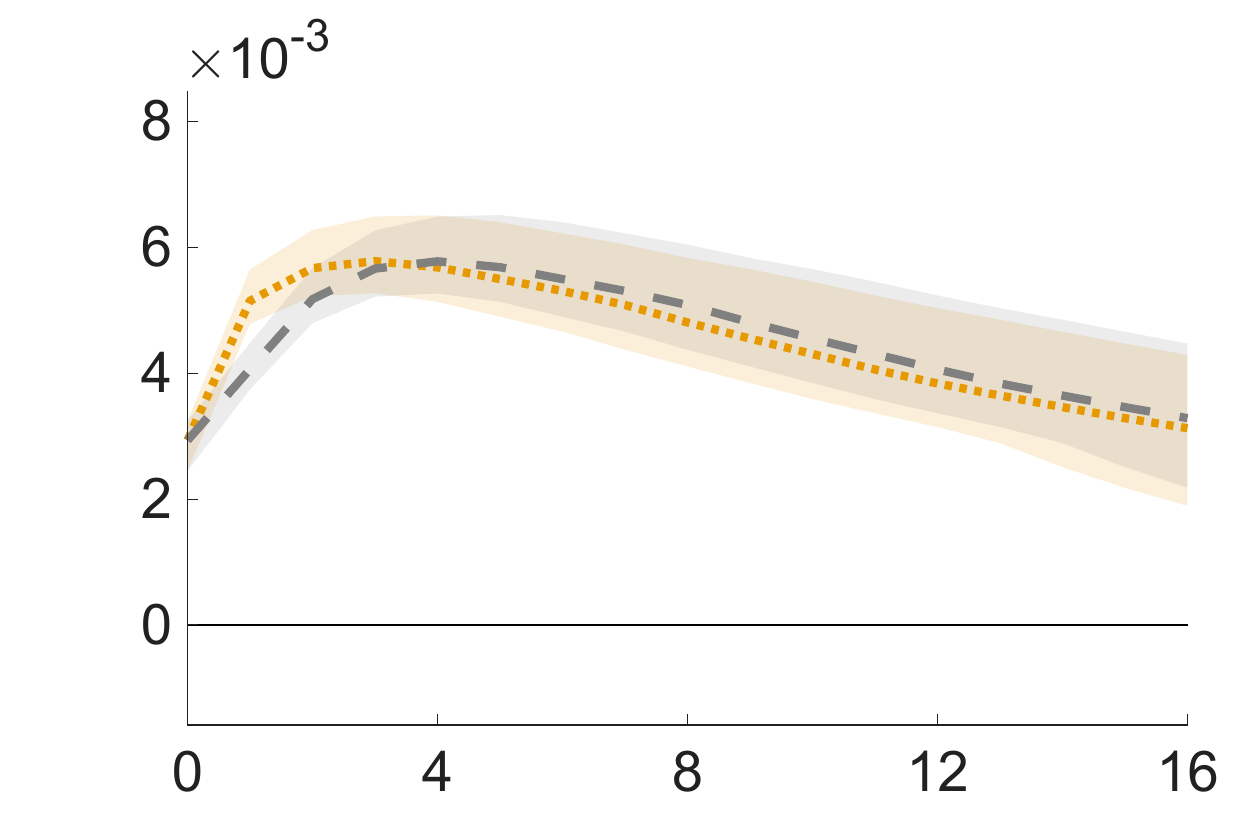} &
			\includegraphics[width=2.75in]{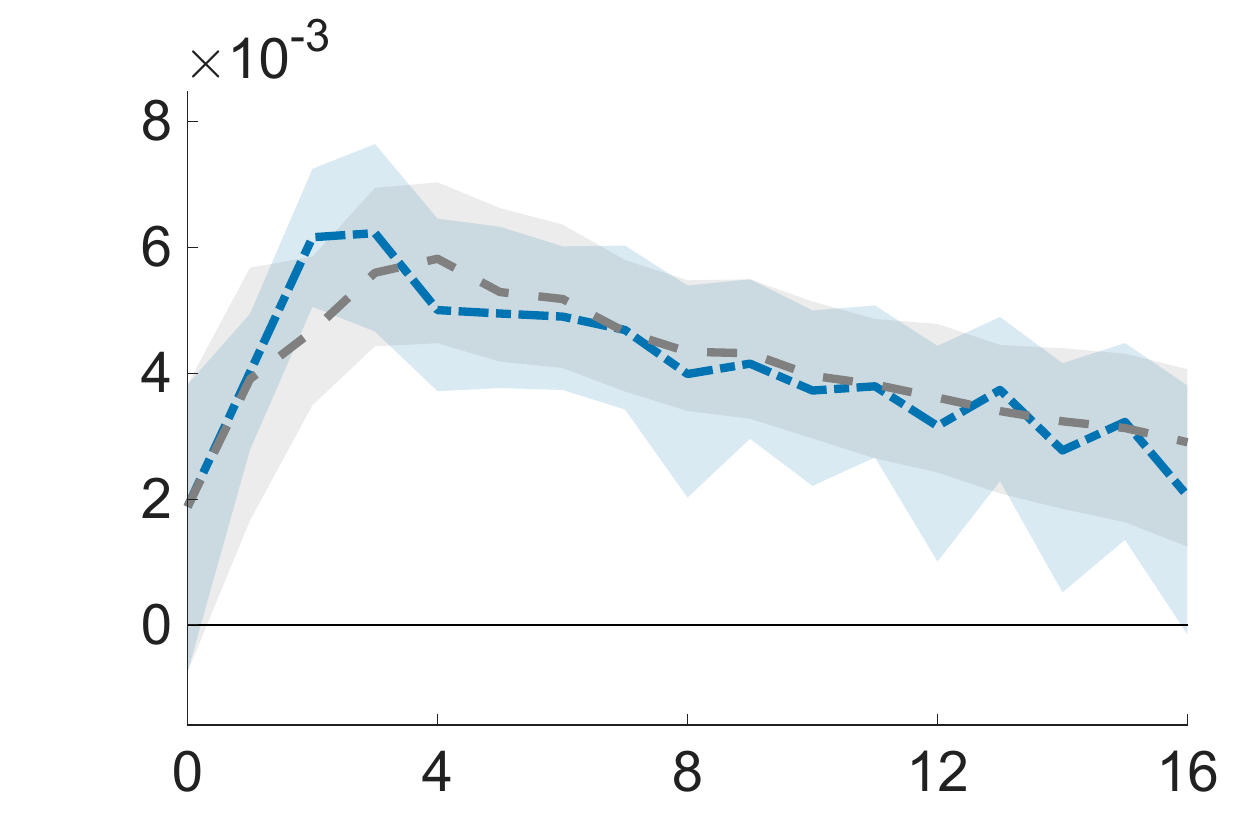} 
		\end{tabular}
	\end{center}
	{\footnotesize {\em Notes}: Panel (1,1): eigenvalues of the posterior mean estimate of the companion-form representation, MA-FI (orange diamonds) versus MA-Q4 (blue crosses). Shaded areas indicate aliasing eigenvalue sets ${\cal A}_2$ and ${\cal A}_4$. Panel (1,2): distribution across posterior draws of the modulus of the eigenvalues associated with four-quarter cycles, MA-FI (orange) versus MA-Q4 (blue). Panels (2,1) and (2,2): original IRFs (orange for MA-FI, blue for MA-Q4) and IRFs from $\Psi_h^c$ in (\ref{eq:Psih.decomposition}) of Online Appendix~\ref{app:analytics} with annihilated aliasing eigenvalues (dashed gray).}\setlength{\baselineskip}{4mm}
\end{figure}

\noindent {\bf Illustration.} Figure~\ref{fig:simulation.ev} applies these diagnostics to Design~3, the design with the largest temporal-aggregation distortion, comparing MA-FI and MA-Q4. Under MA-FI only two eigenvalues of the posterior mean companion matrix fall into the aliasing bands (panel (1,1)), and the posterior distribution of $\varrho_4$ lies mostly below 0.5 (panel (1,2)). Under MA-Q4 thirteen eigenvalues fall into the bands, and $\varrho_4$ is concentrated between 0.85 and 1.05, close to the largest non-aliased modulus. The bottom panels show the IRFs of the 10th percentile together with the ablated IRFs $\Psi_h^c$. Removing the aliased component leaves the MA-FI IRFs essentially unchanged but makes the MA-Q4 IRFs noticeably smoother.

\subsection{MDD Accuracy}
\label{subsec:oddsandends.mdd}

We now turn to the second feature: under Q4 sampling the MDD selects a high lag order and little shrinkage, which in combination produce estimates with substantial fluctuations at aliasing frequencies. We examine the accuracy of the numerical MDD approximation in the AR(4) example.

\noindent {\bf Example: AR(4) (Continued).} Let $Y_4$ collect the observations $y_4, y_8, \ldots$ available under Q4 sampling. We combine the likelihood of $Y_4$ with the prior
\be
\sigma^2 \sim IG(\underline{\nu}/2,\underline{s}^2/2), \quad \phi|\sigma^2 \sim {\cal N} \left(0, \, \frac{\sigma^2}{\lambda} I_4 \right),
\ee
so that $\lambda$ plays the role of the shrinkage hyperparameter $\lambda_1$ of the MF-fVAR. For this model the MDD $p(Y_4|\lambda)$ can be computed (almost) exactly, which provides a benchmark for the harmonic mean approximation used for the MF-fVAR. As in Section~\ref{subsec:fVAR.MF}, the approximation relies on Gibbs draws of the unobserved quarters $Y_{1:3}$ in a state-space representation in which these quarters are padded with the midpoint of adjacent Q4 values, denoted $Y_{1:3}^\dagger$, with measurement-error variance scaled by $\kappa_{\text{nobs}}$. We measure numerical accuracy by the effective sample size (ESS) of the importance weights. ESS ranges from one, when a single draw dominates and the approximation is unreliable, to the number of draws $N_{\text{sim}}$. Details are given in Online Appendix~\ref{app:analytics}.

We simulate $T = 96$ quarters ($m = 24$ annual observations) from the AR(4) with $\phi = [0, -0.95^2, 0, 0]'$ and $\sigma^2 = 1$. This process has a four-quarter cycle with modulus $\varrho = 0.95$. According to the example in Footnote~\ref{FN.aliasing}, its annual observations are indistinguishable from those of the AR(1) process $y_t = 0.95\, y_{t-1} + u_t$ with innovation variance $1/(1+0.95^2) \approx 0.53$. We use a prior with $\underline{\nu}=6$ and $\underline{s}^2 = 2$ and vary $\lambda$. The harmonic mean approximation is based on 50,000 Gibbs draws after a burn-in of 5,000.

\begin{table}[t!]
	\caption{MDD Approximation in AR(4) Example}
	\label{tab:ar4.mdd.approximation}
	\begin{center}
		\begin{tabular}{rrrrr}
		\toprule
		& ``Exact'' & Harm. Mean&  &   \\
		$\ln\lambda$ & $\ln p(Y_{4}|\lambda)$ & $\ln\hat p(Y_{4}|\lambda)$ & Difference & ESS  \\
		\midrule
		$-2$ & $-41.84$ & $\mathbf{-27.20}$ & $14.64$ & $3$ \\
		$-1$ & $-40.48$ & $-38.80$ & $1.68$ & $1$ \\
		$0$ & $-39.60$ & $-36.07$ & $3.53$ & $1$ \\
		$1$ & $\mathbf{-39.27}$ & $-30.60$ & $8.67$ & $4$ \\
		$2$ & $-39.57$ & $-35.26$ & $4.31$ & $1$ \\
		$7$ & $-53.43$ & $-53.43$ & $0.00$ & $18{,}662$ \\
		$10$ & $-54.22$ & $-54.23$ & $-0.01$ & $27{,}005$ \\
		\bottomrule
		\end{tabular}
	\end{center}
	{\footnotesize {\em Notes}: The ``exact'' MDD is computed by importance sampling over $\phi$; see Online Appendix~\ref{app:analytics}. The harmonic mean approximation is based on $N_{\text{sim}} = 50{,}000$ draws from the Gibbs sampler with $\kappa_{\text{nobs}} = \infty$. Difference is $\ln\hat p(Y_{4}|\lambda) - \ln p(Y_{4}|\lambda)$. Bold entries mark the maximum of each MDD column.}\setlength{\baselineskip}{4mm}
\end{table}

Table~\ref{tab:ar4.mdd.approximation} asks whether the numerical approximation selects the same $\lambda$ as the exact MDD. The approximation is computed with $\kappa_{\text{nobs}} = \infty$, the limiting case of the implementation used for the MF-fVAR. For large values of $\lambda$ ($\ln \lambda = 7, 10$), i.e., strong shrinkage, the two coincide and ESS is about 19,000 to 27,000. For small values ($\ln \lambda \le 2$), ESS drops to single digits, i.e., the approximation is essentially based on a single draw, and it overstates the MDD by up to 15 log points. As a consequence, the approximation selects $\ln \lambda = -2$, whereas the exact MDD selects $\ln \lambda = 1$. This offers an explanation for the low values of $\ln \lambda_1$ selected under Q4 sampling in Section~\ref{sec:simulation}: the inaccuracy of the Monte Carlo integration can push the hyperparameter selection toward too little shrinkage.

\begin{figure}[t!]
	\caption{MDD and Its Accuracy}
	\label{fig:ar4.mdd.approximation.ME}
	\begin{center}
		\begin{tabular}{cc}
			{\footnotesize Accuracy (ESS) as function of $\lambda$} & {\footnotesize MDD as function of $\lambda$} \\
			\includegraphics[width=2.6in]{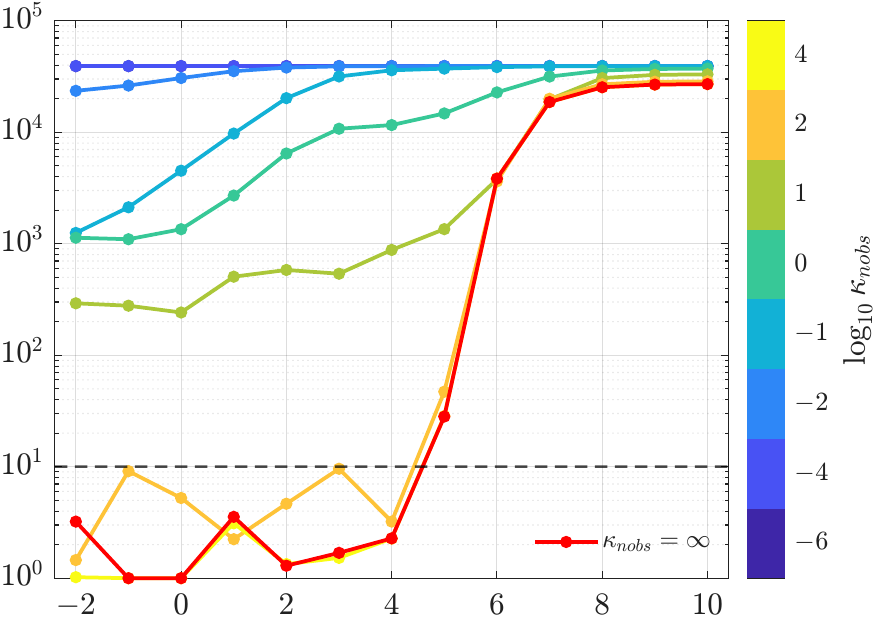} & 			\includegraphics[width=2.6in]{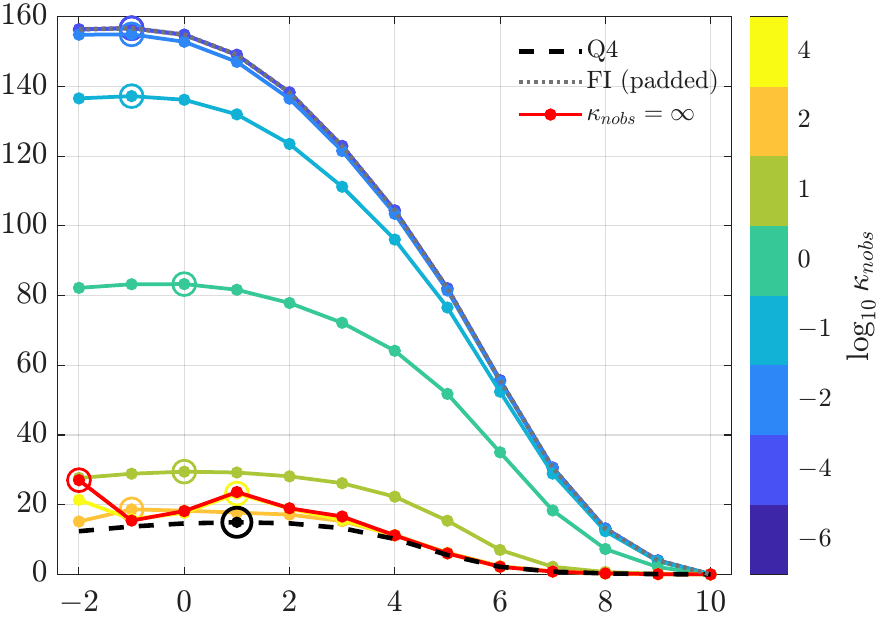} \\[-1.5ex]
			{\footnotesize $\ln \lambda$} & {\footnotesize $\ln \lambda$} 
		\end{tabular}
		\end{center} 
		% trim={left bottom right top}, clip
		{\footnotesize {\em Notes}: Q4 refers to the ``exact'' Q4 MDD (importance sampling, Online Appendix~\ref{app:analytics}). FI (padded) MDD refers to $\ln p(Y_{1:3}^\dagger,Y_{4}|\lambda)$. The dotted gray line (FI, padded) sits behind the dark blue $\kappa_{\text{nobs}} = 10^{-6}$ line. The red line corresponds to the harmonic mean estimator based on $\kappa_{\text{nobs}} = \infty$ and graphs the $\ln \hat{p}(Y_4|\lambda)$ values of Table~\ref{tab:ar4.mdd.approximation}. Right panel: $\ln \hat{p}(Y_{4}|\lambda)$ is normalized to zero at $\ln \lambda = 10$. }\setlength{\baselineskip}{4mm}		
\end{figure} 	
% trim={6in 0in 1in 10in}

The numerical accuracy (ESS) also depends on the scaling of the measurement-error variance $\kappa_{\text{nobs}}$ for $Y_{1:3}^\dagger$: the smaller $\kappa_{\text{nobs}}$ in (\ref{eq:kappa.def}) for $Y_{1:3}^\dagger$, the higher the accuracy. This is shown in the left panel of Figure~\ref{fig:ar4.mdd.approximation.ME}. For small values of $\kappa_{\text{nobs}}$ ESS is flat as a function of $\lambda$ and reaches 40,000 (out of 50,000). For large values of $\kappa_{\text{nobs}}$ ESS deteriorates as $\ln \lambda \downarrow -2$; for $\kappa_{\text{nobs}} = 10^4$ it fluctuates between 1 and 10. In the right panel of Figure~\ref{fig:ar4.mdd.approximation.ME} we show the corresponding log MDD. The plot includes $\kappa_{\text{nobs}} = \infty$ (Table~\ref{tab:ar4.mdd.approximation}), the ``exact'' MDD for $Y_{4}$, and the FI (padded) MDD for $(Y_{1:3}^\dagger,Y_{4})$, which generates a profile that is essentially identical to $\kappa_{\text{nobs}} = 10^{-6}$. As $\kappa_{\text{nobs}}$ falls, the MDD generally increases because the implicit prior for the latent $y_t$s at dates when the actual $y_t$ is unobserved becomes less diffuse. However, it increasingly reflects the padded observations rather than the Q4 observations alone. The ``exact'' Q4 MDD peaks at $\ln \lambda = 1$, whereas the FI (padded) MDD peaks at $\ln \lambda = -1$. This is consistent with the intuition that prior information serves as a substitute for missing sample information. In this illustration, intermediate values of $\kappa_{\text{nobs}}$ generate MDD profiles that (almost) reproduce the peak of the ``exact'' Q4 profile. To summarize, we recommend monitoring ESS and, if it is low, (i) reducing the measurement-error scaling $\kappa_{\text{nobs}}$ for the unobserved periods and (ii) bounding $\ln \lambda$ from below.

\section{Empirical Application}
\label{sec:empirics}

We apply the MF-fVAR framework to German administrative earnings data from the SIAB. This data set allows us to construct quarterly earnings histories and four-quarter trailing averages for the same individuals, so that we can apply the FI, Q4, and MA-Q4 schemes to a common underlying data set.  Section~\ref{subsec:empirics.data} describes the data, the construction of the macroeconomic aggregates, the identification strategy, and the choice of hyperparameters. Section~\ref{subsec:empirics.densities} compares the estimated cross-sectional densities and their percentile paths across schemes. Section~\ref{subsec:empirics.IRFs} reports IRFs to a structural productivity shock.

\subsection{Data, Shock Identification, and Model Determination}
\label{subsec:empirics.data}

\noindent {\bf Earnings Data.} The Integrated Employment Biographies (IEB) of the Institute for Employment Research (IAB) cover all individuals registered in the German social security system, who account for approximately 80\% of the German labor force (the self-employed and civil servants are not included). The SIAB is a 2\% random sample of the IEB that records earnings at the level of employment spells, which can be aggregated to quarterly or annual frequency \citep{stuber2023guide}.\footnote{We use the factually anonymous Scientific Use File SIAB-R~7521 \citep{siabr7521}. See \citet{siabr7521doc} for a detailed description of the data.} To further reduce the cross-sectional dimension of the data set we take a 20\% random subsample of the SIAB.\footnote{Our final data set yields between 100,000 and 120,000 cross-sectional observations per quarter.} We use the sample period 1995:Q1 to 2019:Q4. The subsequent analysis accounts for the top-coding of earnings in the SIAB. We construct two earnings series for each employed individual $i$ (we exclude benefit recipients and consider employed individuals with positive earnings): the quarterly earnings $z_{it}$, obtained by aggregating spell-level wages within the quarter, and the four-quarter MA $\bar{z}_{it} =\frac{1}{4} \sum_{q=0}^3 z_{i,t-q}$.\footnote{If an individual does not work in all four quarters, we only average earnings for quarters in which the individual is employed. Because the sample starts in 1995:Q1, $\bar{z}_{it}$ for 1995:Q1--Q3 averages over the quarters available since 1995:Q1. These three quarters are not observed under the MA-Q4 scheme, so the first MA that enters the MA-Q4 estimation is that of 1995:Q4.} Sample construction details, including the treatment of multiple concurrent spells, are in Online Appendix~\ref{app:data}. All earnings are deflated by the consumer price index (CPI) (base year 2015) and are thus in real terms. 

\noindent {\bf Standardization and Transformation.} Both earnings series are standardized by the cross-sectional median of quarterly earnings $m_t = \mathrm{median}(\{z_{it}\}_i)$ in the same period $t$, and transformed using the inverse hyperbolic sine (IHS):
\be
x_{it} = \sinh^{-1}\!\left( z_{it} / m_t \right), \qquad \bar{x}_{it} = \sinh^{-1}\!\left( \bar{z}_{it} / m_t \right).
\label{eq:empirics.transformation}
\ee
The same denominator $m_t$ is used in both expressions. Differences between the FI/Q4 estimates of the cross-sectional density of $x_{it}$ and the MA-Q4 estimate of the cross-sectional density of $\bar{x}_{it}$ therefore reflect only the level-versus-average distinction. The IHS transformation is approximately logarithmic for large values of its argument and roughly linear near zero. Compared with a logarithm, it produces a more compact lower tail, which improves the fit of the log-spline density estimator.	

\noindent {\bf Macroeconomic Aggregates.} The aggregate vector $Y_t$ contains four variables, all expressed at quarterly frequency: log labor productivity (real GDP per hour worked), log real GDP per capita, log real median earnings, and the unemployment rate. Labor productivity and GDP per capita are obtained from the German Federal Statistical Office (Destatis). Log real median earnings are constructed as $\ln m_t$ from the  20\% SIAB subsample (see also Eq. \eqref{eq:empirics.transformation}), and the unemployment rate is computed from the same  subsample. Since log labor productivity and real GDP per capita are published in seasonally adjusted form, we apply a seasonal adjustment filter to the two series constructed from the SIAB. Series definitions and sources are provided in Online Appendix~\ref{app:data}. 

\noindent {\bf Shock Identification.} The MF-fVAR framework is agnostic about the choice of structural shock. Following CCS, we focus on a productivity shock, identified via a recursive ordering with labor productivity placed first in $Y_t$. The remaining innovations are not given a structural interpretation. Within each period, the contemporaneous block triangularity discussed in Section~\ref{subsec:FI-fVAR.spec} is preserved: aggregates feed into the cross-sectional distribution within the period, while the cross-sectional distribution feeds back into the aggregates only with a lag.
	
\noindent {\bf Cross-Sectional Fit.} The log-spline density with $K=6$ tracks the empirical percentiles of $z_{it}/m_t$ and $\bar z_{it}/m_t$ closely throughout the sample (Figure~\ref{fig:empirics.fit} in Online Appendix~\ref{app:empirics}). By construction, the median of $z_{it}/m_t$ equals one in every period; the median of $\bar z_{it}/m_t$ is close to, but not equal to, one.

\begin{figure}[t!]
	\caption{Heatmaps for MDD Surfaces, $K=6$, $p=2$, $\ln \lambda_*=1.5$}	\label{fig:empirics.MDD}
	\begin{center}
		\setlength{\tabcolsep}{2pt}
		\begin{tabular}{ccc}
			FI MDD & MA-Imputed MDD & MA-Q4 MDD (Harm. Mean) \\
			\includegraphics[width=2.12in]{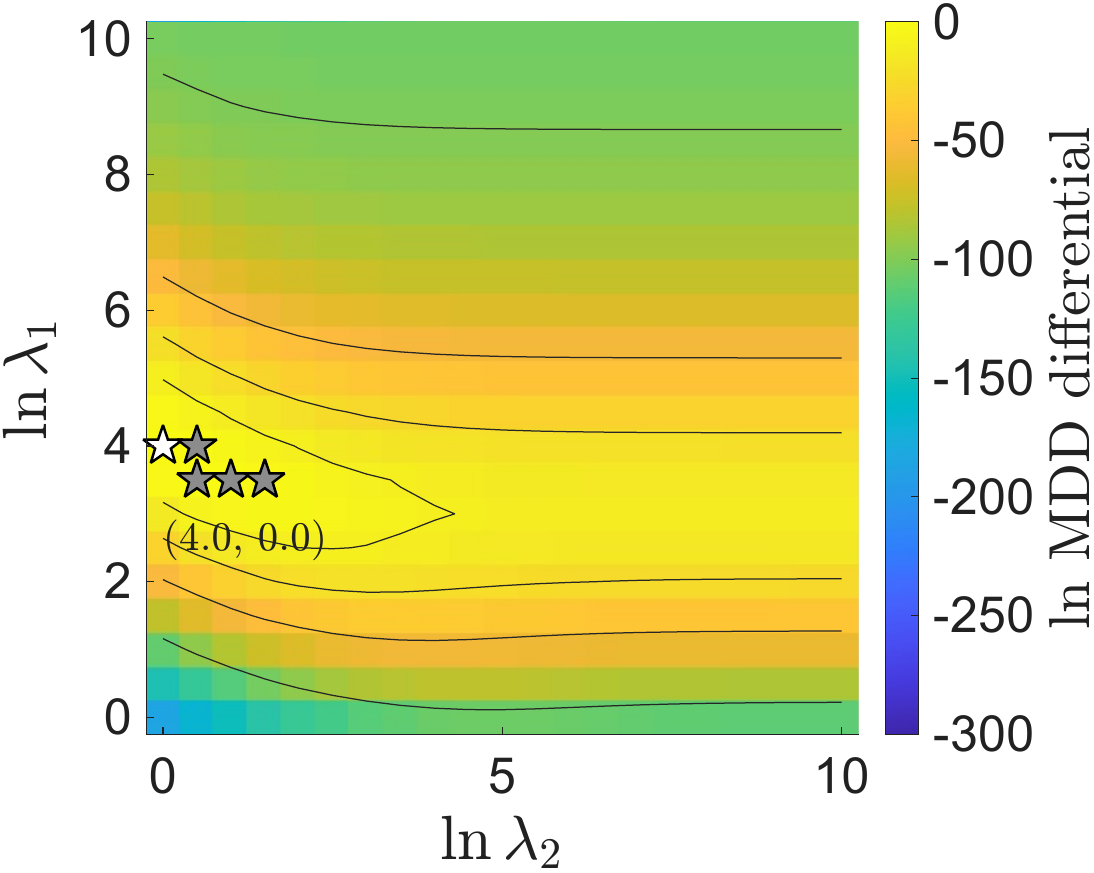} &
			\includegraphics[width=2.12in]{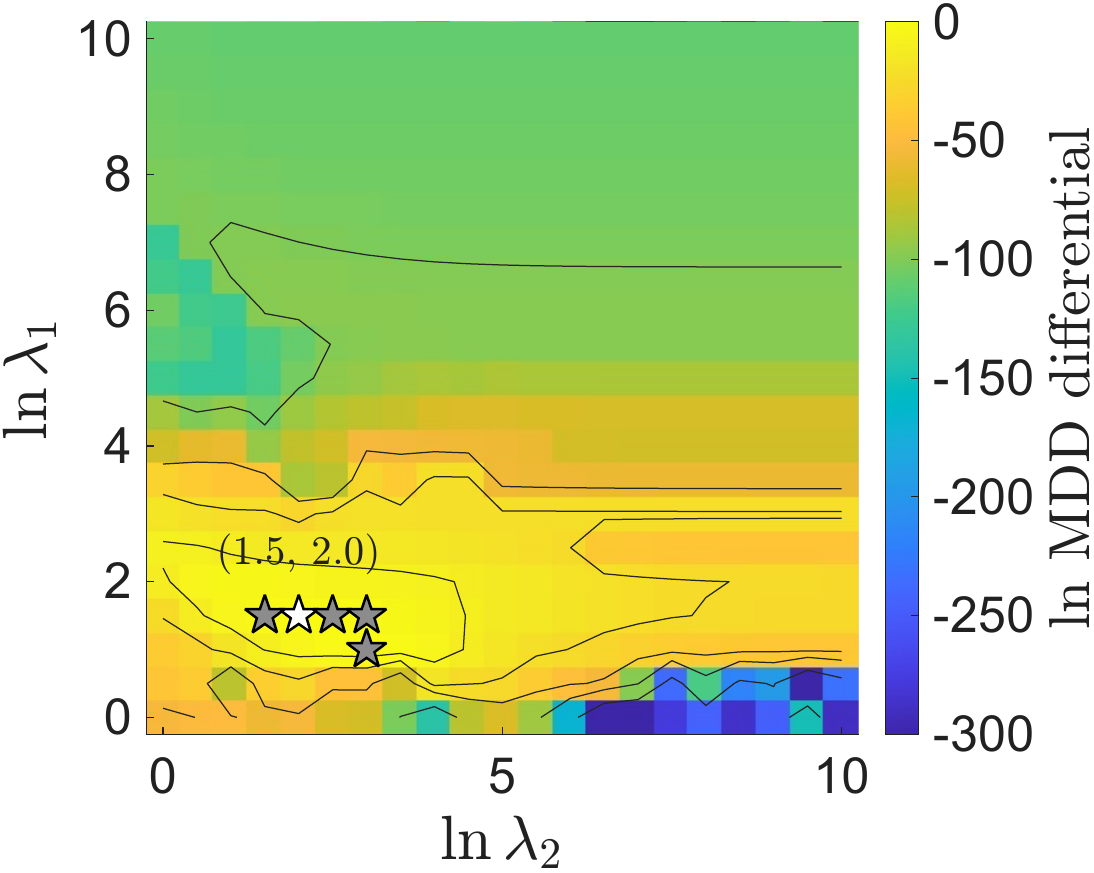} &
			\includegraphics[width=2.12in]{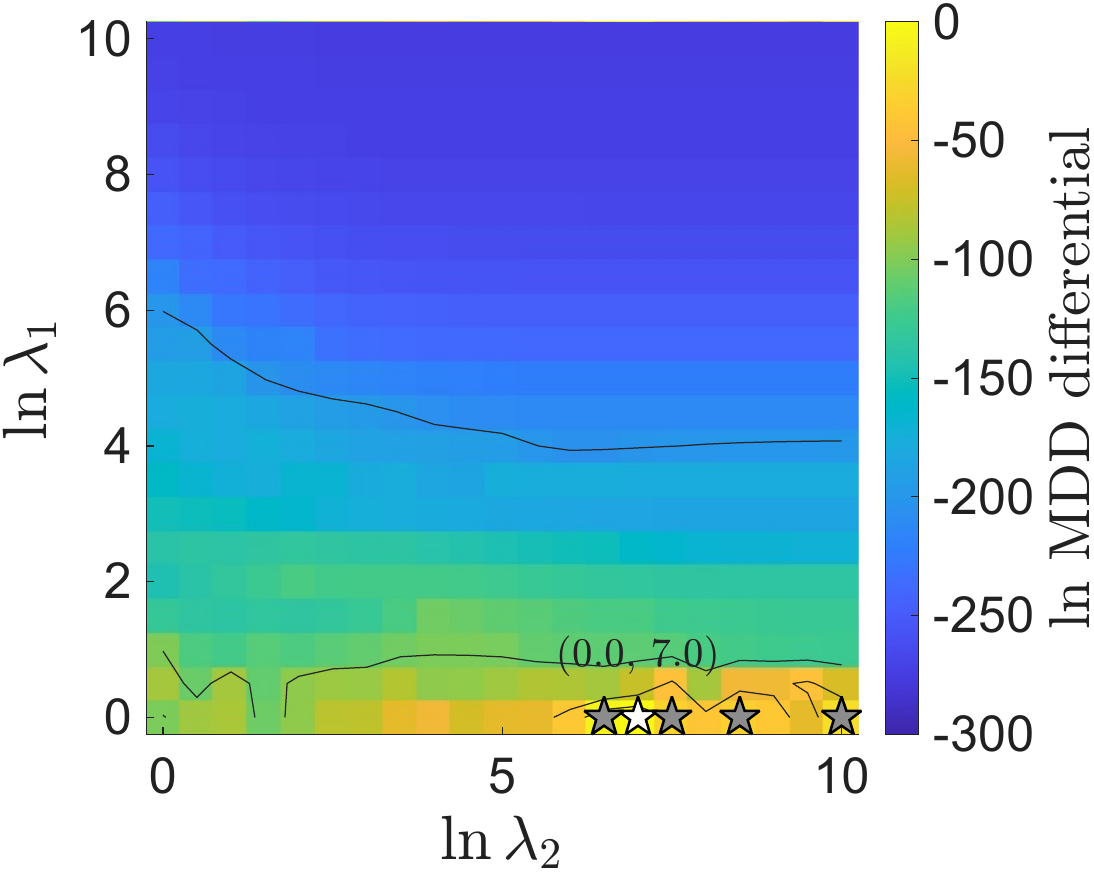}
		\end{tabular}
	\end{center}
	
	{\footnotesize {\em Notes}: Log MDD relative to the best cell on the grid. The white star indicates the maximum over the $\lambda$ grid, with $(\ln \lambda_1, \ln \lambda_2)$ printed below it, and the gray stars mark the next four best hyperparameter choices. For the MA-imputed and the MA-Q4 MDDs we use the measurement-error scalings $\kappa_{\text{obs}}=10^{-4}$ and $\kappa_{\text{nobs}} = 10^2$. For the $\ln \lambda$ grid we use  21 equally spaced values between 0 and 10. We generate 220,000 posterior draws from the Gibbs sampler, discarding the first 20,000. We set $\tau = 0.99$ for the harmonic mean approximation; see (\ref{eq:Geweke.tau}) in Online Appendix~\ref{app:MF}.}\setlength{\baselineskip}{4mm}
\end{figure}

\noindent {\bf Hyperparameters and Aliasing.} To estimate the MF-fVARs we generate a full-length vector of observables using the padding described in (\ref{eq:padding}). Based on a preliminary analysis we set $K = 6$, $p = 2$, and $\ln \lambda_*=1.5$. In Figure~\ref{fig:empirics.MDD} we show heatmaps for the MDD surfaces as functions of the hyperparameters $\lambda_1$ and $\lambda_2$. The left panel depicts the surface for FI. The stars indicate the hyperparameter combinations that yield the five highest MDD values. The argmax is given by $\ln \lambda_1 = 4$ and $\ln \lambda_2 = 0$, the lower bound of the $\ln \lambda_2$ grid. The center panel shows $p\big(Y_{1:T}, \{\bar{\alpha}_{a,1:3}, \hat{\alpha}_{4a}\}_{a=1}^{T/4}\,\big|\, \lambda\big)$, where $\bar{\alpha}_{a,1:3}$ are the posterior mean estimates of $\alpha_t$ for periods in which no cross-sectional information is available (MA-imputed MDD). The MDD surface constructed based on the imputed $\alpha_t$s looks similar to the FI surface, but the modal area is shifted toward larger $\ln \lambda_2$ and smaller $\ln \lambda_1$: the surface is maximized at $\ln \lambda_1 = 1.5$ and $\ln \lambda_2 = 2$. Finally, the right panel shows the harmonic mean approximation of the MA-Q4 MDD surface; see (\ref{eq:lnphat.Y.hatalpha}) in Online Appendix~\ref{app:MF}. As in the simulations (Table~\ref{tab:simulation.mdd}), the MA-Q4 surface favors little shrinkage: it is maximized at the lower bound of the $\ln \lambda_1$ grid and $\ln \lambda_2 = 7$.

\begin{figure}[t!]
	\caption{Selected MA-Q4 Hyperparameters as Functions of $\kappa_{\text{nobs}}$, $K=6$, $p=2$, $\ln \lambda_*=1.5$}
	\label{fig:empirics.lambdahat}
	\begin{center}
	\begin{tabular}{cc} 
		\includegraphics[width=3.1in]{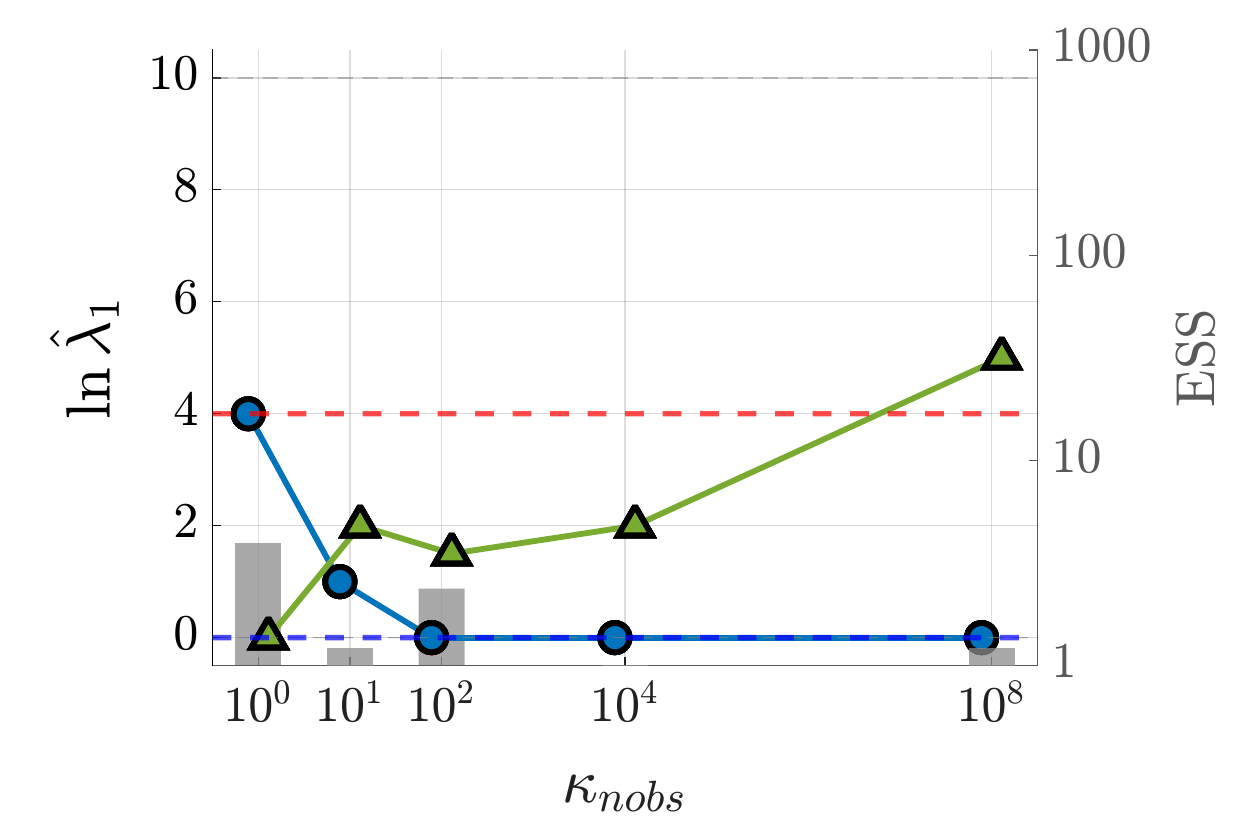} & 
		\includegraphics[width=3.1in]{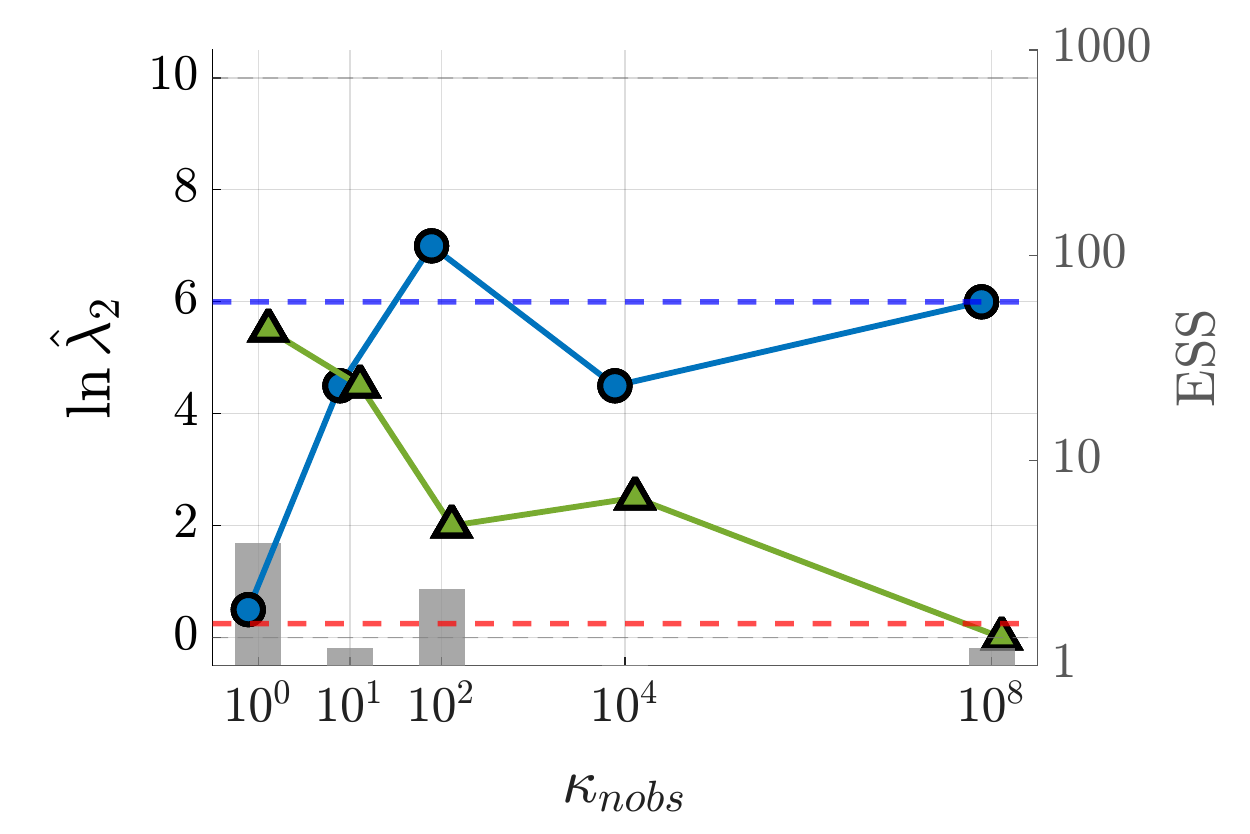}
	\end{tabular} 	
	\end{center}
	
	{\footnotesize {\em Notes}: Argmax of $\ln \lambda_1$ (left panel) and $\ln \lambda_2$ (right panel) over the $\ln \lambda$ grid as a function of $\kappa_{\text{nobs}}$, for the harmonic mean MA-Q4 MDD approximation (blue circles) and the MA-imputed MDD (green triangles). $\kappa_{\text{obs}}=10^{-4}$. Gray bars (right axis): ESS for the harmonic mean approximation at the MDD argmax. Blue and red dashed lines: ``loose'' $(0,6)$ and ``tight'' $(4,0.25)$ hyperparameters of Table~\ref{tab:empirical.mdd}.}\setlength{\baselineskip}{4mm}
\end{figure}

In Figure~\ref{fig:empirics.lambdahat} we plot $\ln \hat{\lambda}_1$ (left panel) and $\ln \hat{\lambda}_2$ (right panel) based on the harmonic mean MA-Q4 MDD approximation and the MA-imputed MDD as functions of $\kappa_{\text{nobs}}$ (we set $\kappa_{\text{obs}}=10^{-4}$). We also indicate ESS associated with the harmonic mean estimator through gray bars. As in Section~\ref{subsec:oddsandends.mdd} ESS decreases to one as the measurement-error scaling $\kappa_{\text{nobs}}$ is increased to $10^8$. The high-dimensional Monte Carlo integration becomes inaccurate and $\ln \hat{\lambda}_1$ reaches zero, the lower bound of the grid, at $\kappa_{\text{nobs}} = 10^2$ and stays there thereafter. At the same time, the MA-Q4 MDD suggests shrinking the coefficients that control the feedback from $\alpha_{t-1}$ to $Y_t$ toward zero. The MA-imputed MDD behaves in the opposite fashion: as $\kappa_{\text{nobs}}$ is increased, it recommends raising the overall shrinkage controlled by $\lambda_1$ and lowering the shrinkage for the block of coefficients that control the feedback effect. The corresponding results for Q4 sampling are reported in Figure~\ref{fig:empirics.lambdahat.Q4} in Online Appendix~\ref{app:empirics}.

\begin{table}[t!]
	\caption{Model / Hyperparameter Specifications, Empirical Application}
	\label{tab:empirical.mdd}
	\begin{center}
		\begin{tabular}{lcc@{\phantom{aaaaa}}cc@{\phantom{aaaaa}}cc} \hline \hline
			& & & \multicolumn{2}{c}{``Loose'' \phantom{aaaa}} & \multicolumn{2}{c}{``Tight'' \phantom{a}} \\ \hline
			Scheme & $K$ & $p$ & $\ln \lambda_1$ & $\ln \lambda_2$ & $\ln \lambda_1$ & $\ln \lambda_2$ \\ \hline
			FI      & 6 & 2 &   &     & 4 & 0 \\ 
			Q4      & 6 & 2 &   &     & 4.5 & 2.5 \\
			MA-Q4   & 6 & 2 & 0 &   6 & 4   & 0.25 \\ \hline
		\end{tabular}
	\end{center}
	{\footnotesize {\em Notes}:  FI and Q4 are estimated under the ``tight'' setting only. We set $\ln \lambda_* = 1.5$, $\kappa_{\text{obs}} = 1$, and $\kappa_{\text{nobs}} = 10^8$ to generate the posterior estimates in Sections~\ref{subsec:empirics.densities} and~\ref{subsec:empirics.IRFs}.}\setlength{\baselineskip}{4mm}
\end{table}

\begin{figure}[t!]
\caption{MA-Q4 Aliasing, $K=6$, $p=2$, $\ln \lambda_* =1.5$}
\label{fig:empirics.aliasing}
	\begin{center}
		\setlength{\tabcolsep}{3pt}
		\begin{tabular}{cc}
			{\footnotesize ``Loose'' MA-Q4 Prior} & {\footnotesize ``Tight'' MA-Q4 Prior} \\
			\includegraphics[height=1.7in]{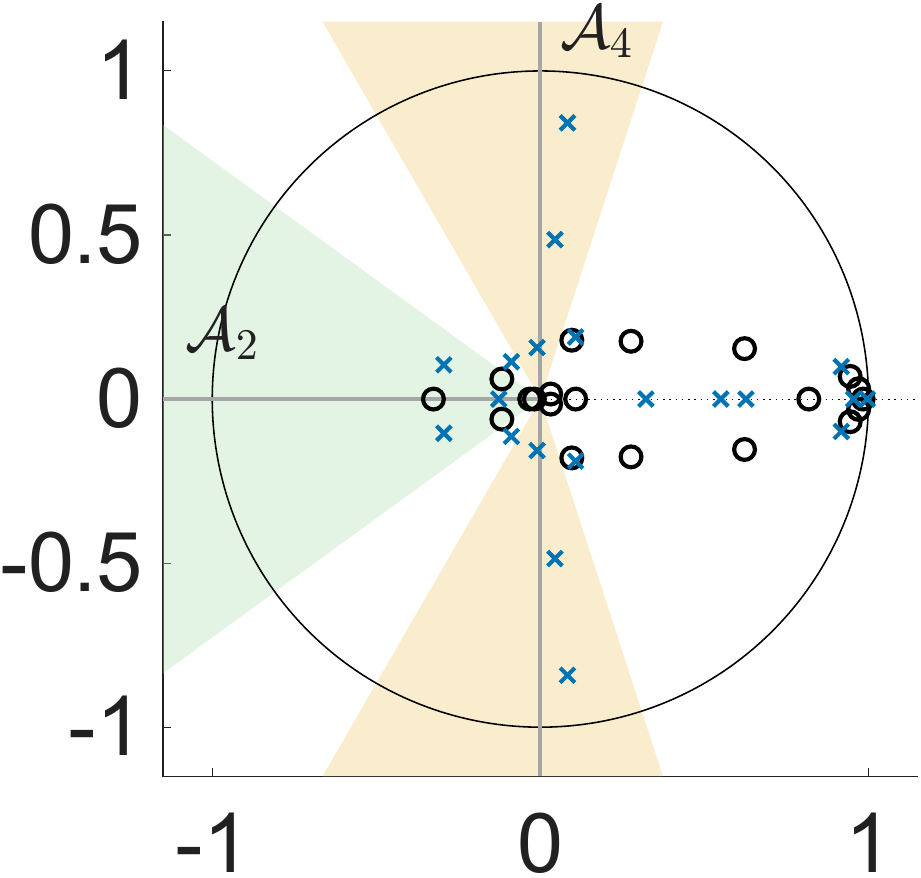} & 			
			\includegraphics[height=1.7in]{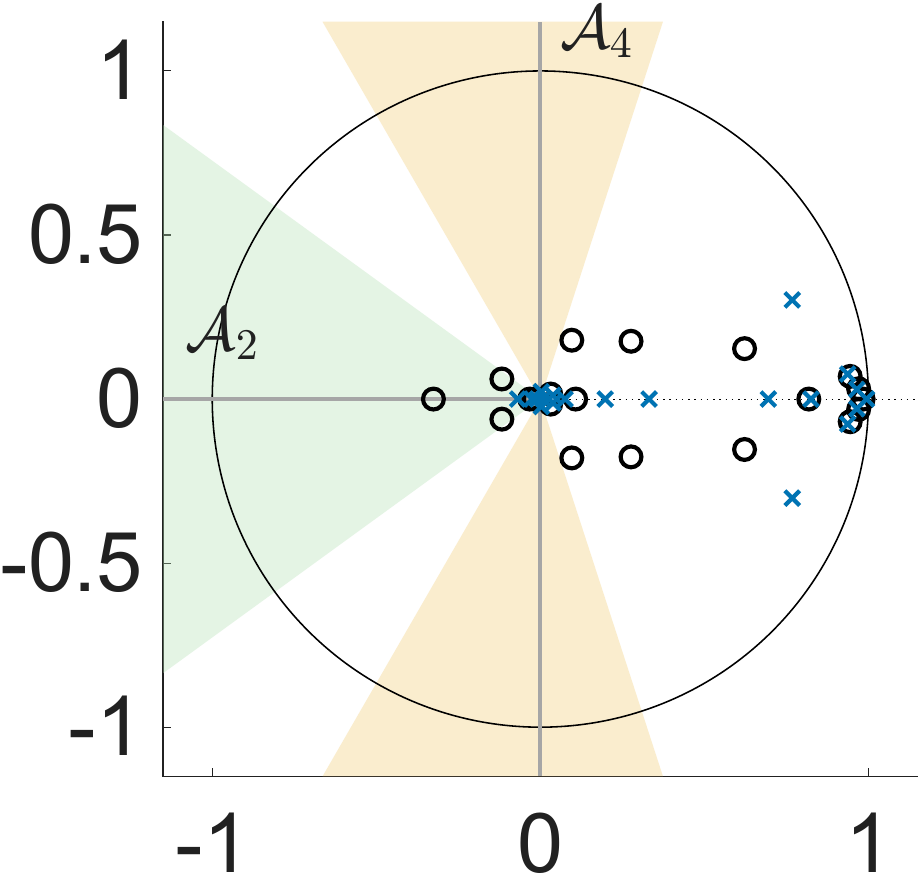} 		
		\end{tabular}
	\end{center}
	{\footnotesize {\em Notes}: Eigenvalues of the posterior mean estimate of the companion-form representation, FI (black circles) versus MA-Q4 (blue crosses). Shaded areas indicate aliasing eigenvalue sets ${\cal A}_2$ and ${\cal A}_4$. ``Loose'' and ``tight'' hyperparameters as in Table~\ref{tab:empirical.mdd}; FI is the same in both panels.}\setlength{\baselineskip}{4mm}
\end{figure}

Based on the MDD profiles, we consider two hyperparameter settings for the subsequent analysis, indicated by the horizontal dashed lines in Figure~\ref{fig:empirics.lambdahat} and summarized in Table~\ref{tab:empirical.mdd}. Under the ``loose'' prior $\ln \lambda_1$ is set to 0, and under the ``tight'' prior it is set to either 4 or 4.5. In Figure~\ref{fig:empirics.aliasing} we show the eigenvalues associated with the posterior mean estimates of the FI and MA-Q4 specifications. Under the ``loose'' prior, several of the MA-Q4 eigenvalues lie in the aliasing bands. Under the ``tight'' prior these eigenvalues are shrunk toward zero. The posterior distributions of $\varrho_2$ and $\varrho_4$ confirm this pattern (Figure~\ref{fig:empirics.aliasing.modulus} in Online Appendix~\ref{app:empirics}).

\subsection{Cross-Sectional Densities Under FI, Q4, and MA-Q4}
\label{subsec:empirics.densities}

\begin{figure}[t!]
	\caption{Estimated Percentiles Under FI, Q4, and MA-Q4 Sampling}
	\label{fig:empirics.percentiles}
	\begin{center}
		\begin{tabular}{ccc}
			10th Pctl & 50th Pctl & 90th Pctl \\
			\includegraphics[width=2in]{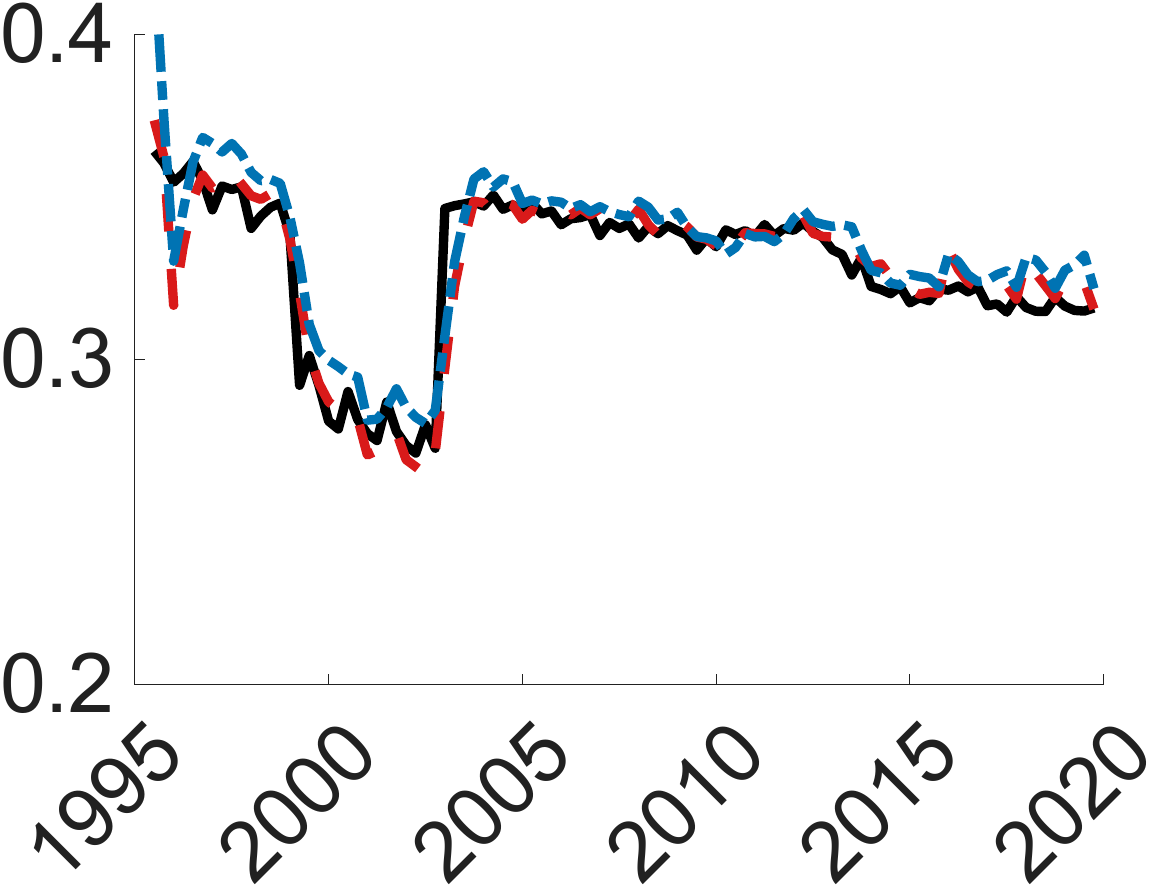} &
			\includegraphics[width=2in]{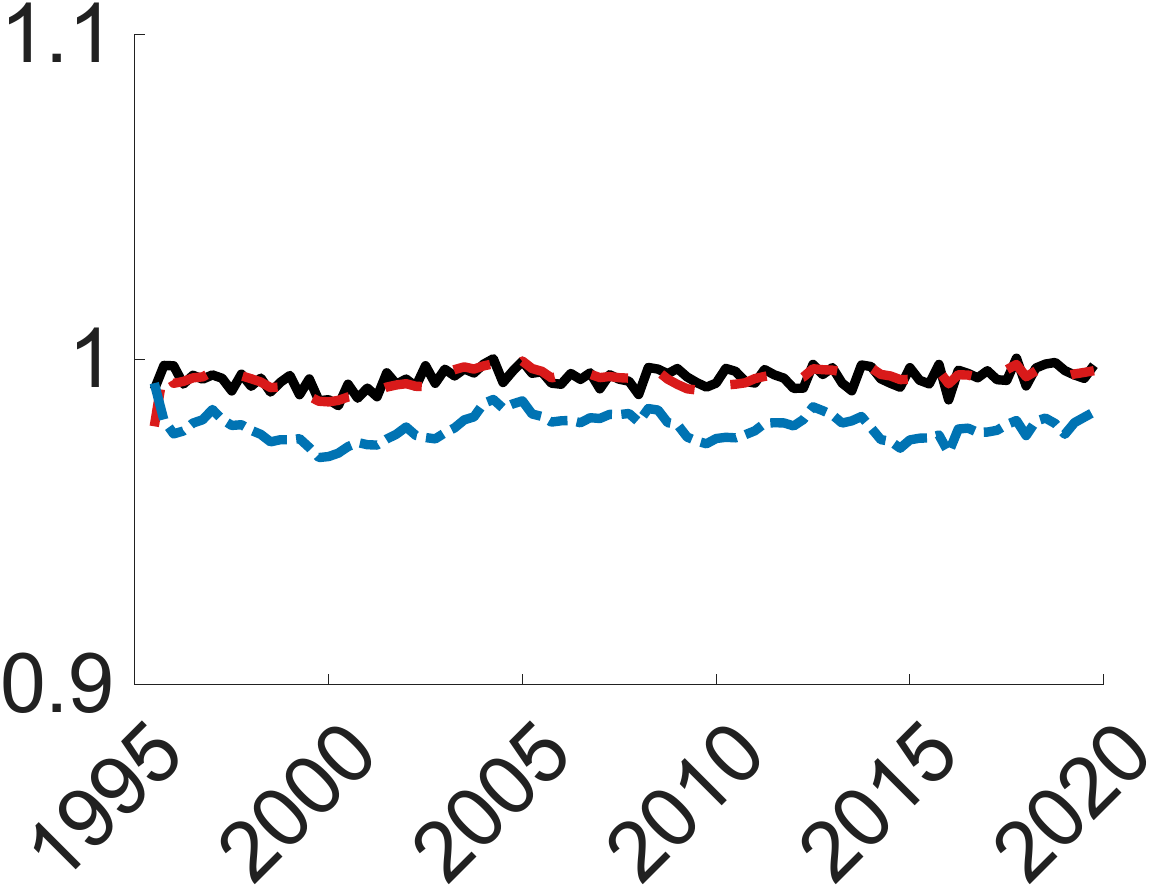} &
			\includegraphics[width=2in]{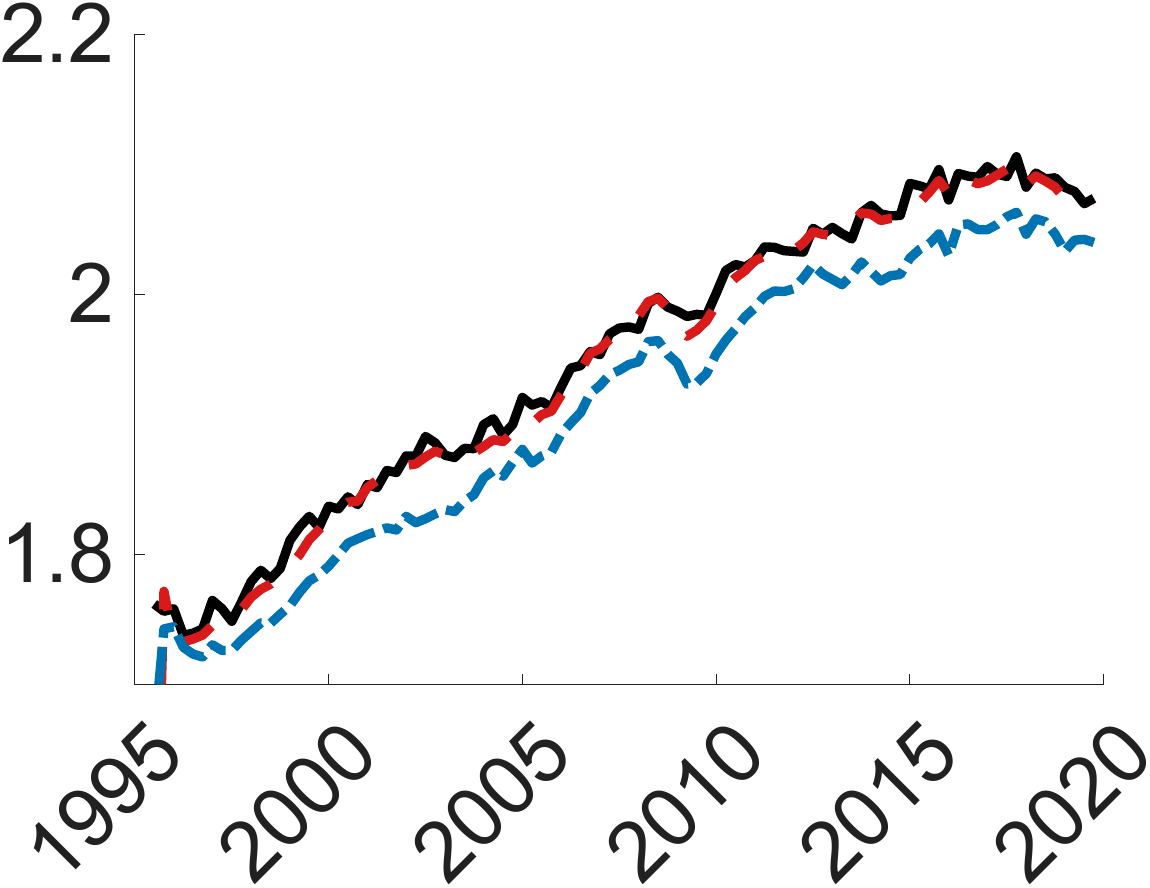}
		\end{tabular}
	\end{center}
	{\footnotesize {\em Notes}: FI is solid black; Q4 is dashed red; and MA-Q4 is dash-dotted blue. FI and Q4 percentiles refer to the distribution of $\{z_{it}/m_t\}_{i=1}^{N_t}$, MA-Q4 percentiles refer to the distribution of $\{\bar{z}_{it}/m_t\}_{i=1}^{N_t}$.  ``Tight'' hyperparameter setting; see Table~\ref{tab:empirical.mdd}. }\setlength{\baselineskip}{4mm}
\end{figure}

Figure~\ref{fig:empirics.percentiles} reports the time series of the 10th, 50th, and 90th percentiles of the smoothed densities under the FI, Q4, and MA-Q4 schemes with the ``tight'' prior. The Q4 estimates track the FI estimates closely throughout, in levels and from quarter to quarter: mixed-frequency sampling on its own leaves the estimated percentile paths essentially intact. The MA-Q4 estimates are compressed: their 90th percentile lies persistently below the FI path and their 10th percentile slightly above. 
This is the direction temporal aggregation predicts. The Q4 50th percentile also lies below the FI path, which is close to one; recall that the MA-Q4 percentiles refer to $\bar{z}_{it}/m_t$, where $m_t$ is the median of $z_{it}$ instead of $\bar{z}_{it}$. 

The magnitude of the compression in the SIAB is much smaller than in Designs 2 and 3 of the simulation. The simulation showed that the size of the temporal-aggregation distortion depends on the share of cross-sectional variability driven by within-unit volatility relative to between-unit heterogeneity in long-run levels. The small distortion in the SIAB data is consistent with most of the cross-sectional dispersmaion in German earnings coming from permanent differences across workers rather than from within-worker volatility. We examine this directly via a Q-Q comparison of the cross-sectional distributions of $x_{it}$ and $\bar{x}_{it}$ in Section~\ref{sec:recommendations}.

\begin{figure}[t!]
	\caption{KL Discrepancies in the SIAB Data}
	\label{fig:empirics.KL}
	\begin{center}
		\begin{tabular}{ccc}
			Time Series & FI vs. Q4 by Quarter & FI vs. MA-Q4 by Quarter \\
			\includegraphics[width=2in]{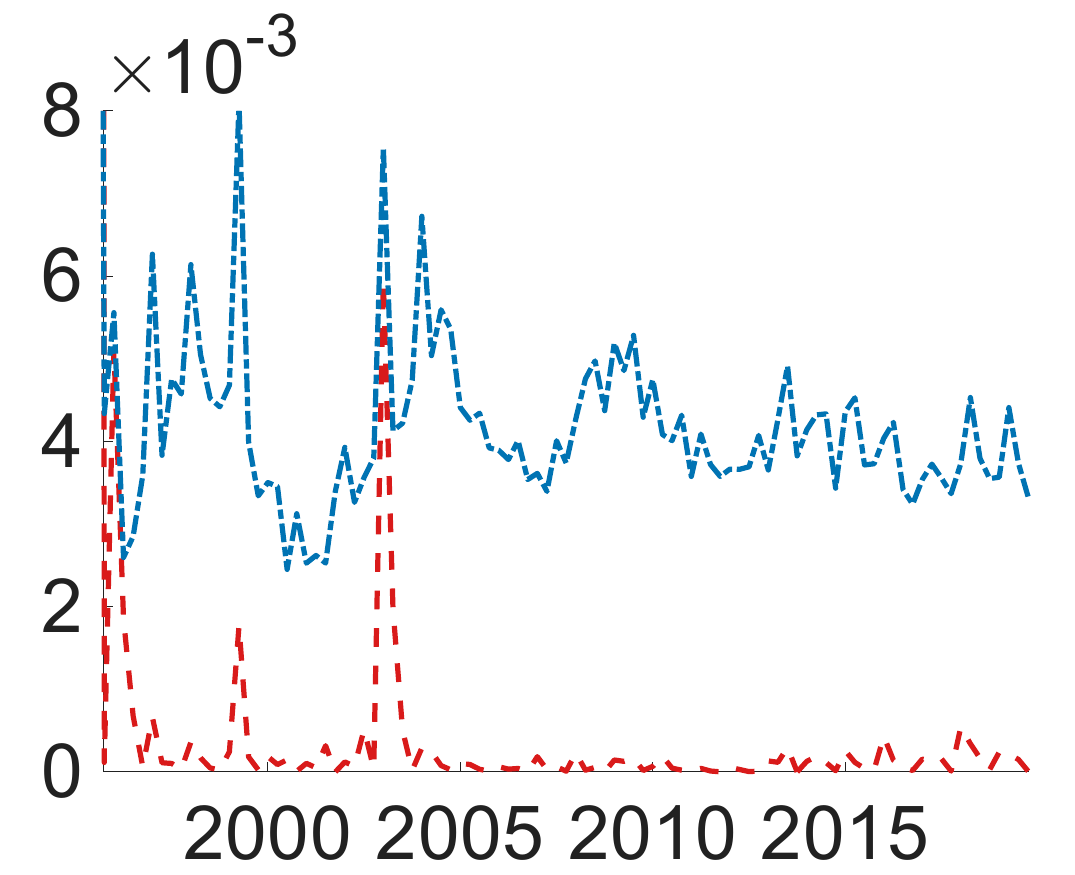} &
			\includegraphics[width=2in]{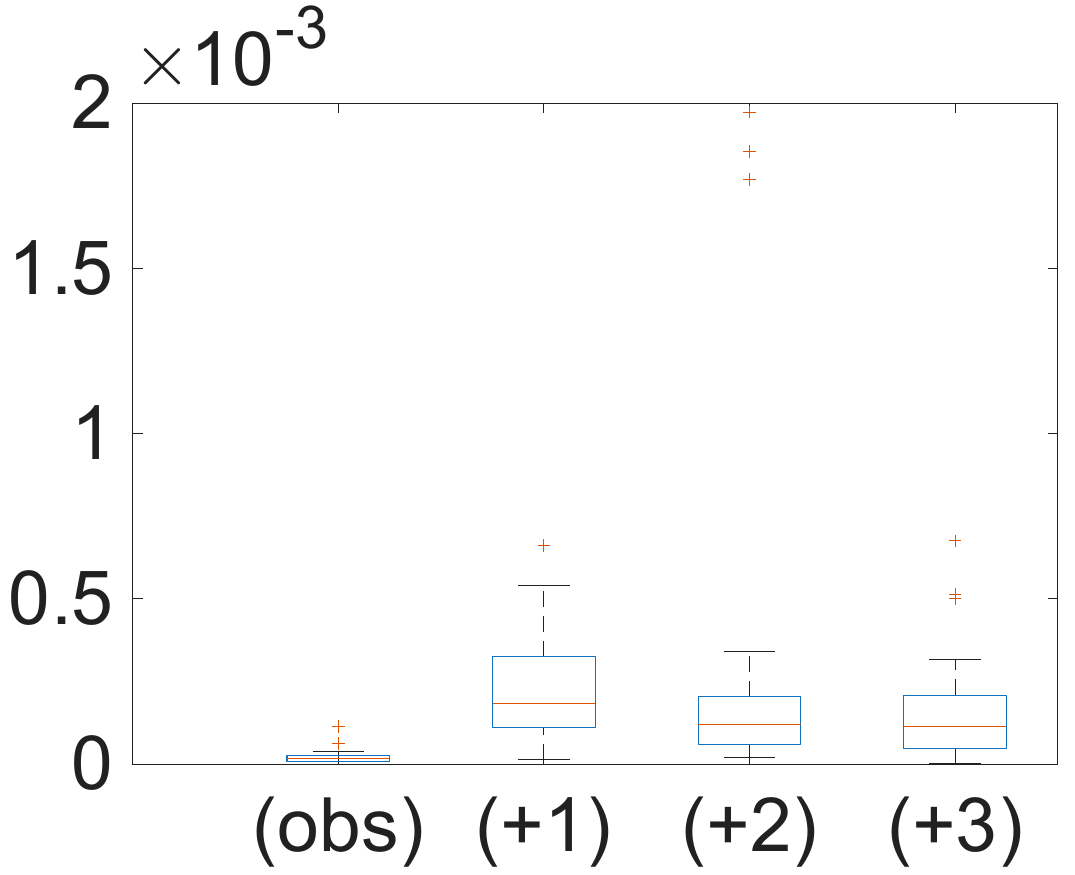} &
			\includegraphics[width=2in]{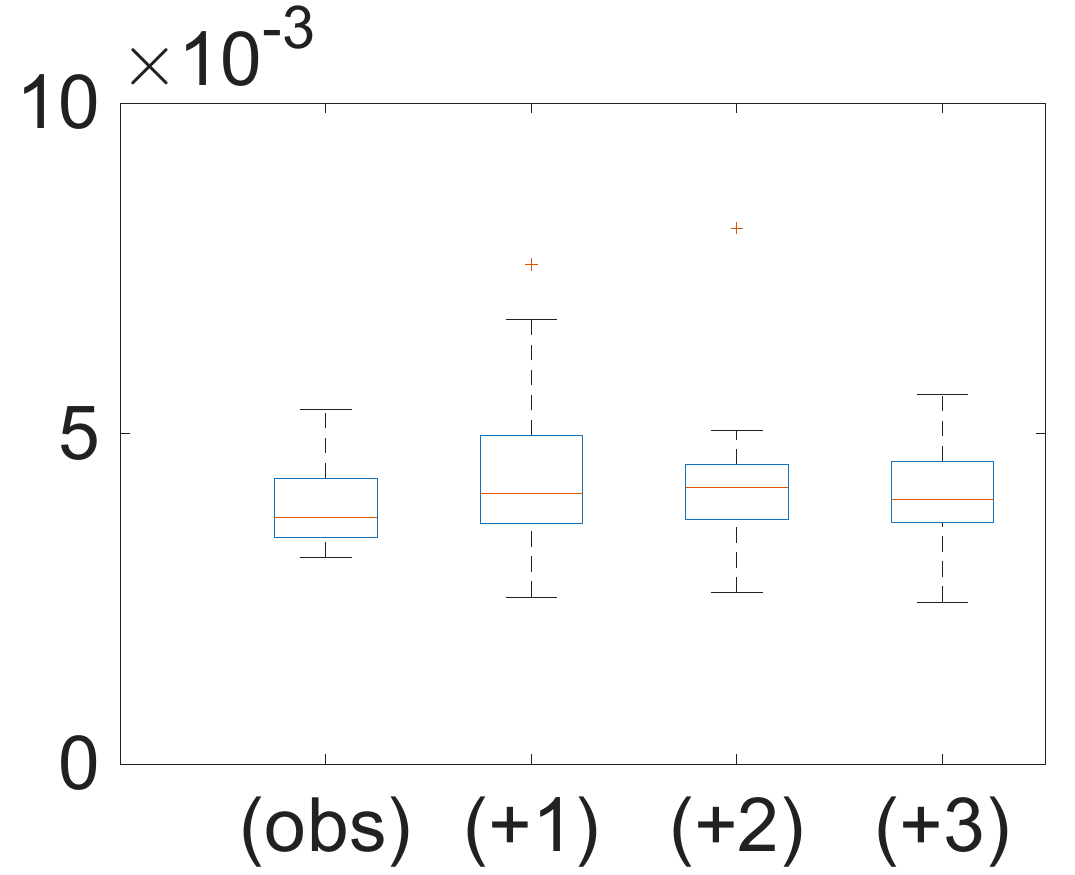}
		\end{tabular}
	\end{center}
	{\footnotesize {\em Notes}: Left panel: time series of KL divergence, FI versus Q4 (dashed red) and FI versus MA-Q4 (dash-dotted blue). Middle and right panels: box plots of the same discrepancies broken down by within-year quarter. ``(obs)'' is the quarter in which the Q4 and MA-Q4 schemes observe the cross-section, and ``(+1)'' to ``(+3)'' are the subsequent quarters. FI and Q4 refer to the cross-sectional distribution of $z_{it}/m_t$, MA-Q4 refers to the distribution of $\bar{z}_{it}/m_t$. ``Tight'' hyperparameter setting; see Table~\ref{tab:empirical.mdd}. Points above the vertical axis range are not shown: two in (+1) and one in (+3) for FI vs. Q4, and one in (+3) for FI vs. MA-Q4. The two (+3) outliers are the first period, 1995:Q3, where the Kalman smoother is initialized.} \setlength{\baselineskip}{4mm}
\end{figure}

To quantify the differences, Figure~\ref{fig:empirics.KL} reports KL discrepancies between the smoothed densities across the different schemes: a time series of the discrepancies (left panel) and box plots by within-year quarter (middle and right panels). Two features stand out. First, the FI versus Q4 discrepancy is small in every quarter (except for three outlier spikes), including those in which the Q4 scheme does not observe the cross-section: the Kalman smoother bridges the unobserved quarters at little cost. Second, the FI versus MA-Q4 discrepancy is more than an order of magnitude larger and is clearly different from zero even in the observed quarters. Both patterns parallel the simulation results in Figure~\ref{fig:simulation.KL.timeseries} and in Figure~\ref{fig:simulation.KL.byquarter} of Online Appendix~\ref{app:simulation}: temporal aggregation distorts the estimated density regardless of whether the cross-section is observed.

\subsection{Aggregate and Percentile IRFs}
\label{subsec:empirics.IRFs}

\begin{figure}[t!]
	\caption{IRFs to a Labor Productivity Shock}
	\label{fig:empirics.IRFs}
	\begin{center}
		\begin{tabular}{cc}
			Labor Productivity [\%] & 10th Pctl \\
			\includegraphics[height=1.3in]{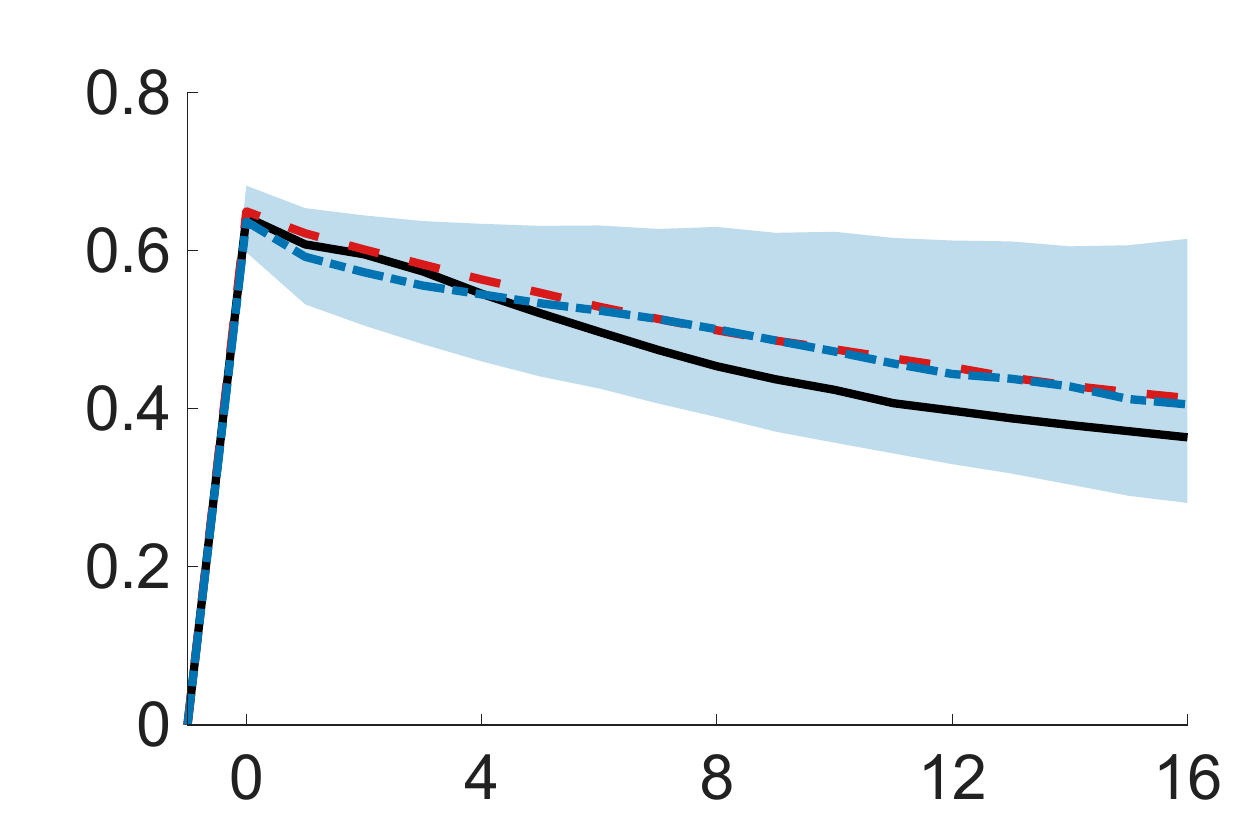} & 			\includegraphics[height=1.3in]{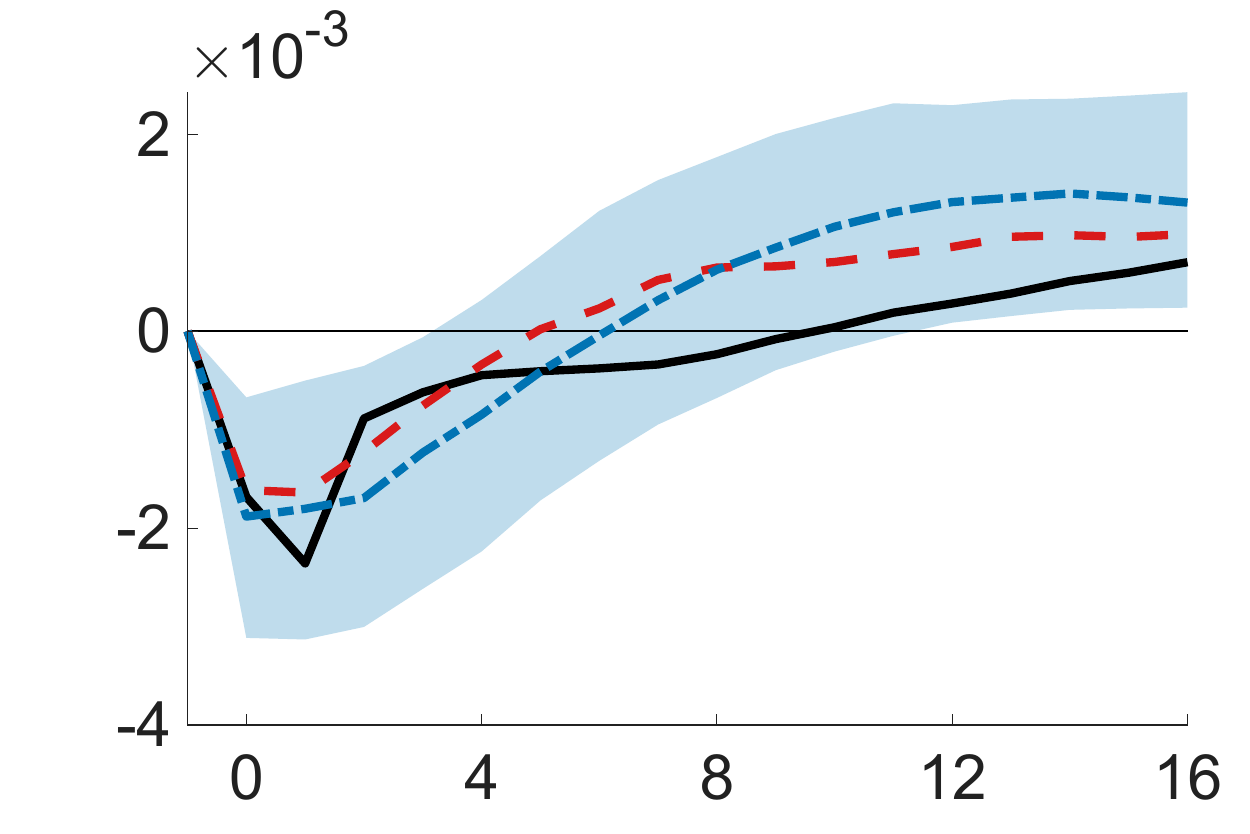}
			\\
			GDP per Capita [\%] & 50th Pctl \\
			\includegraphics[height=1.3in]{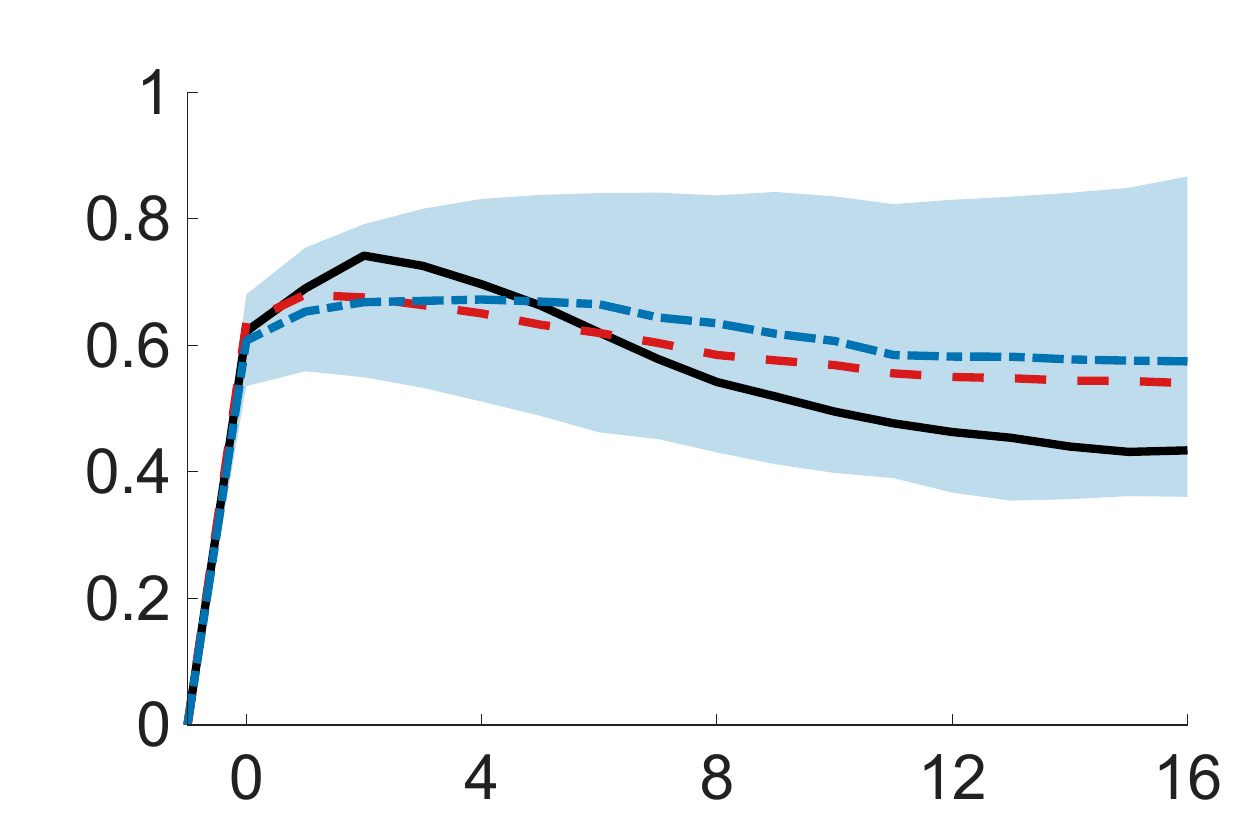} & 			\includegraphics[height=1.3in]{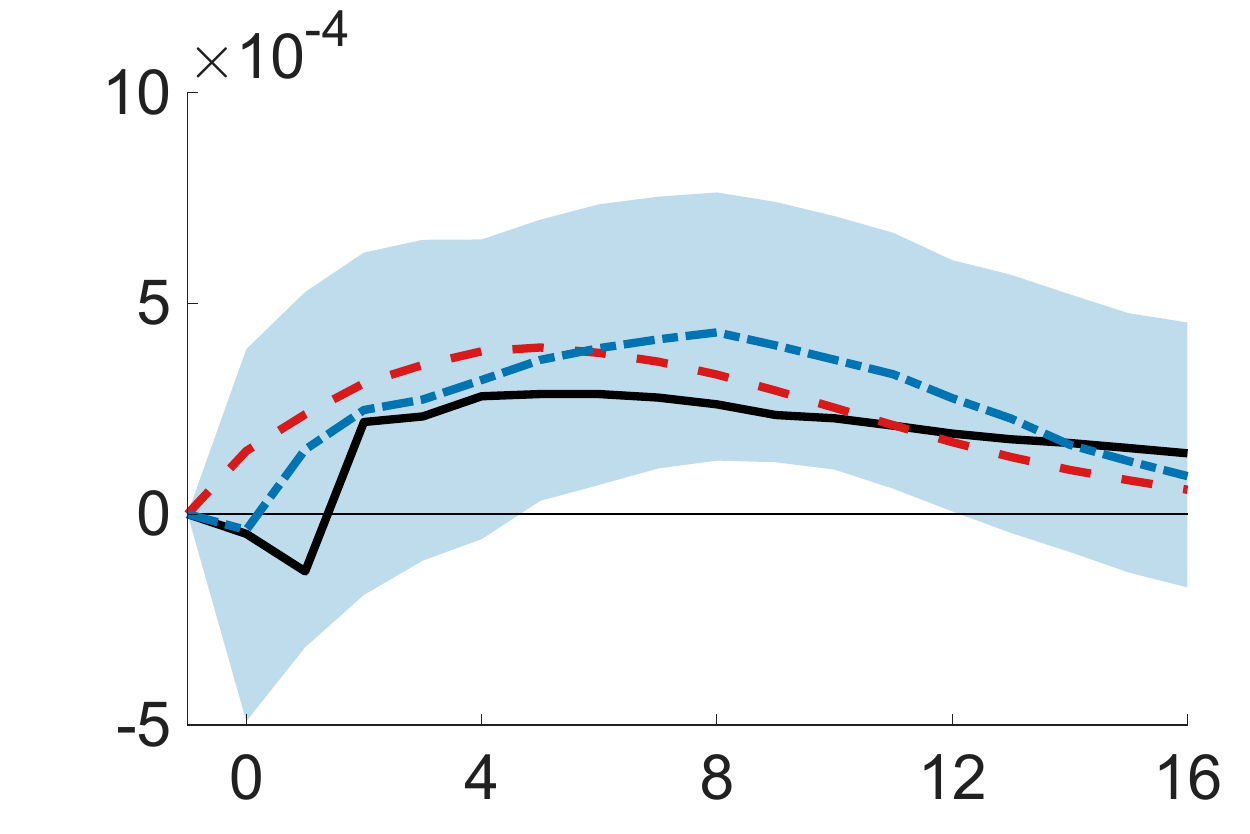}
			\\
			Real Median Earnings [\%] & 90th Pctl  \\
			\includegraphics[height=1.3in]{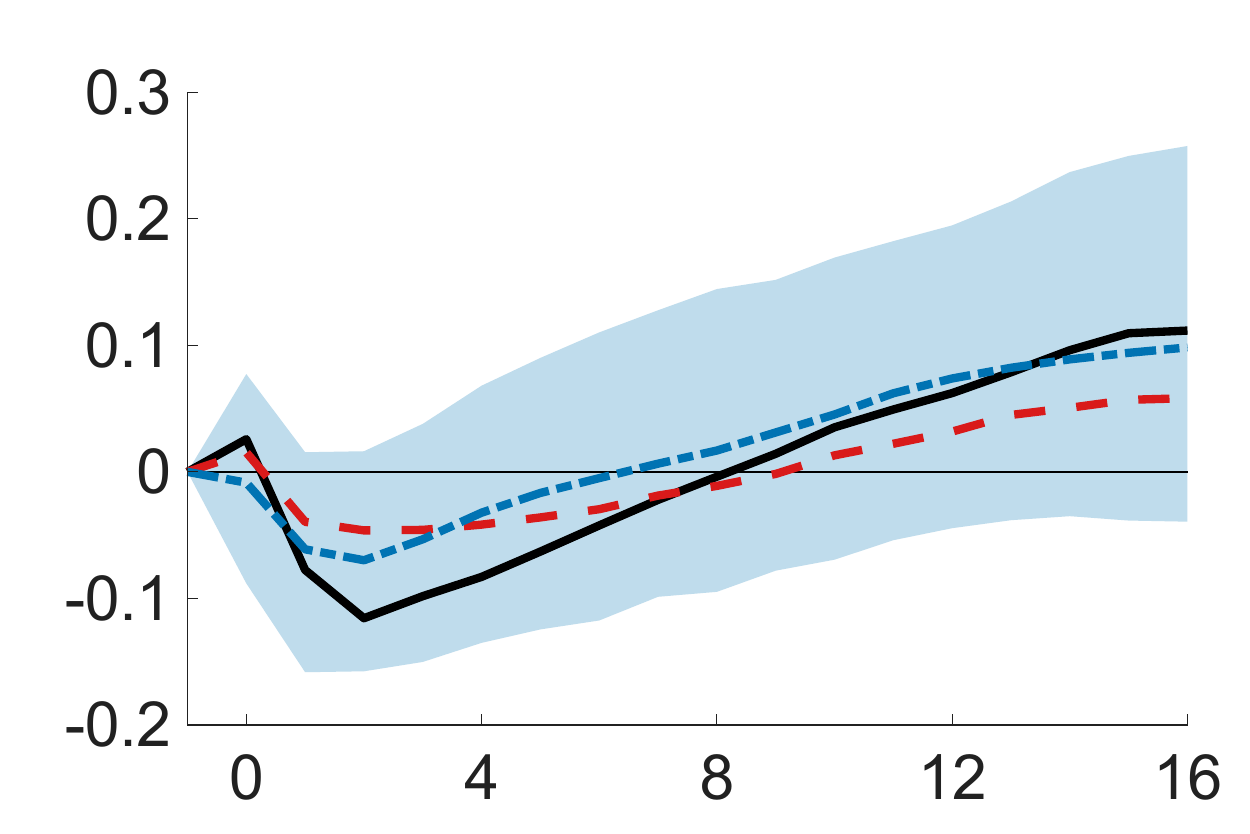} & 			\includegraphics[height=1.3in]{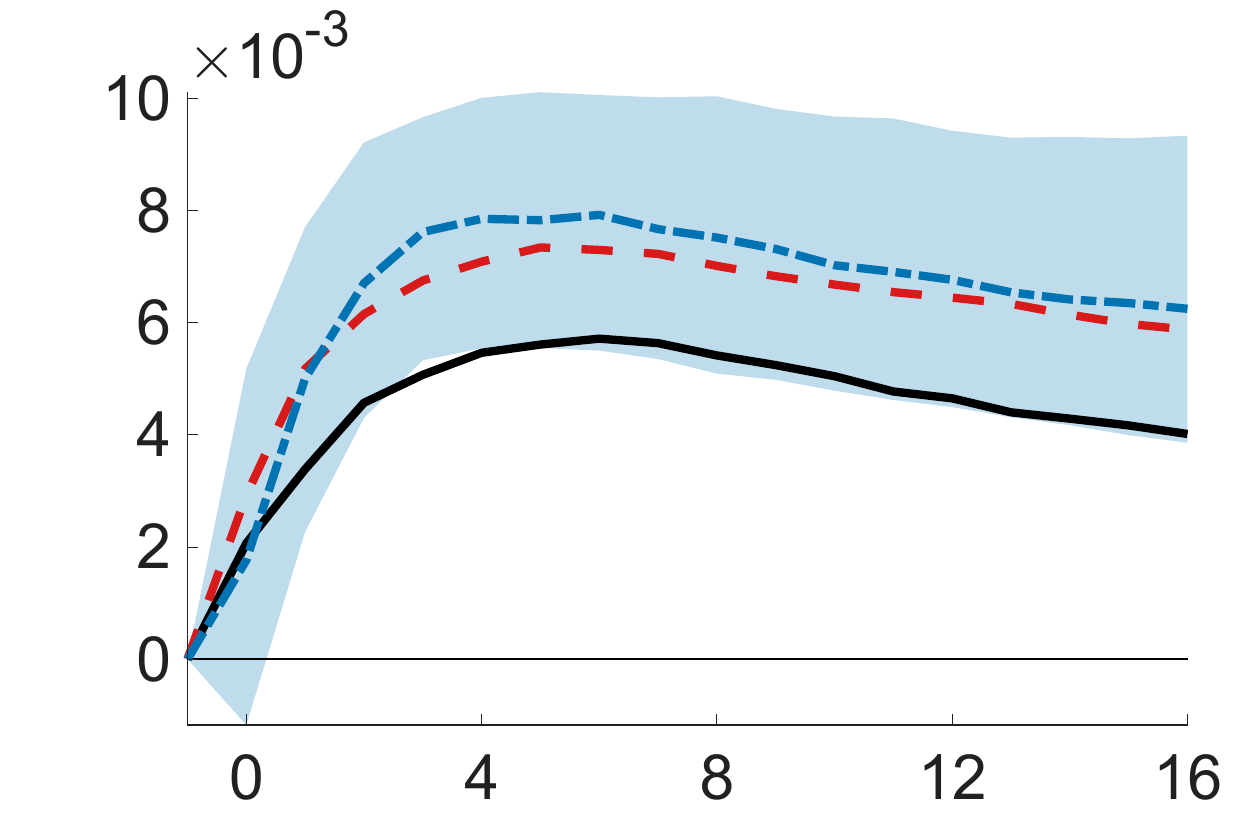}
			\\
			Unemployment [ppt] & 90-10 Ratio \\
			\includegraphics[height=1.3in]{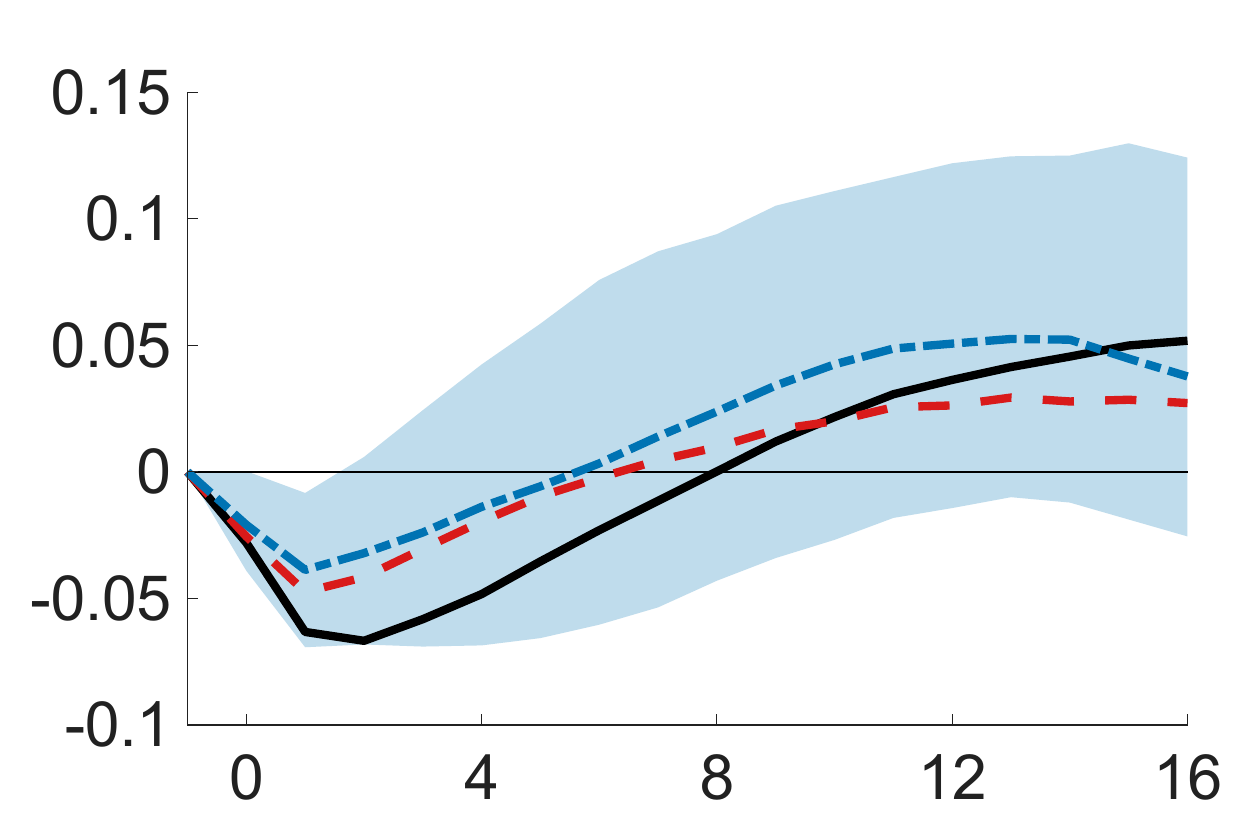} & 			\includegraphics[height=1.3in]{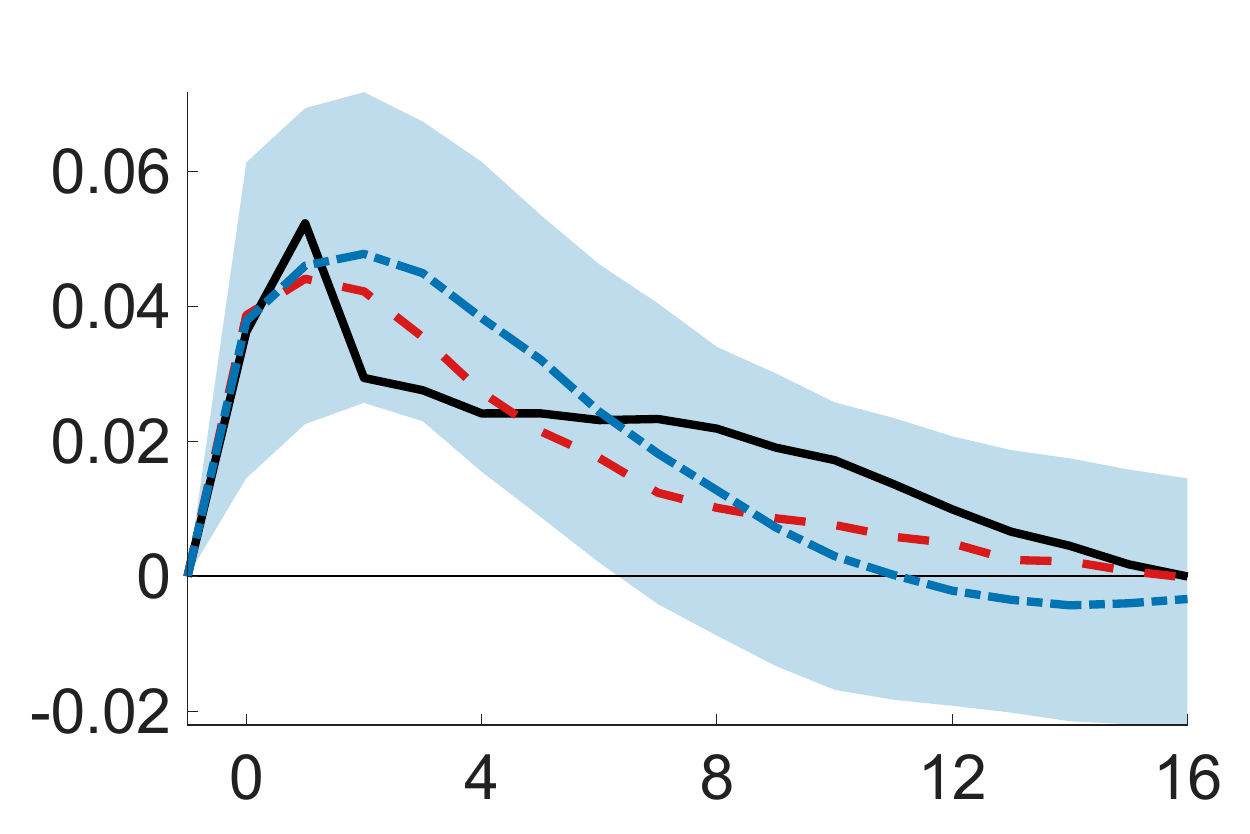}
		\end{tabular}
	\end{center}
	{\footnotesize {\em Notes}: Responses to a one-standard-deviation positive productivity shock. Lines are posterior medians: FI solid black, Q4 dashed red, MA-Q4 dash-dotted blue. Light blue band: 68\% credible set for MA-Q4. ``Tight'' hyperparameter setting; see Table~\ref{tab:empirical.mdd}. Left column: labor productivity, real GDP per capita, and real median earnings responses are in percent relative to the no-shock path; the unemployment rate response is in percentage points relative to the no-shock counterfactual. Right column: FI and Q4 percentile IRFs refer to the distribution of $z_{it}/m_t$, MA-Q4 percentile IRFs refer to the distribution of $\bar{z}_{it}/m_t$.}\setlength{\baselineskip}{4mm}
\end{figure}

Figure~\ref{fig:empirics.IRFs} shows IRFs to a one-standard-deviation positive labor productivity shock under the ``tight'' prior: posterior medians for FI, Q4, and MA-Q4 and 68\% credible bands for MA-Q4. The three schemes deliver very similar aggregate responses (left column). Focusing on the posterior medians, labor productivity has increased by 0.4\% and real GDP per capita by 0.4 to 0.6\% after sixteen quarters. Real median earnings initially fall and then rise, leading to an increase of 0.06 to 0.11\% after four years. The small medium-run response of real median earnings is consistent with earnings gains concentrated in the right tail of the distribution. The unemployment rate falls by 0.04 to 0.07 percentage points over the first two quarters and then returns to zero; its response is small relative to the posterior uncertainty. Differences across schemes are small relative to the posterior uncertainty,\footnote{The bands for Q4 and FI (not shown) are similar in width to the MA-Q4 bands.} so neither mixed-frequency sampling nor temporal aggregation materially affects inference about the aggregate block.

The right column of Figure~\ref{fig:empirics.IRFs} shows the responses of the 10th, 50th, and 90th percentiles and of the 90-10 ratio; MA-Q4 responses refer to the distribution of $\bar{z}_{it}/m_t$, FI and Q4 responses to that of $z_{it}/m_t$. Because earnings are expressed relative to $m_t$, the percentile responses measure changes in relative earnings positions. To convert them into ``absolute'' earnings changes, consider the following example. Suppose that median quarterly earnings are 7,600 EUR (in 2015 prices) and, according to the aggregate IRFs, increase by 0.1\%, which is 7.60 EUR. Combined with an increase of the $z_{it}/m_t$ median by $3 \cdot 10^{-4}$, i.e., from 1 to 1.0003, the median of $z_{it}$ implied by the estimated cross-sectional density IRF rises to 7,609.88 EUR.\footnote{The rescaling of unit-level earnings by the cross-sectional median is a transformation of the original data, but not a model restriction that implies $\mathrm{median}(\{z_{it}/m_t\}_i)=1$ with probability one for all $t$.} 

The 90th percentile of $z_{it}/m_t$ rises and stays elevated, with a long-run response of about $4 \cdot 10^{-3}$ under FI and $6 \cdot 10^{-3}$ under Q4 and MA-Q4. The 10th percentile initially falls by $2 \cdot 10^{-3}$ and then rises to about $10^{-3}$. As a result, the response of the 90-10 ratio first rises to 0.05 and then returns to zero. Because the ratio is close to six, a rise of $10^{-3}$ in the 10th percentile offsets a rise of about $6 \cdot 10^{-3}$ in the 90th percentile. In proportional terms, the MA-Q4 posterior median responses after sixteen quarters are 0.33\% for the 90th and 0.39\% for the 10th percentile (FI: 0.21\% and 0.21\%). The increase in earnings inequality is thus short-lived. Differences across FI, Q4, and MA-Q4 are small relative to the posterior uncertainty, but the MA-Q4 responses refer to different percentile levels than the FI and Q4 responses (Figure~\ref{fig:empirics.percentiles}).

\begin{figure}[t!]
	\caption{IRFs to a Productivity Shock: Effect of Prior in MA-Q4}
	\label{fig:empirics.IRFs.MAQ4.SS3SS4}
	\begin{center}
		\begin{tabular}{cc}
			10th Pctl & 50th Pctl \\
			\includegraphics[height=1.3in]{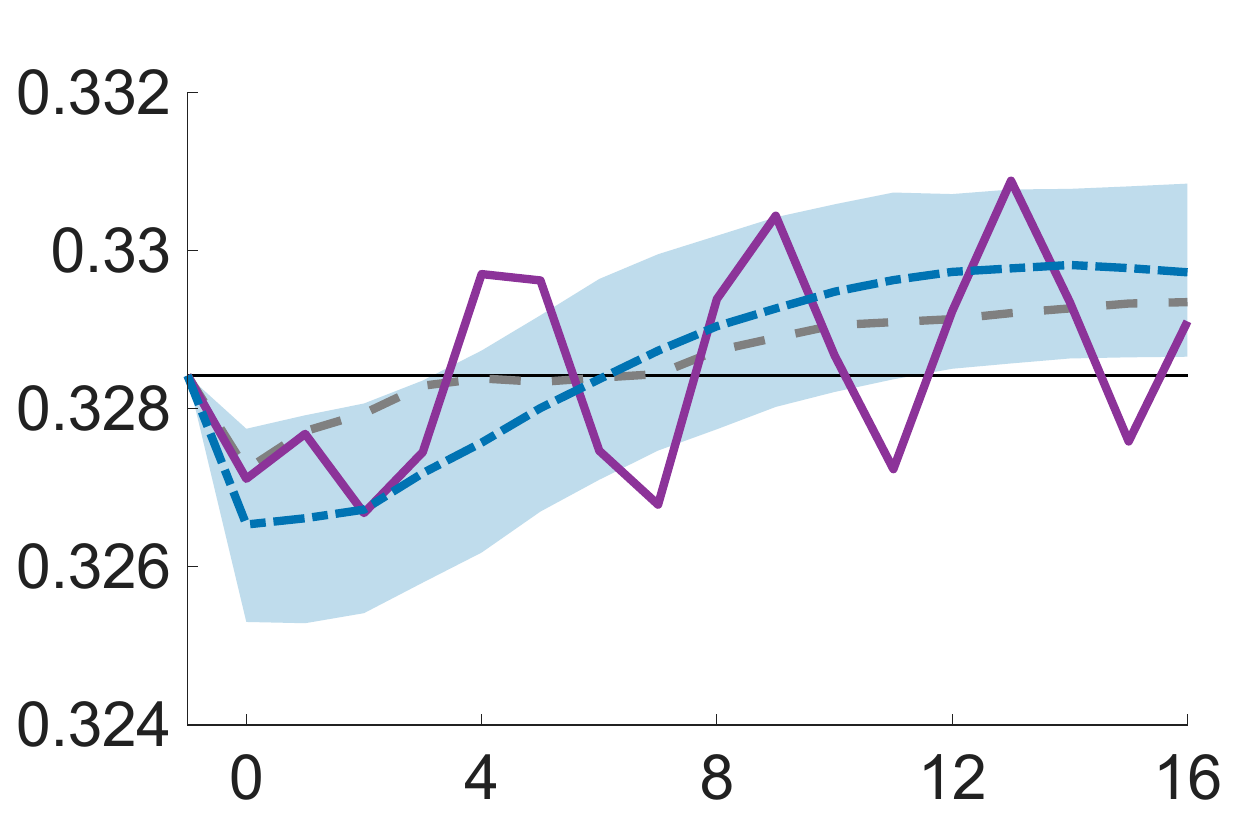} & 
			\includegraphics[height=1.3in]{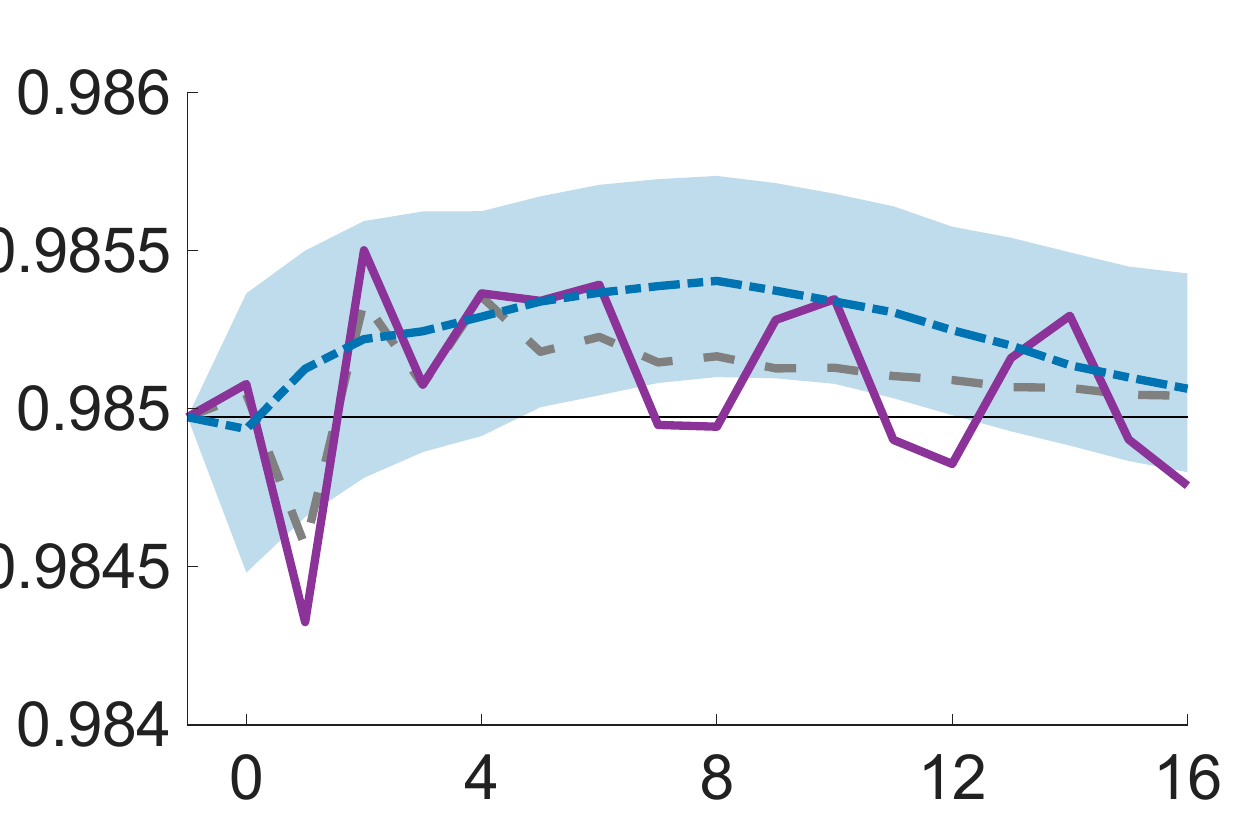}
			\\
			90th Pctl & 90-10 Ratio \\
			\includegraphics[height=1.3in]{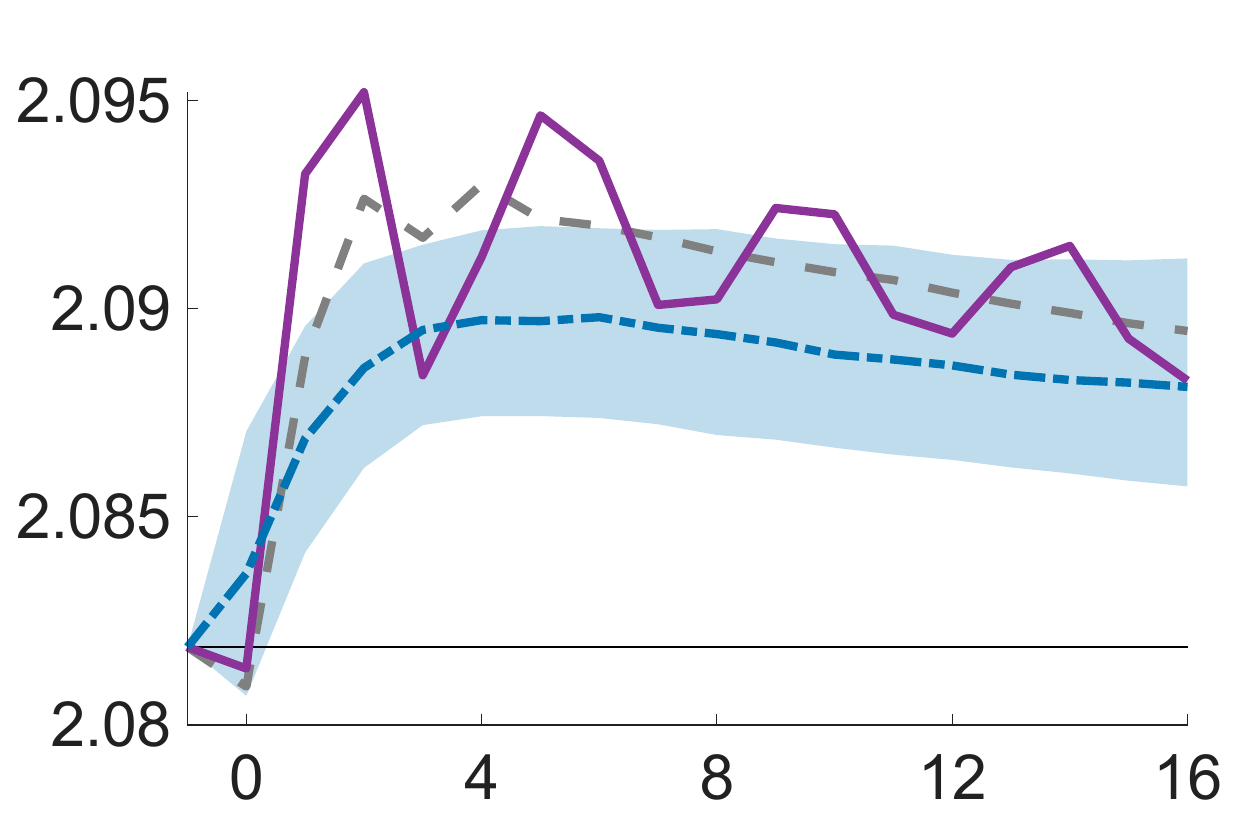} & 	\includegraphics[height=1.3in]{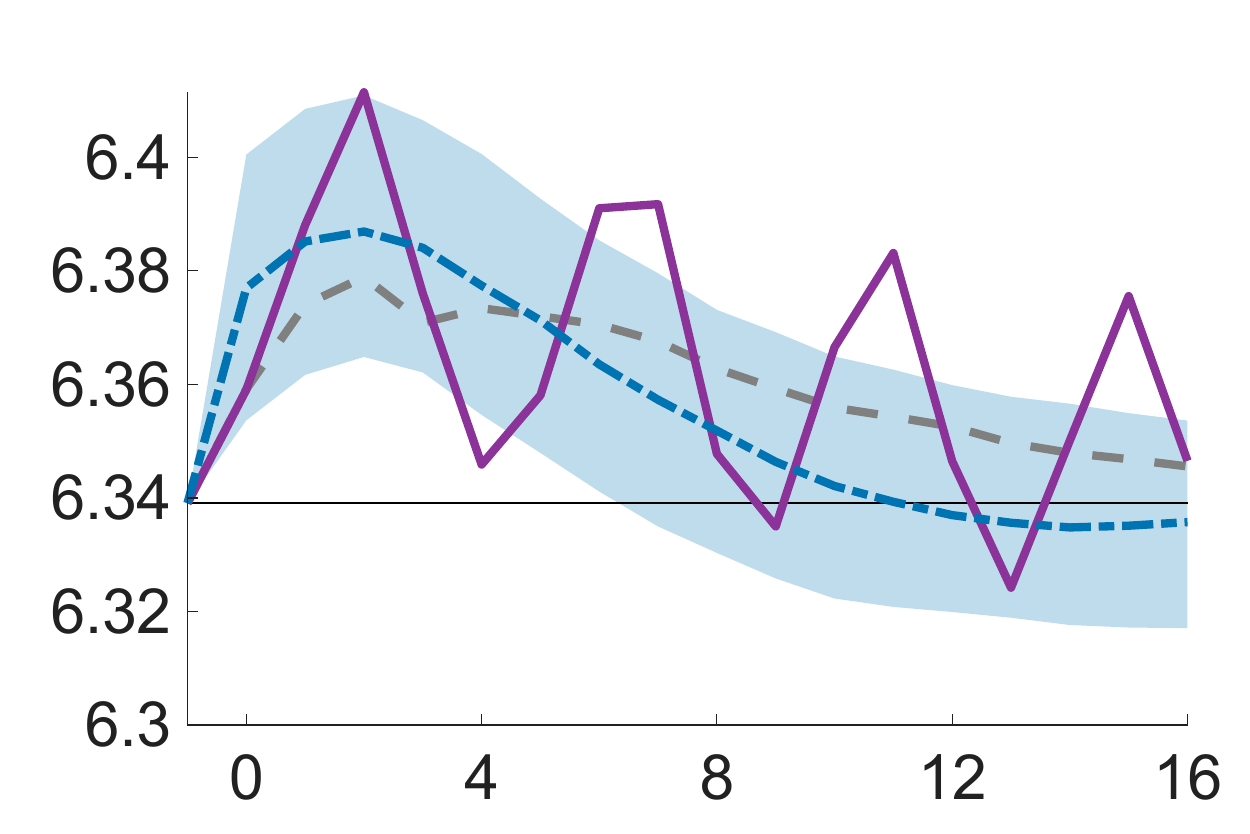}
		\end{tabular}
	\end{center}
	{\footnotesize {\em Notes}: Responses of the $\bar{z}_{it}/m_t$ distribution under the MA-Q4 specification to a one-standard-deviation positive productivity shock. The responses are deviations from the model's steady-state percentiles, added to the 2019:Q4 data values of the percentiles. Lines are posterior medians: ``tight'' hyperparameters are dash-dotted blue; ``loose'' hyperparameters are solid purple; ``loose'' hyperparameters with the eigenvalues in ${\cal A}_4$ (periods of 3 to 5 quarters) damped via $F_c$ in (\ref{eq:Fc}) of Online Appendix~\ref{app:analytics} are dashed gray. Light blue band: 68\% credible set for ``tight'' hyperparameter specification.}\setlength{\baselineskip}{4mm}
\end{figure}

For the distributional responses, the choice of prior matters as much as the sampling scheme. In Figure~\ref{fig:empirics.IRFs.MAQ4.SS3SS4} we compare percentile responses (in levels rather than in deviations from steady state) for the MA-Q4 specification under the ``tight'' prior to those under the ``loose'' prior. The latter oscillate strongly with a period of four quarters, which is the signature of the eigenvalues in ${\cal A}_4$ depicted in Figure~\ref{fig:empirics.aliasing}. Damping the aliased eigenvalues via $F_c$ removes the oscillations, while keeping the average level of the ``loose'' prior IRFs unchanged. The posterior medians of the damped responses under the ``loose'' prior are generally within the 68\% credible sets of the ``tight'' prior. We deduce that if the MF-fVAR is estimated under a prior that implies little shrinkage, it is desirable to damp the eigenvalues in the aliasing bands.

How do our inequality results compare with existing evidence on the distributional effects of business cycle shocks on earnings? Using the same SIAB data, \citet{BroerKramerMitman_forthcoming} show that, among employed individuals, yearly earnings growth responses to an expansionary monetary policy shock, as well as the comovement of earnings growth with aggregate earnings growth, are roughly flat across the permanent-income distribution and rise only at the top.\footnote{Earnings growth is measured for individuals employed both at the beginning and at the end of the twelve-month horizon; these individuals may have been non-employed in between. Moreover, they exclude all top-coded observations, whereas our fVAR extrapolates the right tail of the earnings density above the contribution ceiling using the mass of top-coded individuals.} \citet{busch2022skewed} further show that the skewness of annual earnings growth among West German men is procyclical, whereas its dispersion is acyclical.\footnote{This pattern also holds for the daily wages of full-time workers, including those employed for at least 50 weeks at the same establishment in two consecutive years.} This evidence for Germany is consistent with our result that, conditional on employment, a positive productivity shock shifts earnings toward the upper part of the distribution. For the U.S., CCS show that after a positive TFP shock the 10th percentile of earnings among the employed falls slightly below its baseline, which they attribute to low-productivity individuals entering employment; once the non-employed are included with zero earnings, the 10th percentile rises and inequality declines. In our estimates the 10th percentile (of earnings conditional on being employed) also falls on impact and goes hand in hand with a decline in unemployment. Thus, the same compositional effect may be at work. Finally, \citet{hogan2026measuring} find that a technology shock raises top-end U.S. income inequality, measured by the 95-50 and 99-50 ratios of a quarterly series interpolated from the annual Current Population Survey (CPS). However, they emphasize that the sign and persistence of this response depend on how the high-frequency inequality series is constructed. In contrast, in our application the posterior median IRFs under FI and Q4 mostly lie within the 68\% credible bands of the MA-Q4 IRFs (Figure~\ref{fig:empirics.IRFs}).

\section{Recommendations for Practitioners}
\label{sec:recommendations}

The simulation and empirical results suggest that whether temporal aggregation distorts inference about cross-sectional dynamics depends on the data at hand. This section offers practical guidance to applied researchers who work with micro data sets in which period-level observations are unavailable. We emphasize in Section~\ref{subsec:rec.spec} the importance of being explicit about the cross-sectional density that the fVAR is designed to track. We then describe two diagnostics, a graphical one in Section~\ref{subsec:rec.qq}, and one based on the estimation of a simple parametric panel model in Section~\ref{subsec:rec.boe}, that allow researchers to assess \textit{ex ante} whether their data are likely to be substantially affected by temporal aggregation. Section~\ref{subsec:rec.hyper} summarizes recommendations for the choice of hyperparameters under Q4 sampling.

\subsection{Be Clear About the Model Specification}
\label{subsec:rec.spec}

When period-level observations $x_{it}$ are unavailable and only yearly averages $\bar{x}_{it}$ can be observed, the applied researcher faces a choice that should be made explicit. We see two options.

\noindent {\bf Option 1: Model the Density of Yearly Averages.} The fVAR is specified for the cross-sectional density of $\bar{x}_{it}$. The state-transition equation \eqref{eq:fVAR.ST} describes the joint dynamics of macroeconomic aggregates and the density of yearly averages. Estimation uses $\bar{x}_{it}$ throughout, and the model is correctly specified. Inference about the dynamics of the period-level density is not available without additional 
assumptions or auxiliary information.

\noindent {\bf Option 2: Model the Density of Period-Level Outcomes.} The fVAR is specified for the cross-sectional density of $x_{it}$. Substituting $\bar{x}_{it}$ into the estimator introduces a misspecification, the magnitude of which depends on properties of the underlying unit-level processes, as documented in Section~\ref{sec:simulation}. Inference about the dynamics of the period-level density may still be informative, but its quality depends on the data.

We recommend the following sequence. If the object of interest is the density of yearly averages, Option~1 is correctly specified and no further check is needed. If the object of interest is the density of period-level outcomes, the researcher should first assess the size of the misspecification with the diagnostics described below. If they indicate a small gap, Option~2 can be pursued and the estimates can be interpreted as approximately describing the period-level density. If the gap is large, the researcher should either fall back on Option~1 and interpret the results as statements about yearly averages, or bring in auxiliary period-level information.
	
\subsection{Q-Q Plots}
\label{subsec:rec.qq}

Without observations for a set of units over multiple periods, it is not possible to assess the consequences of temporal averaging. However, this information does not have to stem from the same data set that is used for the functional analysis. Unit-level information might be available from data sets that have a smaller coverage of the population, e.g., in the U.S. the PSID (a panel) versus the CPS (a repeated cross-section). A shorter time dimension is also permitted because the diagnostic compares the cross-sectional distribution of period-level outcomes with the distribution of their averages at given points in time, not the time-series properties of either object. 

\begin{figure}[t!]
	\caption{Q-Q Plots for Simulated and SIAB Data}
	\label{fig:rec.qq}
	\begin{center}
		\begin{tabular}{c@{\hspace*{-0.04cm}}ccc}
			& Design 1 &  Design 3 &  SIAB \\
			\rotatebox{90}{\phantom{aaa} \footnotesize{Moving Average $\bar{x}_{it}$}} &
			\includegraphics[width=1.9in]{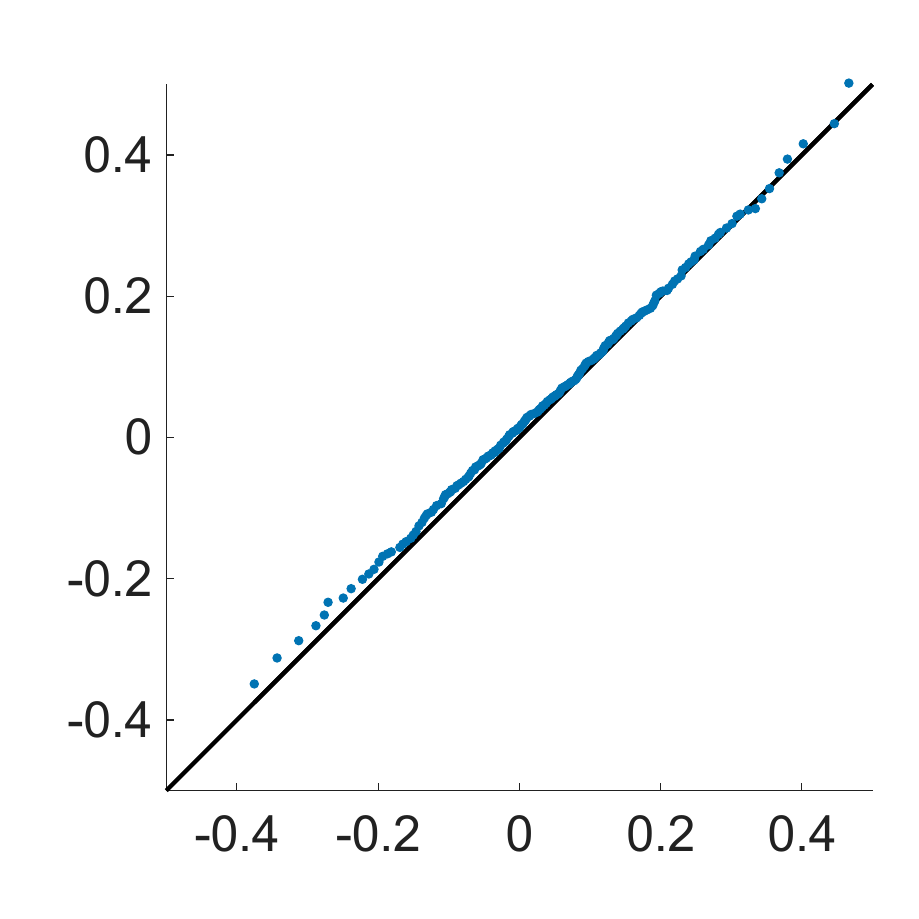} &
			\includegraphics[width=1.9in]{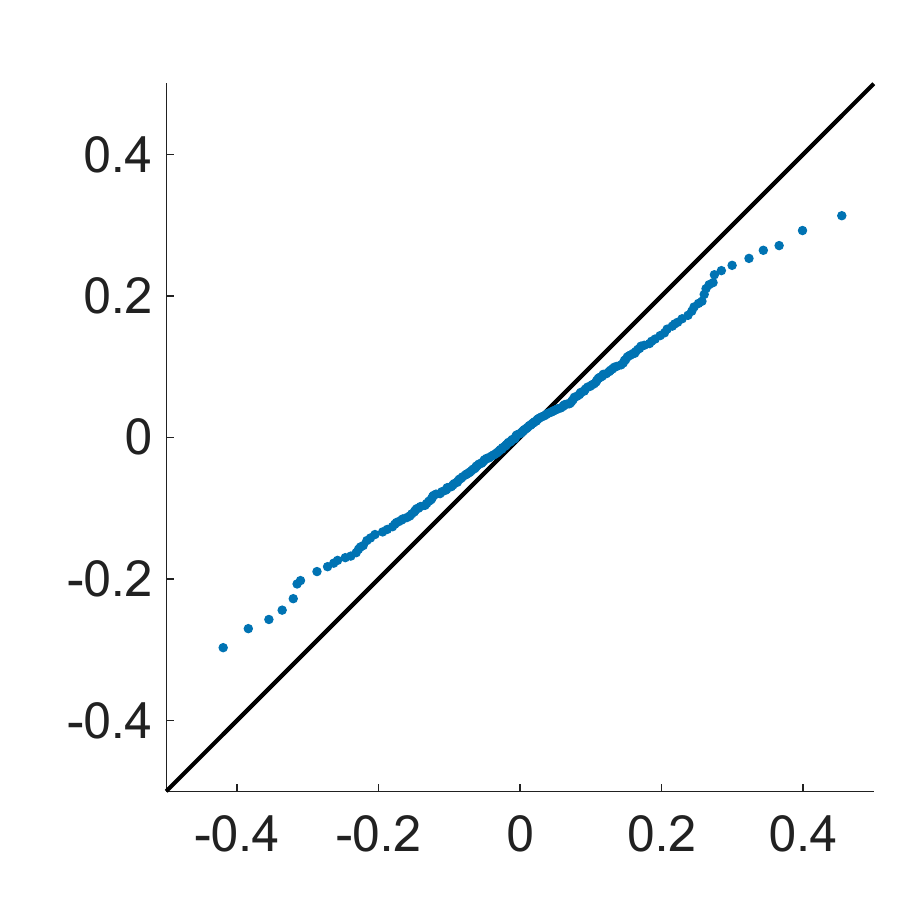}& 
			\includegraphics[width=1.9in]{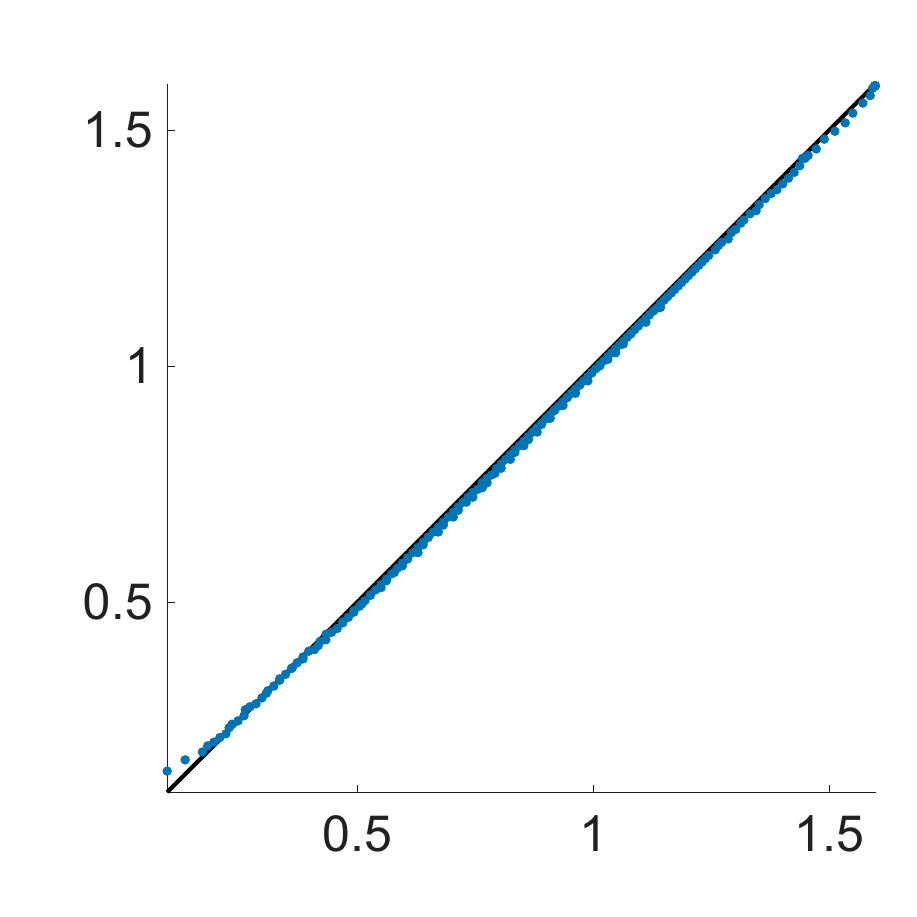} 
			\\[-2ex]
			& {\footnotesize Quarterly $x_{it}$} & {\footnotesize Quarterly $x_{it}$} &  {\footnotesize Quarterly $x_{it}$}
		\end{tabular}
	\end{center}
	{\footnotesize {\em Notes}: Quantiles of $\bar{x}_{it}$ ($y$-axis) plotted against quantiles of $x_{it}$ ($x$-axis) for a single cross-section: period 25 of the simulated sample (Designs 1 and 3) and 2010:Q4 (SIAB). Quantiles are evaluated at 200 equally spaced probabilities between 0.01 and 0.99. The axes of the Design 1 and 3 panels span $[-0.5, 0.5]$; one Design 1 quantile lies just outside this range. The black line is the $45^{\circ}$ reference. }\setlength{\baselineskip}{4mm}
\end{figure}

In the subsequent illustrations, we will not exploit alternative data sets. Instead, we will take the shortcut (infeasible in practice) of simply exploiting the panel structure of the data that have been used for the functional analysis, which are the $x_{it}$s in the simulation and the IHS-transformed standardized earnings $x_{it}$ in (\ref{eq:empirics.transformation}) in the SIAB application. We refer to the period-by-period observations as $x_{it}$ and to the multi-period average as $\bar{x}_{it}$. A simple graphical diagnostic compares the cross-sectional distributions of $x_{it}$ and $\bar{x}_{it}$ via a Q-Q plot. If the two distributions coincide, the Q-Q plot lies on the $45^{\circ}$ line; deviations from the line indicate that yearly averaging has reshaped the cross-sectional distribution. Inward departures at the tails, with $\bar{x}_{it}$ quantiles above the line in the lower tail and below it in the upper tail, indicate the compression toward the median documented analytically in Section~\ref{subsec:model.variance} and numerically in Section~\ref{sec:simulation}. A Q-Q plot close to the $45^{\circ}$ line supports Option~2; marked inward departures in the tails call for Option~1 or for auxiliary information. Figure~\ref{fig:rec.qq} illustrates the diagnostic for the two simulation designs with the smallest and the largest temporal-aggregation distortion, Designs~1 and~3, and for the SIAB data.

In Design 1 (left panel), the Q-Q plot lies close to the $45^{\circ}$ line, with only mild deviations in the tails: the distributions of $x_{it}$ and $\bar{x}_{it}$ nearly coincide. In Design 3 (center panel), the Q-Q plot bends visibly inward at both tails, reflecting the compression of the yearly-average distribution toward its median. In the right panel of Figure~\ref{fig:rec.qq} we show the Q-Q plot for the SIAB data in 2010:Q4. The plot lies close to the $45^{\circ}$ line, with only minor departures at the lower tail. The diagnostic is consistent with the small magnitude of the temporal-aggregation distortion documented in Section~\ref{sec:empirics}: in the German earnings distribution, the cross-sectional spread of yearly averages is similar to the cross-sectional spread of quarterly outcomes, and an applied researcher choosing between Option 1 and Option 2 of Section~\ref{subsec:rec.spec} would face only a small misspecification cost under Option 2.

\subsection{A Back-of-the-Envelope Calculation with a Panel Model}
\label{subsec:rec.boe}
	
The Q-Q diagnostic in Section~\ref{subsec:rec.qq} is graphical. A quantitative complement is available if a panel subsample of the underlying data records both period-level outcomes $x_{it}$ and individual identifiers, even if the subsample is too small or too short for direct fVAR estimation. By fitting a panel autoregressive model to the subsample, the researcher can recover the variance components that determine the size of the temporal-aggregation distortion analytically derived in Section~\ref{subsec:model.variance}.

\noindent {\bf Model.} For unit $i$ at period $t$ in the panel subsample, write
\be
x_{it} = \gamma_i' Z_{1,it} + \delta' Z_{2,it} + \rho x_{i,t-1} + u_{it}, \quad u_{it} \sim {\cal N}(0, \sigma_i^2),
\label{eq:rec.boe.AR}
\ee
where $Z_{1,it}$ collects regressors with heterogeneous coefficients and $Z_{2,it}$ regressors with homogeneous coefficients. In our application, the heterogeneous-coefficient block $Z_{1,it}$ contains an intercept, log GDP, and lagged log GDP, while the homogeneous-coefficient block $Z_{2,it}$ contains demographic controls: age, age squared, indicators for completed apprenticeship and university degree, an indicator for part-time employment, and an indicator for East Germany. We capture the cross-sectional heterogeneity in $\gamma_i$ and $\sigma_i^2$ through a CRE structure similar to~\eqref{eq:model.cre} and \eqref{eq:model.Vgamma}. Because the unit-level model is a linear Gaussian regression with a conjugate prior, we can integrate out the heterogeneous parameters analytically and construct a marginal likelihood function for the homogeneous parameters, including $(\rho,\delta)$ and the hyperparameters that characterize the CRE distribution.\footnote{In this calculation we treat top-coded earnings as actual earnings.} We combine this marginal likelihood function with a prior distribution and use a sequential Monte Carlo (SMC) algorithm to sample from the posterior distribution. Details are provided in Online Appendix~\ref{app:boe}.

\noindent {\bf Predicting the Gap.} The panel autoregression \eqref{eq:rec.boe.AR} shares its primitives with the stylized model of Section~\ref{sec:model}: $\rho$ is the persistence of the unit-level process and $u_{it}$ the idiosyncratic shock that drives the within-unit component of cross-sectional dispersion. Its estimates can therefore be plugged into \eqref{eq:gap}, even if period-level outcomes are only observed in a small panel:
\be
\widehat{\textrm{Gap}} = \big( 1 - \omega(\hat{\rho}) \big) \cdot \frac{\hat{\underline{s}}^2/(\hat{\underline{\nu}}-2)}{1 - \hat{\rho}^2}.
\label{eq:rec.boe.gap}
\ee
A predicted gap close to zero indicates that the cross-sectional distribution of yearly averages is similar to the cross-sectional distribution of period-level outcomes, and an applied researcher can proceed with MA-Q4 sampling without large concern. A predicted gap that is large relative to the period-level variance flags that temporal aggregation is likely to distort inference, in which case the researcher should either restrict attention to the cross-sectional density of yearly averages (Option 1 of Section~\ref{subsec:rec.spec}) or seek auxiliary period-level information before interpreting the estimated dynamics as those of the period-level density.

Estimating the panel autoregression for the SIAB using observations for units $i$ employed in periods $t-1$ and $t$ yields a posterior mean persistence of $\hat{\rho} = 0.81$ and an idiosyncratic variance component $\hat{\underline{s}}^2/(\hat{\underline{\nu}}-2) = 0.0058$. The posterior mean of the gap is $0.0037$, with a $68\%$ posterior credible interval of $[0.0034, 0.0039]$. Because the SIAB allows both the quarterly and the yearly-average series to be constructed for the same individuals, we can compare this prediction with the gap computed directly from the data. The directly observed gap, the difference between the average cross-sectional variances of $x_{it}$ and $\bar{x}_{it}$, is $0.0038$, close to the predicted value and within its credible interval. The gap is small relative to the period-level cross-sectional variance of about $0.15$, consistent with the small temporal-aggregation distortion documented in Section~\ref{sec:empirics} and with the dominance of permanent between-unit differences in the German earnings distribution. 

The panel model diagnostic is most useful when the panel subsample is at a different frequency than the cross-sections used in the fVAR analysis because (\ref{eq:rec.boe.AR}) can be (approximately) re-scaled to the frequency of the fVAR data. In such a setting a simple Q-Q diagnostic plot could not be constructed directly at the relevant frequency.

\subsection{Hyperparameter Choice under Q4 Sampling}
\label{subsec:rec.hyper}

Sections~\ref{sec:oddsandends} and~\ref{sec:empirics} lead to three recommendations for estimating MF-fVARs under Q4 sampling. First, aliased cycles with periods of two and four quarters cannot be detected from the Q4 observations themselves, so the prior has to rule them out. In practice, this calls for more shrinkage than under FI sampling; the statistics $\varrho_2$ and $\varrho_4$ of Section~\ref{subsec:oddsandends.aliasing} show whether the estimated dynamics are dominated by such cycles. Second, the harmonic mean approximation of the MDD can be unreliable for loose priors and then selects too little shrinkage. Researchers should monitor the ESS and, if it is low, reduce the measurement-error scaling $\kappa_{\text{nobs}}$ for the unobserved periods and bound $\ln \lambda_1$ from below. Third, remaining aliased cycles can be damped \textit{ex post} with the companion matrix $F_c$; in our application this smooths the IRFs without changing their level.

\section{Conclusion}\label{sec:conclusion}

We extend the fVAR of CCS to settings in which cross-sectional observations are available less frequently than the macroeconomic aggregates, or only as yearly averages of period-level outcomes. Low-frequency sampling by itself causes little distortion as long as the prior imposes enough shrinkage. With too little shrinkage, the model might fill the unobserved quarters with aliased cycles. These can be ruled out \textit{ex ante} through the prior or damped \textit{ex post}. Numerical MDD approximations should be used with care for hyperparameter selection because they can become unstable when the prior implies little shrinkage. Temporal aggregation is the more important source of distortion, because the density of yearly averages is not the average of the period-level densities. The distortion is small when permanent differences across units account for most of the cross-sectional dispersion, as in the German earnings data, and substantial when within-unit volatility dominates. Researchers should therefore state whether the object of inference is the density of period-level outcomes or of yearly averages. A Q-Q plot or a back-of-the-envelope calculation with a panel AR model shows \textit{ex ante} whether the distinction matters.

%%%%%%%%%%%%%%%%%%%%%%%%%%%%%%%%%%%%%%%%%%%%%%%%%%%%%%%%%%%%%%%%%%%%%%%%%%%%%%%%%%%%%%%%%%%%%
% Bibliography
%%%%%%%%%%%%%%%%%%%%%%%%%%%%%%%%%%%%%%%%%%%%%%%%%%%%%%%%%%%%%%%%%%%%%%%%%%%%%%%%%%%%%%%%%%%%%

\small  \renewcommand{\baselinestretch}{1.2} \normalsize

\bibliography{Heterogeneity-MixedFreq_ref}

\small \renewcommand{\baselinestretch}{1.5} \normalsize

%%%%%%%%%%%%%%%%%%%%%%%%%%%%%%%%%%%%%%%%%%%%%%%%%%%%%%%%%%%%%%%%%%%%%%%%%%%%%%%%%%%%%%%%%%%%%
% Online Appendix 
%%%%%%%%%%%%%%%%%%%%%%%%%%%%%%%%%%%%%%%%%%%%%%%%%%%%%%%%%%%%%%%%%%%%%%%%%%%%%%%%%%%%%%%%%%%%%
	
\clearpage

\renewcommand{\thepage}{A.\arabic{page}}
\setcounter{page}{1}

\begin{appendix}
	
\markright{Online Appendix - This Version: \today }
\renewcommand{\theequation}{A.\arabic{equation}}
\setcounter{equation}{0}

\renewcommand*\thetable{A-\arabic{table}}
\setcounter{table}{0}
\renewcommand*\thefigure{A-\arabic{figure}}
\setcounter{figure}{0}

\begin{center}
	{\large {\bf Online Appendix: Mixed-Frequency Considerations for Functional VARs}}
	
	{\bf Stephanie Ettmeier, Chi Hyun Kim, and Frank Schorfheide}
\end{center}

\noindent This appendix consists of the following sections:

\begin{itemize}
	\item[A.] Analytical Derivations
	\item[B.] Implementation Details for Estimation
	\item[C.] Bayesian fVAR Estimation -- Full Information
	\item[D.] Extension to Mixed-Frequency (Q4) Sampling
	\item[E.] Back-of-the-Envelope Panel Estimation
	\item[F.] Data Appendix
	\item[G.] Additional Simulation Results
	\item[H.] Additional Empirical Results
\end{itemize}

\noindent {\bf Abbreviations.} Throughout this Online Appendix we use the following abbreviations from the main text: VAR (vector autoregression), fVAR (functional VAR), MF-fVAR (mixed-frequency fVAR), MDD (marginal data density), IRF (impulse response function), AR($p$) ($p$-th order autoregressive model), $IG(a,b)$ (inverse-gamma distribution with shape $a$ and scale $b$), SIAB (Sample of Integrated Labour Market Biographies), and CCS \citep{ChangEtAl2024}. The four information sets of Table~\ref{tab:infosets} are FI (full information: period-level observations in every period), Q4 (period-level observations in fourth quarters only), MA-FI, and MA-Q4, where MA refers to four-quarter moving averages (yearly averages) observed in every period or in fourth quarters only, respectively.

\clearpage

\section{Analytical Derivations}
\label{app:analytics}

Throughout, expectations are taken over the idiosyncratic shocks $u_{it}$ and the random coefficients $(\gamma_i, \sigma_i^2)$.

\subsection{Impulse Response Functions of the Stylized Model}
\label{subapp:analytics.IRF}

Based on the reduced form \eqref{eq:model.rf} we can compute the IRFs of $Y_t$ and $\mu_{x,t}$:
\be
\begin{bmatrix}
	\partial Y_{t+h} / \partial \epsilon_t \\
	\partial \mu_{x,t+h} / \partial \epsilon_t
\end{bmatrix}
=
\begin{bmatrix}
	B_{yy} & B_{y\mu} \\
	\underline{\gamma}_Y B_{yy} & \underline{\gamma}_Y B_{y\mu} + \rho
\end{bmatrix}^h
\begin{bmatrix} D^{1/2} \\ \underline{\gamma}_Y D^{1/2} \end{bmatrix}.
\label{eq:app.IRF.aggregate}
\ee
Iterating the law of motion \eqref{eq:model.xit} for $x_{it}$ forward $h$ periods yields
\be
x_{i,t+h} = \rho^{h+1} x_{i,t-1} + \sum_{j=0}^h \rho^j \big( \gamma_{i,0} + \gamma_{i,Y} Y_{t+h-j} + u_{i,t+h-j} \big),
\ee
so that
\be
\frac{\partial x_{i,t+h}}{\partial \epsilon_t}
= \gamma_{i,Y} \sum_{j=0}^h \rho^j \, \frac{\partial Y_{t+h-j}}{\partial \epsilon_t}.
\ee

\subsection{Cross-Sectional Variance of $x_{it}$}
\label{subapp:analytics.V.xit}

To derive \eqref{eq:V.xit}, decompose
\be
x_{it} - \mu_{x,t} 
= \underbrace{ x_{it} - \mathbb{E}[x_{it} | \gamma_i, \sigma_i^2, Y_{-\infty:t}] }_{I} 
+ \underbrace{ \mathbb{E}[x_{it} | \gamma_i, \sigma_i^2, Y_{-\infty:t}] - \mu_{x,t} }_{II}.
\label{eq:app.decomp.xit}
\ee
The conditional mean, which averages over the idiosyncratic shocks $u_{it}$, takes the form
\[
\mathbb{E}[x_{it} | \gamma_i, \sigma_i^2, Y_{-\infty:t}]
= \frac{\gamma_{i,0}}{1-\rho} + \gamma_{i,Y} \sum_{j=0}^\infty \rho^j Y_{t-j}.
\]
Solving \eqref{eq:model.mut} backwards yields
\[
\mu_{x,t} = \underline{\gamma}_Y \sum_{j=0}^\infty \rho^j Y_{t-j},
\]
so that
\be
\mathbb{E}[x_{it} | \gamma_i, \sigma_i^2, Y_{-\infty:t}]
= \frac{\gamma_{i,0}}{1-\rho} + \frac{\gamma_{i,Y}}{\underline{\gamma}_Y} \mu_{x,t}.
\ee
Substituting back into \eqref{eq:app.decomp.xit} gives
\begin{eqnarray}
	I  &=& \sum_{j=0}^\infty \rho^j u_{i,t-j}, \\
	II &=& \frac{\gamma_{i,0}}{1-\rho} + \left( \frac{\gamma_{i,Y}}{\underline{\gamma}_Y} - 1 \right) \mu_{x,t}.
\end{eqnarray}
Both terms have mean zero conditional on $Y_{-\infty:t}$:
\[
\mathbb{E}[I | Y_{-\infty:t}] = 0, \quad
\mathbb{E}[II | Y_{-\infty:t}] = 0.
\]
They are also uncorrelated: conditional on $(\gamma_i, \sigma_i^2)$, $u_{it}$ has mean zero and is independent of the aggregates, so $\mathbb{E}[I \,|\, \gamma_i, \sigma_i^2, Y_{-\infty:t}] = 0$ and hence $\mathbb{E}[I \cdot II \,|\, Y_{-\infty:t}] = 0$. Therefore
\begin{eqnarray}
	\lefteqn{ \mathbb{V}\big[ x_{it} \,\big|\, Y_{-\infty:t} \big] = \mathbb{E}[I^2 | Y_{-\infty:t}] + \mathbb{E}[II^2 | Y_{-\infty:t}] } \\
	&=& \frac{\mathbb{E}[\sigma_i^2]}{1 - \rho^2}
	+ \frac{\mathbb{E}[\gamma_{i,0}^2]}{(1-\rho)^2}
	+ \mathbb{E}\!\left[ \left( \frac{\gamma_{i,Y}}{\underline{\gamma}_Y} - 1 \right)^{\!2} \right] \mu_{x,t}^2
	+ 2 \, \mathbb{E}\!\left[ \frac{\gamma_{i,0}}{1-\rho} \left( \frac{\gamma_{i,Y}}{\underline{\gamma}_Y} - 1 \right) \right] \mu_{x,t} \nonumber \\
	&=& \frac{\underline{s}^2/(\underline{\nu}-2)}{1-\rho^2}
	+ \mathbb{E}[\sigma_i^2] \bigg[ \frac{\underline{v}_{\gamma,0}^2}{(1-\rho)^2}
	+ \left( \frac{\underline{v}_{\gamma,Y}}{\underline{\gamma}_Y} \right)^{\!2} \mu_{x,t}^2
	+ \frac{2\varphi}{1-\rho} \, \underline{v}_{\gamma,0} \!\left( \frac{\underline{v}_{\gamma,Y}}{\underline{\gamma}_Y} \right)\! \mu_{x,t} \bigg], \nonumber
\end{eqnarray}
where the last equality uses $\mathbb{E}[\sigma_i^2] = \underline{s}^2/(\underline{\nu}-2)$ and, because $\gamma_i | \sigma_i^2 \sim {\cal N}(\underline{\gamma}, \sigma_i^2 \underline{V}_\gamma)$ by \eqref{eq:model.cre} and the mean $\underline{\gamma}$ does not depend on $\sigma_i^2$,
\begin{eqnarray*}
\mathbb{E}[\gamma_{i,0}^2] &=& \mathbb{E}[\sigma_i^2] \, \underline{v}_{\gamma,0}^2, \\
\mathbb{E}\!\left[ \left( \frac{\gamma_{i,Y}}{\underline{\gamma}_Y} - 1 \right)^{\!2} \right] &=& \mathbb{E}[\sigma_i^2] \, \frac{\underline{v}_{\gamma,Y}^2}{\underline{\gamma}_Y^2}, \\
\mathbb{E}\!\left[ \gamma_{i,0} \left( \frac{\gamma_{i,Y}}{\underline{\gamma}_Y} - 1 \right) \right] &=& \mathbb{E}[\sigma_i^2] \, \varphi \, \underline{v}_{\gamma,0} \frac{\underline{v}_{\gamma,Y}}{\underline{\gamma}_Y}.
\end{eqnarray*}
This is \eqref{eq:V.xit}. Thus, we can summarize the conditioning set $Y_{-\infty:t}$ by $\mu_{x,t}$.

\subsection{Cross-Sectional Variance of $\bar{x}_{i,4a}$}
\label{subapp:analytics.V.xbar}

The derivation of \eqref{eq:V.xbar} proceeds analogously. Decompose
\be
\bar{x}_{i,4a} - \bar{\mu}_{x,4a}
= \underbrace{ \bar{x}_{i,4a} - \mathbb{E}[\bar{x}_{i,4a} | \gamma_i, \sigma_i^2, Y_{-\infty:4a}] }_{I_4}
+ \underbrace{ \mathbb{E}[\bar{x}_{i,4a} | \gamma_i, \sigma_i^2, Y_{-\infty:4a}] - \bar{\mu}_{x,4a} }_{II_4}.
\ee
The conditional mean is
\[
\mathbb{E}[\bar{x}_{i,4a} | \gamma_i, \sigma_i^2, Y_{-\infty:4a}]
= \frac{\gamma_{i,0}}{1-\rho} + \gamma_{i,Y} \cdot \frac{1}{4} \sum_{q=1}^4 \sum_{j=0}^\infty \rho^j Y_{4(a-1)+q-j},
\]
and using $\bar{\mu}_{x,4a} = \underline{\gamma}_Y \cdot \tfrac{1}{4} \sum_{q=1}^4 \sum_{j=0}^\infty \rho^j Y_{4(a-1)+q-j}$,
\be
\mathbb{E}[\bar{x}_{i,4a} | \gamma_i, \sigma_i^2, Y_{-\infty:4a}]
= \frac{\gamma_{i,0}}{1-\rho} + \frac{\gamma_{i,Y}}{\underline{\gamma}_Y} \bar{\mu}_{x,4a}.
\ee
Therefore
\begin{eqnarray}
	I_4  &=& \frac{1}{4} \sum_{q=1}^4 \sum_{j=0}^\infty \rho^j u_{i,4(a-1)+q-j}, \\
	II_4 &=& \frac{\gamma_{i,0}}{1-\rho} + \left( \frac{\gamma_{i,Y}}{\underline{\gamma}_Y} - 1 \right) \bar{\mu}_{x,4a}.
\end{eqnarray}

The terms $I_4$ and $II_4$ have the same structure as $I$ and $II$ above, with the temporal averaging accommodated in $I_4$. By the same argument as above, $\mathbb{E}[I_4 \cdot II_4 \,|\, Y_{-\infty:4a}] = 0$. Computing the variance of $I_4$ requires tracking the contribution of each $u_{it}$ to the four within-year realizations $x_{i,4(a-1)+q}, q = 1, 2, 3, 4$. Up to the common factor $1/4$, the coefficients are
\begin{eqnarray*}
	u_{i,4a}   &:& \rho^0, \\
	u_{i,4a-1} &:& \rho^1 + \rho^0, \\
	u_{i,4a-2} &:& \rho^2 + \rho^1 + \rho^0, \\
	u_{i,4a-3} &:& \rho^0 \big( \rho^3 + \rho^2 + \rho^1 + \rho^0 \big), \\
	u_{i,4a-4} &:& \rho^1 \big( \rho^3 + \rho^2 + \rho^1 + \rho^0 \big), \\
	u_{i,4a-5} &:& \rho^2 \big( \rho^3 + \rho^2 + \rho^1 + \rho^0 \big), \\
	&\vdots&
\end{eqnarray*}
Summing over the squared coefficients yields
\begin{eqnarray}
	\mathbb{E}\big[I_4^2 \big| Y_{-\infty:4a} \big]
	&=& \frac{\mathbb{E}[\sigma_i^2]}{16} \!\left( 1 + (1+\rho)^2 + (1+\rho+\rho^2)^2 + \frac{(1+\rho+\rho^2+\rho^3)^2}{1-\rho^2} \right) \\
	&=& \frac{\underline{s}^2/(\underline{\nu}-2)}{1-\rho^2} \!\left[ \frac{1}{4} + \frac{1}{8} \big( 3\rho + 2\rho^2 + \rho^3 \big) \right] \nonumber \\
	&=& \frac{\underline{s}^2/(\underline{\nu}-2)}{1-\rho^2} \cdot \omega(\rho), \nonumber
\end{eqnarray}
with $\omega(\rho)$ as defined in \eqref{eq:omega.rho}. Because $\omega'(\rho) = (3 + 4\rho + 3\rho^2)/8 > 0$, the function $\omega(\rho)$ is increasing, with $\omega(\rho) \to 0$ as $\rho \to -1$ and $\omega(\rho) \to 1$ as $\rho \to 1$. Since $\omega(\rho) < 1$ for all $\rho \in (-1,1)$, temporal averaging reduces the contribution of the idiosyncratic shocks to the cross-sectional variance.

The expectation of $II_4^2$ is
\be
\mathbb{E}\big[II_4^2 \big| Y_{-\infty:4a} \big]
= \mathbb{E}[\sigma_i^2] \bigg[ \frac{\underline{v}_{\gamma,0}^2}{(1-\rho)^2}
+ \left( \frac{\underline{v}_{\gamma,Y}}{\underline{\gamma}_Y} \right)^{\!2} \bar{\mu}_{x,4a}^2
+ \frac{2\varphi}{1-\rho} \, \underline{v}_{\gamma,0} \!\left( \frac{\underline{v}_{\gamma,Y}}{\underline{\gamma}_Y} \right)\! \bar{\mu}_{x,4a} \bigg],
\ee
which differs from $\mathbb{E}[II^2 | Y_{-\infty:t}]$ only in the substitution of $\bar{\mu}_{x,4a}$ for $\mu_{x,t}$. Combining the two contributions delivers \eqref{eq:V.xbar}.

\subsection{Calculations for the Example in Footnote~\ref{FN.aliasing}}

Let $\varrho \in (0,1)$ and use $\phi(L)$ to denote the lag polynomial of the AR(4) model. We consider the following two parameterizations:
     	\bean
      	\phi(L) & = & 1 + \varrho^2 L^2,
      	\qquad \phi_1 = 0, \;\; \phi_2 = -\varrho^2, \;\; \phi_3 = 0, \;\; \phi_4 = 0,
      	\qquad \sigma^2, \\
      	\tilde\phi(L) & = & 1 - \varrho L,
      	\qquad\;\; \tilde\phi_1 = \varrho, \;\; \tilde\phi_2 = 0, \;\; \tilde\phi_3 = 0, \;\; \tilde\phi_4 = 0,
      	\qquad \sigma^2/(1+\varrho^2).
\eean
The first parameterization leads to the eigenvalues $\mu \in \{0,0,i\varrho,-i\varrho\}$, whereas the second parameterization implies $\mu \in  \{0,0,0,\varrho\}$.

Inverting the lag polynomial $\phi(L) = 1+\varrho^2L^2$ leads to 
\[
  [\phi(z)]^{-1} = \sum_{h=0}^ \infty \psi_h z^h, 
  \quad \mbox{with} \quad 
  \psi_{2n} = (-\varrho^2)^n, \quad \psi_{2n+1}=0.
\]
This can be written more compactly as 
\[
   \psi_h = \varrho^h \cos(\pi h/2).
\]
In turn, the autocovariance function is given by
\[
   \gamma(h) = \sigma^2 \sum_{j=0}^\infty \psi_{j+h} \psi_j = \sigma^2 \varrho^h \sum_{j=0}^\infty (\varrho^2)^j \cos(\pi(j+h)/2) \cos( \pi j /2) = \sigma^2 \frac{\varrho^{|h|}}{1-\varrho^4} \cos( \pi |h|/2).
\]
For the tilde parameterization we obtain
\[
    \tilde{\gamma}(h) = \frac{\sigma^2}{1+\varrho^2} \frac{\varrho^{|h|}}{1-\varrho^2} = \sigma^2 \frac{\varrho^{|h|}}{1-\varrho^4}.
\]
We deduce that $\tilde{\gamma}(h) = \gamma(h)$ for $h=0,4,8,\ldots$.

Both models induce the \emph{same} annual process, an AR(1) with coefficient $\varrho^4$. Yet the autocovariances of the first oscillate with period 4 and change sign every two quarters, while those of the second decay monotonically. This is the analytical counterpart of the observation in Section~\ref{subsec:oddsandends.aliasing} that under four-quarter sampling a quarterly cycle with a period of four quarters, generated by the complex eigenvalues $\pm i\varrho$, is indistinguishable from monotone decay generated by a real positive eigenvalue of the same modulus $\varrho$.

\subsection{Derivations and Proofs for Section~\ref{subsec:oddsandends.aliasing}}

This subsection provides the details of the ablated IRFs and the damped companion form introduced in Section~\ref{subsec:oddsandends.aliasing}.

\noindent {\bf Ablated IRFs.} To remove the aliasing frequencies from the IRFs of the companion form VAR we proceed as follows. As before, let $F$ be the $np \times np$ matrix of autoregressive coefficients for the companion form and $M$ the $np \times n$ selection matrix such that $W_t = M'\mathbf{W}_t$, where $\mathbf{W}_t = [W_t', \ldots, W_{t-p+1}']'$.
We use a real Schur decomposition
\be
 F = QRQ', \quad R = \begin{bmatrix} R_{11} & R_{12} \\ 0 & R_{22} \end{bmatrix},
\ee
where $Q$ is an orthogonal matrix and $R$ is quasi-upper-triangular. The decomposition is ordered such that the aliased set of eigenvalues ${\cal A}$ sits in the $r \times r$ upper left block $R_{11}$. Let $G$ be the solution to the equation $R_{11}G - GR_{22} + R_{12} = 0$. Decompose $Q = [ Q_{\cdot 1} \; Q_{\cdot 2}]$, where the column dimensions match the partitions of $R$. Define the $np \times np$ matrix 
\be
    \Pi = Q \begin{bmatrix} I_r  & - G \\ 0 & 0 \end{bmatrix} Q' = Q_{\cdot 1}Q_{\cdot 1}' - Q_{\cdot 1} G Q_{\cdot 2}'.
\ee 
This matrix is idempotent and has the property $F \Pi = \Pi F$. In turn, the responses at horizon $h$ can be decomposed into 
\bea
   \Psi_h &=&  M'F^h(I-\Pi) M + M'F^h \Pi M \label{eq:Psih.decomposition}\\
   &=& \underbrace{M'\big( Q_{\cdot 1} G R_{22}^h Q_{\cdot 2}' + Q_{\cdot 2} R_{22}^h Q_{\cdot 2}' \big) M}_{\displaystyle \; \Psi_h^c} + \underbrace{M' \big( Q_{\cdot 1} R_{11}^h Q_{\cdot 1}' - Q_{\cdot 1} R_{11}^h G Q_{\cdot 2}' \big) M}_{\displaystyle \Psi_h^a} . \nonumber
\eea
$\Psi^a_h$ captures the response dynamics associated with the eigenvalues in the aliasing set, $\mu_k \in {\cal A}$. $\Psi^c_h$ reflects the remaining eigenvalues, those in ${\cal A}^c$.

\noindent {\bf A Damped Companion Form System.} The matrix $F(I- \Pi)$ is not a companion form of a VAR($p$) process because rows $n+1$ to $np$ of this matrix do not deliver the temporal shifts $(I-MM')F$ required from a companion-form representation; see (\ref{eq:AR4.companion.form}) for the AR(4) example. A companion-form representation with damped aliasing frequencies can be obtained from 
\be
   F_c = F - M M'F \Pi.
  \label{eq:Fc}
\ee 
Write ${\cal V}_a = \mathrm{range}(\Pi) = \mathrm{span}(Q_{\cdot 1})$ and ${\cal V}_c = \ker(\Pi) = \mathrm{span}(Q_{\cdot 1} G + Q_{\cdot 2})$ for the invariant subspaces of ${\cal A}$ and ${\cal A}^c$.

\begin{proposition}
	\label{prop:damp.spec}
	Define the $r \times r$ matrix $C \;=\; \big(Q_{\cdot 1}' - G Q_{\cdot 2}' \big) M M' Q_{\cdot 1}$. Then, for $F_c$ in (\ref{eq:Fc}):\\
    (i) $F_c v = F v$ for every $v \in {\cal V}_c$. \\
		(ii) The remaining $r$ eigenvalues of $F_c$ are those of $(I_r - C)\,R_{11}$. \\
	(iii) If $p = 1$, then $C = I_r$ and $F_c = F(I - \Pi)$. 
\end{proposition}

According to (i), every eigenvalue in ${\cal A}^c$ is 
an eigenvalue of $F_c$, with the same multiplicity and the same right eigenvectors. However, (ii) implies that the aliased eigenvalues are not fully removed, once the companion form has been rebuilt. Since $\det\big((I_r - C)R_{11}\big) = \det(I_r - C)\prod_{\mu_k \in {\cal A}}\mu_k$, the product of the replacement eigenvalues is shrunk toward zero to the extent that $\det(I_r - C)$ is small.\footnote{We are unable to bound the replacement eigenvalues. In the computations we verify draw by draw that the largest eigenvalue modulus of $F_c$ does not exceed that of $F$ by more than $10^{-6}$.} (iii) implies that in the special case of a VAR(1) the aliased eigenvalues are simply replaced by zeros.  The next proposition compares the IRF $\Psi_h^c$ to the IRF computed from $F_c$:

\begin{proposition}
	\label{prop:damp.irf}
	For $h \ge 1$, the responses implied by $F_c$ decompose as
	\be
	M'F_c^h M \;=\; \underbrace{M'F^h(I - \Pi)M}_{\displaystyle \Psi_h^c }
	\;+\; \underbrace{M'F_c^{\,h-1}(I - MM')\,F\,\Pi M}_{\displaystyle E_h}.
	\label{eq:damp.irfsplit}
	\ee
		Moreover, $E_1 = 0$, and $E_h = 0$ for every $h$ when $p = 1$.
\end{proposition}

The damped response is the non-aliased component $\Psi_h^c$ of the original response plus an ``echo'' $E_h$. In the echo, the aliased component is moved one step down the state by the shift rows and then propagated by the damped VAR. The two coincide at $h = 1$ and separate from $h = 2$ onward. The matrix $F_c$ can be used in the simulation smoother to back out an alternative $\alpha_{1:T}$ sequence conditional on $Y_{1:T},\hat{\alpha}_{1:T}$.

\noindent {\bf Derivation of (\ref{eq:Psih.decomposition}).} Using $Q'Q = I$, write
\[
\Pi = Q \begin{bmatrix} I_r \\ 0 \end{bmatrix} \begin{bmatrix} I_r & -G \end{bmatrix} Q', \qquad
I - \Pi = Q \begin{bmatrix} G \\ I \end{bmatrix} \begin{bmatrix} 0 & I \end{bmatrix} Q'
= Q_{\cdot 1} G Q_{\cdot 2}' + Q_{\cdot 2} Q_{\cdot 2}'.
\]
Because $R$ is block upper triangular and $G$ solves $R_{11}G - GR_{22} + R_{12} = 0$,
\[
R \begin{bmatrix} I_r \\ 0 \end{bmatrix} = \begin{bmatrix} I_r \\ 0 \end{bmatrix} R_{11}, \qquad
R \begin{bmatrix} G \\ I \end{bmatrix} = \begin{bmatrix} R_{11}G + R_{12} \\ R_{22} \end{bmatrix} = \begin{bmatrix} G \\ I \end{bmatrix} R_{22},
\]
and by induction the same relations hold with $R^h$, $R_{11}^h$ and $R_{22}^h$ in place of $R$, $R_{11}$ and $R_{22}$. Hence, using $F^h = QR^hQ'$,
\bean
F^h \Pi
	&=& Q R^h \begin{bmatrix} I_r \\ 0 \end{bmatrix} \begin{bmatrix} I_r & -G \end{bmatrix} Q'
	= Q \begin{bmatrix} I_r \\ 0 \end{bmatrix} R_{11}^h \begin{bmatrix} I_r & -G \end{bmatrix} Q' \\
	&=& Q_{\cdot 1} R_{11}^h Q_{\cdot 1}' - Q_{\cdot 1} R_{11}^h G Q_{\cdot 2}', \\
F^h (I-\Pi)
	&=& Q R^h \begin{bmatrix} G \\ I \end{bmatrix} \begin{bmatrix} 0 & I \end{bmatrix} Q'
	= Q \begin{bmatrix} G \\ I \end{bmatrix} R_{22}^h Q_{\cdot 2}' \\
	&=& Q_{\cdot 1} G R_{22}^h Q_{\cdot 2}' + Q_{\cdot 2} R_{22}^h Q_{\cdot 2}',
\eean
which delivers (\ref{eq:Psih.decomposition}).

\noindent {\bf Proof of Proposition~\ref{prop:damp.spec}.} (i) $\Pi v = 0$, so $F_c v = Fv$; and $Fv \in {\cal V}_c$ because
${\cal V}_c$ is $F$-invariant. Hence ${\cal V}_c$ is $ F_c$-invariant and $F_c$ agrees with $F$
on it. (ii) Let the columns of $U$ be a basis of ${\cal V}_c$, and set $S = [\,Q_{\cdot 1} \ U\,]$, which is
nonsingular since ${\cal V}_a \oplus {\cal V}_c = \mathbb{C}^{np}$. By (i),
$F_c U = U Z$ with $\mathrm{spec}(Z) = {\cal A}^c$. Write $F_c Q_{\cdot 1} = Q_{\cdot 1} X + U Y$. Then
$S^{-1}F_c S$ is block lower triangular with diagonal blocks $X$ and $Z$, so
$\mathrm{spec}(F_c) = \mathrm{spec}(X) \cup {\cal A}^c$. To find $X$, apply $\Pi$, which
annihilates $U$ and fixes $Q_{\cdot 1}$: $\Pi F_c Q_{\cdot 1} = Q_{\cdot 1} X$. On the other hand, using $\Pi F = F\Pi$,
$FQ_{\cdot 1} = Q_{\cdot 1}R_{11}$ and $\Pi Q_{\cdot 1} = Q_{\cdot 1}$,
\[
\Pi F_c Q_{\cdot 1} = \Pi F Q_{\cdot 1} - \Pi M M' F \Pi Q_{\cdot 1}
= Q_{\cdot 1} R_{11} - Q_{\cdot 1} \big(Q_{\cdot 1}' - G Q_{\cdot 2}'\big) M M' Q_{\cdot 1} R_{11}
= Q_{\cdot 1} (I_r - C)\, R_{11} ,
\]
so $X = (I_r - C)R_{11}$. (iii) At $p = 1$, $M = I$, so $C = \big(Q_{\cdot 1}' - G Q_{\cdot 2}'\big)Q_{\cdot 1} = I_r$ and
$MM'F\Pi = F\Pi$. $\Box$

\noindent {\bf Proof of Proposition~\ref{prop:damp.irf}.} Split $M = (I - \Pi)M + \Pi M$. The first piece lies in ${\cal V}_c$, where
$F_c = F$ by Proposition~\ref{prop:damp.spec}(i), and $F$ commutes with $I - \Pi$, so
$F_c^h(I-\Pi)M = F^h(I-\Pi)M$. For the second piece,
$F_c \Pi M = F\Pi M - MM'F\Pi^2 M = (I - MM')F\Pi M$, and hence
$F_c^h \Pi M = F_c^{h-1}(I-MM')F\Pi M$. $E_1 = 0$ because $M'(I - MM') = 0$, and at $p = 1$,
$I - MM' = 0$. $\Box$

\subsection{Derivations for Section~\ref{subsec:oddsandends.mdd}}
\label{subapp:analytics.mdd}

This subsection provides the notation and derivations for the AR(4) example in Section~\ref{subsec:oddsandends.mdd}. Assume that the AR(4) model \eqref{eq:AR4} is initialized at $y_{-3}=y_{-2} = y_{-1} = y_0 =0$. Let $Y$ be the $T \times 1$ vector with elements $y_t$, where $T = 4m$, and let $M_4'$ be the $m \times T$ selection matrix that selects the subset of observations $y_4, y_8,\ldots, y_{4m}$ from $Y$. Using this notation we can write $Y_4 = M_4' Y$. Then define $M_{1:3}'$ as the selection matrix that selects the complement of $Y_4$ and let $Y_{1:3} = M_{1:3}'Y$. For clarity we will also use $Y_{1:4} = Y$. The latent block is three times the observed one, exactly as in the application. The density of the observations $Y_4$ is given by 
\be
p(Y_4|\phi,\sigma^2) = (2\pi \sigma^2)^{-m/2} |S(\phi)|^{1/2} \exp \left\{ - \frac{1}{2 \sigma^2} Y_4' S(\phi) Y_4 \right\},
\ee  
where $S(\phi)$, the precision matrix of $Y_4/\sigma$, is derived below. The prior is given in Section~\ref{subsec:oddsandends.mdd}.

To monitor the accuracy of the numerical MDD approximation (\ref{eq:app.mdd.q4}), which for the AR(4) model takes the form $\hat{p}(Y_4|\lambda) = \big[ N_{\text{sim}}^{-1} \sum_{l=1}^{N_{\text{sim}}} v^l \big]^{-1}$, define the summands $v^l$ and the accuracy measure ESS (effective sample size)
\be
v^l = \frac{\prod_{a=1}^{m} f_{a,1:3}\big(Y^l_{a,1:3}\big)}
{p\big(Y^l_{1:3}, Y_4 \,\big|\, \lambda\big)}
\quad \mbox{and} \quad {\rm ESS} = \frac{N_{\text{sim}}}{ \frac{1}{N_{\text{sim}}} \sum_{l=1}^{N_{\text{sim}}} \left( \frac{v^l}{\frac{1}{N_{\text{sim}}} \sum_{\tilde{l}=1}^{N_{\text{sim}}} v^{\tilde{l}} }  \right)^2 } \label{eq:ESS},
\ee
where $Y^l_{a,1:3} = [y^l_{4(a-1)+1}, y^l_{4(a-1)+2}, y^l_{4(a-1)+3}]'$ collects the latent observations of year $a$ in the $l$-th draw from the Gibbs sampler, $Y^l_{1:3}$ stacks them over $a = 1,\ldots,m$, $f_{a,1:3}(\cdot)$ is the trimmed normal density in (\ref{eq:Geweke.tau}) with $d = 3$, and $p(Y^l_{1:3}, Y_4|\lambda)$ is the complete-data MDD. The denominator of ESS is the uncentered second moment of the normalized summands. In the importance-sampling literature ESS can be interpreted as an approximation to the number of iid-equivalent draws generated by the sampler. Here we are using it informally as a measure of numerical accuracy. It ranges from one (all but one $v^l$ are zero) to $N_{\text{sim}}$ (all $v^l$ equal). While ESS does not directly translate into a measure of numerical accuracy of the harmonic mean estimator, a value close to one indicates that the approximation is likely to be unreliable, because it is essentially derived from a few dominating $v^l$ values. The (almost) exact MDD that serves as a basis of comparison is derived in Appendix~\ref{subapp:analytics.mdd.exact}.

\noindent {\bf Derivation of $S(\phi)$.} 

Let $U$ be the $T \times 1$ vector with elements $u_t$. After setting the initial values to zero, we obtain a linear map from $U = [u_1,\ldots,u_T]'$ to $Y$. Define the $T \times T$ matrix
\be
\Theta(\phi)_{t,s} = \begin{cases}
      	1 & s = t \\
      	-\phi_{t-s} & 1 \le t-s \le 4 \\
      	0 & \mbox{otherwise,}
\end{cases}
\qquad \mbox{so that} \qquad \Theta(\phi) \, Y = U .
\label{eq:cont.Theta}
\ee
$\Theta$ is unit lower triangular and banded with bandwidth four. Hence, we express the joint distribution of $Y_{1:4}$ as:
\be
Y \,|\, (\phi,\sigma^2) \;\sim\; {\cal N}\big(0, \; \sigma^2 (\Theta'\Theta)^{-1}\big),
\label{eq:cont.joint}
\ee
with the property that $|\Theta | = 1$. 

Let $P(\phi) = \Theta'\Theta$, which by \eqref{eq:cont.joint} is the precision matrix of $Y$ up to the innovation variance $\sigma^2$. Define the index set for the observed dates as ${\cal O} = \{4, 8, \ldots, T\}$, and use ${\cal U}$ to denote its complement, i.e., the index set for the unobserved dates. Partition $P(\phi)$ conformably with the index sets ${\cal U}$ and ${\cal O}$ into $P_{uu}, P_{uo}, P_{oo}$. Using the formula for conditional mean and variance of a partitioned vector of Normal random variables, we can express the conditional distribution of the unobserved $Y_{1:3}$ given the observed $Y_4$ and the AR(4) parameters as:
\be
Y_{1:3} \,\big|\, (Y_4, \phi, \sigma^2) \;\sim\;
{\cal N}\Big( -P_{uu}^{-1}(\phi) P_{uo}(\phi) Y_4 , \;\; \sigma^2 P_{uu}^{-1}(\phi) \Big).
\label{eq:cont.cond}
\ee
To obtain the density of the marginal distribution of $Y_4$ define 
\[
S(\phi) = P_{oo}(\phi) - P_{uo}'(\phi) P_{uu}^{-1}(\phi) P_{uo}(\phi).
\]
Then, 
\be
Y_4 \,\big|\, (\phi, \sigma^2) \;\sim\;
{\cal N}\Big( 0, \; \; \sigma^2 S^{-1}(\phi) \Big),
\label{eq:cont.marg}
\ee
where $|S(\phi)|= |P_{uu}(\phi)|^{-1}$ because $|P| = |P_{uu}| \cdot|S|$ and $| P | = | \Theta'\Theta |= 1$.\footnote{In our implementation, we build $\Theta$, take a block-tridiagonal Cholesky factor of $P_{uu}$ to obtain the log-determinant $\ln |S(\phi)| = -\ln |P_{uu}|$, and compute $Y_4'S(\phi)Y_4$ by solving the linear system $P_{uu} x = P_{uo} Y_4$ for $x$. This avoids computing the inverse of $P_{uu}$.}

To reproduce the computations for the MF-fVAR model, we use a Gibbs sampler that alternates between $p(Y_{1:3} | Y_4,\phi,\sigma^2)$ and the complete-data posterior $p(\phi,\sigma^2 | Y_{1:4} ,\lambda)$. The MDD approximation in (\ref{eq:app.mdd.q4}) requires the complete-data MDD for $Y = Y_{1:4}$,
\be
\ln p(Y|\lambda) = - \frac{T}{2} \ln(2\pi) + \frac{1}{2} \big( 4 \ln \lambda - \ln |\bar{P}| \big) + \frac{\underline{\nu}}{2} \ln \frac{\underline{s}^2}{2} - \frac{\bar{\nu}}{2} \ln \frac{\bar{s}^2}{2} - \ln \Gamma \Big(\frac{\underline{\nu}}{2}\Big) + \ln \Gamma \Big(\frac{\bar{\nu}}{2}\Big),
\ee
where $X$ is the $T \times 4$ matrix with rows $[y_{t-1}, y_{t-2}, y_{t-3}, y_{t-4}]$ and
\bean
\bar{P} &=& \lambda I_4 + X'X, \quad \bar{\phi} = \bar{P}^{-1} X'Y, \\
\bar{\nu} &=& \underline{\nu} + T, \quad \bar{s}^2 = \underline{s}^2 + Y'Y - \bar{\phi}'\bar{P} \bar{\phi},
\eean
so that $\sigma^2 | (Y, \lambda) \sim IG(\bar{\nu}/2, \bar{s}^2/2)$.

\noindent {\bf Finite $\kappa_{\text{nobs}}$ and the FI (Padded) MDD.} The Gibbs sampler above corresponds to $\kappa_{\text{nobs}} = \infty$, the setting of Table~\ref{tab:ar4.mdd.approximation}. For the finite values of $\kappa_{\text{nobs}}$ in Figure~\ref{fig:ar4.mdd.approximation.ME}, the padded values $Y_{1:3}^\dagger$ enter a state-space representation of the AR(4) as noisy measurements of $Y_{1:3}$ whose variance is scaled by $\kappa_{\text{nobs}}$, as in (\ref{eq:kappa.def}). The Gibbs sampler then draws $Y_{1:3}$ from the simulation smoother given $(Y_{1:3}^\dagger, Y_4, \phi, \sigma^2)$ instead of from (\ref{eq:cont.cond}), and the denominator of $v^l$ is modified as described in Appendix~\ref{subapp:MF.mdd.Q4.sampling} for finite $\kappa_{\text{nobs}}$. The FI (padded) MDD $\ln p(Y_{1:3}^\dagger, Y_4|\lambda)$ treats the padded values as actual observations and is obtained from the complete-data formula above with $Y = (Y_{1:3}^\dagger, Y_4)$.

\subsection{``Exact'' Q4 MDD for AR(4) Example}
\label{subapp:analytics.mdd.exact}

\noindent {\em The Target.} To obtain the exact MDD we first integrate out $\sigma^2$ analytically to calculate $p(Y_4|\phi,\lambda)$. In a second step, we integrate over $\phi$, which leads to 
\bea
\ln p(Y_4|\lambda) &=& -\frac{m}{2}\ln(2\pi) + 2\ln\frac{\lambda}{2\pi}
+ \frac{\underline{\nu}}{2} \ln \frac{\underline{s}^2}{2} - \ln\Gamma\Big(\frac{\underline{\nu}}{2}\Big) + \ln\Gamma(a)
+ \ln {\cal I}(\lambda), \nonumber \\
{\cal I}(\lambda) &=& \int_{\RR^4} |S(\phi)|^{1/2}
\Big[ \tfrac{1}{2}\big( \underline{s}^2 + Y_4'S(\phi) Y_4 + \lambda \phi'\phi \big) \Big]^{-a} d\phi ,
\label{eq:cont.exact}
\eea
where $a = (m + \underline{\nu})/2 + 2$. Write the integrand of \eqref{eq:cont.exact} as
\be
\iota(\phi) \;=\; |P_{uu}(\phi)|^{-1/2}
\Big[ \tfrac{1}{2}\big( \underline{s}^2 + Y_4'S(\phi) Y_4 + \lambda \phi'\phi \big) \Big]^{-a},
\label{eq:is.target}
\ee
and let $C(\lambda)$ collect the terms of \eqref{eq:cont.exact} outside $\ln{\cal I}(\lambda)$, so that
$p(Y_4|\lambda) = e^{C(\lambda)} \int \iota(\phi)\, d\phi$. Both are deterministic and available in
closed form. The Gibbs output is used only to construct the proposal, and no average is taken over
the chain.

\medskip
\noindent {\em The Proposal.} The marginal posterior of $\phi$ is a mixture over the latent path,
\be
p(\phi|Y_4,\lambda) \;=\; \int p(\phi|Y_{1:3},Y_4,\lambda)\,
p(Y_{1:3}|Y_4,\lambda)\, dY_{1:3} ,
\label{eq:is.mixture}
\ee
where the first density under the integral is the conjugate complete-data posterior of Appendix~\ref{subapp:analytics.mdd}, and the Gibbs sampler supplies draws from the second.
Take $J$ evenly spaced paths $Y^j$ from the retained draws and compute $\bar P_j$, $\bar\phi_j$ and
$\bar s_j^2$ from $Y^j$ as in Appendix~\ref{subapp:analytics.mdd}, with $\bar\nu = \underline{\nu} + T$ common to all $j$. Integrating out $\sigma^2$, each
component is a multivariate $t$,
\be
\phi \,|\, Y^j,\lambda \;\sim\;
t_{\bar\nu}\Big( \bar\phi_j, \; (\bar s_j^2/\bar\nu)\, \bar P_j^{-1} \Big) .
\label{eq:is.component}
\ee
The proposal adds a wide $t_5$ whose location $\hat\mu$ and scale matrix $\hat\Sigma$ are the sample mean
and covariance of the Gibbs draws of $\phi$:
\be
g(\phi) \;=\; (1-\delta)\, \frac{1}{J} \sum_{j=1}^{J} p(\phi|Y^j,\lambda)
\;+\; \delta \, t_5\big(\phi; \hat\mu, \hat\Sigma\big) .
\label{eq:is.proposal}
\ee
In our computations we use $J = 1{,}000$ out of $50{,}000$ retained draws, $\delta = 0.05$ and
$N_{\text{IS}} = 200{,}000$ importance-sampling (IS) draws. The mixture follows the curved, multimodal posterior without any tuning, because the
chain has already located those regions.

\noindent {\em The $t_5$ Component Bounds the Weights.} By Cauchy--Binet, $|P_{uu}(\phi)|$ is a sum of squared
minors of the columns of $\Theta$ indexed by ${\cal U}$, and one of those minors is the determinant of a
unit lower triangular matrix. So $|P_{uu}| \ge 1$, and since $Y_4'S(\phi)Y_4 \ge 0$,
\[
\iota(\phi) \;\le\; \Big[ \tfrac{1}{2}\big( \underline{s}^2 + \lambda\, \phi'\phi \big) \Big]^{-a} .
\]
With $m = 24$ and $\underline{\nu} = 6$, $a = 17$, so $\iota$ decays like $\|\phi\|^{-34}$ against
$\|\phi\|^{-9}$ for the $t_5$ density in four dimensions. Hence
$\iota/g \le \iota/(\delta t_5)$ is bounded on all of $\RR^4$, even at a mode that the chain missed.

\medskip
\noindent {\em The Estimator.} For $l = 1,\ldots,N_{\text{IS}}$:
\begin{enumerate}
      	\item With probability $\delta$ draw $\phi^l$ from the $t_5$. Otherwise draw $j$ uniformly on
      	$\{1,\ldots,J\}$, then $\sigma^2 \sim IG(\bar\nu/2, \bar s_j^2/2)$ and
      	$\phi^l \sim {\cal N}(\bar\phi_j, \sigma^2 \bar P_j^{-1})$, and discard $\sigma^2$.
      	\item Evaluate $\ln g(\phi^l)$ by log-sum-exp over all $J$ components and the $t_5$, using the stored
      	Cholesky factors of the $\bar P_j$.
      	\item Set $w_l = \iota(\phi^l) / g(\phi^l)$, with $\iota$ computed as described in the footnote to \eqref{eq:cont.marg}: through
      	the Cholesky factor of $P_{uu}$ and never through $S$ or $|P|$.
\end{enumerate}
Then
\be
\ln \hat p(Y_4|\lambda) \;=\; C(\lambda) \;+\; \ln\Big( \frac{1}{N_{\text{IS}}} \sum_{l=1}^{N_{\text{IS}}} w_l \Big) .
\label{eq:is.estimator}
\ee
A draw at which the integrand is degenerate has $w_l = 0$ and still counts in $N_{\text{IS}}$. Accuracy can be assessed through
\be
\mbox{ESS}_{\text{IS}} \;=\; \frac{\big(\sum_l w_l\big)^2}{\sum_l w_l^2} ,
\qquad
\mbox{se} \;=\; \sqrt{ \frac{1}{\mbox{ESS}_{\text{IS}}} - \frac{1}{N_{\text{IS}}} } ,
\label{eq:is.se}
\ee
the second being the delta-method standard error of the log of the sample mean. Each value of $\lambda$ costs about
$J N_{\text{IS}} = 2\times 10^8$ evaluations of \eqref{eq:is.component}.

\section{Implementation Details for Estimation}
\label{app:truncation}

\noindent {\bf Top Coding.} In the SIAB, individual earnings are top-coded at the social security contribution ceiling. We determine the threshold in each quarter from the data, as described in Appendix~\ref{app:data}. After the standardization and inverse hyperbolic sine transformation in~\eqref{eq:empirics.transformation}, it maps into a period-specific threshold $c_t$ on the support of $x_{it}$: observations with $x_{it} < c_t$ are recorded exactly, while observations with $x_{it} \geq c_t$ are censored at $c_t$. This appendix describes the modification of the density-estimation step of Section~\ref{subsec:FI-fVAR.spec} that accommodates this censoring.

We work within a single period and suppress the time index, writing $c$ for $c_t$. Let
\be
f(x; \alpha) = \exp\{ \zeta'(x) \alpha \}
\ee
denote the unnormalized density associated with the sieve representation \eqref{eq:fVAR.sieve}, defined on the support $[x_{lb}, x_{ub}]$ with $c \in (x_{lb}, x_{ub})$. The corresponding normalized density is
\be
p(x; \alpha) = \frac{f(x; \alpha)}{\int_{x_{lb}}^{x_{ub}} f(x; \alpha) \, dx}.
\ee
Of the $N$ within-period observations, $N_c$ are censored at $c$ and $N - N_c$ are observed exactly. Each uncensored observation contributes $\ln p(x_i; \alpha)$ to the log likelihood; each censored observation 
contributes the parametric tail probability
\be
\mathbb{P}\{ x \geq c; \alpha \} 
= \frac{ \int_c^{x_{ub}} f(x; \alpha) \, dx }{ \int_{x_{lb}}^{x_{ub}} f(x; \alpha) \, dx }.
\ee

Using the decomposition $\int_{x_{lb}}^{x_{ub}} f = \int_{x_{lb}}^c f + \int_c^{x_{ub}} f$, the censored log likelihood is
\begin{eqnarray}
	\ell(\alpha \, | \, x_{1:N})
	&=& \sum_{i=1}^N \mathbb{I}\{ x_i < c \} \ln f(x_i; \alpha)
	- (N - N_c) \ln \int_{x_{lb}}^{x_{ub}} f(x; \alpha) \, dx \nonumber \\
	&& + N_c \ln \frac{ \int_c^{x_{ub}} f(x; \alpha) \, dx }{ \int_{x_{lb}}^{x_{ub}} f(x; \alpha) \, dx } \label{eq:app.trunc.ell} \\
	&=& \sum_{i=1}^N \mathbb{I}\{ x_i < c \} \ln f(x_i; \alpha)
	+ N_c \ln \int_c^{x_{ub}} f(x; \alpha) \, dx
	- N \ln \int_{x_{lb}}^{x_{ub}} f(x; \alpha) \, dx. \nonumber
\end{eqnarray}
The maximum likelihood estimator $\hat{\alpha}_t$ is obtained by maximizing~\eqref{eq:app.trunc.ell} period by period. The integrals over $[x_{lb}, x_{ub}]$ and $[c, x_{ub}]$ are evaluated by adaptive Gauss--Kronrod quadrature, with the integration range split at the knots, where the spline basis below is not smooth. To avoid overflow, the integrand is rescaled by its maximum before integrating, and the logarithm of the integral is computed directly. If the quadrature fails, we fall back to a trapezoid rule on 8,001 equally spaced nodes.

\noindent {\bf Basis Functions.} Following CCS, we represent the log density by a spline, i.e., a piecewise polynomial function with knots $x_1 < x_2 < \cdots < x_{K-1}$; see \citet{KooperbergStone1991}. We construct the spline from the upper bound $x_{ub}$ of the support, rather than from the lower bound, and use a linear element for the right tail:
\be
\zeta_k(x) = \max\{ x_k - x, 0 \}^3, \quad k = 1, \ldots, K-1, \qquad
\zeta_K(x) = \max\{ x_{ub} - x, 0 \}.
\label{eq:app.basis}
\ee
Thus, the log density is a cubic polynomial between adjacent knots and below $x_1$, and it is linear on the right-most segment $[x_{K-1}, x_{ub}]$. A linear right segment makes the log density linear (the density monotone) between the top-coding threshold $c_t$ and the upper bound $x_{ub}$, ruling out spurious bumps, while the cubic segments approximate the shape of the density near the lower end of the support well. We exclude the constant function $\zeta_0(x) = 1$ because it is redundant in light of the normalization of the density in \eqref{eq:fVAR.ME.approx}. The support is $[x_{lb}, x_{ub}] = [0.01, 1.9]$. The knots are fixed over time: they are quantiles of the cross-sectional observations pooled across all periods. For $K = 6$, the specification used in the empirical analysis, the knots are the 10th, 25th, 50th, 75th, and 90th percentiles of the pooled distribution, i.e., $x_{1:5} = (0.32, 0.58, 0.88, 1.15, 1.43)$ for $x_{it}$ and $(0.33, 0.57, 0.87, 1.14, 1.42)$ for $\bar{x}_{it}$. For $K=4$ we use the quartiles, and for $K=8$ we add the 40th and 60th percentiles. The knots are computed once from the full sample of cross-sections and are shared by all four information sets. Under Q4 and MA-Q4 sampling they therefore draw on the cross-sections of the first three quarters, which a researcher with Q4 data only would not observe. Because the knots only fix the location of the basis functions, we do not expect this to matter; with Q4-only data, the knots would be computed from the fourth-quarter cross-sections.

\noindent {\bf Seasonal Adjustment and Dimensionality Reduction.} Two transformations are applied to the sequence of maximum likelihood estimates $\hat{\alpha}_t$, $t = 1, \ldots, T$, before it enters the fVAR. First, unlike the macroeconomic variables stacked in $Y_t$, the SIAB earnings data are not seasonally adjusted, and seasonal variation in the cross-sectional distribution translates into seasonal variation in the $\hat{\alpha}_t$s. We remove deterministic seasonality as follows. Let $s_q(t) = 1$ if period $t$ falls into calendar quarter $q$ and $s_q(t) = 0$ otherwise. For each element of $\hat{\alpha}_t$ we estimate the regression
\be
\hat{\alpha}_t = \sum_{q=1}^4 \mu_q s_q(t) + e_t
\label{eq:app.seas}
\ee
by ordinary least squares (OLS), and define the seasonally adjusted coefficients $\tilde{\alpha}_t = \hat{\alpha}_t - \sum_{q=1}^4 \hat{\mu}_q s_q(t)$. Because the quarterly dummies span the constant, $\tilde{\alpha}_t$ has mean zero. We apply the same adjustment to the coefficients of the moving-average densities.

Second, even though $K$ basis functions may be necessary to approximate the cross-sectional densities, the time variation might be concentrated in a lower-dimensional space, for instance, if only the location of the distribution varies over time. Following CCS, we therefore conduct a principal components analysis of the adjusted coefficients. Arrange the $\tilde{\alpha}_t$s in the $T \times K$ matrix $\tilde{A}$ with rows $\tilde{\alpha}_t'$, and let $\hat{M}$ be the $K \times \tilde{K}$ matrix of eigenvectors of the sample covariance matrix $\tilde{A}'\tilde{A}/T$ associated with the $\tilde{K}$ eigenvalues that exceed $10^{-10}$. Then let
\be
\hat{a} = \tilde{A} \hat{M}, \qquad \hat{\Lambda} = (\hat{a}'\hat{a})^{-1} \hat{a}' \tilde{A},
\label{eq:app.compress}
\ee
where $\hat{a}$ is the $T \times \tilde{K}$ matrix with rows $\hat{a}_t'$, so that $\tilde{\alpha}_t = \hat{\Lambda}' \hat{a}_t$. The cutoff only eliminates exact collinearities. In our application none of the eigenvalues falls below it, so that $\tilde{K} = K$ and the operation amounts to an orthogonal rotation of the seasonally adjusted coefficients. The fVAR is estimated for the rotated coefficients: in the state-transition equation \eqref{eq:fVAR.ST.compact} and in the measurement equation \eqref{eq:fVAR.ME.lin}, $\alpha_t$ and $\hat{\alpha}_t$ stand for $a_t$ and $\hat{a}_t$, and the measurement-error covariance $\hat{V}_t$ is replaced by $(\hat{\Lambda} \hat{V}_t^{-1} \hat{\Lambda}')^{-1}$, the covariance matrix of the generalized least squares estimator of $a_t$ implied by $\hat{\alpha}_t$. To recover cross-sectional densities from a draw of $a_t$, for instance along an IRF, we compute $\alpha_t = \bar{\mu} + \hat{\Lambda}' a_t$, where $\bar{\mu} = \frac{1}{4} \sum_{q=1}^4 \hat{\mu}_q$ is the average of the seasonal intercepts, and evaluate the density $p^{(K)}(x | \alpha_t) = \exp\{\zeta'(x)\alpha_t\} / \int \exp\{\zeta'(\tilde{x})\alpha_t\} d\tilde{x}$. The recovered densities are therefore seasonally adjusted.

\section{Bayesian fVAR Estimation -- Full Information}
\label{app:fVAR}

This appendix describes the Bayesian estimation of the fVAR. We detail the construction of the prior distribution following \citet{Chan2022} in Appendix~\ref{subapp:fVAR.prior}, and posterior sampling and the MDD in Appendix~\ref{subapp:fVAR.posterior}. Estimation details for the back-of-the-envelope panel autoregression of Section~\ref{subsec:rec.boe} are in Appendix~\ref{app:boe}.

\subsection{Construction of the Prior Distribution}
\label{subapp:fVAR.prior}

Recall from Section~\ref{subsec:FI-fVAR.spec} that the state-transition equation is the VAR
\be
W_t = \sum_{j=1}^p \Phi_j W_{t-j} + \Phi_0 + u_t, \quad u_t \sim {\cal N}(0, \Sigma),
\label{eq:app.fVAR.ST}
\ee
where $W_t = [Y_t', \alpha_t']'$ and $\Phi_0$ is a vector of intercepts. Defining $W$ as the $T \times n$ matrix with rows $W_t'$, where $n = n_y + K$, and $n_y$ denotes the dimension of $Y_t$, $\tilde{Z}$ as the $T \times k$ matrix, $k = np+1$, with rows $\tilde{Z}_t' = [W_{t-1}', \ldots, W_{t-p}',1]$, and $\Phi = [\Phi_1, \ldots, \Phi_p, \Phi_0]'$, the model in matrix form is
\be
W = \tilde{Z} \Phi + U.
\label{eq:app.fVAR.ST.matrixform}
\ee

\noindent {\bf Reparameterizing the VAR.} To generate a prior distribution, we rewrite \eqref{eq:app.fVAR.ST} in quasi-structural form:
\be
A W_t = \sum_{j=1}^p B_j W_{t-j} + B_0 + \epsilon_t, \quad \epsilon_t \sim {\cal N}(0, D),
\label{eq:app.largeVAR.A}
\ee
where $D$ is a diagonal matrix with diagonal elements $D_i$ and $A$ is a lower-triangular matrix with ones on the diagonal. Here $D$ denotes the diagonal matrix of innovation variances; it should not be confused with the discrepancy measures $D_{\textrm{KL}}$, $D_{\textrm{H}}$, and $D_{\textrm{TV}}$.

Define the $k \times n$ matrix $B = [B_1, \ldots, B_p, B_0]'$, so that \eqref{eq:app.largeVAR.A} can be written as
\be
W_t' A' = \tilde{Z}_t' B + \epsilon_t'.
\ee
We use $M_{i\cdot}$ to denote the $i$-th row of matrix $M$ and $M_{\cdot j}$ to denote the $j$-th column. Using the lower-triangular structure of $A$, define the $(i-1) \times 1$ vectors
\[
a_i = \big[ A_{i,1}, \ldots, A_{i,i-1} \big]', \quad 
\tilde{W}_{<i,t} = -\big[ W_{1,t}, \ldots, W_{i-1,t} \big]', \quad i = 2, \ldots, n.
\]

The $i$-th equation can be written as
\be
W_{i,t} = \tilde{W}_{<i,t}' a_i + \tilde{Z}_t' B_{\cdot i} + \epsilon_{i,t}.
\ee
Although $W_{i,t}$ depends on the contemporaneous variables $W_{1,t}, \ldots, W_{i-1,t}$, the lower-triangular structure of $A$ with ones on the diagonal implies that the determinant of the Jacobian for the change of variables from $\epsilon_t$ to $W_t$ is one, so the likelihood retains the standard Gaussian form. Letting 
$k_i = k + i - 1$, define the $k_i \times 1$ vectors $Z_{i,t} = [\tilde{W}_{<i,t}', \tilde{Z}_t']'$ and 
$\beta_i = [a_i', B_{\cdot i}']'$, so that the $i$-th equation becomes
\[
W_{i,t} = Z_{i,t}' \beta_i + \epsilon_{i,t}.
\]
Stacking, we obtain $W_{\cdot i} = Z_i \beta_i + \epsilon_i$, where $W_{\cdot i}$ is $T \times 1$ and $Z_i$ is $T \times k_i$.

\noindent {\bf Overview of the Prior.} We assume the parameters are {\em a priori} independent across equations:
\be
p(\beta, D) = \prod_{i=1}^n p(\beta_i | D_i) p(D_i).
\ee
For each pair $(\beta_i, D_i)$ we use a Normal-Inverse-Gamma (NIG) distribution:
\be
\beta_i | D_i \sim {\cal N}\big( \underline{\beta}_i, \, D_i \underline{V}_i^\beta \big), \quad
D_i \sim IG\big( \underline{\nu}_i, \underline{S}_i \big).
\label{eq:app.largeVAR.prior}
\ee
The prior is obtained by transforming a prior for the reduced-form parameters $(\Phi, \Sigma)$ into a prior for the quasi-structural parameters $(\beta_1, \ldots, \beta_n, D)$.

\noindent {\bf Prior for $D_i$ and the $a_i$ Component of $\beta_i$.} We start from a prior on $\Sigma = A^{-1} D A^{-1\prime}$:
\be
\Sigma \sim IW\big( \underline{\nu}, \underline{S} \big), \quad
\underline{S} = \mathrm{diag}\big( \underline{s}_1^2, \ldots, \underline{s}_n^2 \big),
\label{eq:app.prior.rf.Sigma}
\ee
where $IW$ denotes the inverse Wishart distribution. \citet{Chan2022} shows that this prior implies
\be
D_i \sim IG\!\left( \frac{\underline{\nu} + i - n}{2}, \, \frac{\underline{s}_i^2}{2} \right), \quad i = 1, \ldots, n.
\label{eq:app.largeVAR.prior.D}
\ee
Comparison with \eqref{eq:app.largeVAR.prior} gives
\be
\underline{\nu}_i = \frac{\underline{\nu} + i - n}{2}, \quad
\underline{S}_i = \frac{\underline{s}_i^2}{2}.
\ee
The prior \eqref{eq:app.prior.rf.Sigma} also implies
\be
A_{ij} | D_i \sim {\cal N}\!\left( 0, \, \frac{D_i}{\underline{s}_j^2} \right), \quad 1 \leq j < i, \quad i = 2, \ldots, n,
\label{eq:app.largeVAR.prior.A}
\ee
which determines the prior for the $a_i$ component of $\beta_i$.

\noindent {\bf Prior for the $B_{\cdot i}$ Component of $\beta_i$.} The prior takes the form
\be
B_{\cdot i} \,|\, D_i \sim {\cal N}\big( \underline{B}_{\cdot i}, D_i \underline{V}_i^B \big),
\label{eq:app.largeVAR.prior.B}
\ee
with $\underline{V}_i^B$ assumed diagonal. Letting $\phi_i = \Phi_{\cdot i}$, we map prior beliefs about 
$(a_i, \phi_i)$ into beliefs about $B_{\cdot i}$ via
\be
\phi_i \sim {\cal N}\big( \underline{\phi}_i, D_i \underline{V}_i^\phi \big),
\label{eq:app.largeVAR.prior.phi}
\ee
where $\underline{\phi}_i$ corresponds to the univariate unit-root representations of the Minnesota prior. The prior covariance $\underline{V}_i^\phi$ is diagonal. Writing $[\underline{V}_i^\phi]_{l}$ for its $l$-th diagonal element, we set
\[
[\underline{V}_i^\phi]_{l} = \begin{cases}
	\dfrac{1}{\lambda_1} \dfrac{1}{\underline{s}_j^2 \, h^{\lambda_4}} & \text{$h$-th lag, $(i,j)$ in same block,} \\[2mm]
	\dfrac{1}{\lambda_1} \dfrac{1}{\lambda_2 \underline{s}_j^2 \, h^{\lambda_4}} & \text{$h$-th lag, $i \in Y$, $j \in \alpha$,} \\[2mm]
	\dfrac{1}{\lambda_1} \dfrac{1}{\lambda_3 \underline{s}_j^2 \, h^{\lambda_4}} & \text{$h$-th lag, $i \in \alpha$, $j \in Y$,} \\[2mm]
	\dfrac{1}{\lambda_5} & \text{intercept $h=0$.}
\end{cases}
\]

The quasi-structural coefficients $B$ are related to the reduced-form coefficients $\Phi$ via
\be
[B_h]_{ij} = [\Phi_h]_{ij} + \sum_{l=1}^{i-1} A_{il} [\Phi_h]_{lj}.
\label{eq:app.largeVAR.Phi.to.A}
\ee
Taking expectations and using $\mathbb{E}[A_{ij}] = 0$ gives $\mathbb{E}[[B_h]_{ij}] = \mathbb{E}[[\Phi_h]_{ij}]$, hence $\underline{B}_{\cdot i} = \underline{\phi}_i$. The variance of a generic element 
$[B_h]_{ij}$ is
\begin{eqnarray*}
	\mathbb{V}\big[ [B_h]_{ij} \big]
	&=& \mathbb{V}\big( [\Phi_h]_{ij} \big)
	+ \sum_{l=1}^{i-1} \mathbb{V}(A_{il}) \mathbb{V}\big( [\Phi_h]_{lj} \big)
	+ \sum_{l=1}^{i-1} \mathbb{V}(A_{il}) \big( \mathbb{E}([\Phi_h]_{lj}) \big)^2.
\end{eqnarray*}

The diagonal of the $k \times k$ matrix $\underline{V}_i^B$ is arranged conformably with
$\tilde{Z}_t = [W_{t-1}', \ldots, W_{t-p}', 1]'$. We use the index function
\[
f(j,h) = \begin{cases}
	(h-1)n + j, & h = 1, \ldots, p, \quad j = 1, \ldots, n, \\
	np+1,       & h = 0,
\end{cases}
\]
so that $h=0$ refers to the intercept throughout, consistent with
$\Phi = [\Phi_1, \ldots, \Phi_p, \Phi_0]'$; for $h=0$ the index $j$ is immaterial, since
$[\Phi_0]_{ij} \equiv [\Phi_0]_i$. Together with \eqref{eq:app.largeVAR.prior.A} and
\eqref{eq:app.largeVAR.prior.phi}, this gives
\[
\mathbb{V}\big[ [B_h]_{ij} \big] =
D_i [\underline{V}_i^\phi]_{f(j,h)}
+ \sum_{l=1}^{i-1} \frac{D_i}{\underline{s}_l^2} \!\left( D_l [\underline{V}_l^\phi]_{f(j,h)} + [\underline{\phi}_l]_{f(j,h)}^2 \right).
\]
Replacing $D_l$ by its prior scale $\underline{s}_l^2$, as in \citet{Chan2022}, ensures that $\underline{V}_i^B$ does not depend on the unknown $D_l$, $l<i$, and simplifies posterior calculations. Using $\mathbb{V}\big[[B_h]_{ij}\big] = D_i [\underline{V}_i^B]_{f(j,h)}$ yields
\be
[\underline{V}_i^B]_{f(j,h)} = [\underline{V}_i^\phi]_{f(j,h)} + \sum_{l=1}^{i-1} \!\left( [\underline{V}_l^\phi]_{f(j,h)} + \frac{1}{\underline{s}_l^2} [\underline{\phi}_l]_{f(j,h)}^2 \right).
\label{eq:app.largeVAR.prior.B.variance}
\ee

Using the $f(j,h)$ notation, we can also describe the prior mean $\underline{\phi}_i$ concisely: the elements of $\underline{\phi}_i$ are equal to zero, except for  $ [\underline{\phi}_i]_{f(i,1)} = 1$.

\noindent {\bf Summary.} The overall prior is given by \eqref{eq:app.largeVAR.prior}; the prior for $D_i$ by 
\eqref{eq:app.largeVAR.prior.D}; the prior for $\beta_i$ is constructed by combining \eqref{eq:app.largeVAR.prior.A} and \eqref{eq:app.largeVAR.prior.B}. The hyperparameters are summarized in Table~\ref{tab:largeVAR.hyperparas}.

\noindent {\bf Prior Scales.} We elicit $\underline{s}_i^2$ series by series from a univariate AR(1) with intercept, estimated by OLS on the estimation sample: $\underline{s}_i^2$ is its residual variance, i.e., the sum of squared residuals divided by the number of transitions. For the aggregates $Y_t$, and for $\hat{\alpha}_t$ under FI and MA-FI sampling, the AR(1) is fitted to the quarterly series. Under Q4 and MA-Q4 sampling, $\hat{\alpha}_t$ is observed only in the fourth quarter and the first three quarters are padded (see Section~\ref{subsec:fVAR.MF}); a variance computed from the padded quarterly path would understate the variability of the factors. For these series we fit the AR(1) to the annual observations, which yields $(\rho_a, s_a^2)$, and convert it to the quarterly frequency. A quarterly AR(1) with coefficient $\rho_q$ and innovation variance $s_q^2$ implies, at four-quarter sampling, an AR(1) with coefficient $\rho_q^4$ and innovation variance $s_q^2 (1-\rho_q^8)/(1-\rho_q^2)$. We therefore set $\rho_q = \rho_a^{1/4}$ and
\[
\underline{s}_i^2 = s_a^2 \, \frac{1-\rho_q^2}{1-\rho_q^8}.
\]
If $\rho_a \le 0$ we set $\underline{s}_i^2 = s_a^2$, and if $\rho_a \ge 1$ we use the limit $s_a^2/4$.

\begin{table}[t!]
	\caption{Hyperparameters for VAR Prior}
	\label{tab:largeVAR.hyperparas}
	\begin{center}
		\begin{tabular}{ll} \hline \hline
			Parameter & Description \\ \hline
			$\underline{\nu} = n+2$ & Degrees of freedom for $IW$ prior on $\Sigma$ \\
			$\underline{s}_i^2$ & Diagonal element of $IW$ scale matrix; \\ & residual variance of a univariate AR(1) for $W_{\cdot i}$ \\
			$\lambda_1$ & Overall precision of prior \\
			$\lambda_2$ & Relative precision for $\alpha$ to $Y$ transmission \\
			$\lambda_3 = 1$ & Relative precision for $Y$ to $\alpha$ transmission \\
			$\lambda_4 = 2$ & Decay rate for prior variance on lags \\
			$\lambda_5 = 0.001$ & Precision of the intercept prior \\ 
			$\lambda_* = e^{1.5}$ & Weight on co-persistence dummy observations \\
	 \hline
		\end{tabular}
	\end{center}
\end{table}

\noindent {\bf Adding Dummy Observations.} We refine the prior distribution using dummy observations that incorporate additional {\em a priori} information that we will specify below. The dummy observations are organized in the matrices $W^*$ and $Z^*$, which have $T_*$ rows, and interpreted through the lens of the likelihood function
\be
  p(W^* | \beta, D) = \prod_{i=1}^n  (2\pi D_i)^{-T_*/2} \exp\!\left\{ -\frac{1}{2 D_i} (W_{\cdot i}^* - Z^*_i \beta_i)'(W_{\cdot i}^* - Z^*_i \beta_i) \right\}.
\ee
The overall prior distribution $p^*(\cdot)$ is then proportional to
\be
p^*(\beta, D|W^*) \propto p(W^* | \beta, D) \prod_{i=1}^n p(\beta_i|D_i) p(D_i).
\ee 

The dummy observations are constructed for the matrix form  (\ref{eq:app.fVAR.ST.matrixform}) of the state-transition equation (\ref{eq:app.fVAR.ST}). We include the so-called co-persistence dummy observations, which reflect the belief that when data on all $W_t$s are stable at some pre-specified levels, they will tend to persist at those levels. Using the partitioning of $W_t$ into $Y_t$ and $\alpha_t$, let, in this example for $p=2$,
\be
\left[ \begin{array}{cc} \lambda_* \underline{Y}' & \lambda_* \underline{\hat{\alpha}}'
\end{array} \right]
= \left[ \begin{array}{ccccc} \lambda_* \underline{Y}' & \lambda_* \underline{\hat\alpha}' & \lambda_* \underline{Y}' & \lambda_* \underline{\hat \alpha}' & \lambda_*
\end{array} \right] \Phi + U^*.
\ee
We set $\underline{Y}$ and $\underline{\hat \alpha}$ equal to the sample means of the available observations; under Q4 and MA-Q4 sampling, the mean of $\hat\alpha_t$ is taken over the fourth-quarter observations. $\lambda_*$ is an additional hyperparameter.

\subsection{Posterior Sampling and Marginal Data Density}
\label{subapp:fVAR.posterior}

The model and prior are constructed so that coefficients can be estimated equation by equation:
\be
p(W, \beta, D) = \left( \prod_{i=1}^n  (2\pi D_i)^{-T/2} \exp\!\left\{ -\frac{1}{2 D_i} (W_{\cdot i} - Z_i \beta_i)'(W_{\cdot i} - Z_i \beta_i) \right\}  \right) p^*(\beta, D |W^*).
\ee
Because the prior is conjugate, the posterior remains in the NIG family:
\be
\beta_i | (D_i, W_{\cdot i}, W_{\cdot i}^*) \sim {\cal N}\big( \bar{\beta}_i, D_i \bar{V}_i^\beta \big), \quad
D_i \,|\, (W_{\cdot i}, W_{\cdot i}^*) \sim IG\big( \bar{\nu}_i, \bar{S}_i \big).
\ee
Working with precision matrices is more efficient. Define $\underline{P}_i^\beta = (\underline{V}_i^\beta)^{-1}$ and $\bar{P}_i^\beta = (\bar{V}_i^\beta)^{-1}$. The posterior parameters satisfy
\begin{eqnarray*}
	\bar{P}_i^\beta &=& \underline{P}_i^\beta + Z_i^{*'} Z^*_i + Z_i' Z_i, \\
	\bar{\beta}_i &=& (\bar{P}_i^\beta)^{-1} \big( \underline{P}_i^\beta \underline{\beta}_i + Z_i^{*'} W_{\cdot i}^* + Z_i' W_{\cdot i} \big), \\
	\bar{\nu}_i &=& \underline{\nu}_i + T_*/2 + T/2, \\
	\bar{S}_i &=& \underline{S}_i + \tfrac{1}{2}\!\left( W_{\cdot i}^{*'} W_{\cdot i}^* + W_{\cdot i}' W_{\cdot i} + \underline{\beta}_i' \underline{P}_i^\beta \underline{\beta}_i - \bar{\beta}_i' \bar{P}_i^\beta \bar{\beta}_i \right).
\end{eqnarray*}

In the presence of dummy observations, the MDD can be defined as
\be
\ln p(W) = \ln p(W^*,W) - \ln p(W^*).
\label{eq:pW}
\ee 
Under FI and MA-FI sampling we have
	\begin{eqnarray}
		\ln p(W^*, W) &=& -\frac{(T+T_*)n}{2} \ln(2\pi) + \sum_{i=1}^n \bigg[ \tfrac{1}{2} \big( \ln | \underline{P}_i^\beta | - \ln | \bar{P}_i^\beta | \big)
		\label{eq:app.mdd.analytical} \\
		&& \;+\; \underline{\nu}_i \ln \underline{S}_i - \bar{\nu}_i \ln \bar{S}_i - \ln \Gamma(\underline{\nu}_i) + \ln \Gamma(\bar{\nu}_i) \bigg]. \nonumber
	\end{eqnarray}
To express $\ln p(W^*)$ define 
\begin{eqnarray*}
\underline{P}_i^{\beta *} &=& \underline{P}_i^\beta + Z_i^{*'} Z^*_i, \\
\underline{\beta}_i^* &=& (\underline{P}_i^{\beta*})^{-1} \big( \underline{P}_i^\beta \underline{\beta}_i + Z_i^{*'} W_{\cdot i}^* \big), \\
\underline{\nu}_i^* &=& \underline{\nu}_i + T_*/2 , \\
\underline{S}_i^* &=& \underline{S}_i + \tfrac{1}{2}\!\left( W_{\cdot i}^{*'} W_{\cdot i}^*  + \underline{\beta}_i' \underline{P}_i^\beta \underline{\beta}_i - \underline{\beta}_i^{*'} \underline{P}_i^{\beta*} \underline{\beta}_i^* \right),
\end{eqnarray*}
and let
\begin{eqnarray}
\ln p(W^*) &=& -\frac{T_* n}{2} \ln(2\pi) + \sum_{i=1}^n \bigg[ \tfrac{1}{2} \big( \ln | \underline{P}_i^\beta | - \ln | \underline{P}_i^{\beta*} | \big)
\\
&& \;+\; \underline{\nu}_i \ln \underline{S}_i - \underline{\nu}_i^* \ln \underline{S}_i^* - \ln \Gamma(\underline{\nu}_i) + \ln \Gamma(\underline{\nu}^*_i) \bigg]. \nonumber
\end{eqnarray}
Note that $\ln p(W^*)$ is also needed for the MDD under Q4 and MA-Q4 sampling; see below.

\section{Extension to Mixed-Frequency (Q4) Sampling}
\label{app:MF}
	
Estimation under Q4 sampling requires the Kalman filter and a simulation smoother to impute missing quarterly observations. The starting point is the linear Gaussian state-space model defined by the measurement equation \eqref{eq:fVAR.ME.lin} and the state-transition equation \eqref{eq:fVAR.ST.compact}, generalized to allow for $p$ lags in the state-transition equation. The treatment follows \citet{Carter1994}, \citet{DurbinKoopman2012}, and \citet{SchorfheideSong2015}; the recursions adapt the standard formulas to the companion-form representation that is convenient for the multi-lag case. Throughout we work in deviation form, ignoring the deterministic components $Y_*$ and $\alpha_*$, and use $V_t$ for the measurement-error covariance of $\hat{\alpha}_t$. In the notation of Section~\ref{subsec:fVAR.MF}, $V_t = N^{-1} \kappa_t \hat{V}_t$, so that setting $\kappa_t = \kappa_{\text{nobs}}$ large corresponds to a large $V_t$ in the recursions below, which makes the period's likelihood contribution uninformative. We begin with the companion-form representation of the state-transition equation in Section~\ref{subapp:MF.companion}. The forward filtering and simulation smoothing steps are presented in Sections~\ref{subapp:MF.filter} and~\ref{subapp:MF.smoother}. Finally, we show how to approximate the MDD in Section~\ref{subapp:MF.mdd.Q4.sampling}.

\subsection{Companion Form}
\label{subapp:MF.companion}

To derive the updating equations for the filter and the simulation smoother we express the state-transition equation in companion form. We illustrate the notation for $p=2$ without intercept; the generalization is straightforward. Define
\be
\mathbf{W}_t' = \big[ Y_t', \, Y_{t-1}', \, \alpha_t', \, \alpha_{t-1}' \big]
\ee
and partition $\mathbf{W}_t'$ into
\[
\mathbf{W}_t' = [{\cal Z}_t', s_t'], \quad 
{\cal Z}_t = [Y_t', Y_{t-1}']', \quad 
s_t = [\alpha_t', \alpha_{t-1}']'.
\]
The companion-form law of motion for $\mathbf{W}_t$ can be written as
\be
\left[ \begin{array}{c} Y_t \\ Y_{t-1} \\ \alpha_t \\ \alpha_{t-1} \end{array} \right]
= \left[ \begin{array}{cccc} 
	\Phi_{1,yy} & \Phi_{2,yy} & \Phi_{1,y\alpha} & \Phi_{2,y\alpha} \\
	I_y & 0 & 0 & 0 \\
	\Phi_{1,\alpha y} & \Phi_{2,\alpha y} & \Phi_{1,\alpha\alpha} & \Phi_{2,\alpha\alpha} \\
	0 & 0 & I_\alpha & 0
\end{array} \right]
\left[ \begin{array}{c} Y_{t-1} \\ Y_{t-2} \\ \alpha_{t-1} \\ \alpha_{t-2} \end{array} \right]
+ \left[ \begin{array}{cc} I_y & 0 \\ 0 & 0 \\ 0 & I_\alpha \\ 0 & 0 \end{array} \right]
\left[ \begin{array}{c} u_{y,t} \\ u_{\alpha,t} \end{array} \right],
\label{eq:app.KF.companion}
\ee
or, more compactly,
\be
\mathbf{W}_t = F \mathbf{W}_{t-1} + M u_t.
\label{eq:app.KF.companion.compact}
\ee

We further partition the selection matrix $M$ into $M = [M_y \; M_\alpha]$, so that
\[
M_y' \mathbf{W}_t = Y_t, \quad M_\alpha' \mathbf{W}_t = \alpha_t.
\]
In some places we extract the subvectors ${\cal Z}_t$ and $s_t$ from $\mathbf{W}_t$ via the selection matrices
\[
\Xi_z' = [I_z \; 0], \quad {\cal Z}_t = \Xi_z' \mathbf{W}_t, \quad
\Xi_s' = [0 \; I_s], \quad s_t = \Xi_s' \mathbf{W}_t.
\]

For the forward iterations of the Kalman filter it is useful to separate $s_t$ and ${\cal Z}_t$. Define
\[
F_{ss} = \Xi_s' F \Xi_s = \left[ \begin{array}{cc} \Phi_{1,\alpha\alpha} & \Phi_{2,\alpha\alpha} \\ I_\alpha & 0 \end{array} \right], \quad
F_{sz} = \Xi_s' F \Xi_z = \left[ \begin{array}{cc} \Phi_{1,\alpha y} & \Phi_{2,\alpha y} \\ 0 & 0 \end{array} \right],
\]
and
\[
M_{s\alpha} = \Xi_s' M_\alpha = \left[ \begin{array}{c} I_\alpha \\ 0 \end{array} \right], \quad
\Phi_{yz} = [\Phi_{1,yy} \; \Phi_{2,yy}], \quad
\Phi_{ys} = [\Phi_{1,y\alpha} \; \Phi_{2,y\alpha}].
\]
Using this notation, the measurement equation reads
\be
\hat{\alpha}_t = M_{s\alpha}' s_t + \eta_t, \quad \eta_t \sim {\cal N}(0, V_t).
\label{eq:app.KF.ME}
\ee

\subsection{Forward Filtering}
\label{subapp:MF.filter}

The forward filtering iterations are obtained from a modified Kalman filter that recognizes that $Y_t$ is directly observable, so that only $s_t$ is a latent state variable.

\noindent {\bf Recursive Assumption.} We start from the assumption that
\be
s_{t-1} | (Y_{-p+1:t-1}, \hat{\alpha}_{-p+1:t-1}) \sim {\cal N}\big( s_{t-1|t-1}, P_{t-1|t-1}(ss) \big).
\label{eq:app.KF.recursive}
\ee
We use the notation $P_{t-1|t-1}(ss)$ to indicate that one can define a larger matrix, conforming with $\mathbf{W}_t$, partitioned as
\[
P_{t-1|t-1} = \left[ \begin{array}{cc}
	P_{t-1|t-1}(zz) & P_{t-1|t-1}(zs) \\
	P_{t-1|t-1}(sz) & P_{t-1|t-1}(ss)
\end{array} \right],
\]
with the understanding that
\[
P_{t-1|t-1}(zz) = 0, \quad P_{t-1|t-1}(zs) = 0, \quad P_{t-1|t-1}(sz) = 0.
\]

\noindent {\bf Initialization.} As in a regular VAR analysis, we condition the likelihood function on observations to initialize the lags associated with the determination of $({\cal Z}_1, s_1)$. The initial lags of $Y_t$ are directly observed under a suitable definition of the sample period, so ${\cal Z}_0$ is known. To initialize the latent state we set
\[
s_{0|0} = \left[ \begin{array}{c} \hat{\alpha}_0 \\ \vdots \\ \hat{\alpha}_{-p+1} \end{array} \right], \quad
P_{0|0}(ss) = \mbox{diag}\big[ V_0, \ldots, V_{-p+1} \big].
\]
That is,
\[
s_0 \, | \, (Y_{-p+1:0}, \hat{\alpha}_{-p+1:0}) \sim {\cal N}\big( s_{0|0}, P_{0|0}(ss) \big).
\]
For the smoother below it will be important to account properly for the initialization, because draws of $s_0 = \alpha_{-p+1:0}$ are needed to set up the Gibbs sampler.

\noindent {\bf Forecasting.} We forecast $(Y_t, s_t)$ jointly using \eqref{eq:app.KF.companion}. Let
\be
\left[ \begin{array}{c} Y_t \\ s_t \end{array} \right] \bigg| (Y_{-p+1:t-1}, \hat{\alpha}_{-p+1:t-1})
\sim {\cal N}\!\left( 
\left[ \begin{array}{c} Y_{t|t-1} \\ s_{t|t-1} \end{array} \right], \;
\left[ \begin{array}{cc} P_{t|t-1}(yy) & P_{t|t-1}(ys) \\ P_{t|t-1}(sy) & P_{t|t-1}(ss) \end{array} \right]
\right),
\ee
where
\begin{eqnarray*}
	Y_{t|t-1} &=& \Phi_{yz} {\cal Z}_{t-1} + \Phi_{ys} s_{t-1|t-1}, \\
	s_{t|t-1} &=& F_{sz} {\cal Z}_{t-1} + F_{ss} s_{t-1|t-1}, \\
	P_{t|t-1}(yy) &=& \Phi_{ys} P_{t-1|t-1}(ss) \Phi_{ys}' + \Sigma_{yy}, \\
	P_{t|t-1}(sy) &=& F_{ss} P_{t-1|t-1}(ss) \Phi_{ys}' + M_{s\alpha} \Sigma_{\alpha y}, \\
	P_{t|t-1}(ss) &=& F_{ss} P_{t-1|t-1}(ss) F_{ss}' + M_{s\alpha} \Sigma_{\alpha\alpha} M_{s\alpha}'.
\end{eqnarray*}

We factorize the joint distribution of $(Y_t, s_t)$ into a marginal distribution of $Y_t$ and a conditional distribution of $s_t | Y_t$:
\begin{eqnarray}
	Y_t \, | \, (Y_{-p+1:t-1}, \hat{\alpha}_{-p+1:t-1}) 
	&\sim& {\cal N}\big( Y_{t|t-1}, P_{t|t-1}(yy) \big), \\
	s_t \, | \, (Y_t, Y_{-p+1:t-1}, \hat{\alpha}_{-p+1:t-1})
	&\sim& {\cal N}\big( s_{t|y,t-1}, P_{t|y,t-1}(ss) \big), \nonumber
\end{eqnarray}
where
\begin{eqnarray*}
	s_{t|y,t-1} &=& s_{t|t-1} + P_{t|t-1}(sy) [P_{t|t-1}(yy)]^{-1} (Y_t - Y_{t|t-1}), \\
	P_{t|y,t-1}(ss) &=& P_{t|t-1}(ss) - P_{t|t-1}(sy) [P_{t|t-1}(yy)]^{-1} P_{t|t-1}(ys).
\end{eqnarray*}

The distribution of $\hat{\alpha}_t$ conditional on $Y_t$ and $t-1$ information is
\be
\hat{\alpha}_t \, | \, (Y_t, Y_{-p+1:t-1}, \hat{\alpha}_{-p+1:t-1}) \sim {\cal N}\big( \hat{\alpha}_{t|y,t-1}, \Omega_{t|y,t-1} \big),
\ee
where
\begin{eqnarray*}
	\hat{\alpha}_{t|y,t-1} &=& M_{s\alpha}' s_{t|y,t-1}, \\
	\Omega_{t|y,t-1} &=& M_{s\alpha}' P_{t|y,t-1}(ss) M_{s\alpha} + V_t.
\end{eqnarray*}

\noindent {\bf Updating.} The updating step is performed conditional on $Y_t$. Generically,
\begin{eqnarray}
	\lefteqn{ p(s_t | \hat{\alpha}_t, Y_t, Y_{-p+1:t-1}, \hat{\alpha}_{-p+1:t-1}) } \\
	&\propto& p(\hat{\alpha}_t | s_t, Y_t, Y_{-p+1:t-1}, \hat{\alpha}_{-p+1:t-1}) \, p(s_t | Y_t, Y_{-p+1:t-1}, \hat{\alpha}_{-p+1:t-1}). \nonumber
\end{eqnarray}
Substituting the means and variances conditional on $Y_t$ into the standard updating formulas yields
\begin{eqnarray}
	s_{t|t} &=& s_{t|y,t-1} + P_{t|y,t-1}(ss) M_{s\alpha} \Omega_{t|y,t-1}^{-1} \big( \hat{\alpha}_t - \hat{\alpha}_{t|y,t-1} \big), 
	\label{eq:app.KF.update} \\
	P_{t|t}(ss) &=& P_{t|y,t-1}(ss) - P_{t|y,t-1}(ss) M_{s\alpha} \Omega_{t|y,t-1}^{-1} M_{s\alpha}' P_{t|y,t-1}(ss). \nonumber
\end{eqnarray}
		
\noindent {\bf Missing Observations in the Mixed-Frequency Setting.} One way of treating missing cross-sectional observations formally is to set $V_t$ very large in periods $t \notin {\cal T}_{\text{obs}}$; see \citet{GiannoneReichlinSmall2008}. In the notation of Section~\ref{subsec:fVAR.MF} this amounts to setting $\kappa_t = \kappa_{\text{nobs}}$ with $\kappa_{\text{nobs}}$ sufficiently large. Under this convention, the missing observations do not contribute meaningfully to the likelihood function and, in the updating step, large $\Omega_{t|y,t-1}$ leads to the simplification
\begin{eqnarray}
	s_{t|t} &=& s_{t|y,t-1}, 
	\label{eq:app.KF.update.missing} \\
	P_{t|t}(ss) &=& P_{t|y,t-1}(ss). \nonumber
\end{eqnarray}
The state forecasts are no longer updated in those periods because no observations are available to inform the update.

\subsection{Simulation Smoothing}
\label{subapp:MF.smoother}

The goal is to generate draws from the distribution of $\alpha_{-p+1:T}$ given $(Y_{-p+1:T}, \hat{\alpha}_{-p+1:T})$. The filter delivers in its final step the distribution $s_T | (Y_{-p+1:T}, \hat{\alpha}_{-p+1:T})$. Because of the companion form, a draw $s_T^l$ determines $\alpha_T^l, \ldots, \alpha_{T-p+1}^l$, so the distribution $s_{T-1} | (s_T, Y_{-p+1:T}, \hat{\alpha}_{-p+1:T})$ is degenerate. We therefore draw blocks as follows:
\[
s_T, \quad s_{T-p} | s_T, \quad s_{T-2p} | (s_{T-p}, s_T), \quad s_{T-3p} | (s_{T-2p}, s_{T-p}, s_T), \ldots
\]
Because $s_{T-jp} = [\alpha_{T-jp}', \ldots, \alpha_{T-(j+1)p+1}']'$, this approach generates the full sequence $\alpha_{-p+1:T}$. Special care is needed for $\alpha_{-p+1:0}$ and for the case in which $T$ is not a multiple of $p$.

\noindent {\bf Preliminaries.} Assuming that $T = bp$ where $b$ is the number of blocks, the simulation smoother relies on the factorization
\[
p(Y_{1:T}, \alpha_{1:T} \, | \, Y_{-p+1:0}, \alpha_{-p+1:0})
= \prod_{j=1}^b p(Y_{(j-1)p+1:jp}, \alpha_{(j-1)p+1:jp} \, | \, Y_{-p+1:(j-1)p}, \alpha_{-p+1:(j-1)p}),
\]
where, by the VAR($p$) structure of the state transition,
\begin{eqnarray*}
	\lefteqn{ p(Y_{(j-1)p+1:jp}, \alpha_{(j-1)p+1:jp} \, | \, Y_{-p+1:(j-1)p}, \alpha_{-p+1:(j-1)p}) } \\
	&=& p(Y_{(j-1)p+1:jp}, \alpha_{(j-1)p+1:jp} \, | \, Y_{(j-2)p+1:(j-1)p}, \alpha_{(j-2)p+1:(j-1)p}).
\end{eqnarray*}
The conditional distribution on the right-hand side is obtained by iterating the companion form \eqref{eq:app.KF.companion.compact} forward $p$ periods:
\[
\mathbf{W}_{t+p} = F^p \mathbf{W}_t + \sum_{h=0}^{p-1} F^h M u_{t+p-h}.
\]
Therefore
\be
\mathbf{W}_{t+p} \, | \, \mathbf{W}_t \sim {\cal N}\!\left( F^p \mathbf{W}_t, \, \sum_{h=0}^{p-1} F^h M \Sigma M' (F^h)' \right).
\label{eq:app.KF.wtp}
\ee
Setting $t = (j-1)p$ delivers the building block of the smoother, with $\mathbf{W}_{(j-1)p}$ collecting the relevant lagged values of $Y$ and $\alpha$.

\noindent {\bf Generic Smoother.} We modify the generic derivation of the smoother to account for the joint conditioning set $(Y_{-p+1:T}, \hat{\alpha}_{-p+1:T})$ and the block structure. Maintaining $T = bp$ and $t = (j-1)p$, consider the factorization
\begin{eqnarray*}
	\lefteqn{ p(\alpha_{t-p+1:t}, \alpha_{t+1:T}, Y_{-p+1:T}, \hat{\alpha}_{-p+1:T}) } \\
	&=& \int p(\alpha_{-p+1:T}, Y_{-p+1:T}, \hat{\alpha}_{-p+1:T}) \, d \alpha_{-p+1:t-p} \\
	&=& \int p(\alpha_{-p+1:t}, Y_{-p+1:t}, \hat{\alpha}_{-p+1:t}) \\
	&& \times \left( \prod_{\tau=t+1}^T p(Y_\tau | Y_{\tau-p:\tau-1}, \alpha_{\tau-p:\tau-1}) p(\alpha_\tau | Y_\tau, Y_{\tau-p:\tau-1}, \alpha_{\tau-p:\tau-1}) p(\hat{\alpha}_\tau | \alpha_\tau) \right) d\alpha_{-p+1:t-p} \\
	&=& p(\alpha_{t-p+1:t}, Y_{-p+1:t}, \hat{\alpha}_{-p+1:t}) \\
	&& \times \prod_{\tau=t+1}^{t+p} p(Y_\tau | Y_{\tau-p:\tau-1}, \alpha_{\tau-p:\tau-1}) p(\alpha_\tau | Y_\tau, Y_{\tau-p:\tau-1}, \alpha_{\tau-p:\tau-1}) p(\hat{\alpha}_\tau | \alpha_\tau) \\
	&& \times \mbox{terms without } \alpha_{t-p+1:t}.
\end{eqnarray*}
It follows that
\begin{eqnarray}
	\lefteqn{ p(s_t | s_{t+p}, s_{t+2p}, \ldots, s_T, Y_{-p+1:T}, \hat{\alpha}_{-p+1:T}) } \\
	&=& p(\alpha_{t-p+1:t} | \alpha_{t+1:T}, Y_{-p+1:T}, \hat{\alpha}_{-p+1:T}) \nonumber \\
	&\propto& p(\alpha_{t-p+1:t}, \alpha_{t+1:T}, Y_{-p+1:T}, \hat{\alpha}_{-p+1:T}) \nonumber \\
	&\propto& p(\alpha_{t-p+1:t}, Y_{-p+1:t}, \hat{\alpha}_{-p+1:t}) \, p(Y_{t+1:t+p}, \alpha_{t+1:t+p} | Y_{t-p+1:t}, \alpha_{t-p+1:t}) \nonumber \\
	&=& p(s_t, Y_{-p+1:t}, \hat{\alpha}_{-p+1:t}) \, p({\cal Z}_{t+p}, s_{t+p} | {\cal Z}_t, s_t). \nonumber
\end{eqnarray}

The first proportionality follows from Bayes' theorem; the second from dropping
\[
p(Y_{t+p+1:T}, \alpha_{t+p+1:T} | Y_{t+1:t+p}, \alpha_{t+1:t+p}),
\]
which does not depend on $\alpha_{t-p+1:t}$. The last equality uses $s_t = [\alpha_t', \ldots, \alpha_{t-p+1}']'$ and ${\cal Z}_t = [Y_t', \ldots, Y_{t-p+1}']'$. Since 
\[
p(s_t, Y_{-p+1:t}, \hat{\alpha}_{-p+1:t}) = p(s_t | Y_{-p+1:t}, \hat{\alpha}_{-p+1:t}) \, p(Y_{-p+1:t}, \hat{\alpha}_{-p+1:t}),
\]
we obtain
\be
p(s_t | s_{t+p}, s_{t+2p}, \ldots, s_T, Y_{-p+1:T}, \hat{\alpha}_{-p+1:T})
\propto p(s_t | Y_{-p+1:t}, \hat{\alpha}_{-p+1:t}) \, p({\cal Z}_{t+p}, s_{t+p} | {\cal Z}_t, s_t).
\label{eq:app.KF.smoother.generic}
\ee

\noindent {\bf Smoothing Formulas for the Linear Gaussian Model.} From the forward filter,
\[
s_t \, | \, (Y_{-p+1:t}, \hat{\alpha}_{-p+1:t}) \sim {\cal N}\big( s_{t|t}, P_{t|t}(ss) \big).
\]
Iterating the companion form forward for $p$ periods, as in \eqref{eq:app.KF.wtp}, yields
\be
({\cal Z}_{t+p}, s_{t+p}) \, | \, ({\cal Z}_t, s_t) \sim {\cal N}\!\left( F^p \mathbf{W}_t, \, \sum_{h=0}^{p-1} F^h M \Sigma M' (F^h)' \right).
\ee
Let $\mathbf{W}_{t|t} = [{\cal Z}_t', s_{t|t}']'$ and define
\be
P_{t+p|t}(ww) = F^p \Xi_s P_{t|t}(ss) \Xi_s' (F^p)' + \sum_{h=0}^{p-1} F^h M \Sigma M' (F^h)'.
\ee
The joint distribution of $(s_t, \mathbf{W}_{t+p})$ is then
\be
\left[ \begin{array}{c} s_t \\ \mathbf{W}_{t+p} \end{array} \right] \bigg| \, (\cdot) 
\sim {\cal N}\!\left(
\left[ \begin{array}{c} s_{t|t} \\ F^p \mathbf{W}_{t|t} \end{array} \right], \;
\left[ \begin{array}{cc} P_{t|t}(ss) & P_{t|t}(ss) \Xi_s' (F^p)' \\ F^p \Xi_s P_{t|t}(ss) & P_{t+p|t}(ww) \end{array} \right]
\right).
\ee
We sample $s_t$ from
\be
s_t \sim {\cal N}\big( s_{t|t+p}, P_{t|t+p}(ss) \big),
\label{eq:app.KF.st.future}
\ee
where
\begin{eqnarray}
	s_{t|t+p} &=& s_{t|t} + P_{t|t}(ss) \Xi_s' (F^p)' P_{t+p|t}^{-1}(ww) \!\left( \left[ \begin{array}{c} {\cal Z}_{t+p} \\ s_{t+p} \end{array} \right] - F^p \mathbf{W}_{t|t} \right), \\
	P_{t|t+p}(ss) &=& P_{t|t}(ss) - P_{t|t}(ss) \Xi_s' (F^p)' P_{t+p|t}^{-1}(ww) F^p \Xi_s P_{t|t}(ss). \nonumber
\end{eqnarray}

\noindent {\bf $T$ Not a Multiple of $p$.} Suppose, by way of example, that $T = 10$ and $p = 3$. The formulas above generate
\begin{eqnarray*}
	&& p(s_{10} | Y_{-2:10}, \hat{\alpha}_{-2:10}), \quad
	p(s_7 | s_{10}, Y_{-2:10}, \hat{\alpha}_{-2:10}), \\
	&& p(s_4 | s_7, s_{10}, Y_{-2:10}, \hat{\alpha}_{-2:10}), \quad
	p(s_1 | s_4, s_7, s_{10}, Y_{-2:10}, \hat{\alpha}_{-2:10}).
\end{eqnarray*}
The last step delivers $p(\alpha_{-1:1} | \alpha_{2:10}, Y_{-2:10}, \hat{\alpha}_{-2:10})$, but we still lack $p(\alpha_{-2} | \alpha_{-1:10}, Y_{-2:10}, \hat{\alpha}_{-2:10})$. To generate the draws needed to initialize the state-transition equation, we take the following shortcut: (i) discard $\alpha_{-1:0}$, (ii) redraw $s_0$ from \eqref{eq:app.KF.st.future} by evaluating the formulas $s_{t|t+p}$ and $P_{t|t+p}(ss)$ at $t=0$.

\noindent {\bf Missing Observations in the Mixed-Frequency Setting.} No further adjustments are necessary: the measurement-error covariance $V_t$ does not appear in the smoothing formulas, so the
$\kappa_t = \kappa_{\text{nobs}}$ device of Section~\ref{subsec:fVAR.MF} affects only the forward filter via \eqref{eq:app.KF.update.missing}.

\subsection{MDD under Q4 Sampling and Aliasing Diagnostics}
\label{subapp:MF.mdd.Q4.sampling}

This subsection provides the details of the MDD approximation under Q4 sampling outlined in Section~\ref{subsec:fVAR.MF}. Following \cite{SchorfheideSong2015}, we use a modified harmonic mean estimator based on the draws of the latent states from the Gibbs sampler. Set $t = 4(a-1)+q$, where $q \in \{1,2,3,4\}$ and $a = 1, \ldots, T/4$ indexes the years. Denote by $\alpha_{a,1:3} = (\alpha_{4(a-1)+1}, \alpha_{4(a-1)+2}, \alpha_{4(a-1)+3})$ the latent quarterly states within year $a$, and by $\alpha^l_{a,1:3}$ their values in the $l$-th draw from the Gibbs sampler ($l = 1, \ldots, N_{\text{sim}}$). The proposed estimator is
\be
\hat{p}\big(Y_{1:T}, \{\hat{\alpha}_{4a}\}_{a=1}^{T/4},W^* \,\big| \, \lambda \big) 
= \left[ \frac{1}{N_{\text{sim}}} \sum_{l=1}^{N_{\text{sim}}} 
\frac{\prod_{a=1}^{T/4} f_{a,1:3}\big(\alpha^l_{a,1:3}\big)}
{p\big(Y_{1:T}, \{\alpha^l_{a,1:3}, \hat{\alpha}_{4a}\}_{a=1}^{T/4},W^* \,\big|\, \lambda\big)} 
\right]^{-1},
\label{eq:app.mdd.q4}
\ee
where the denominator is the analytical MDD evaluated at the completed data $W^l_t = [Y_t', \alpha^{l\prime}_t]'$ with $\alpha^l_t = \hat{\alpha}_t$ in quarter four and $\alpha^l_t$ drawn from the simulation smoother otherwise. To obtain a density for the actual data, we subtract the density associated with the dummy observations:
\be
\ln \hat{p}\big(Y_{1:T}, \{\hat{\alpha}_{4a}\}_{a=1}^{T/4} \,\big| \, \lambda \big) = \ln \hat{p}\big(Y_{1:T}, \{\hat{\alpha}_{4a}\}_{a=1}^{T/4},W^* \,\big| \, \lambda \big) - \ln p(W^* | \lambda). \label{eq:lnphat.Y.hatalpha}
\ee 

The importance function $f_{a,1:3}(\cdot)$ is a trimmed multivariate normal whose mean and covariance match the empirical moments of the Gibbs draws:
\be
	\bar{\alpha}_{a,1:3} = \frac{1}{N_{\text{sim}}} \sum_{l=1}^{N_{\text{sim}}} \alpha^l_{a,1:3}, \quad
	V_{\alpha,a,1:3} = \frac{1}{N_{\text{sim}}} \sum_{l=1}^{N_{\text{sim}}} 
	\big(\alpha^l_{a,1:3} - \bar{\alpha}_{a,1:3}\big) \big(\alpha^l_{a,1:3} - \bar{\alpha}_{a,1:3}\big)'.
\ee
Letting $d = 3 K$ denote the dimension of $\alpha_{a,1:3}$, we set
\begin{eqnarray}
	f_{a,1:3}\big(\alpha_{a,1:3}\big)
	&=& \tau^{-1} (2\pi)^{-d/2} |V_{\alpha,a,1:3}|^{-1/2} \exp\!\left[-\tfrac{1}{2}\big(\alpha_{a,1:3} - \bar{\alpha}_{a,1:3}\big)' V^{-1}_{\alpha,a,1:3} \big(\alpha_{a,1:3} - \bar{\alpha}_{a,1:3}\big)\right] \nonumber \\
	&& \times \mathbb{I}\!\left\{\big(\alpha_{a,1:3} - \bar{\alpha}_{a,1:3}\big)' V^{-1}_{\alpha,a,1:3} \big(\alpha_{a,1:3} - \bar{\alpha}_{a,1:3}\big) \leq F_{\chi^2_d}^{-1}(\tau)\right\}, \label{eq:Geweke.tau}
	\end{eqnarray}
where $\tau \in (0,1)$ is a trimming quantile and $F_{\chi^2_d}^{-1}$ is the inverse cumulative distribution function of the $\chi^2$ distribution with $d$ degrees of freedom. Trimming ensures finite variance of the importance-sampling weights.

If $\kappa_{\text{nobs}} < \infty$, then the term $p\big(Y_{1:T}, \cdot | \cdot \big)$ in (\ref{eq:app.mdd.q4}) needs to be replaced by 
\[
   p\big(Y_{1:T}, \cdot | \cdot \big) \mapsto
   p\big(Y_{1:T}, \cdot | \cdot \big) c(\kappa_{1:T}) \exp \left\{ -\frac{1}{2} \sum_{t=1}^T \mathbb{I}\{t \notin {\cal T}_{\text{obs}}\} (\hat{\alpha}_t - \alpha_t^l)' \big(\kappa_t \hat{V}_t/N \big)^{-1} (\hat{\alpha}_t - \alpha_t^l) \right\},
\]
where the constant $c(\cdot)$ does not depend on the hyperparameter $\lambda$ and is given by $c(\kappa_{1:T}) = \prod_{t \notin {\cal T}_{\text{obs}}} (2 \pi)^{-K/2} | \kappa_t \hat{V}_t/N |^{-1/2}$. In the computation of the MDD surface we omit $c(\kappa_{1:T})$, which has the undesirable property that it goes to zero as $\kappa_{\text{nobs}} \longrightarrow \infty$. Without $c(\kappa_{1:T})$, the modification depends on $\kappa_{\text{nobs}}$ only through the exponential term, which is bounded by one and converges to one as $\kappa_{\text{nobs}} \longrightarrow \infty$. Thus, we are approximating the Q4-only MDD surface from below as the scale of the measurement-error variance for the unobserved quarters is increased. The estimates themselves need not be monotone in $\kappa_{\text{nobs}}$, since the accuracy of the importance-sampling estimator deteriorates as $\kappa_{\text{nobs}}$ grows.

In practice we evaluate \eqref{eq:app.mdd.q4} in logarithms via the log-sum-exp transformation:
\begin{eqnarray}
\ln \hat{p}\big(Y_{1:T}, \{\hat{\alpha}_{4a}\}_{a=1}^{T/4},W^* \,\big| \, \lambda \big)  &=& \ln N_{\text{sim}} - \mathrm{lse}\big(\ln v^1, \ldots, \ln v^{N_{\text{sim}}}\big), \\
\ln v^l &=& \ln \prod_a f_{a,1:3}\big(\alpha^l_{a,1:3}\big) - \ln p\big(W^l,W^* \,|\, \lambda\big), \nonumber 
\end{eqnarray}
where $\mathrm{lse}(x_1, \ldots, x_n) = \max_l x_l + \ln \sum_l \exp(x_l - \max_l x_l)$. Draws for which the indicator in $f_{a,1:3}$ is zero in any year $a$ are excluded from the sum, but count toward $N_{\text{sim}}$. Finally, using (\ref{eq:pW}) we obtain \eqref{eq:lnphat.Y.hatalpha}.

In our implementation we set $\tau = 0.99$ for the simulation and empirical analysis. The choice of $\tau$ close to one reflects the joint trimming over $T/4$ years: a stricter cutoff in each year would leave too few draws after intersecting the indicators across years. For the simulation we let $N_{\text{sim}} = 50{,}000$ draws after a burn-in of $5{,}000$ draws, with common random numbers across the hyperparameter grid. For the empirical analysis we increase the number of draws to $N_{\text{sim}} = 200{,}000$ draws after a burn-in of $20{,}000$ draws.  The grid search is computationally demanding, since it requires a separate Gibbs sampler for every cell, and was carried out on a high-performance computing cluster.

\noindent {\bf Companion-Matrix Diagnostics.}
The aliasing diagnostics in Figures~\ref{fig:simulation.ev}, \ref{fig:empirics.aliasing}, and~\ref{fig:empirics.aliasing.modulus} are computed as follows. For each posterior draw we form the companion matrix of \eqref{eq:app.fVAR.ST} (ignoring the intercept; recall that in Sections~\ref{subapp:MF.companion} to \ref{subapp:MF.smoother} we dropped the intercept to streamline the exposition) and assign each eigenvalue $\mu$ to the sets ${\cal A}_4$ and ${\cal A}_2$ of Section~\ref{subsec:oddsandends.aliasing} based on $P(\mu) = 2\pi / |\arg \mu|$. Real negative eigenvalues are assigned to ${\cal A}_2$ separately, because they sit at $|\arg \mu| = \pi$ exactly and would be missed by a test for complex pairs. The posterior distributions of $\varrho_2$ and $\varrho_4$ are based on every fiftieth draw.

\noindent {\bf MA-Imputed MDD.} The center panel of Figure~\ref{fig:empirics.MDD} shows, and the green triangles in Figure~\ref{fig:empirics.lambdahat} are based on, the complete-data MDD $p\big(Y_{1:T}, \{\bar{\alpha}_{a,1:3}, \hat{\alpha}_{4a}\}_{a=1}^{T/4}\,\big|\, \lambda\big)$, available in closed form, evaluated at the posterior means $\bar{\alpha}_{a,1:3}$ of the latent states defined above. The $\bar{\alpha}_{a,1:3}$ are recomputed from the Gibbs sampler output at every $\lambda$ on the grid, so the imputed data change with the hyperparameters.

\section{Back-of-the-Envelope Panel Estimation}
	
\label{app:boe}

We describe the prior distribution, marginal likelihood, and posterior sampler for the panel autoregression of 
Section~\ref{subsec:rec.boe}. Recall the unit-level model
\be
x_{it} = \gamma_i' Z_{1,it} + \delta' Z_{2,it} + \rho x_{i,t-1} + u_{it}, 
\quad u_{it} \sim {\cal N}(0, \sigma_i^2),
\label{eq:app.boe.AR}
\ee
with $Z_{1,it}$ collecting the $k_1 \times 1$ regressors with heterogeneous coefficients $\gamma_i$ and $Z_{2,it}$ the $k_2 \times 1$ regressors with homogeneous coefficient $\delta$. Defining the 
quasi-differenced outcome $\tilde{x}_{it} = x_{it} - \rho x_{i,t-1} - \delta' Z_{2,it}$, we have
\be
\tilde{x}_{it} = \gamma_i' Z_{1,it} + u_{it}.
\label{eq:app.boe.AR.qd}
\ee

\noindent {\bf Prior Distribution.} The cross-sectional heterogeneity in $(\gamma_i, \sigma_i^2)$ is described by a NIG distribution:
\begin{eqnarray}
\gamma_i \, | \, \big( \sigma_i^2, \xi, x_{i,t_0} \big)
& \sim & {\cal N}\big( \underline{\gamma}_i, \, \sigma_i^2 \underline{V}_\gamma \big), 
\label{eq:app.boe.prior.gamma} \\
\sigma_i^2 \, | \, \xi
& \sim & IG\big( \underline{\nu}/2, \underline{s}^2/2 \big).
\label{eq:app.boe.prior.sigma}
\end{eqnarray}
The prior mean $\underline{\gamma}_i$ and prior covariance $\underline{V}_\gamma$ depend on a vector of hyperparameters $\xi$, defined below, that are themselves estimated. We let
\[
\underline{\gamma}_i = \lambda_0 + \lambda_x x_{i, t_0},
\]
where $x_{i, t_0}$ is the unit's outcome in an initialization period $t_0$, and $\lambda_0$ and $\lambda_x$ are $k_1 \times 1$ vectors. The prior covariance is parameterized as
\[
\underline{V}_\gamma = \lambda_\eta \lambda_\eta' + V_\eta,
\]
with $\lambda_\eta$ a $k_1 \times 1$ vector and $V_\eta$ a $k_1 \times k_1$ diagonal matrix. The rank-one term $\lambda_\eta \lambda_\eta'$ introduces correlation across the elements of $\gamma_i$, which is necessary to reproduce the dispersion of the unit-specific intercepts and macro loadings observed in the data.

The level-1 hyperparameters
\[
\xi = \big( \lambda_0, \lambda_x, \lambda_\eta, \mathrm{diag}(V_\eta), \underline{\nu}, \underline{s}^2 \big),
\]
together with $\rho$ and $\delta$, are the parameters over which posterior inference is conducted. The hyperprior takes the form
\begin{eqnarray}
\lambda_{0,j} & \stackrel{iid}{\sim} & {\cal N}\!\left( 0, \, \frac{1}{\kappa_{\lambda_0} \hat{\sigma}_{Z_{1,j}}^2} \right), \quad j = 1, \ldots, k_1, 
\label{eq:app.boe.hyperprior} \\
\lambda_{x,j} & \stackrel{iid}{\sim} & {\cal N}\!\left( 0, \, \frac{1}{\kappa_{\lambda_x} \hat{\sigma}_{Z_{1,j}}^2} \right), \quad j = 1, \ldots, k_1, \nonumber \\
\lambda_{\eta,j} & \stackrel{iid}{\sim} & {\cal N}\!\left( 0, \, \frac{1}{\kappa_{\lambda_\eta} \hat{\sigma}_{Z_{1,j}}^2} \right), \quad j = 1, \ldots, k_1, \nonumber \\
V_{\eta,j} & \stackrel{iid}{\sim} & IG\big( \underline{\nu}_{V_\eta}/2, \underline{s}^2_{V_\eta}/2 \big), \quad j = 1, \ldots, k_1. \nonumber
\end{eqnarray}

The priors on the homogeneous parameters are
\be
\rho \sim {\cal B}\big( \underline{a}_\rho, \underline{b}_\rho \big), \quad
\delta_j \stackrel{iid}{\sim} {\cal N}\!\left( 0, \, \frac{1}{\kappa_\delta \hat{\sigma}_{Z_{2,j}}^2} \right), \quad j = 1, \ldots, k_2.
\label{eq:app.boe.prior.rho.delta}
\ee

The level-2 constants $\big( \kappa_{\lambda_0}, \kappa_{\lambda_x}, \kappa_{\lambda_\eta}, \kappa_\delta, \underline{\nu}_{V_\eta}, \underline{s}^2_{V_\eta}, \underline{a}_\rho, \underline{b}_\rho \big)$ are fixed by the researcher prior to estimation. The variances $\hat{\sigma}_{Z_{1,j}}^2$ and $\hat{\sigma}_{Z_{2,j}}^2$ are sample variances of the regressors.

\noindent {\bf Marginal Likelihood.} Conditional on $(\xi, \rho, \delta)$, the posterior of $(\gamma_i, \sigma_i^2)$ is available in closed form unit by unit. Combining \eqref{eq:app.boe.AR.qd} with the NIG prior in \eqref{eq:app.boe.prior.gamma}--\eqref{eq:app.boe.prior.sigma} yields
\begin{eqnarray}
p\big( \gamma_i \, | \, \sigma_i^2, \rho, \delta, \xi, x_{i,1:T} \big) 
&=& p_{\cal N}\big( \gamma_i \, | \, \bar{\gamma}_i, \sigma_i^2 \bar{V}_{\gamma,i} \big), \\
p\big( \sigma_i^2 \, | \, \rho, \delta, \xi, x_{i,1:T} \big) 
&=& p_{IG}\big( \sigma_i^2 \, | \, \bar{\nu}_i/2, \bar{s}_i^2/2 \big), \nonumber
\end{eqnarray}
with the standard NIG updating formulas
\begin{eqnarray}
\bar{V}_{\gamma,i} 
&=& \!\left( \underline{V}_\gamma^{-1} + \sum_{t=1}^T Z_{1,it} Z_{1,it}' \right)^{\!-1}, 
\label{eq:app.boe.posterior.formulas} \\
\bar{\gamma}_i 
&=& \bar{V}_{\gamma,i} \!\left( \underline{V}_\gamma^{-1} \underline{\gamma}_i + \sum_{t=1}^T Z_{1,it} \tilde{x}_{it} \right), \nonumber \\
\bar{\nu}_i 
&=& \underline{\nu} + T, \nonumber \\
\bar{s}_i^2 
&=& \underline{s}^2 + \sum_{t=1}^T \tilde{x}_{it}^2 + \underline{\gamma}_i' \underline{V}_\gamma^{-1} \underline{\gamma}_i - \bar{\gamma}_i' \bar{V}_{\gamma,i}^{-1} \bar{\gamma}_i. \nonumber
\end{eqnarray}
Inference for $(\xi, \rho, \delta)$ is based on the marginal likelihood obtained by integrating out $(\gamma_i, \sigma_i^2)$:
\begin{eqnarray}
\lefteqn{ p\big( \{ x_{i,1:T} \}_{i=1}^N \, \big| \, \xi, \rho, \delta \big) } \\
&=& \prod_{i=1}^N (2\pi)^{-T/2} \, 
\frac{ 2^{\bar{\nu}_i/2} \, \Gamma(\bar{\nu}_i/2) \, |\underline{s}^2|^{\underline{\nu}/2} \, |\underline{V}_\gamma|^{-1/2} }{ 2^{\underline{\nu}/2} \, \Gamma(\underline{\nu}/2) \, |\bar{s}_i^2|^{\bar{\nu}_i/2} \, |\bar{V}_{\gamma,i}|^{-1/2} }, \nonumber 
\end{eqnarray}
where $(\bar{V}_{\gamma,i}, \bar{s}_i^2, \bar{\nu}_i)$ are given in \eqref{eq:app.boe.posterior.formulas}.

\noindent {\bf Sequential Monte Carlo Sampler.} Let $\theta = (\xi, \rho, \delta)$. We sample from the posterior $p(\theta \, | \, \{ x_{i,1:T} \}_{i=1}^N)$ using the sequential Monte Carlo algorithm of \citet{HerbstSchorfheide2016}, targeting the marginal likelihood above multiplied by the priors in \eqref{eq:app.boe.hyperprior}--\eqref{eq:app.boe.prior.rho.delta}.

\section{Data Appendix}
\label{app:data}

\subsection{Micro Earnings Data }
\label{subapp:data.micro}

We use the Regional File of the SIAB (SIAB-R), based on a 2\% random sample of the population of Integrated Employment Biographies (IEB) of the Institute for Employment Research (IAB).\footnote{This study uses the factually anonymous version of the Sample of Integrated Labour Market Biographies (SIAB-Regionalfile) -- Version 7519 v1 \citep{SIAB_R7519}, documented in \citet{FDZ_Datenreport_0521}. Data access was provided via a Scientific Use File supplied by the Research Data Centre (FDZ) of the German Federal Employment Agency (BA) at the IAB, under project number 103811, ``Heterogeneity and Aggregate Fluctuations -- the German Labour Market''.} The IEB records all individuals who have ever been registered with the German social security system since 1975, covering approximately 80\% of the German labor force; the self-employed and civil servants are not included. The data are organized as labor market spells, each reporting the average daily wage and the number of working days during the spell. We take a 20\% random subsample of the SIAB-R.

We restrict attention to the post-reunification period 1995:Q1 to 2019:Q4. Spell-level earnings are converted to quarterly frequency using the procedure of \citet{stuber2023guide}, and deflated by the quarterly consumer price index (CPI) of the Federal Statistical Office of Germany (Statistisches Bundesamt) with base year 2015.\footnote{We adapt the replication package of \citet{stuber2023guide} for the spell-to-quarter
conversion.} Because $x_{it}$ in \eqref{eq:empirics.transformation} depends on earnings only through the ratio $z_{it}/m_t$, the deflator cancels in the cross-sectional densities of $x_{it}$. It matters for the median-earnings series in $Y_t$ and, through price changes within the year, for the MA $\bar{z}_{it}$, whose four quarters are deflated separately. Marginally employed individuals, who enter the data only from 1999 onward, are excluded. We exclude recipients of earnings replacement benefits under Book III of the German Social Code (Sozialgesetzbuch, SGB III; short-term unemployment benefits) and recipients of benefits under SGB II, which were introduced in 2005. For individuals with multiple concurrent employment spells within a quarter, we aggregate spell-level wages across all parallel jobs. In other words, $z_{it}$ reflects the worker's total earnings from all jobs in quarter $t$.

Earnings in the SIAB are censored at the social security contribution ceiling (Beitragsbemessungsgrenze). Because we sum earnings across all spells an individual holds within a quarter, individuals with multiple jobs can have quarterly earnings above this ceiling; the official ceiling may not identify the censored observations correctly. We therefore determine the top-coding threshold from the data. Censoring creates a mass point in the upper tail of the earnings distribution, which we locate in each quarter as the mode of normalized earnings among observations at or above the 85th percentile. We treat every observation at or above this value as top-coded. The modified likelihood used to handle the censoring is described in Appendix~\ref{app:truncation}.

For each individual $i$ we construct two earnings series at quarterly frequency. The level series $z_{it}$ aggregates within-quarter spell-level wages, weighted by the number of working days per spell. The four-quarter MA is
\be
\bar{z}_{it} = \frac{1}{4} \sum_{q=0}^3 z_{i,t-q},
\ee
aligned to the same calendar quarter $t$ as $z_{it}$.\footnote{If an individual does not work in all four quarters, we only average earnings for quarters in which the individual is employed.}

\subsection{Macro Data}
\label{subapp:data.macro}

The aggregate vector $Y_t$ contains four variables at quarterly frequency:

\begin{enumerate}
	\item Real GDP per capita (seasonally adjusted) is the expenditure-approach measure at constant (2015) prices. Source: Statistisches Bundesamt (Federal Statistical Office of Germany).
	\item Labor productivity is constructed as the ratio of real GDP to total hours worked (both seasonally adjusted). Total hours worked covers all employees in Germany. Source: Statistisches Bundesamt (Federal Statistical Office of Germany).
	\item National median earnings are constructed from the SIAB-R subsample as the period-$t$ median quarterly earnings across individuals with positive earnings. A seasonal adjustment is applied.
	\item The unemployment rate is the share of individuals in the SIAB-R subsample classified as unemployed in period $t$ (U/(E+U), where U and E denote the numbers of unemployed and employed individuals). We consider recipients of benefits under SGB III to compute the unemployment rate because SGB II was only introduced in 2005. A seasonal adjustment is applied.
\end{enumerate}   

\noindent To seasonally adjust the SIAB series we use a ratio-to-moving-average procedure: for each calendar quarter, we compute a seasonal factor as the average ratio of the series to its centered four-quarter MA, and divide the series by this factor.\footnote{There is a structural break in 2005:Q1 related to the Hartz IV benefits. This break generates a large level shift of the SIAB unemployment rate. We apply the seasonal adjustment separately to the pre- and post-break samples. Moreover, we create an adjusted SIAB unemployment rate by replacing the change in the unemployment rate between 2004:Q4 and 2005:Q1 with the change in the unemployment rate obtained from the Statistisches Bundesamt.} We take logs of real GDP per capita, labor productivity, and median quarterly earnings.

\section{Additional Simulation Results}
\label{app:simulation}

\begin{figure}[h!]
	\caption{Hellinger Discrepancies for Smoothed Distributions}
	\label{fig:simulation.H.timeseries}
	\begin{center}
		\begin{tabular}{ccc}
			Design 1 & Design 2 & Design 3 \\
			\includegraphics[width=2in]{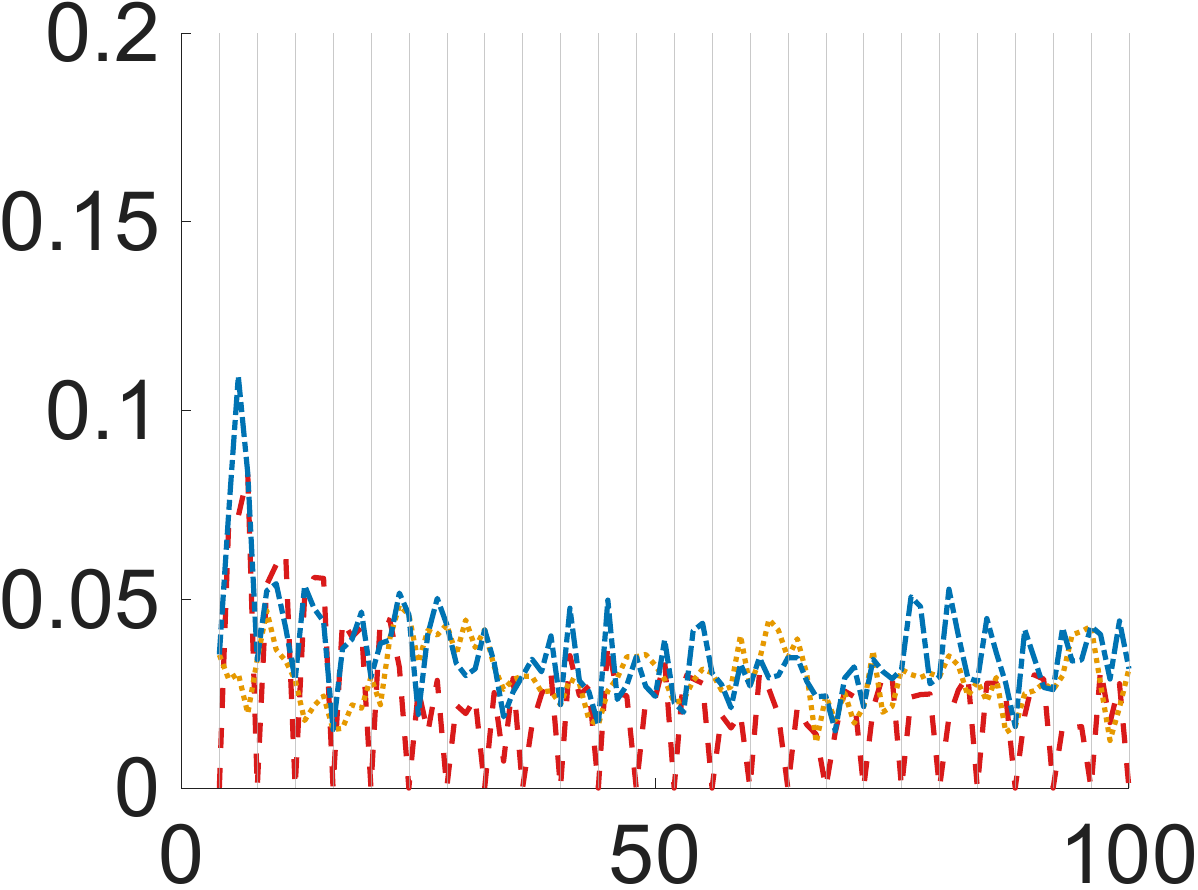} & 	
			\includegraphics[width=2in]{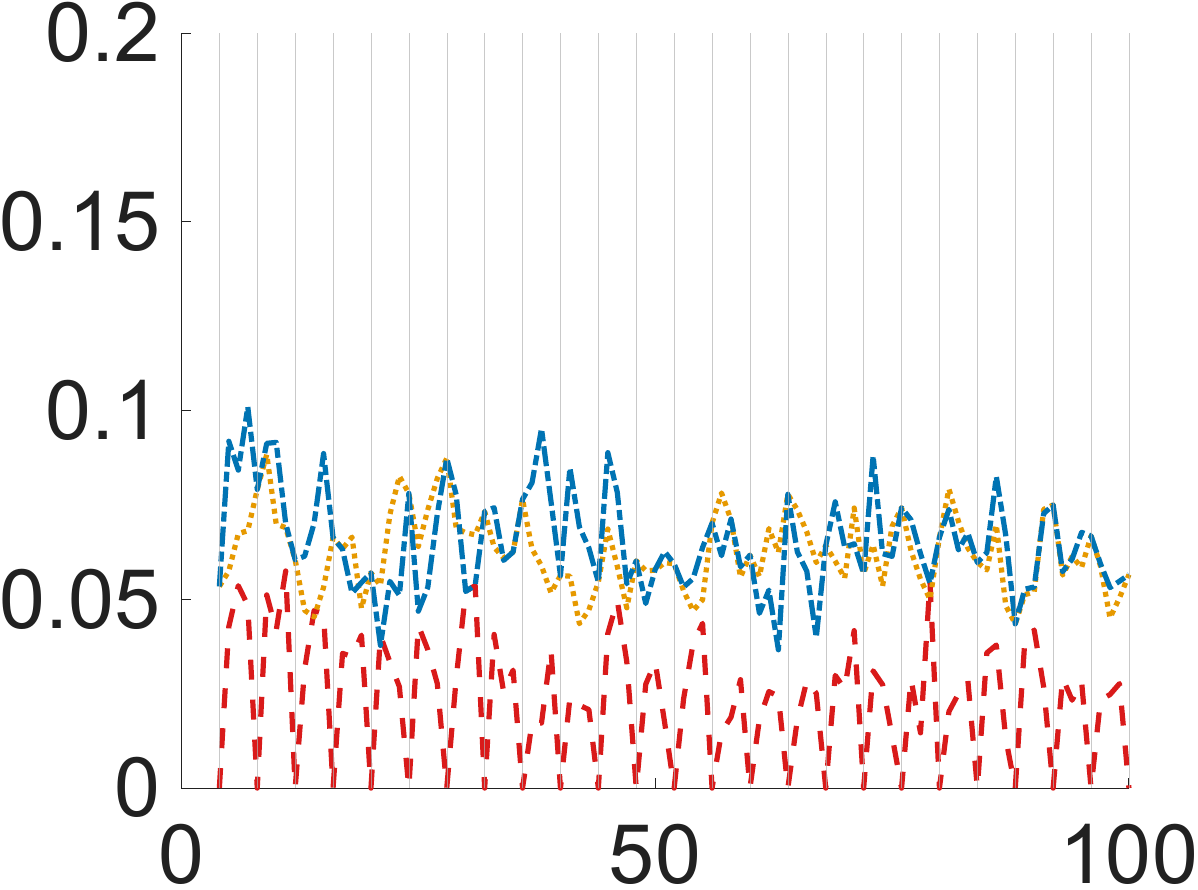} & 		
			\includegraphics[width=2in]{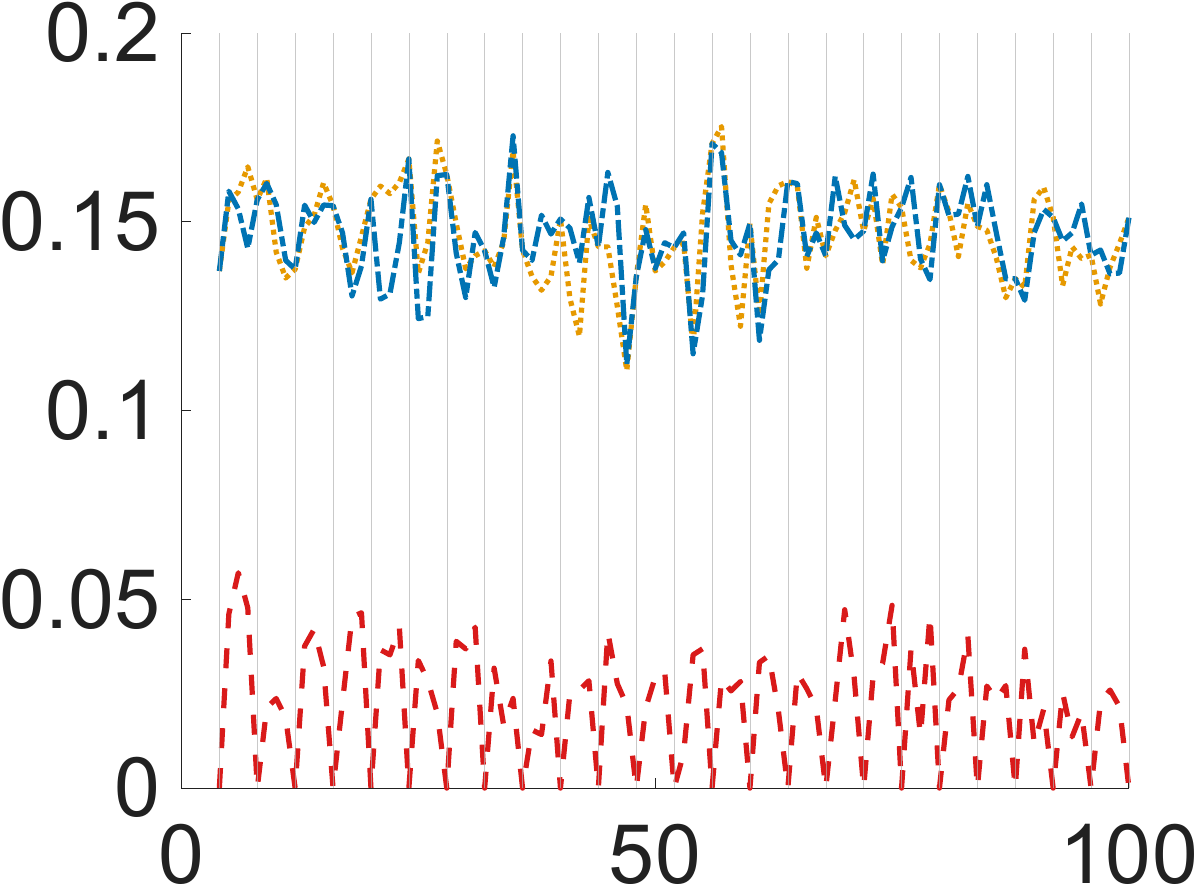}
		\end{tabular}		
	\end{center}
	{\footnotesize {\em Notes}: FI vs. Q4 is dashed red, FI vs. MA-FI is dotted orange, FI vs. MA-Q4 is dash-dotted blue. Gray vertical lines indicate Q4 periods.}\setlength{\baselineskip}{4mm}
\end{figure}

\begin{figure}[h!]
	\caption{Total Variation Discrepancies for Smoothed Distributions}
	\label{fig:simulation.TV.timeseries}
	\begin{center}
		\begin{tabular}{ccc}
			Design 1 & Design 2 & Design 3 \\
			\includegraphics[width=2in]{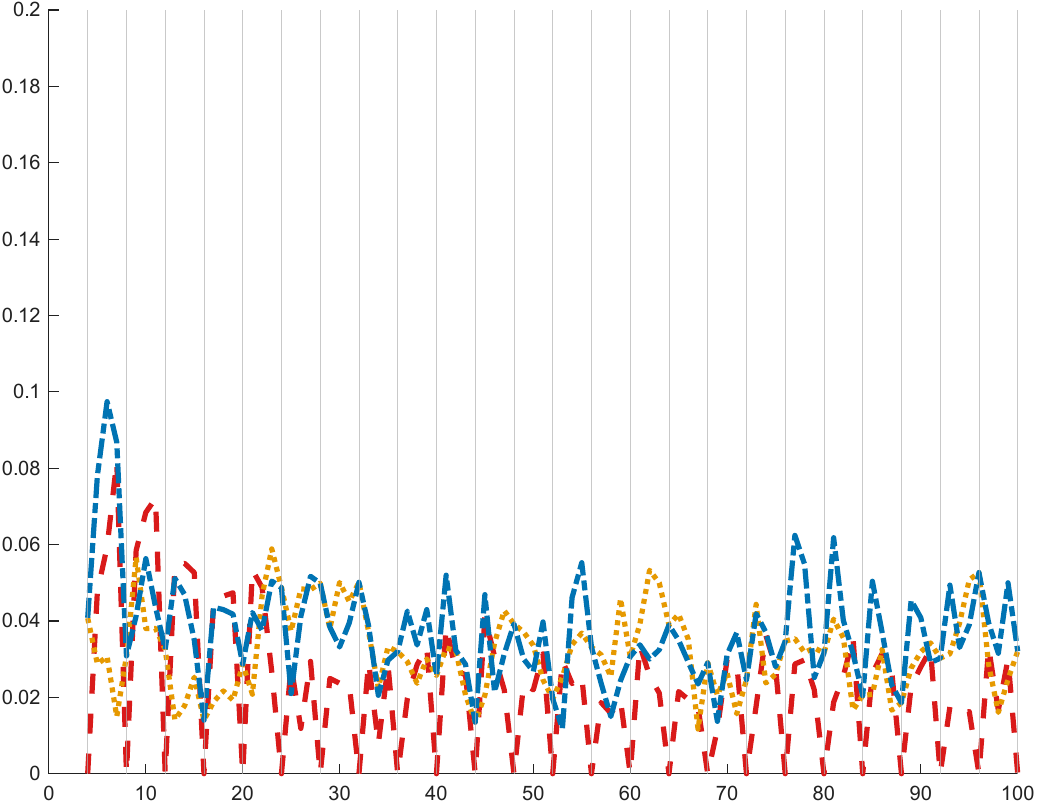} & 	
			\includegraphics[width=2in]{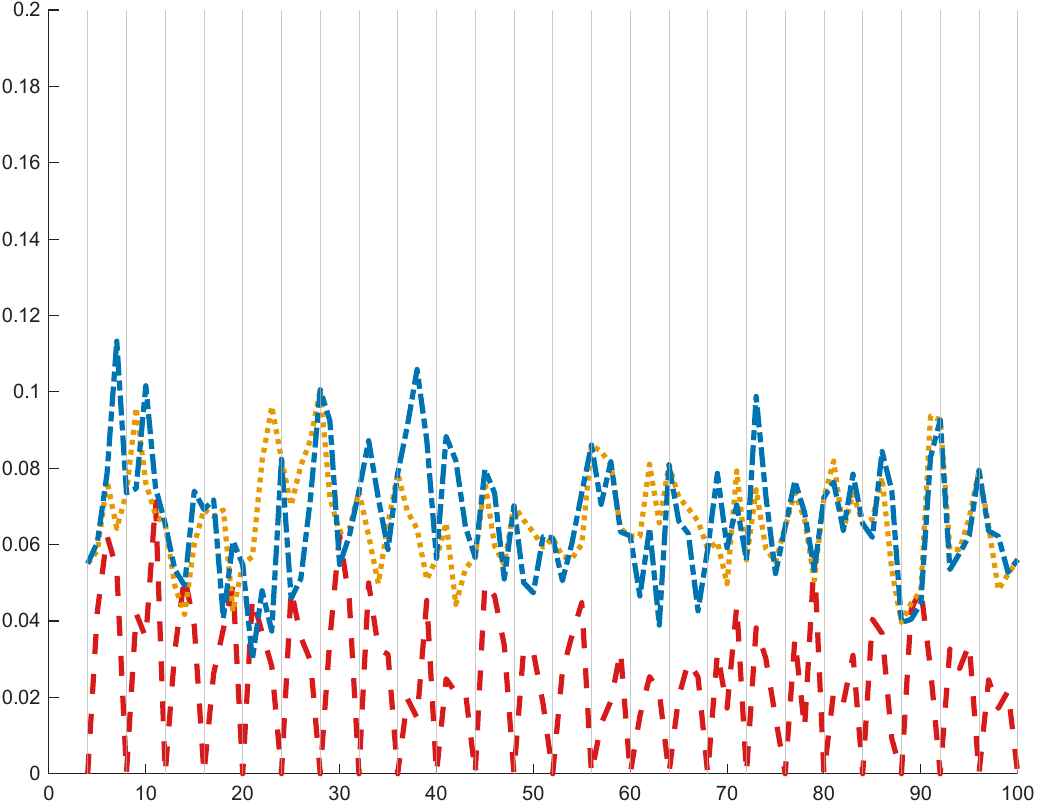} & 		
			\includegraphics[width=2in]{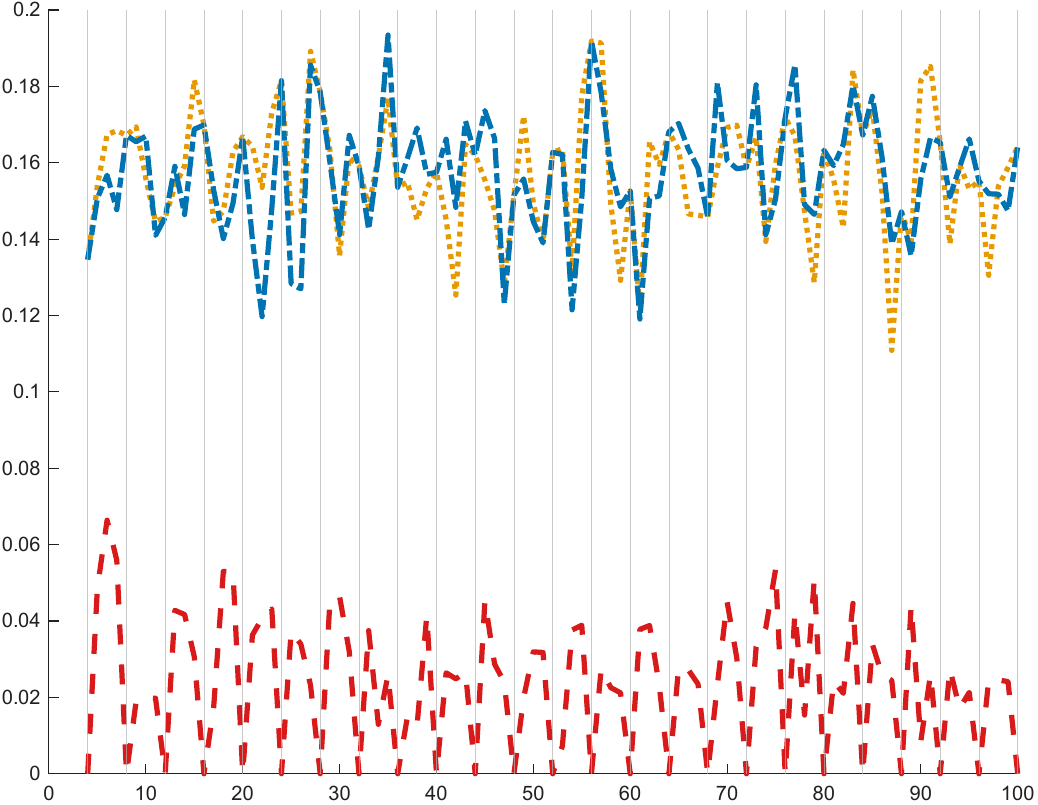}
		\end{tabular}		
	\end{center}
	{\footnotesize {\em Notes}: FI vs. Q4 is dashed red, FI vs. MA-FI is dotted orange, FI vs. MA-Q4 is dash-dotted blue. Gray vertical lines indicate Q4 periods.}\setlength{\baselineskip}{4mm}
\end{figure}

This appendix reports the Hellinger and total variation discrepancies that complement the Kullback--Leibler (KL) discrepancies discussed in Section~\ref{subsec:simulation.discrepancies}, as well as two further figures referenced in Section~\ref{sec:simulation}: KL discrepancies by quarter and percentile differences. The Hellinger distance is given by
\be
D_{\textrm{H}}(\hat{p}, \hat{q}) = \left[ \frac{1}{2} \int \big( \sqrt{\hat{p}(x)} - \sqrt{\hat{q}(x)} \big)^2 \, dx \right]^{1/2},
\label{eq:fVAR.H}
\ee
and the total variation distance is
\be
D_{\textrm{TV}}(\hat{p}, \hat{q}) = \frac{1}{2} \int \big| \hat{p}(x) - \hat{q}(x) \big| \, dx.
\label{eq:fVAR.TV}
\ee
The alternative distances are plotted in Figures~\ref{fig:simulation.H.timeseries} and~\ref{fig:simulation.TV.timeseries}. The qualitative pattern is the same across all three measures: FI versus Q4 discrepancies are small, while discrepancies involving MA-FI and MA-Q4 are substantially larger and grow from Design 1 to Design 3. 

\clearpage 

\begin{figure}[h!]
	\caption{KL Discrepancies by Quarter}
	\label{fig:simulation.KL.byquarter}
	\begin{center}
		\begin{tabular}{cccc}
			& FI vs. Q4 & FI vs. MA-FI & FI vs. MA-Q4 \\ 
			\rotatebox{90}{\phantom{aaaaaa} Design 1} & \includegraphics[width=1.85in]{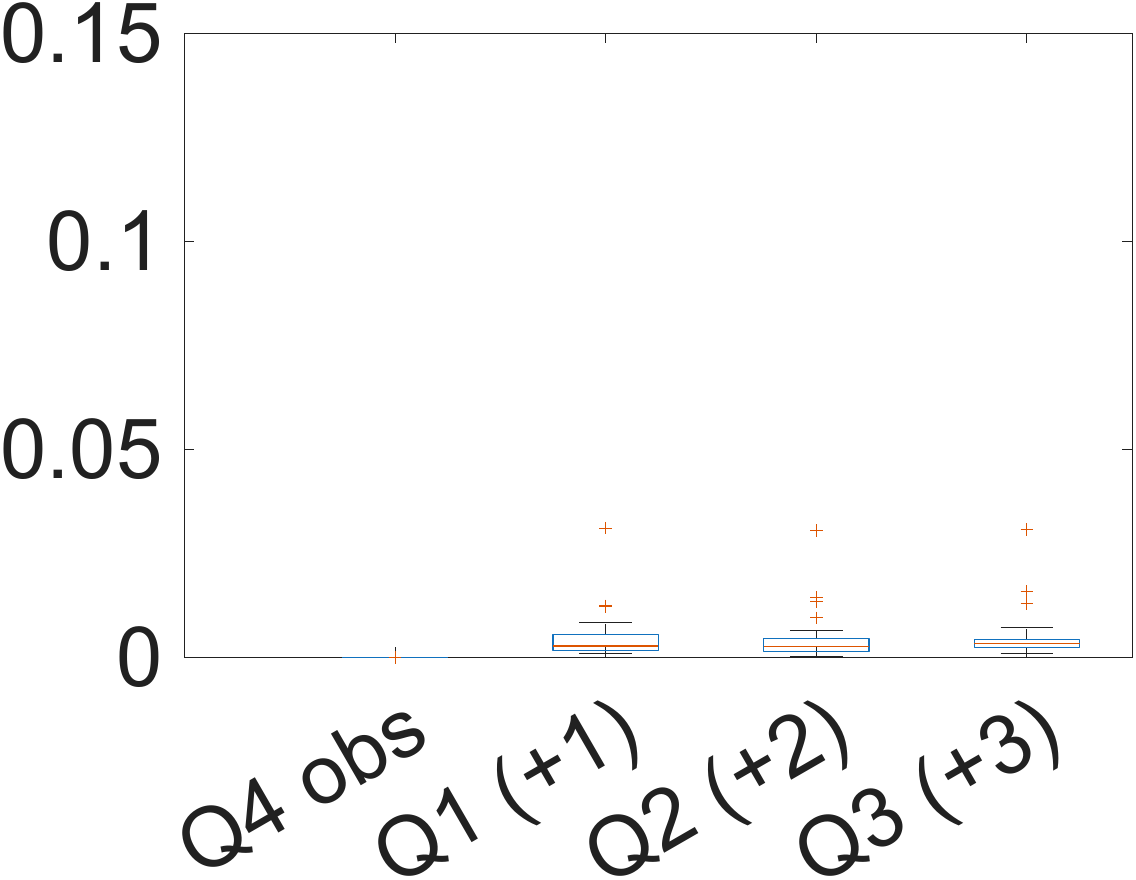} & \includegraphics[width=1.85in]{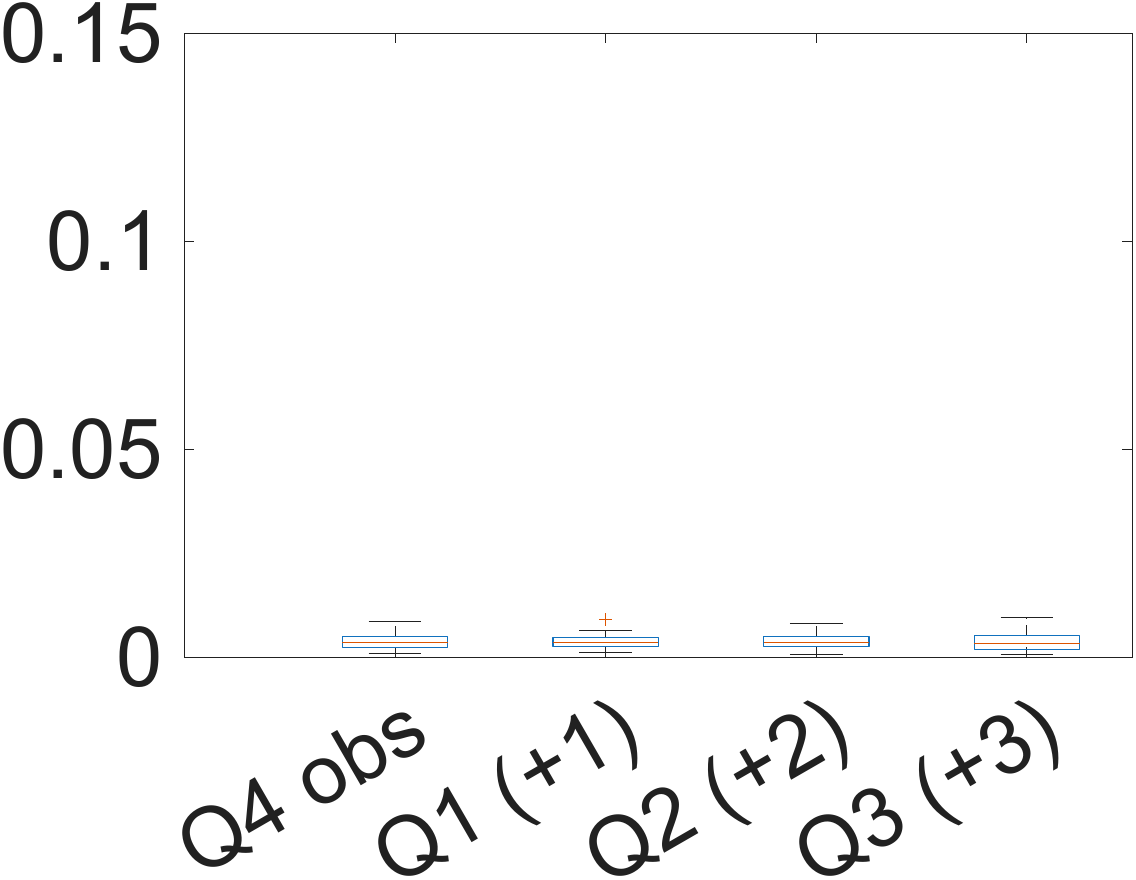} &	\includegraphics[width=1.85in]{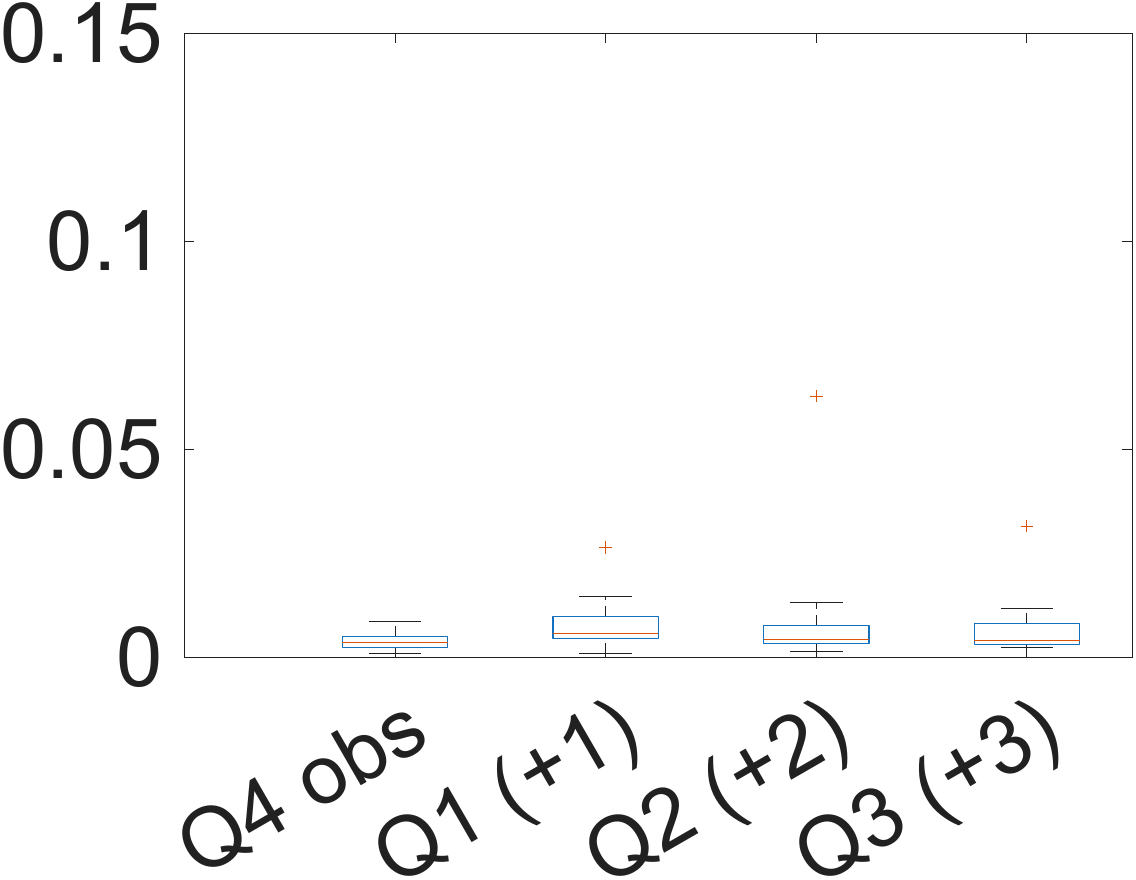} \\
			\rotatebox{90}{\phantom{aaaaaa} Design 2} & \includegraphics[width=1.85in]{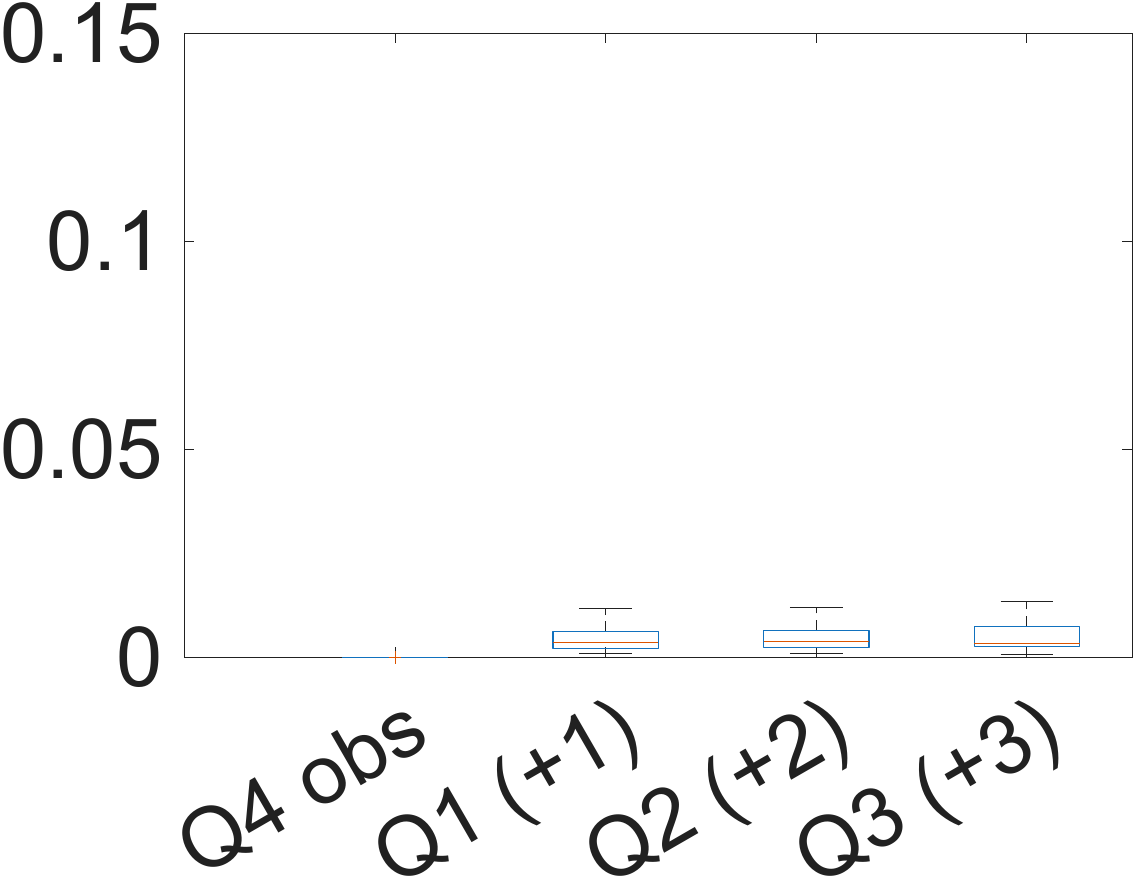} & \includegraphics[width=1.85in]{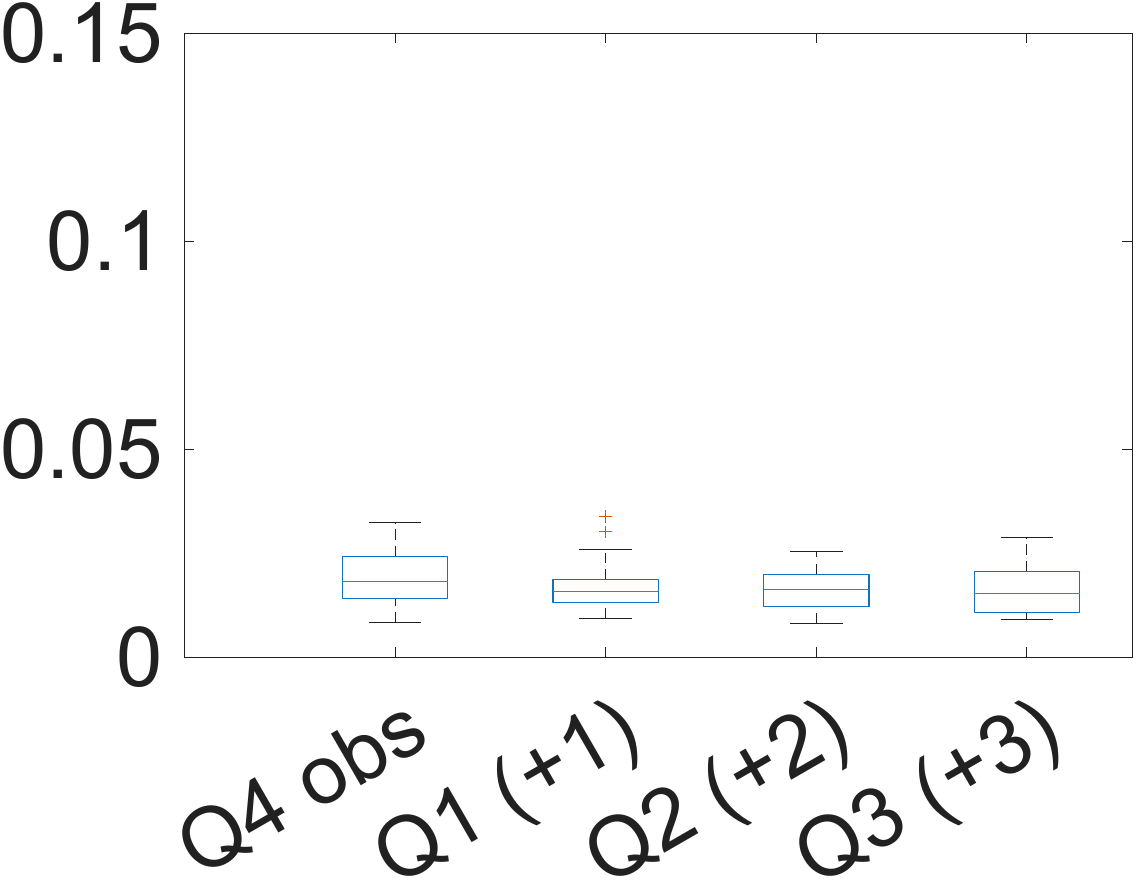} & \includegraphics[width=1.85in]{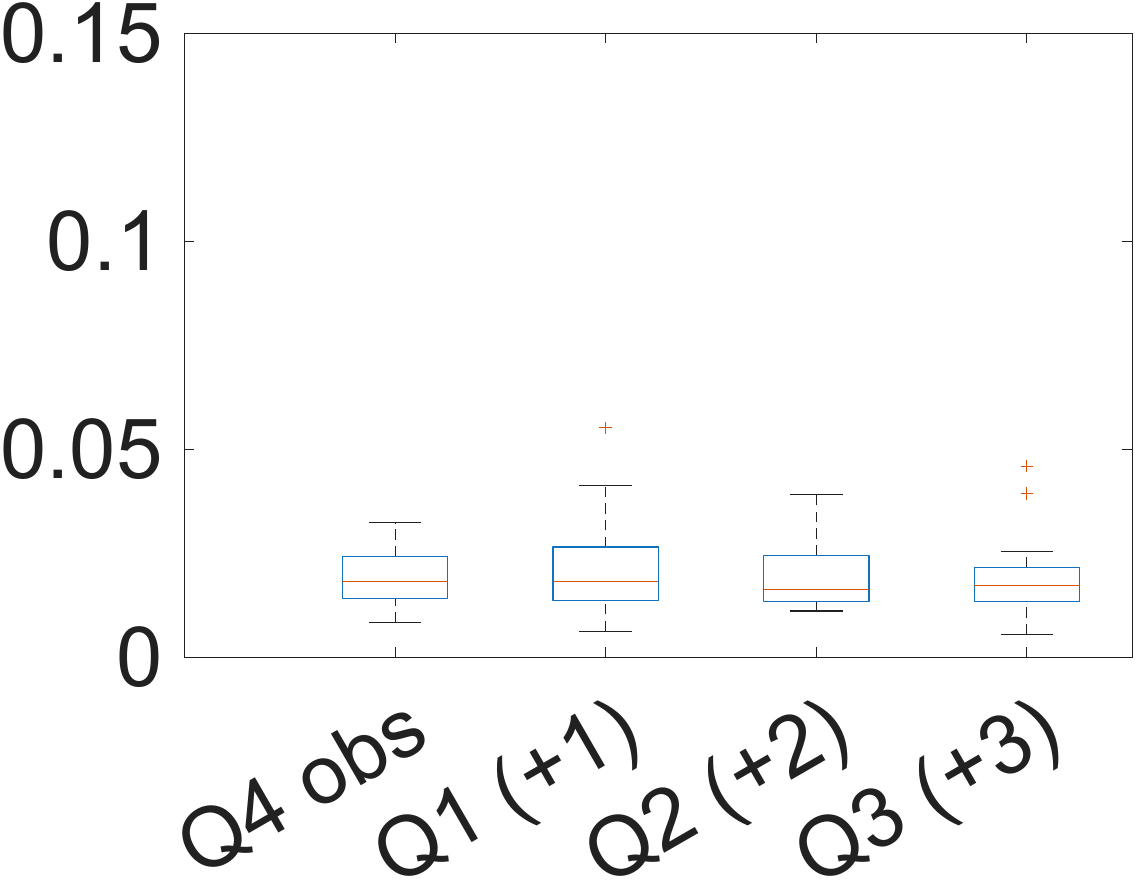} \\
			\rotatebox{90}{\phantom{aaaaaa} Design 3} & \includegraphics[width=1.85in]{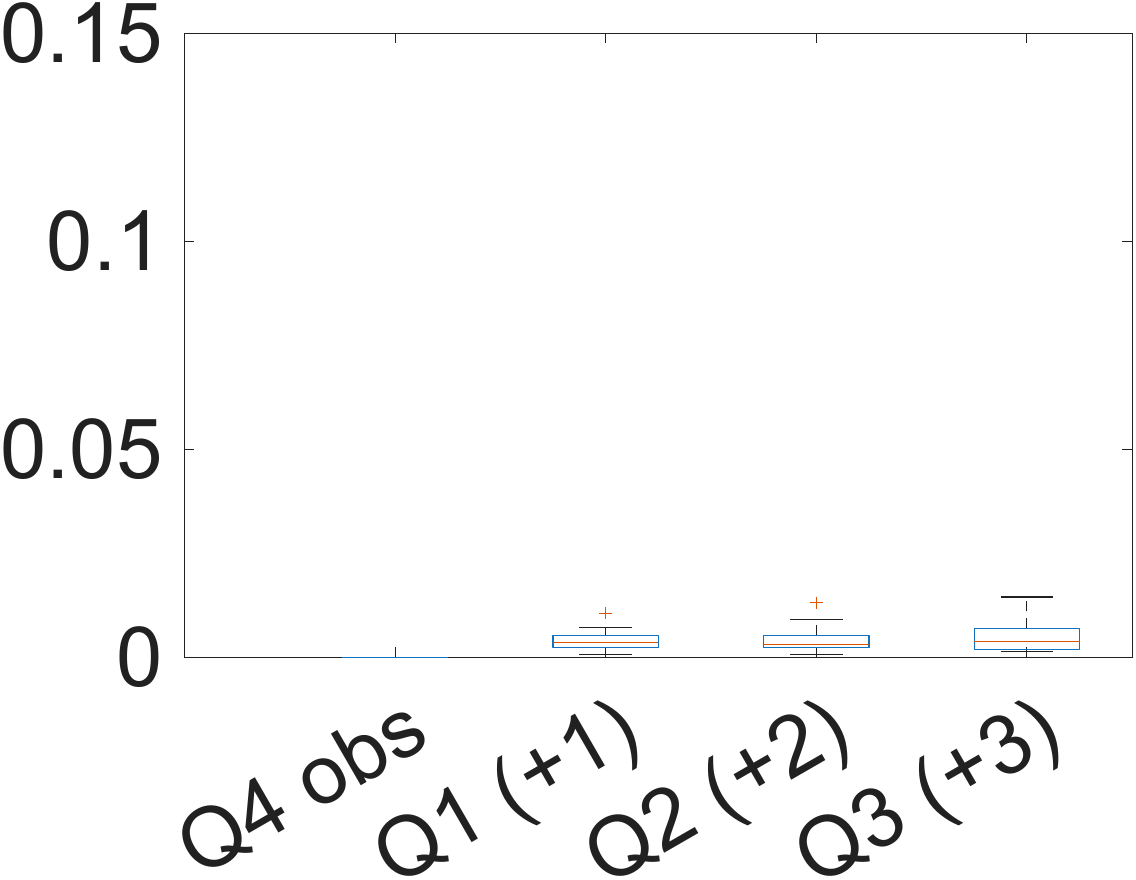} & \includegraphics[width=1.85in]{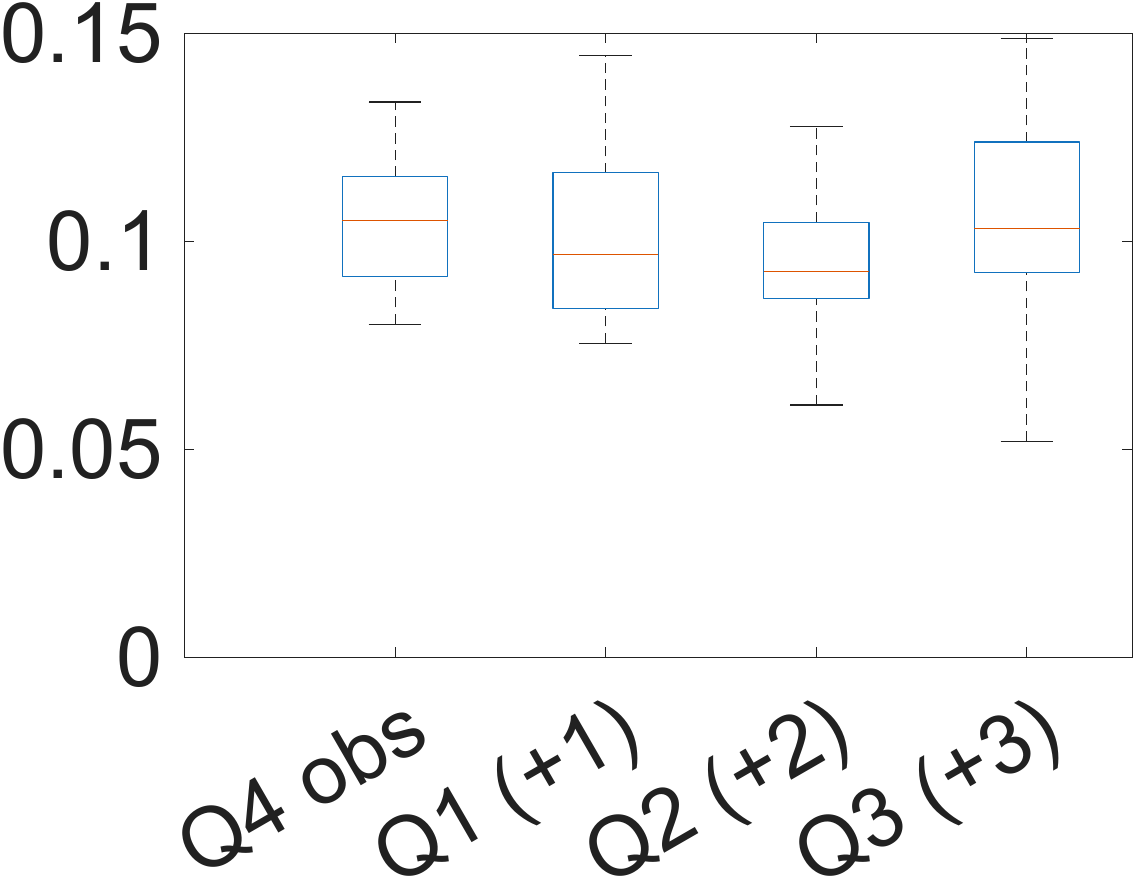} & \includegraphics[width=1.85in]{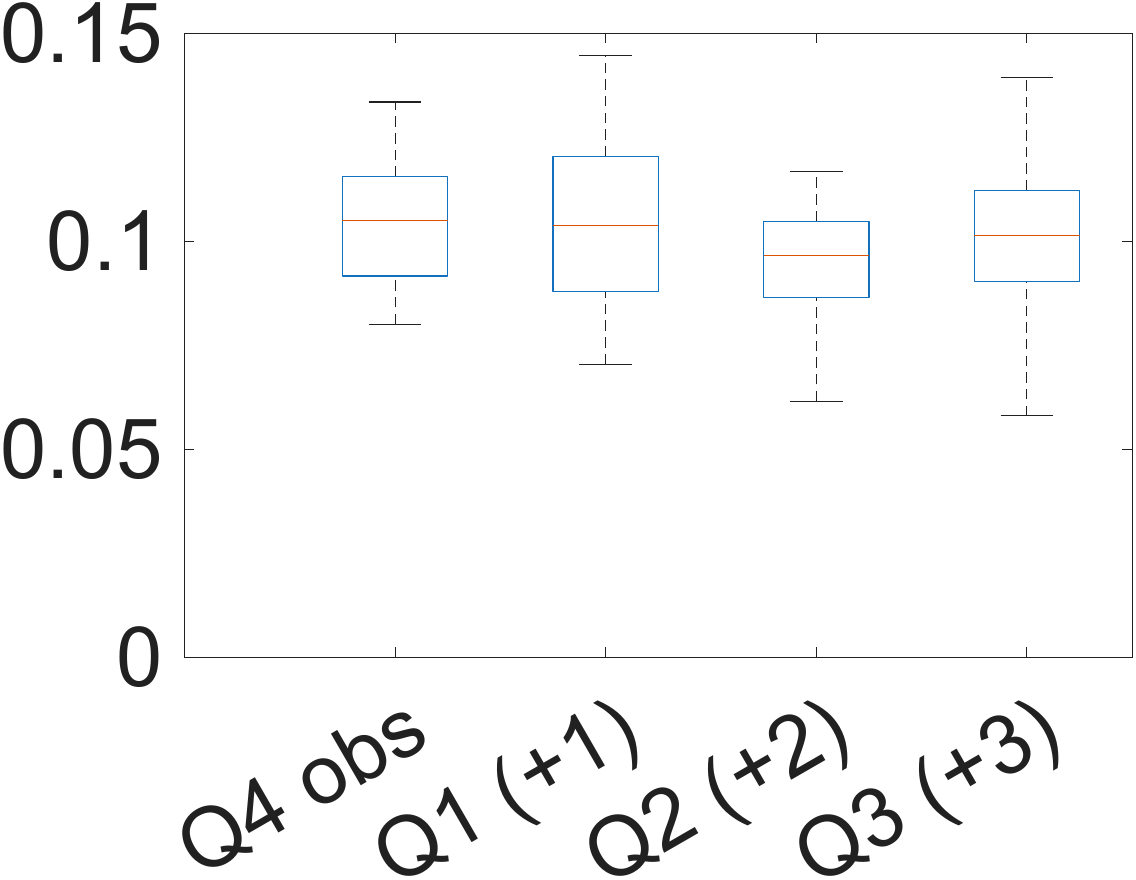}
		\end{tabular}		
	\end{center}
	{\footnotesize {\em Notes}: Box plots of the KL discrepancies for Q1 through Q4.}\setlength{\baselineskip}{4mm}
\end{figure}

\noindent {\bf KL Discrepancies by Quarter.} Figure~\ref{fig:simulation.KL.byquarter} breaks the KL discrepancies of Figure~\ref{fig:simulation.KL.timeseries} down by within-year quarter. The results are discussed in Section~\ref{subsec:simulation.discrepancies}.

\clearpage 

\begin{figure}[H]
	\caption{Percentile Differences}
	\label{fig:simulation.percentile.differences}
	\begin{center}
		\begin{tabular}{cccc}
			& 10th Pctl & 50th Pctl & 90th Pctl \\
			\rotatebox{90}{\phantom{abcd} Design 1} &
			\includegraphics[width=1.85in]{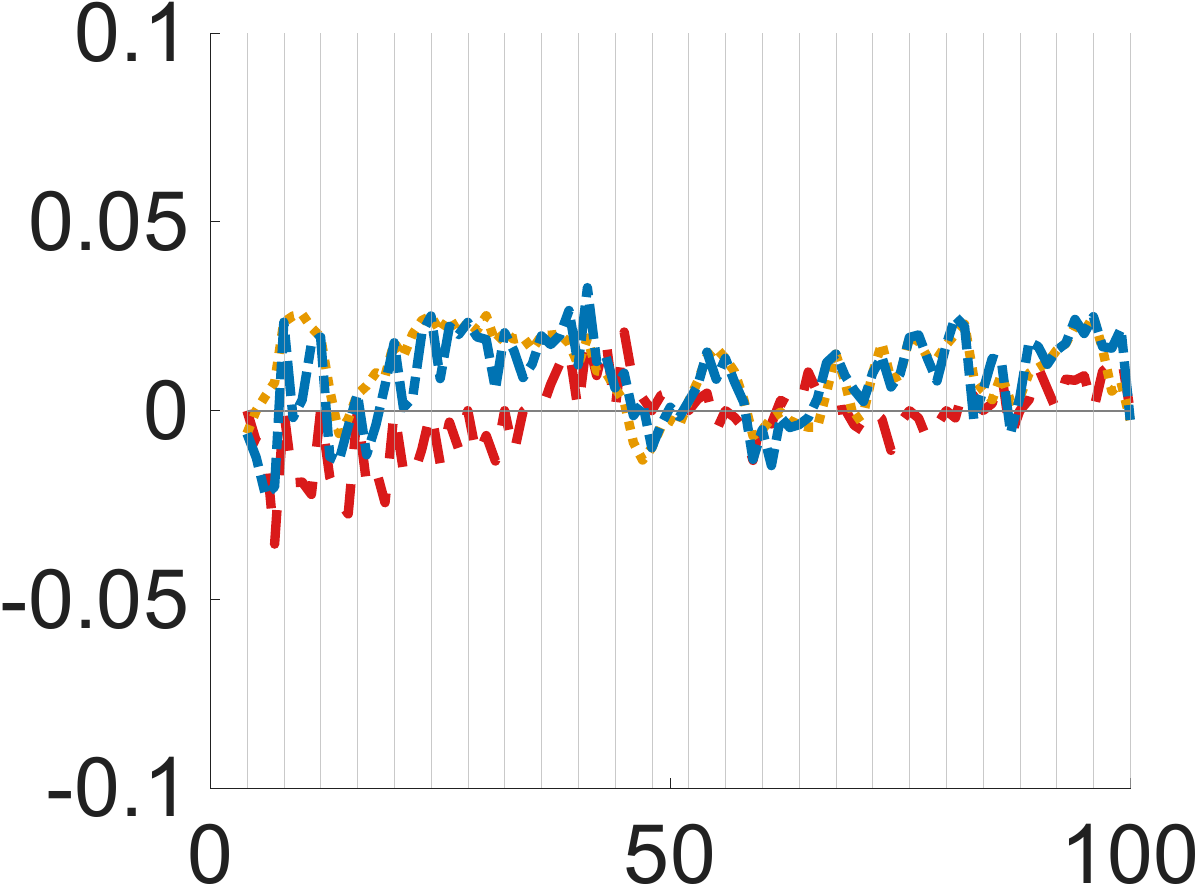} &
			\includegraphics[width=1.85in]{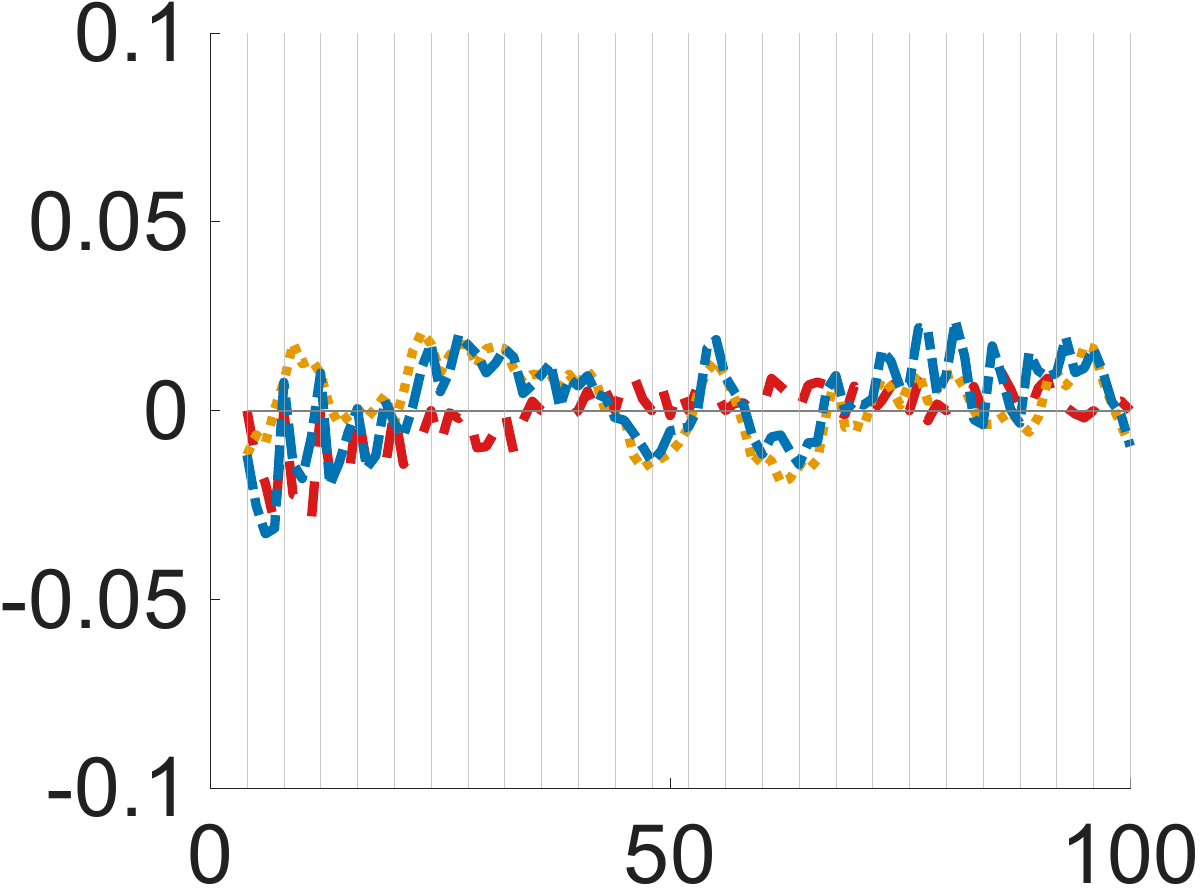} &
			\includegraphics[width=1.85in]{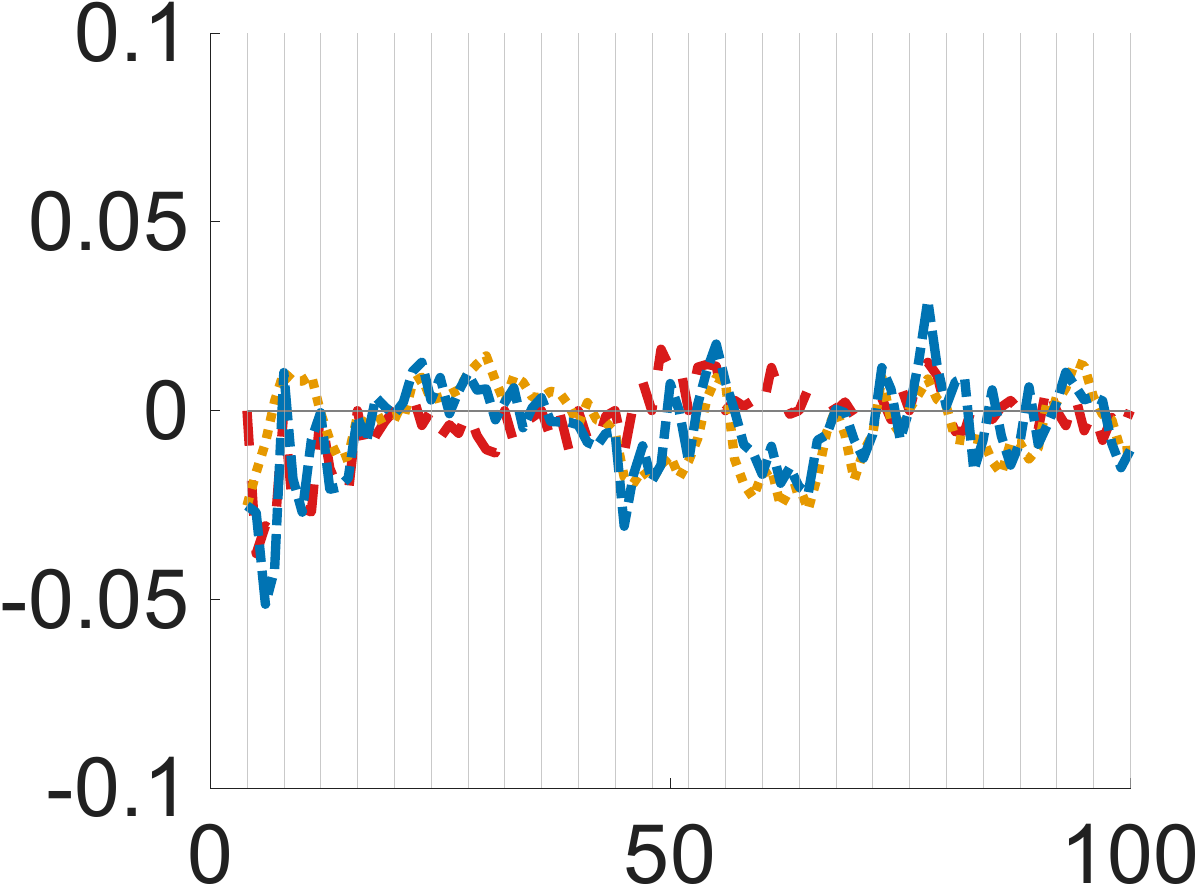} \\
			\rotatebox{90}{\phantom{abcd} Design 2} &
			\includegraphics[width=1.85in]{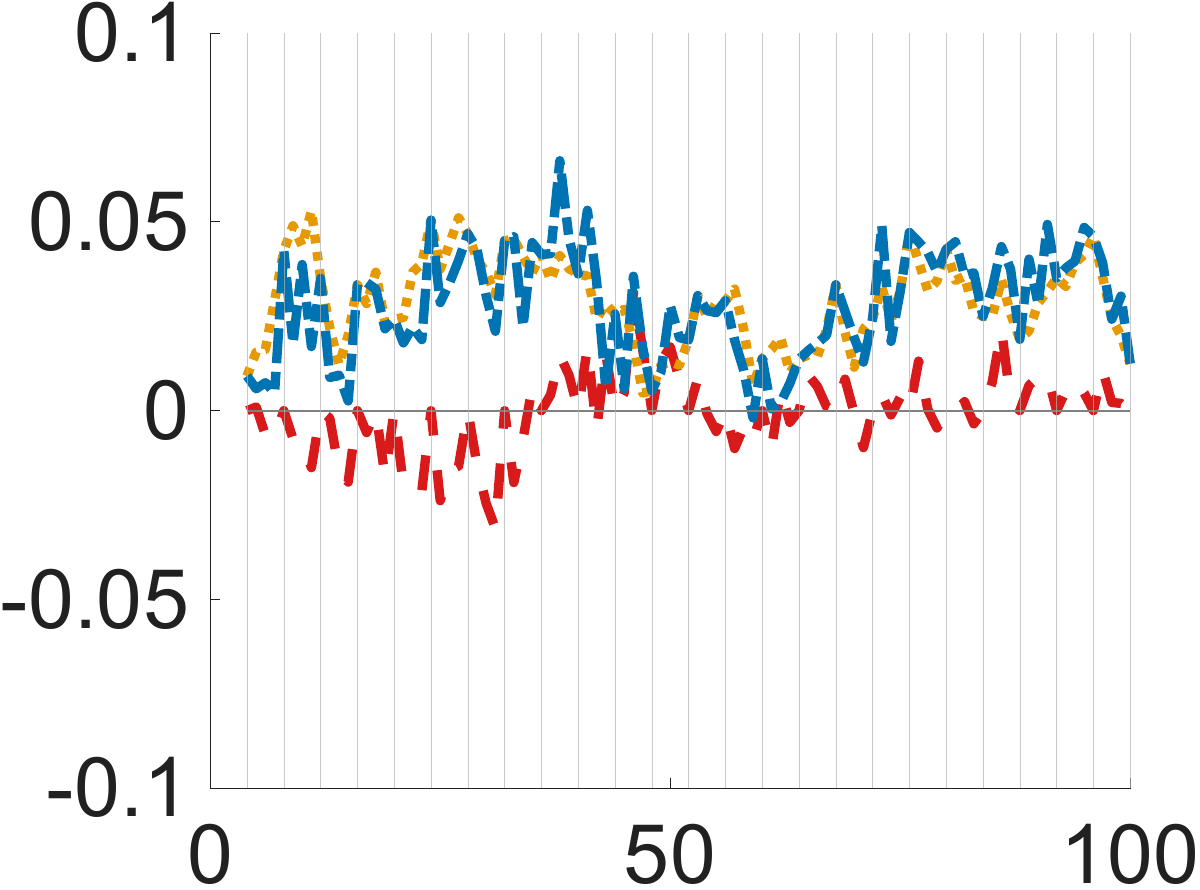} &
			\includegraphics[width=1.85in]{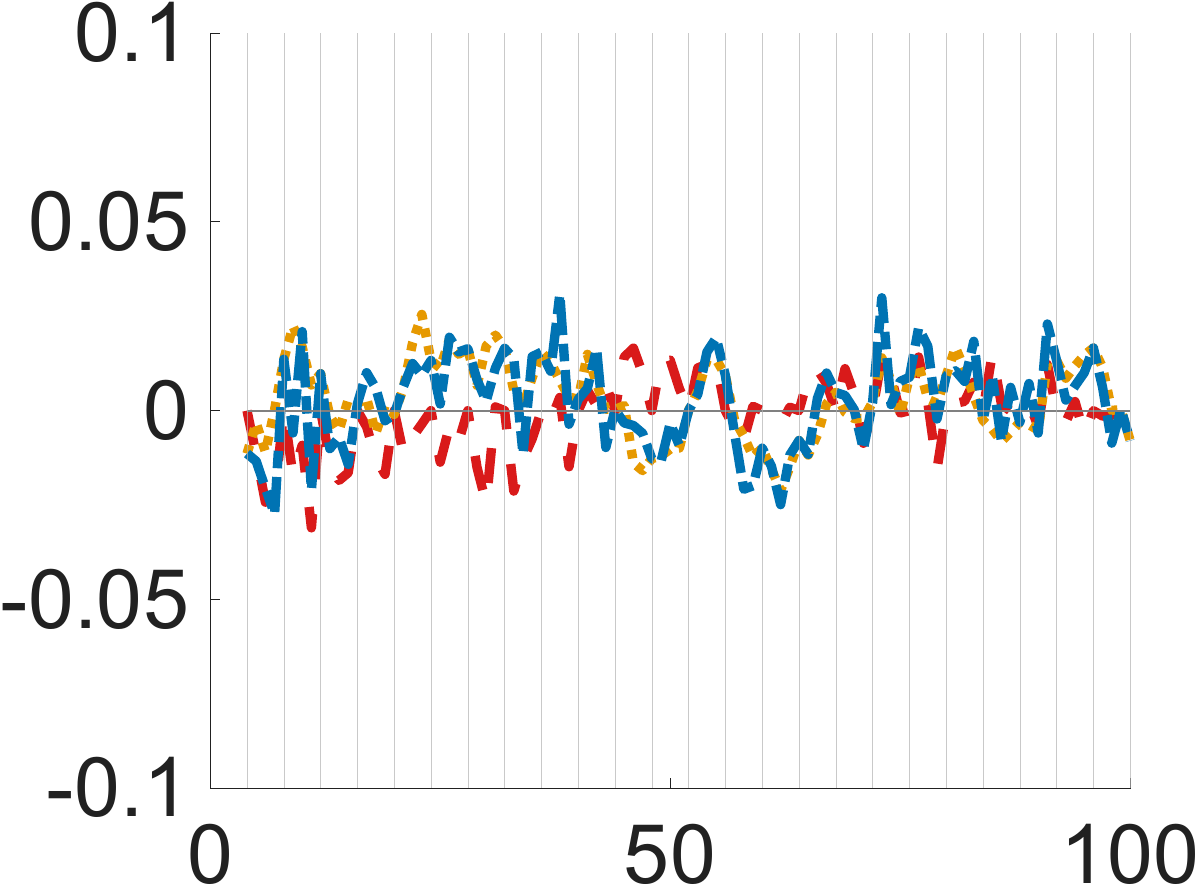} &
			\includegraphics[width=1.85in]{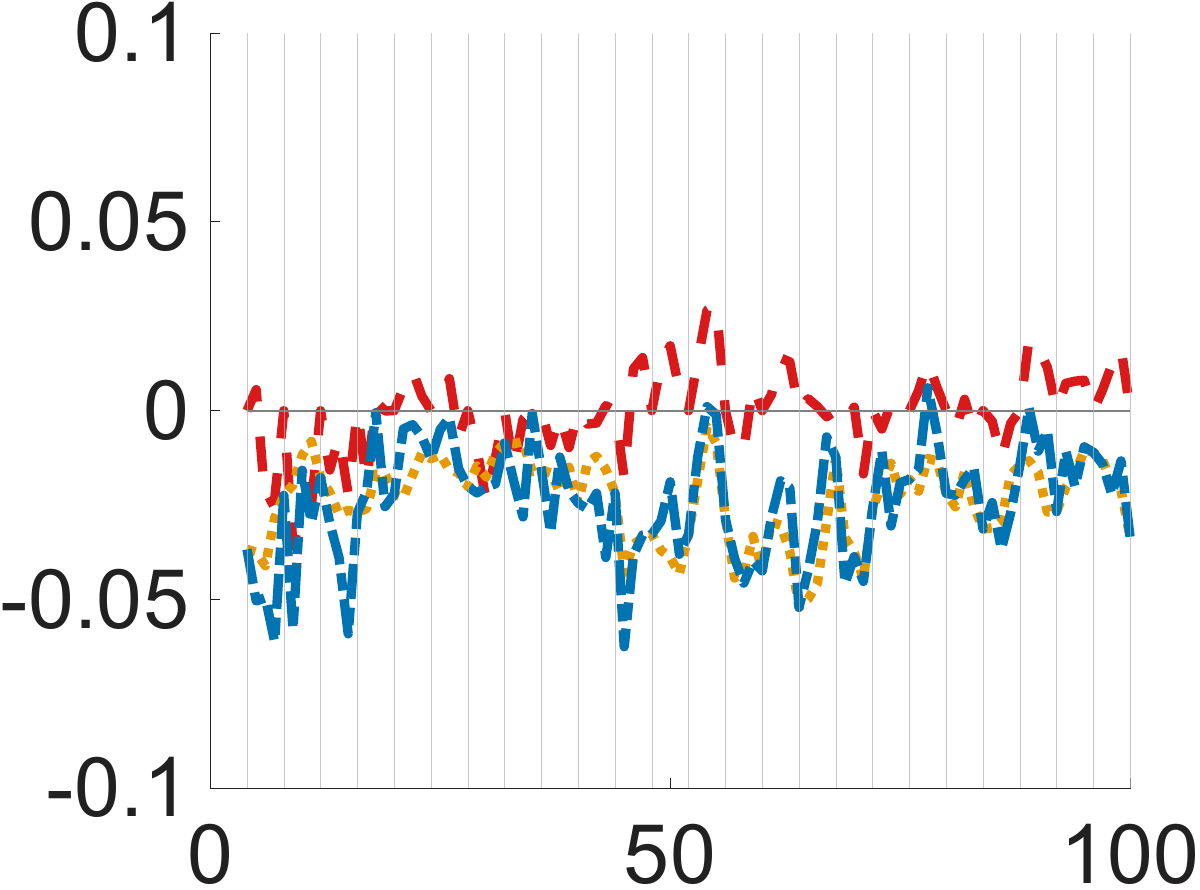} \\
			\rotatebox{90}{\phantom{abcd} Design 3} &
			\includegraphics[width=1.85in]{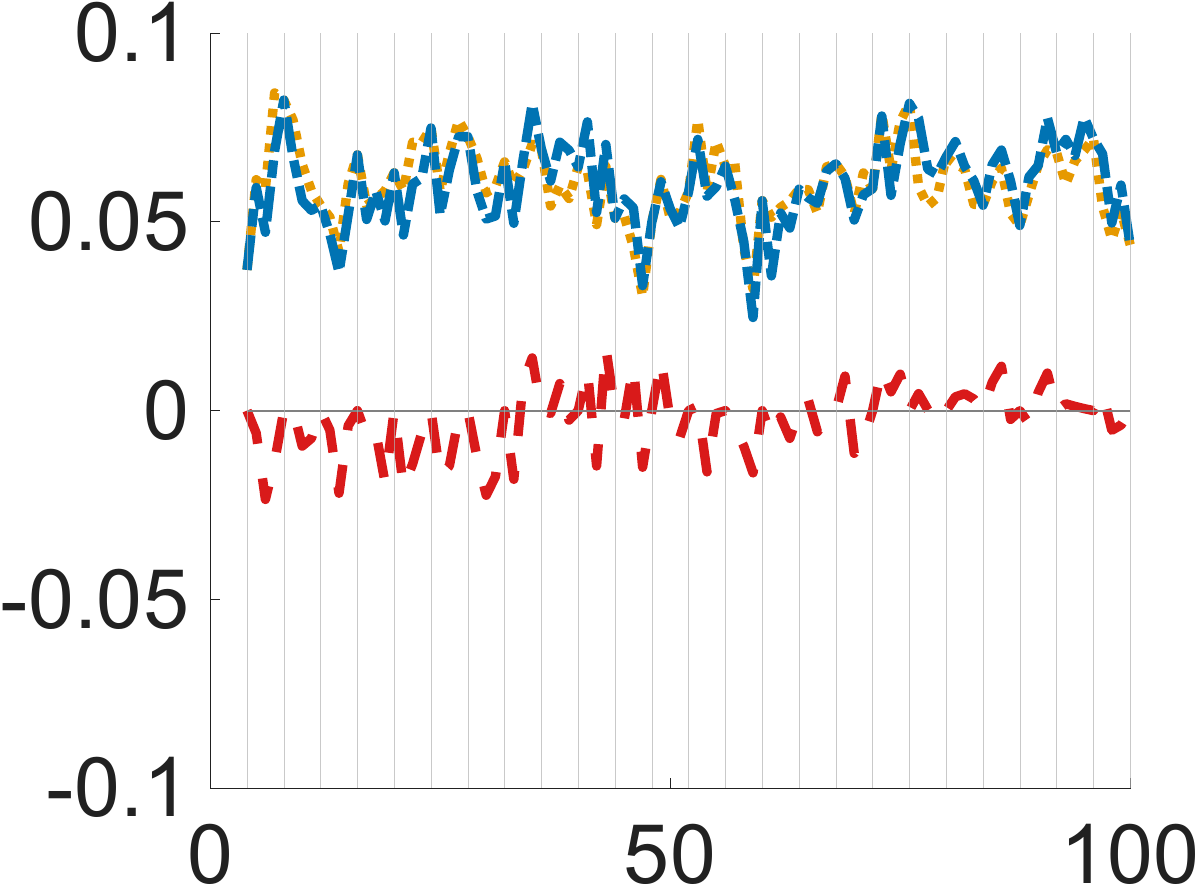} &
			\includegraphics[width=1.85in]{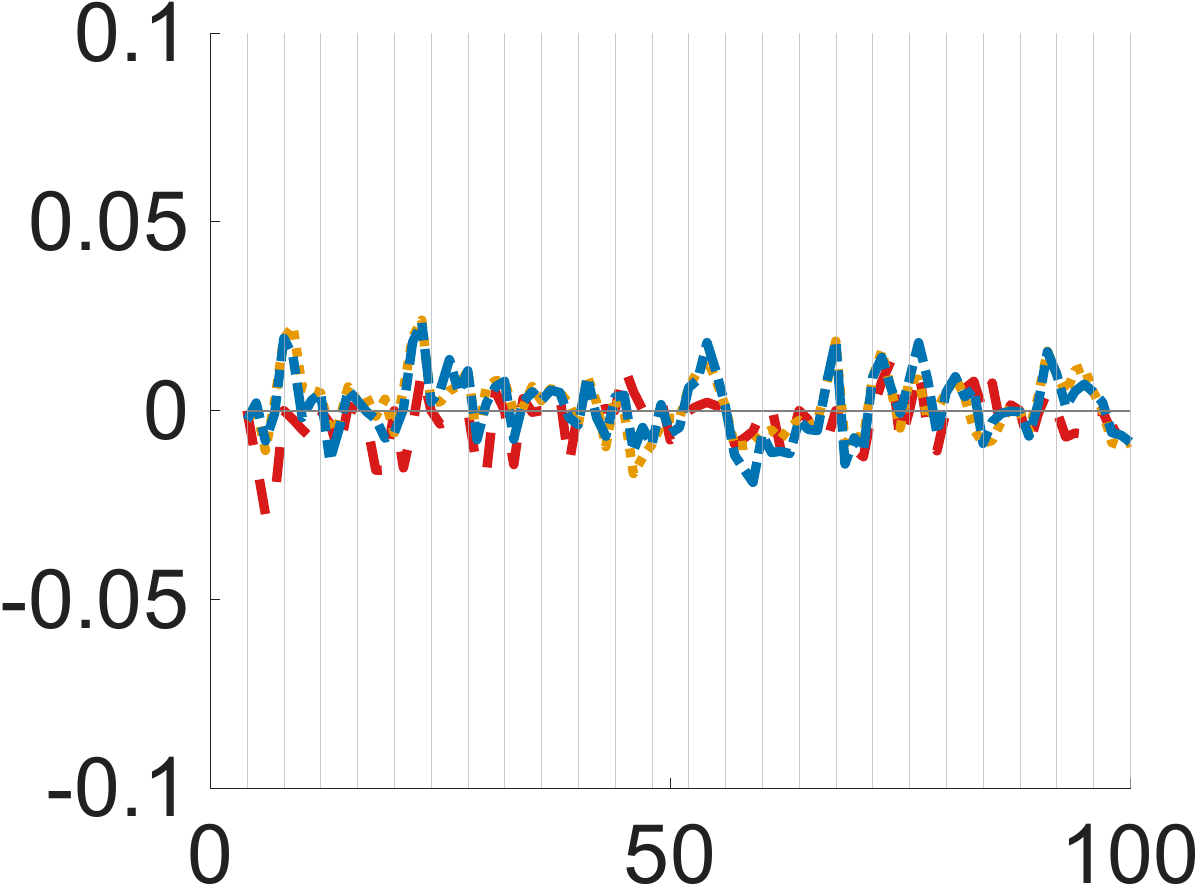} &
			\includegraphics[width=1.85in]{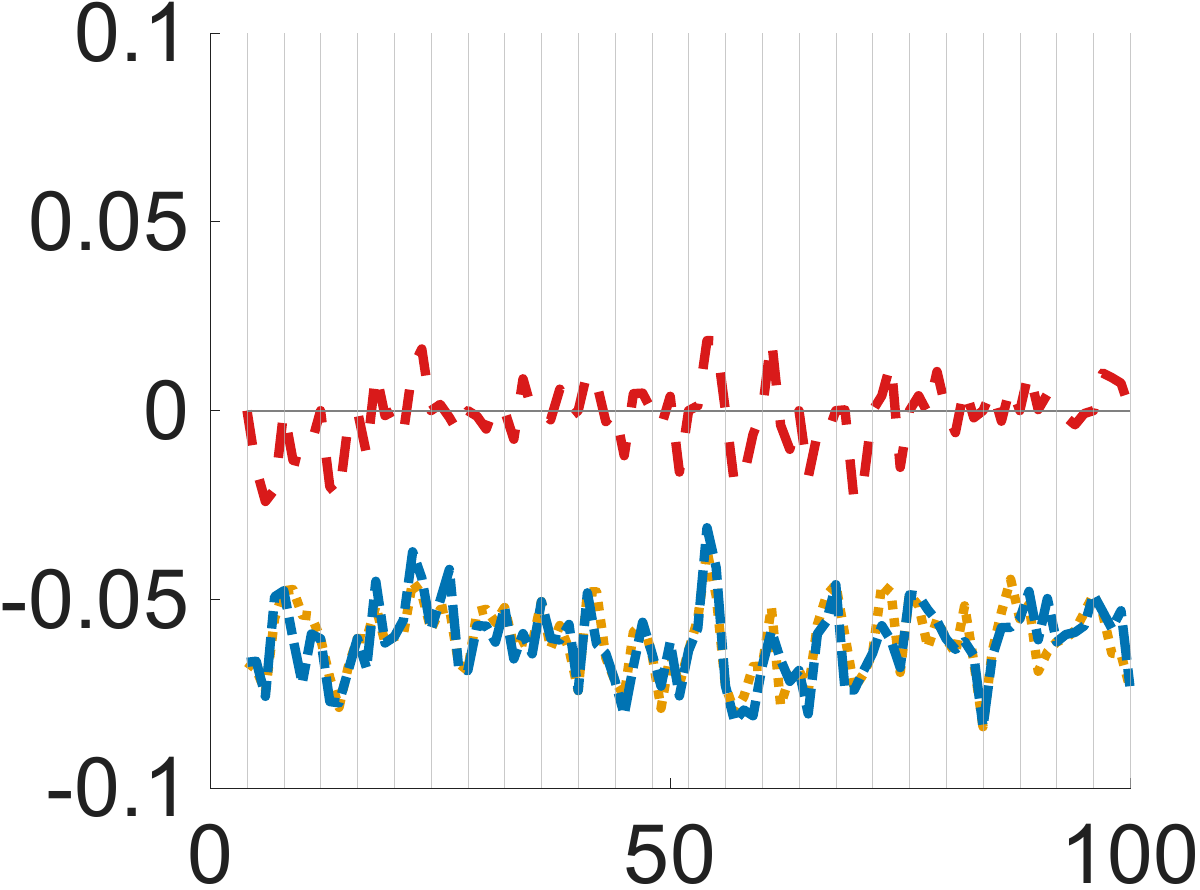}
		\end{tabular}
	\end{center}
	{\footnotesize {\em Notes}: Q4 minus FI is dashed red, MA-FI minus FI is dotted orange, MA-Q4 minus FI is dash-dotted blue. Gray vertical lines indicate Q4 periods. }\setlength{\baselineskip}{4mm}
\end{figure}

\noindent {\bf Percentile Differences.} Figure~\ref{fig:simulation.percentile.differences} reports period-by-period differences in the 10th, 50th, and 90th percentiles of the smoothed densities between each scheme and the FI benchmark. The results are discussed in Section~\ref{subsec:simulation.discrepancies}.

\clearpage
\section{Additional Empirical Results} 
\label{app:empirics}

This appendix collects additional results for the empirical application in Section~\ref{sec:empirics}.

\begin{figure}[H]
	\caption{Empirical and Fitted Cross-Sectional Percentiles}
	\label{fig:empirics.fit}
	\begin{center}
		\begin{tabular}{cc}
			Distribution of $z_{it}/m_t$ & Distribution of $\bar z_{it}/m_t$ (MA) \\
			\includegraphics[width=2.8in]{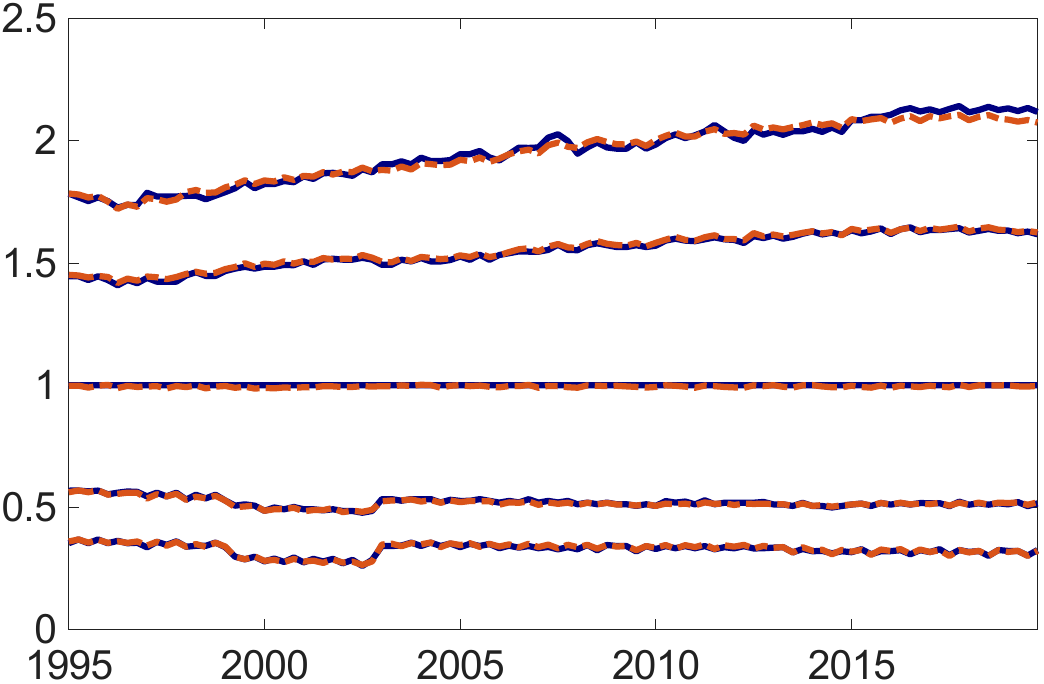} &
			\includegraphics[width=2.8in]{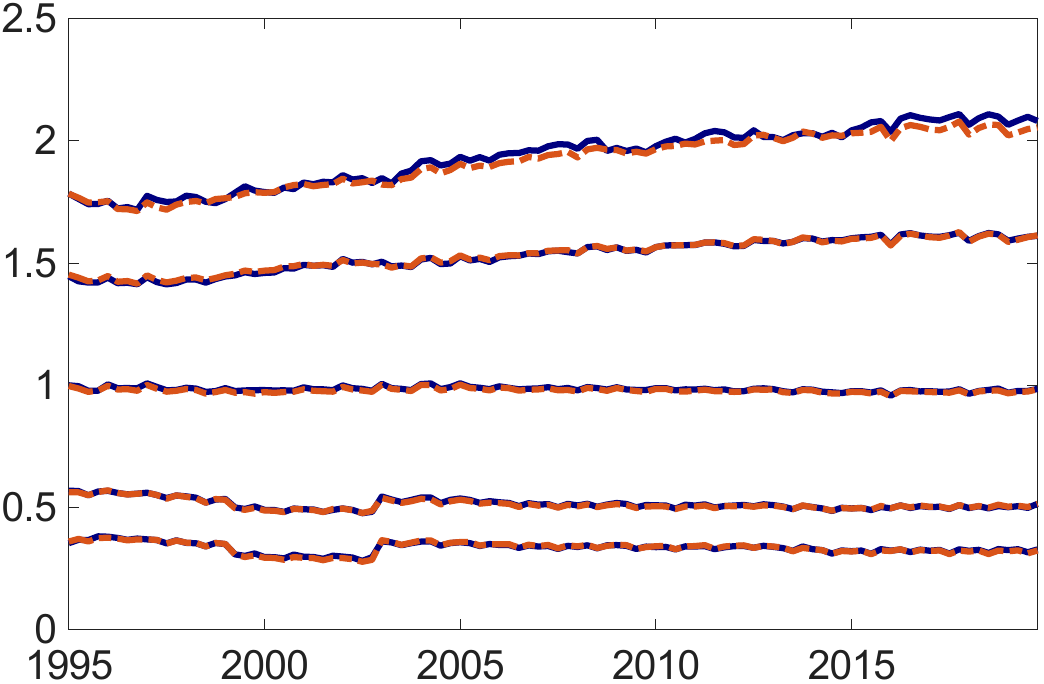}
		\end{tabular}
	\end{center}
	{\footnotesize {\em Notes}: Blue lines: empirical percentiles (10, 20, 50, 80, 90) of the cross-sectional distribution. Red lines: percentiles of the estimated log-spline density.}\setlength{\baselineskip}{4mm}
\end{figure}

\noindent {\bf Cross-Sectional Fit.} Figure~\ref{fig:empirics.fit} overlays the empirical percentiles of the cross-sectional distribution with percentiles of the estimated log-spline density, separately for the quarterly earnings $\{z_{it}/m_t\}_{i=1}^{N_t}$ (left panel) and the four-quarter MAs $\{\bar z_{it}/m_t\}_{i=1}^{N_t}$ (right panel). The fitted percentiles track the empirical percentiles closely throughout the sample period in both cases. By the definition of $m_t$, the median of $z_{it}/m_t$ is equal to one for each period $t$. The cross-sectional median of $\bar z_{it}/m_t$ is close to one, but not equal to one.

\begin{figure}[H]
	\caption{Selected Q4 Hyperparameters as Functions of $\kappa_{\text{nobs}}$, $K=6$, $p=2$, $\ln \lambda_*=1.5$}
	\label{fig:empirics.lambdahat.Q4}
	\begin{center}
	\begin{tabular}{cc}
		\includegraphics[width=3.1in]{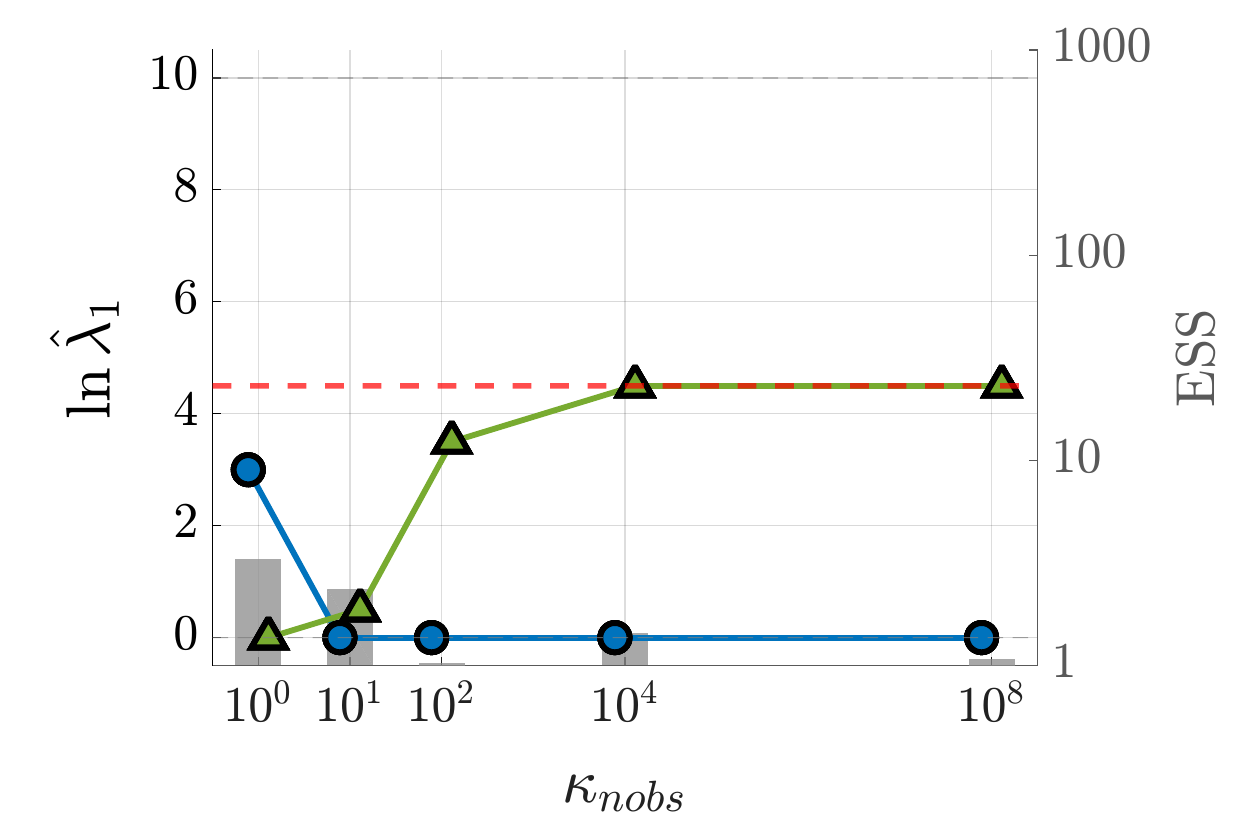} &
		\includegraphics[width=3.1in]{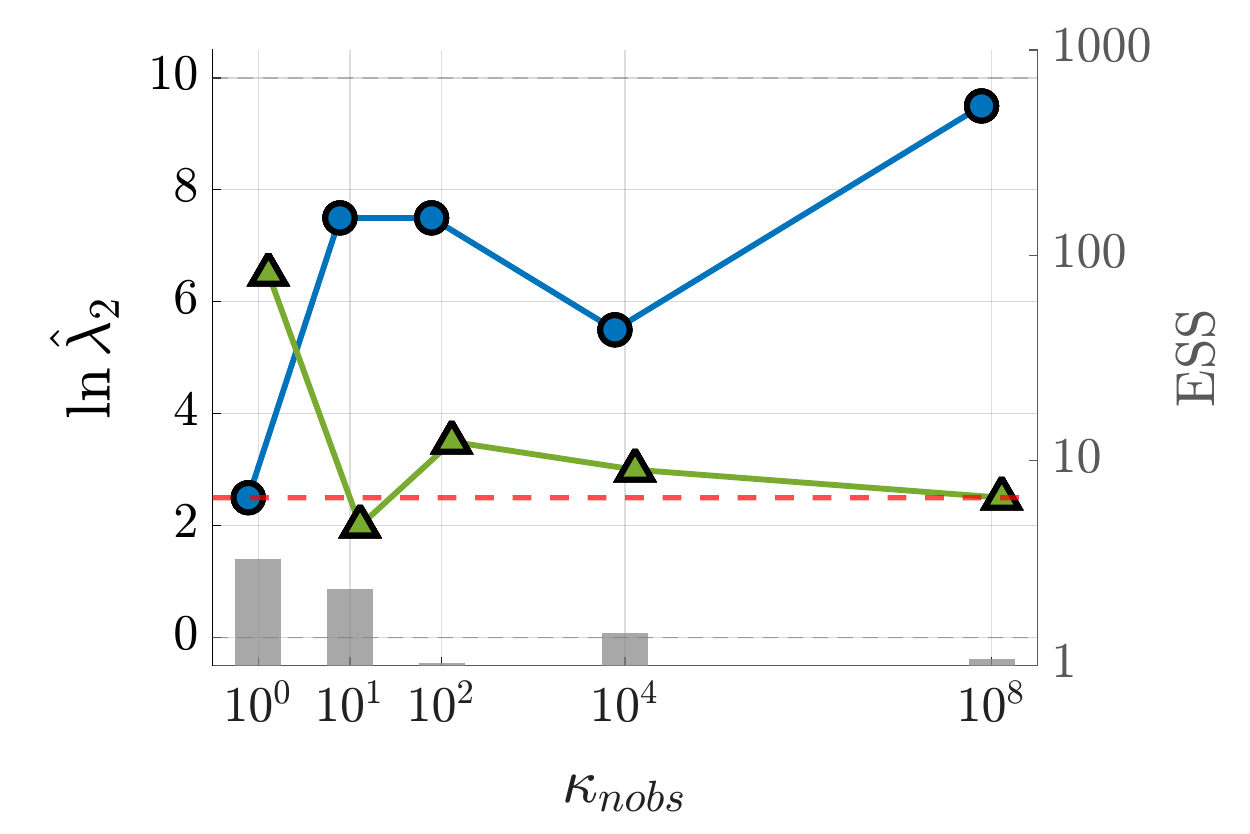}
	\end{tabular}
	\end{center}

	{\footnotesize {\em Notes}: Argmax of $\ln \lambda_1$ (left panel) and $\ln \lambda_2$ (right panel) over the $\ln \lambda$ grid as a function of $\kappa_{\text{nobs}}$, for the harmonic mean Q4 MDD approximation (blue circles) and the imputed MDD (green triangles). $\kappa_{\text{obs}}=10^{-4}$. Gray bars (right axis): ESS for the harmonic mean approximation at the MDD argmax. Red dashed line: ``tight'' Q4 hyperparameters of Table~\ref{tab:empirical.mdd}.}\setlength{\baselineskip}{4mm}
\end{figure}

\noindent {\bf Hyperparameter Selection under Q4 Sampling.} Figure~\ref{fig:empirics.lambdahat.Q4} is the Q4 counterpart of Figure~\ref{fig:empirics.lambdahat} in Section~\ref{subsec:empirics.data}. The pattern is the same as under MA-Q4 sampling. The ESS of the harmonic mean approximation is close to one for $\kappa_{\text{nobs}} \geq 10^2$. The associated $\ln \hat{\lambda}_1$ equals 3 at $\kappa_{\text{nobs}} = 1$ and drops to zero, the lower bound of the grid, at $\kappa_{\text{nobs}} = 10$, while $\ln \hat{\lambda}_2$ rises from 2.5 to values between 5.5 and 9.5. The imputed MDD behaves in the opposite fashion: as $\kappa_{\text{nobs}}$ is increased, $\ln \hat{\lambda}_1$ rises from 0 to 4.5 and $\ln \hat{\lambda}_2$ falls from 6.5 to values between 2 and 3.5.

\begin{figure}[H]
	\caption{Posterior Distribution of Aliased Moduli, $K=6$, $p=2$, $\ln \lambda_* =1.5$}
	\label{fig:empirics.aliasing.modulus}
	\begin{center}
		\setlength{\tabcolsep}{3pt}
		\begin{tabular}{ccc}
			& Period 2: $\varrho_2$ & Period 4: $\varrho_4$ \\
			\rotatebox{90}{\phantom{aaaa} ``Loose'' MA-Q4 Prior} &
			\includegraphics[height=2in]{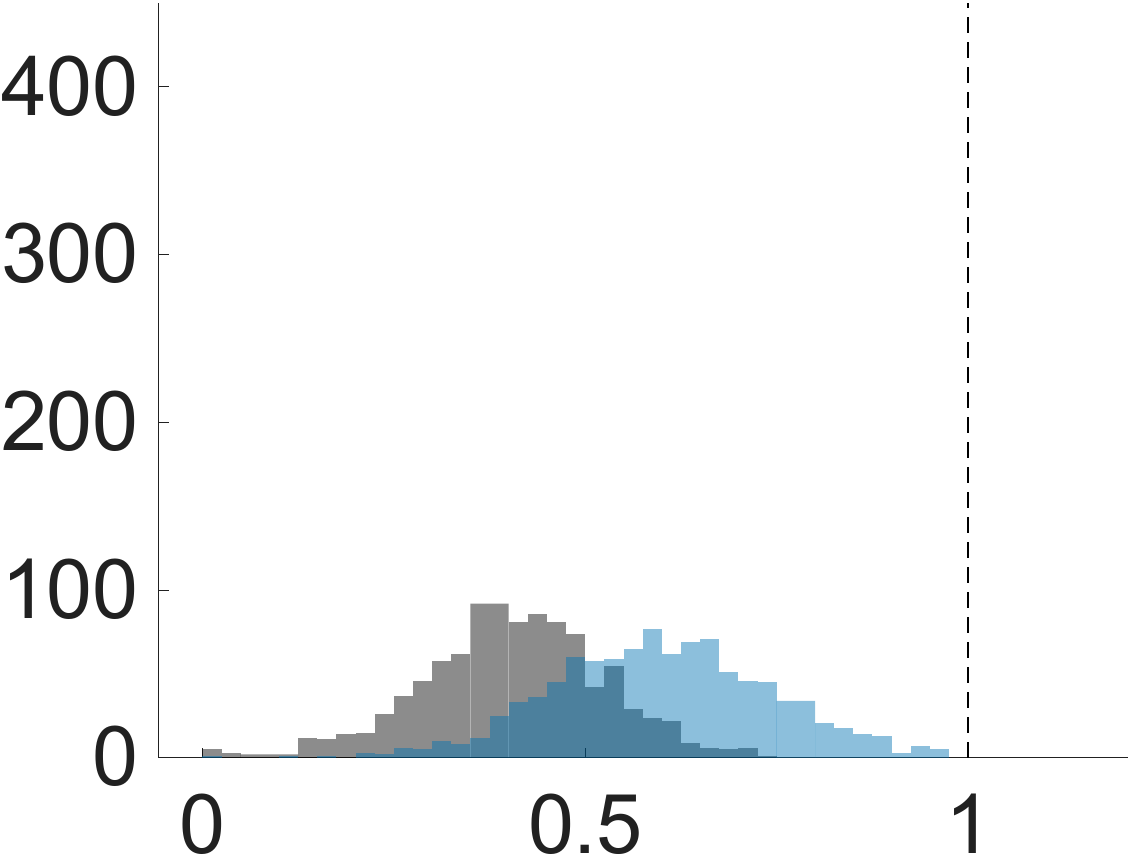} &
			\includegraphics[height=2in]{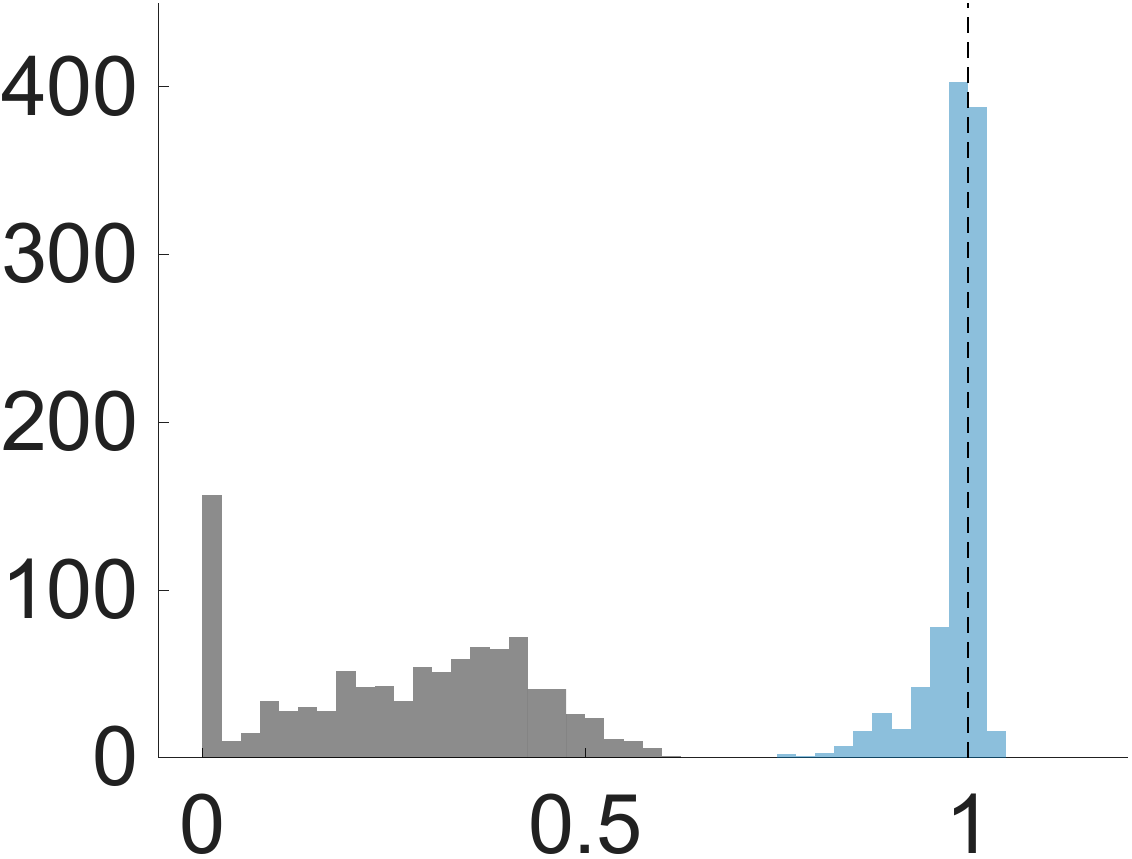} \\
			\rotatebox{90}{\phantom{aaaa} ``Tight'' MA-Q4 Prior} &
			\includegraphics[height=2in]{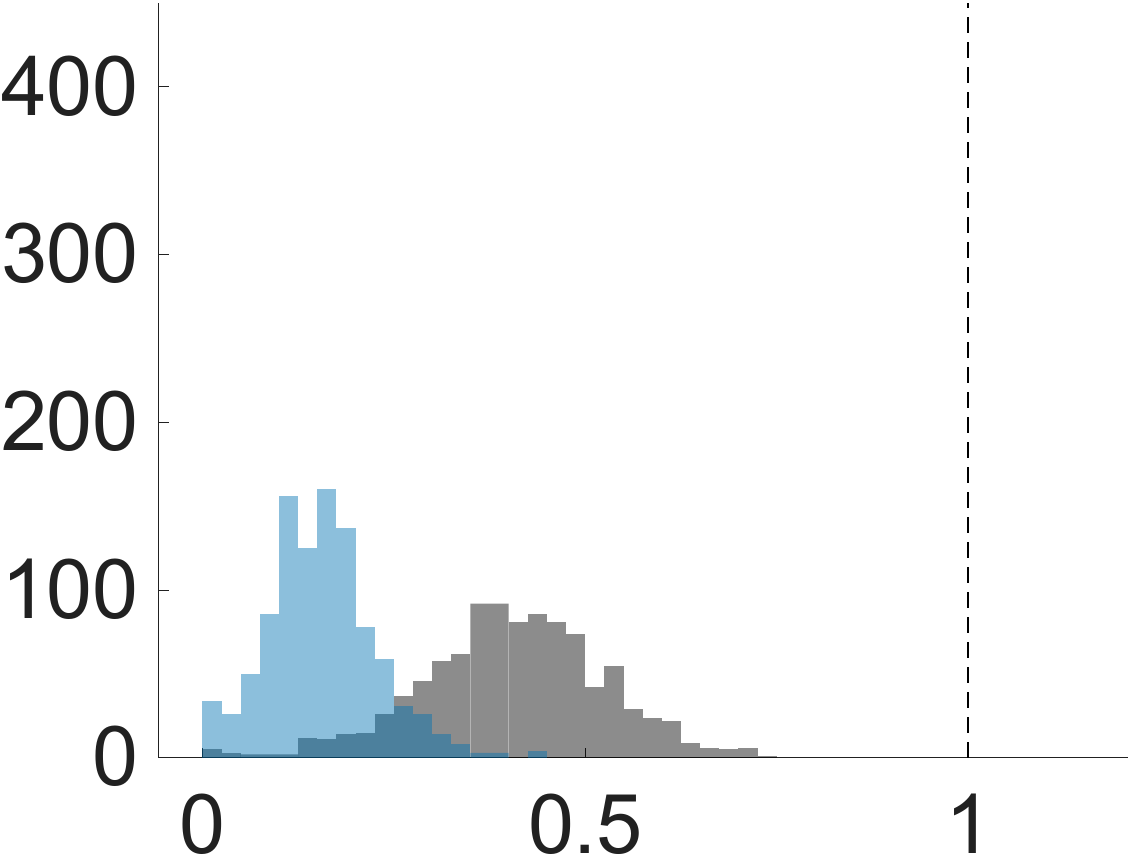} &
			\includegraphics[height=2in]{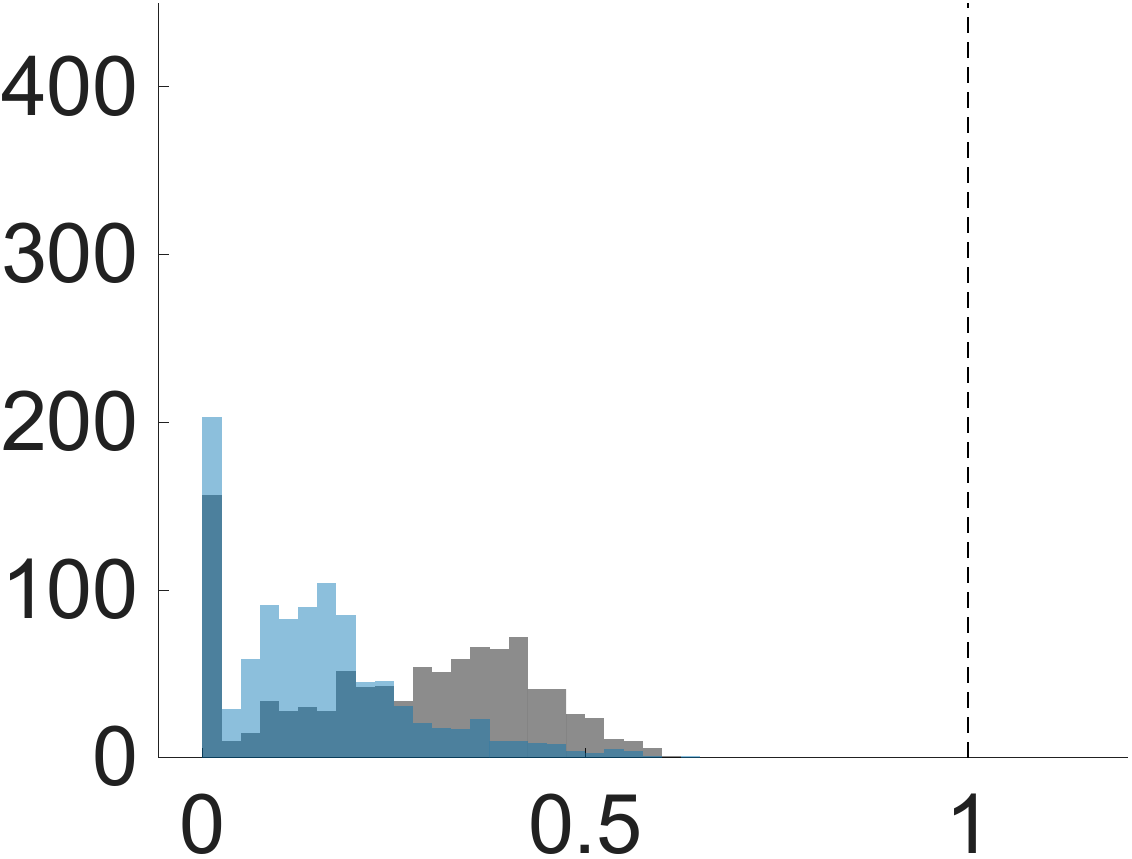}
		\end{tabular}
	\end{center}
	{\footnotesize {\em Notes}: Distribution across posterior draws (thinned one in fifty) of the largest modulus of the eigenvalues in ${\cal A}_2$ (left column) and ${\cal A}_4$ (right column), the frequencies that four-quarter sampling annihilates; FI (gray) versus MA-Q4 (blue). The vertical dashed line marks a modulus of one. ``Loose'' and ``tight'' hyperparameters as in Table~\ref{tab:empirical.mdd}; FI is the same in both rows.}\setlength{\baselineskip}{4mm}
\end{figure}

\noindent {\bf Moduli of Eigenvalues in the Aliasing Bands.} Figure~\ref{fig:empirics.aliasing} in Section~\ref{subsec:empirics.data} shows the eigenvalues at the posterior mean. Figure~\ref{fig:empirics.aliasing.modulus} complements it with the posterior distributions of $\varrho_2$ and $\varrho_4$, the largest moduli of the eigenvalues in the period-2 and period-4 aliasing bands ${\cal A}_2$ and ${\cal A}_4$ defined in Section~\ref{subsec:oddsandends.aliasing}. Under FI (gray histograms, identical in top and bottom panels), which always uses a ``tight'' prior, the posterior distribution of $\varrho_2$ is centered around 0.4. The posterior distribution of $\varrho_4$ has a point mass at zero (draws without an eigenvalue in ${\cal A}_4$) and is otherwise centered around 0.3. Under MA-Q4 (blue histograms) with the ``loose'' prior (top panels), the distribution of $\varrho_4$ is concentrated close to one and the distribution of $\varrho_2$ is centered around 0.6. Under the ``tight'' prior (bottom panels) both distributions are centered around 0.15, again with a point mass at zero for $\varrho_4$. Thus, stronger shrinkage suppresses both the number and the modulus of the eigenvalues in the aliasing bands. Computational details are given in Appendix~\ref{subapp:MF.mdd.Q4.sampling}.

\end{appendix}
	
\end{document}